\documentclass[aps,prxquantum,reprint,superscriptaddress,nofootinbib,floatfix,
  amsmath,amssymb,longbibliography]{revtex4-2}
\usepackage{graphicx}
\usepackage[colorlinks=true,linkcolor=blue,citecolor=blue,urlcolor=blue]{hyperref}
\usepackage{xcolor}
\usepackage{braket}
\usepackage{booktabs}
\usepackage{array}[=2016-10-06]
\usepackage[expansion=false]{microtype}
\usepackage{enumitem}
\usepackage{amsthm}
\usepackage{bm}

\DeclareMathOperator*{\argmin}{\arg\!\min}

\newcommand{\tr}{\mathrm{Tr}}
\newcommand{\Ustar}{U^{*}}

\newcommand{\Nexc}{N_{\mathrm{exc}}}
\newcommand{\Liou}{\mathcal{L}}
\newcommand{\dAB}{d_{AB}}
\newcommand{\Hcal}{\mathcal{H}}
\newcommand{\Bcal}{\mathcal{B}}
\newcommand{\norm}[1]{\left\|#1\right\|}
\newcommand{\abs}[1]{\left|#1\right|}
\newcommand{\ip}[2]{\langle #1, #2\rangle_{\rm HS}}
\newcommand{\dket}[1]{|#1\rangle\!\rangle}
\newcommand{\dbra}[1]{\langle\!\langle #1|}

\newcommand{\id}{\mathbf{1}}

\newtheorem{theorem}{Theorem}
\newtheorem{proposition}[theorem]{Proposition}
\newtheorem{lemma}[theorem]{Lemma}
\newtheorem{corollary}[theorem]{Corollary}

\graphicspath{{figs/}}

\begin{document}

\title{Quantum Nature Import}

\author{Shunji Matsuura}
\affiliation{RIKEN Center for Interdisciplinary Theoretical and Mathematical Sciences (iTHEMS), RIKEN, Wako, Saitama 351-0198, Japan}
\affiliation{Department of Electrical and Computer Engineering, University of British Columbia, Vancouver, BC V6T 1Z4, Canada}
\affiliation{Stewart Blusson Quantum Matter Institute, University of British Columbia, Vancouver, BC V6T 1Z4, Canada}
\affiliation{Center for Mathematical Science and Advanced Technology (MAT), Japan Agency for Marine-Earth Science and Technology (JAMSTEC), Yokohama 236-0001, Japan}
\affiliation{Department of Physics, University of Guelph, Guelph, ON N1G 2W1, Canada}
\author{Yoji Kawamura}
\affiliation{Center for Mathematical Science and Advanced Technology (MAT), Japan Agency for Marine-Earth Science and Technology (JAMSTEC), Yokohama 236-0001, Japan}
\author{Joseph Salfi}
\affiliation{Department of Electrical and Computer Engineering, University of British Columbia, Vancouver, BC V6T 1Z4, Canada}
\affiliation{Stewart Blusson Quantum Matter Institute, University of British Columbia, Vancouver, BC V6T 1Z4, Canada}
\affiliation{Department of Physics and Astronomy, University of British Columbia, Vancouver, BC V6T 1Z4, Canada}
\author{Franco Nori}
\affiliation{Center for Quantum Computing (RQC), RIKEN, Wako, Saitama 351-0198, Japan}
\affiliation{Physics Department, University of Michigan, Ann Arbor, MI 48109, USA}
\author{Elo\"ise Baril}
\affiliation{Department of Electrical and Computer Engineering, University of British Columbia, Vancouver, BC V6T 1Z4, Canada}
\author{Satoshi Iso}
\affiliation{RIKEN Center for Interdisciplinary Theoretical and Mathematical Sciences (iTHEMS), RIKEN, Wako, Saitama 351-0198, Japan}
\affiliation{KEK Theory Center, Institute of Particle and Nuclear Studies, Oho 1-1, Tsukuba, Ibaraki 305-0801, Japan}
\affiliation{Graduate University for Advanced Studies (SOKENDAI), Oho 1-1, Tsukuba, Ibaraki 305-0801, Japan}

\begin{abstract}
Importing quantum states directly from nature into quantum computers
would open new possibilities for the natural sciences.
Yet the microscopic degrees of freedom of natural systems
are generally inaccessible to direct control and measurement.
We introduce Quantum Nature Import (QNI),
a framework for coherently transferring unknown quantum states
from natural systems to quantum processors using only probe access,
and show that such a transfer is possible.
The key is the combination of probe-based Hamiltonian learning
with a recovery protocol that needs no gates or measurements on the natural system,
so that the learned dynamics suffices to transfer the state.
As a realization, we combine a new Hamiltonian-learning method,
infinite-temperature autocorrelation matching (iTAM),
with Hayden--Preskill--Yoshida--Kitaev (HPYK) recovery.
For a fixed pure input state,
we derive exact expressions for the acceptance probability and conditional fidelity
in terms of the reduced natural-system dynamics,
which reduce to the known trade-off under strong scrambling
and reveal limits set by symmetries and incomplete scrambling.
Amplification acts as a spectral filter of the Choi state of the reduced dynamics
and can raise acceptance without generally preserving fidelity
or overcoming symmetry-imposed ceilings.
We prove stability bounds linear in the Hamiltonian fitting error,
with explicit dependence on the number of amplification rounds and,
for fidelity, the acceptance probability.
Benchmarks on the Dicke model and two others show that learned decoders
match exact-Hamiltonian decoders for noiseless data,
leaving the natural dynamics as the dominant limitation in the tested regimes,
and we quantify robustness against measurement noise.
\end{abstract}

\maketitle

\tableofcontents

\section{Introduction}
\label{sec:intro}

Our understanding of natural systems has largely relied on indirect measurement.
In conventional approaches,
experiments measure observables such as order parameters,
correlation functions, and responses to external fields.
In parallel, theoretical studies investigate simplified models,
typically described by Hamiltonians, to explain the observed quantities.
By comparing experimental results with theoretical predictions,
we determine whether the Hamiltonian used in the analysis
captures the underlying physical systems accurately.
A natural question is whether the Hamiltonian itself
can be determined directly from measurements on the system.
Reference~\cite{matsuura2026opkrylov}
(see also
Refs.~\cite{burgarth2009coupling,difranco2009hamiltonian,zhang2014,sone2017,chen2025probe})
addresses this question at the level of the time evolution generator of operators,
building on Krylov-space
methods~\cite{parker2019universal,rabinovici2022krylov,liu2022krylov,nandy2025quantum,matsuura2026state}.
It shows that restricted-access probe measurements
recover a rigorous, model-independent spectral object
encoding the dynamics of an uncontrolled system,
without oracle access to its Hamiltonian.

A similar problem arises when studying quantum states generated by natural systems.
On programmable quantum processors, quantum states can be prepared, transformed,
and measured using accurate quantum control techniques.
For example, quantum state tomography reconstructs
the density matrix of a quantum state from measurements
performed on multiple identically prepared
copies~\cite{cramer2010efficient,gross2010quantum,xiao2025unified}.
Quantum processors also allow more general measurements,
including collective measurements on multiple copies
and quantum circuits designed to extract specific properties
of a state~\cite{aharonov2022quantum,huang2021quantum}.
These capabilities provide access to information
about quantum states that may be significantly less efficient
to obtain by measuring each quantum state separately.

In contrast, natural quantum systems generally
do not provide the same level of microscopic control.
Here, we use the term ``natural quantum systems''
to refer broadly to quantum systems that are not programmable,
for example, quantum materials studied in
condensed matter physics and molecules studied in chemistry laboratories.
Unlike quantum states prepared on programmable quantum computers,
states in natural quantum systems cannot generally be manipulated
through arbitrary quantum gates or subjected to arbitrary quantum measurements.
Experimental access is typically restricted to a limited set of observables.
Controllable few-level systems coupled to larger,
uncontrolled quantum degrees of freedom are available
in platforms such as nitrogen-vacancy (NV)
centers~\cite{doherty2013nitrogen,li2016nv,li2020enhancing},
trapped ions~\cite{porras2004effective},
and single dopant atoms in silicon~\cite{salfi_ge,kobayashi2021}.
See Ref.~\cite{degen2017quantum} for a review of quantum sensing.
As a result, quantum algorithms that operate directly on quantum states
cannot generally be applied to states in natural quantum systems.

Transferring quantum states from natural systems into programmable quantum processors
while preserving their coherence would overcome this restriction.
Once imported, these states could be processed using quantum circuits and measurements
that are unavailable on the original physical system.
Without such a transfer, observing the microscopic quantum state
of a natural system (quantum state tomography) is not possible in general,
because its microscopic degrees of freedom can be
neither controlled nor measured individually.
Coherent state import would therefore provide access to microscopic quantum-state information
that is out of reach of any measurement performed directly on the natural system. 

This could open new possibilities for studying natural quantum systems.
For example, imported quantum states could be used to
characterize entanglement and other quantum correlations
through measurements that are difficult to implement
directly on the natural
system~\cite{horodecki2009quantum,brydges2019probing,elben2023randomized,lin2025resource}.
Such coherent access can also provide substantial computational advantages
over measuring each quantum state separately without quantum memory.
For certain tasks, coherent processing offers
provable exponential advantages in sample complexity
over protocols restricted to individual measurements~\cite{chen2022exponential}.
The quantum algorithmic measurements (QUALMs) framework~\cite{aharonov2022quantum}
establishes exponential separations between coherent and incoherent experimental protocols.
Huang et al.~\cite{huang2021quantum} further proved information-theoretic exponential advantages
for quantum learning tasks, including the prediction of incompatible observables.
Related quantum advantages have also been demonstrated experimentally
on superconducting quantum processors~\cite{huang2021quantum}.

Beyond quantum measurements,
quantum simulations could be initialized with states prepared by nature,
rather than states artificially prepared on quantum computers.
This would enable the study of their subsequent quantum dynamics under different Hamiltonians,
including quantum
quenches~\cite{polkovnikov2011colloquium,lloyd1996universal,georgescu2014quantum}.
Imported quantum states could also serve as inputs to
quantum machine-learning
algorithms~\cite{lloyd2014quantum,biamonte2017quantum,cong2019quantum,sharma2022reformulation,huang2021quantum}.

However, coherently transferring an unknown quantum state
from a natural system into a quantum computer presents a fundamental challenge.
Conventional quantum state transfer and teleportation
protocols~\cite{bennett1993teleporting,bose2003quantum,kimble2008quantum}
require controlled operations, measurements, or both on the system carrying the original state.
Such operations are generally unavailable for natural quantum systems
whose microscopic degrees of freedom cannot be directly controlled.
Furthermore, the Hamiltonian governing the dynamics may be unknown.
Even if the natural dynamics could in principle
generate the operations required for quantum state transfer,
the unknown Hamiltonian makes it difficult to determine how to implement them.

The Hayden--Preskill--Yoshida--Kitaev (HPYK) protocol~\cite{hayden2007black,yoshida2017efficient}
provides an alternative based on the scrambling dynamics and a programmable decoder.
The decoding process is performed on a programmable quantum processor
that implements the dynamics of an effective Hamiltonian
describing the relevant degrees of freedom of the natural quantum system.
The HPYK decoder requires implementing $\Ustar = e^{+iH^{*}t}$ on the quantum computer,
where $H$ is the microscopic Hamiltonian of the natural system.
For the real Hamiltonians considered here, $\Ustar = e^{+iHt}$,
as explained in Sec.~\ref{sec:interface}.

The Hayden--Preskill protocol,
originally introduced in the context of the black hole information problem~\cite{hayden2007black},
has also motivated theoretical proposals and experimental demonstrations
of quantum information scrambling and recovery in controllable quantum systems.
Yoshida and Yao related decoding to scrambling and decoherence
via teleportation~\cite{yoshida2019disentangling},
and Landsman et al.~\cite{landsman2019verified} implemented
a teleportation-based scrambling test motivated by Yoshida--Kitaev decoding
on a trapped-ion quantum computer.
The recovery has also been studied
in Hamiltonian systems~\cite{nakata2024recovery}
and in the presence of symmetries and conservation
laws~\cite{yoshida2019soft,tajima2021universal,nakata2023black}.
Purity-based measures of decoding error have been analyzed
in Haar-random and dual-unitary circuits~\cite{rampp2023hayden}.

The Yoshida--Kitaev circuit implements the adjoint of the Hayden--Preskill channel,
which is a Petz-type recovery map~\cite{nakayama2023petzlite,li2024projective}.
Its acceptance probability can be raised by a Grover-type
iteration~\cite{yoshida2017efficient,grover1996fast,brassard2002amplitude},
and fixed-point amplitude amplification based on quantum singular value transformation (QSVT)
extends this to general channels and nonflat spectra~\cite{utsumi2026explicit,zhao2026petz}.

The Petz map can be implemented using QSVT~\cite{gilyen2022petz}.
A polar transformation provides a unified description
of stochastic, deterministic, and Petz-lite decoders~\cite{zhao2026petz},
and QSVT can also reduce the need for postselection~\cite{wang2025relieving}.
In our setting, polar filtering can be implemented
using the learned mirror decoder without further access to the natural system
(Sec.~\ref{sec:stability}).

Cheng et al.~\cite{cheng2020dicke}
proposed a realization of the Yoshida--Kitaev decoder with two coupled Dicke models,
and Huang et al.~\cite{huang2025scrambling}
reported an experimental simulation of Yoshida--Kitaev decoding.
More recently,
Vikram et al.~\cite{vikram2026bidirectional}
proposed a bidirectional quantum state transfer protocol based on scrambling dynamics.
All of these studies investigate quantum information recovery
using specified models or controllable quantum dynamics; in particular,
the Dicke-model proposals~\cite{cheng2020dicke,vikram2026bidirectional}
assume a known Hamiltonian and the ability to reverse
the dynamics by changing the signs of its parameters.
In contrast,
we consider natural systems whose Hamiltonians are unknown
and whose dynamics cannot be directly controlled.

In this work,
we introduce Quantum Nature Import (QNI),
a general framework for coherently transferring unknown quantum states
from natural systems to programmable quantum processors using only probe access.
To our knowledge,
no previous protocol has established coherent state import under these restrictions.
The QNI protocol consists of two stages.
In the first stage,
the Hamiltonian of the natural system is learned from probe measurements.
In the second stage,
the learned Hamiltonian is used to transfer the quantum state
to a programmable quantum processor without applying gates or performing
measurements directly on the natural system.
The QNI protocol does not depend on a particular choice
of Hamiltonian learning or state recovery method.
In this paper, we present a concrete realization of QNI
by combining infinite-temperature autocorrelation matching (iTAM) with HPYK recovery,
a special case of Petz-type recovery~\cite{nakayama2023petzlite,li2024projective}.
Other Hamiltonian learning methods,
such as quantum probe tomography~\cite{chen2025probe},
could also be used within the QNI framework.
We analyze both the unamplified protocol and the protocol
with Grover amplification~\cite{yoshida2017efficient}
(Secs.~\ref{sec:oracle_pair} and~\ref{sec:grover}).
\begin{figure*}[tbp]
\centering
\includegraphics[width=0.9\textwidth]{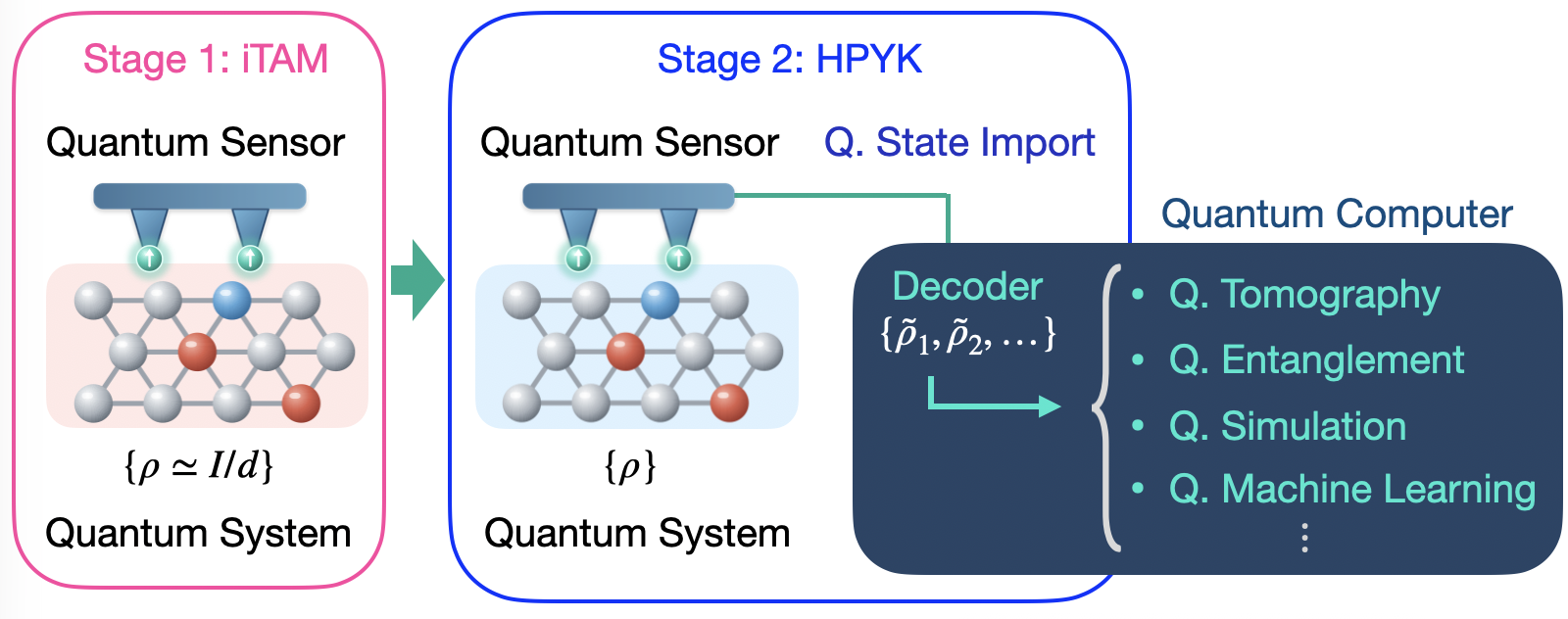}
\caption{
\textbf{Realization of Quantum Nature Import (QNI) using iTAM and HPYK recovery.}
The goal is to transfer an unknown quantum state from a natural
quantum system into a programmable quantum computer,
without directly controlling or measuring the natural system.
The protocol consists of two stages.
In Stage~1 (pink box), quantum sensors interact with the
natural system, which is prepared near the maximally mixed
state $\rho \simeq I/d$, where $d$ is its Hilbert-space dimension.
Measurements on the sensors provide autocorrelation signals,
which are used by infinite-temperature autocorrelation matching (iTAM)
to learn the unknown parameters of the system Hamiltonian.
The learned Hamiltonian is then used to construct a quantum decoder.
In Stage~2 (blue box), the natural system contains an unknown
quantum state $\rho$, which need not be maximally mixed.
A controllable quantum sensor acts as a probe and interacts
with the natural system.
The probe is then collected and transferred coherently
to the quantum computer, as indicated by ``Q. State Import.''
The learned decoder and a $\Phi$-projection implement the
Hayden--Preskill--Yoshida--Kitaev (HPYK) recovery protocol,
which recovers the unknown quantum state
on the quantum computer upon successful projection.
The resulting states $\{\tilde\rho_1,\tilde\rho_2,\ldots\}$
are approximations to the original unknown states
and can be used for quantum state tomography,
the study of quantum entanglement,
quantum simulations initialized with natural quantum states,
and quantum machine learning.
Both stages require access only to the controllable probes,
with no direct control or measurement of the natural system.}
\label{fig:state_import_overview}
\end{figure*}

Figure~\ref{fig:state_import_overview} illustrates
the realization of QNI based on iTAM and HPYK.
In the Hamiltonian learning stage,
carried out once before any state is imported,
the controllable probe interacts with the natural quantum system.
Only the probe is prepared and measured.
For iTAM, the thermal energy of the natural system
needs to be much larger than its own coupling energy scale, $k_BT \gg \|H_A\|$,
with $H_A$ the part of $H$ acting on the natural system alone,
so that its state is well approximated by the maximally mixed state
$\rho^{\textrm{max mixed}}_A \simeq \mathbf 1_A / d_A$.
Given a known interaction form,
iTAM fits measured probe autocorrelations
to a parametrized Hamiltonian model $H(\lambda)$
to estimate the unknown couplings $\hat\lambda$.
Full column rank of the Jacobian of the modeled autocorrelations
with respect to the coupling parameters
is a sufficient condition for local identifiability.
The method requires neither excitation-number conservation
nor re-thermalization at different temperatures.
Deviations from the idealized high-temperature preparation
introduce model mismatch in the learning stage.

In the subsequent coherent import stage,
the natural quantum system carries an unknown state $|\psi\rangle_A$.
The fitted Hamiltonian is used to construct an executable HPYK decoder
on the programmable quantum processor.
The state is recovered without directly controlling or measuring the natural system.
We assume that the Hamiltonian remains unchanged between the two stages.
This realization requires no oracle access to the Hamiltonian.

Although we use iTAM in this work,
the stability bound for HPYK recovery in Theorem~\ref{thm:main}
depends on the learning method
only through the Hamiltonian fitting error $\epsilon_{\rm fit}$.
Under the same recovery assumptions,
the bound therefore also applies
when the decoder is constructed from parameters $\hat\lambda$
obtained by another learning method.

Several methods have been developed for learning Hamiltonians
under restricted experimental access~\cite{burgarth2012,lapasar2012,difranco2009hamiltonian},
in addition to methods that assume more general
access~\cite{wiebe2014,wang2017experimental,anshu2021sample,haah2021optimal,bairey2019,huang2023heisenberg,stilckfranca2024efficient,bakshi2024learning,hangleiter2024}.
Parameter estimation from quantum-jump records has also been studied~\cite{rinaldi2024}.
These methods differ in their assumptions about the accessible measurements
and the degree of control available over the natural quantum system.
For example, Zhang and Sarovar~\cite{zhang2014} identified the parameters of a Hamiltonian
with a known interaction form from time traces of local observables
using an eigensystem realization algorithm and solving a system of polynomial equations,
an approach later adapted to single-probe access with a maximally mixed background
by Sone and Cappellaro~\cite{sone2017};
however, these realization-based methods rely on a transfer-function step
without end-to-end noise-propagation guarantees,
whereas iTAM fits the infinite-temperature probe autocorrelations directly.
Survival-amplitude methods of the Burgarth--Maruyama--Nori
type~\cite{burgarth2009coupling,burgarth2009indirect,burgarth2011indirect}
are formulated for chains that conserve the total excitation number $\Nexc$
and are accessed through an edge probe.
Here we do not assume that $\Nexc$ is conserved, as for
the Dicke model~\cite{emary2003chaos,kirton2019introduction}
used in our benchmarks (Sec.~\ref{sec:benchmark_models}),
a situation that arises naturally
in ultrastrongly coupled light--matter systems~\cite{kockum2019ultrastrong}.

Meanwhile,
quantum probe tomography~\cite{chen2025probe}
established the first rigorous end-to-end $\mathrm{poly}(1/\varepsilon)$ guarantee
in this more general setting without excitation-number conservation.
Quantum probe tomography estimates derivatives of probe observables
with respect to both time and inverse temperature.
It therefore requires access to natural systems prepared at different controlled temperatures.
In contrast, iTAM uses probe autocorrelations at a single temperature,
namely infinite temperature ($\beta = 0$, where $\beta$ is the inverse temperature),
and requires no re-thermalization at different temperatures.
The two methods are complementary because they rely on different experimental access assumptions.
We defer a detailed comparison to Sec.~\ref{sec:construct}.

Our main result is a concrete realization of QNI
using only probe access to the natural system.
We characterize its recovery performance,
establish the accuracy required for Hamiltonian learning,
and verify the protocol numerically.
For a fixed pure input state,
the acceptance probability and the conditional fidelity of the unamplified protocol
are given exactly in terms of the reduced dynamics of the natural system
(Sec.~\ref{sec:oracle_pair}).
Their product, the accepted overlap, is bounded by $1/d_A$ for any dynamics and any decoder,
and for the oracle decoder it equals the purity of the reduced state divided by $d_A$
(Sec.~\ref{sec:wacc}).
Under strong scrambling the acceptance probability falls to order $d_A^{-2}$
while the conditional fidelity approaches one,
whereas a conserved quantity caps the conditional fidelity
at the largest weight of the input in a symmetry sector,
however long the system evolves (Sec.~\ref{sec:sourcelimits}).
For the amplified protocol,
we show that amplification acts on the accepted state
as a spectral filter of the Choi state of the reduced dynamics,
yielding closed-form expressions for any number of Grover iterations
(Secs.~\ref{sec:grover} and~\ref{sec:grover_effect}).
Amplification can increase the acceptance probability
but does not generally preserve the conditional fidelity.
It cannot overcome the fidelity ceiling imposed by symmetry.
For the learned decoder,
we prove stability bounds for the acceptance probability
and the conditional fidelity that are linear in the Hamiltonian fitting error
and the number of mirror calls.
The fidelity bound also depends on the inverse square root
of the larger of the learned and oracle acceptance probabilities
(Sec.~\ref{sec:stability}).
Numerical benchmarks on the Dicke model and two other models show that,
for noiseless data, the learned decoder performs as well as
the decoder built from the exact Hamiltonian,
so that the dynamics of the natural system is the dominant limitation in the tested regimes,
and they quantify the effect of measurement noise (Sec.~\ref{sec:results}).

The rest of this paper is organized as follows.
Section~\ref{sec:interface} formulates the coherent interface problem
and reduces state import to implementing $\Ustar$ on the programmable processor.
Section~\ref{sec:theory} determines what the unamplified and the amplified protocols
can achieve with the exact (oracle) decoder,
namely the acceptance probability and the conditional fidelity
together with their structural and dynamical limits.
Section~\ref{sec:construct} then establishes the accuracy requirements
for the learned Hamiltonian, states the stability bounds for both protocols,
and presents iTAM and the construction of the executable decoder from probe data.
Section~\ref{sec:results} tests these results numerically
on the Dicke benchmark and on other Hamiltonians.
Section~\ref{sec:experimental-feasibility}
investigates experimental implementation and time scales.
Section~\ref{sec:discussion} discusses the scope and limitations of the protocol.
The central comparison is presented in Fig.~\ref{fig:tradeoff},
which plots the acceptance probability and the conditional fidelity
of the unamplified and the amplified protocols in a single plane.
Technical details are given in the appendices.
Appendix~\ref{sec:S1} fixes the notation,
and Appendix~\ref{sec:oracle_si} proves the oracle identities and the universal upper bound.
Appendix~\ref{sec:petz} relates the HPYK circuit to the Petz map,
and Appendix~\ref{sec:grover_SI} contains the proofs for the amplified protocol.
Appendix~\ref{sec:S4} proves the stability theorems,
and Appendix~\ref{sec:Saprime} gives the iTAM fitting protocol.
Appendix~\ref{sec:numdetails} collects the numerical details.

Throughout this paper, ``qubit'' is used for brevity
and also stands for a $d$-level system (qudit) or a bosonic mode,
such as a cavity photon, whenever the context requires it.
The term ``logical qubit'' then means the corresponding logical degree of freedom.

\section{The Coherent Interface Problem}
\label{sec:interface}

\begin{figure}[tbp]
\centering
\includegraphics[width=0.7\columnwidth]{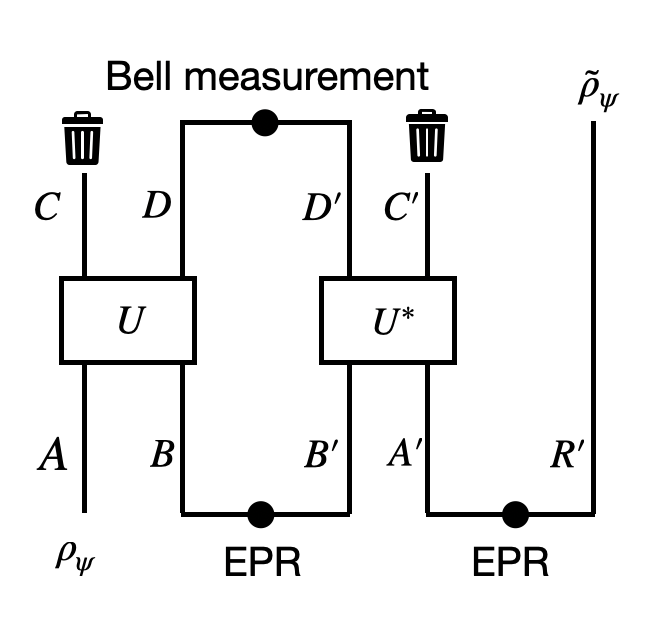}
\caption{
\textbf{Quantum state recovery using the Hayden--Preskill--Yoshida--Kitaev (HPYK) protocol.}
Time runs upward.
The input state to be imported, $\rho$,
enters the natural quantum system register $A$ of dimension $d_A$.
A maximally entangled Einstein--Podolsky--Rosen (EPR) pair $BB'$
of local dimension $d_B$ serves as a controllable probe
(such as cavity photons in our benchmarks):
the probe register $B$ is the half of the EPR pair that acts as the quantum sensor
coupled to $A$ (the same register used both to probe the natural system
for Hamiltonian learning and as the probe of the recovery circuit),
while the partner probe register $B'$ is held on the controllable quantum processor.
The unknown natural time-evolution operator $U = e^{-iHt}$ acts jointly on $A$ and $B$,
scrambling $\rho$ and splitting the output into
a discarded register $C$ (remaining in nature, shown by the trash icon)
and a collected register $D$ (in our benchmarks, the entire probe $B$).
On the controllable processor,
an auxiliary EPR pair $A'R'$ of local dimension $d_A$ is prepared,
consisting of an ancilla register $A'$ and a recovery register $R'$.
The decoder $\Ustar = e^{+iH^{*}t}$,
the complex-conjugate evolution implemented on the programmable quantum processor,
acts on $A'$ and $B'$,
producing a discarded register $C'$ (trash icon) and a collected register $D'$.
Both the decoder and the final $\Phi$-projection on $(D,D')$
are implemented on the controllable processor together with $B'$, $A'$, and $R'$.
When the scrambling is sufficiently strong, approaching Haar-random,
the successful $\Phi$-projection teleports $\rho$ into $R'$,
yielding the imported state $\tilde{\rho} \approx \rho$
with fidelity approaching unity~\cite{hayden2007black,yoshida2017efficient}.}
\label{fig:protocol}
\end{figure}

The objective of this work is to establish a coherent interface
between an uncontrolled physical system and a programmable quantum processor.
Figure~\ref{fig:protocol} illustrates the setting.
A natural system $A$ interacts with a controllable probe $B$ under an unknown Hamiltonian
$H = H_{\textrm{nature}} + H_{\textrm{nature-probe}} + H_{\textrm{probe}}$,
becoming entangled through scrambling dynamics.
The system is assumed to be inaccessible at the microscopic level.
Its individual degrees of freedom cannot be directly addressed
or measured, and its dynamics cannot be modified during evolution.
Operations conditioned on its quantum state are also unavailable.
The probe, by contrast, can be prepared, manipulated, and measured
with full experimental control.
Section~\ref{sec:protocol_overview} describes the two-stage protocol
and its experimental access model,
and Sec.~\ref{sec:benchmark_models} defines the benchmark Hamiltonians
used throughout this paper.

\subsection{Protocol overview and access model}
\label{sec:protocol_overview}

The mechanism that makes coherent transfer possible is
the Hayden--Preskill--Yoshida--Kitaev (HPYK) recovery
protocol~\cite{hayden2007black,yoshida2017efficient},
which introduces a programmable mirror decoder of the physical dynamics
together with auxiliary entangled registers.
The circuit in Fig.~\ref{fig:protocol} describes the import stage.
Suppose the natural quantum system carries
an unknown state $\rho$ at the beginning of each import run.
The circuit uses the natural quantum system register $A$ ($d_A$-dimensional)
carrying that input state $\rho$,
a maximally entangled Einstein--Podolsky--Rosen (EPR) probe pair $BB'$ ($d_B$-dimensional),
and a second EPR pair $A'R'$ ($d_A$-dimensional) on the controllable processor.

Although the protocol applies to arbitrary initial states of the natural quantum system,
we consider a pure state $|\psi\rangle_A$ for simplicity,
$\rho = \rho_\psi = |\psi\rangle\langle\psi|$.
The stability results extend to mixed inputs through a purification (Theorem~\ref{thm:main}).
Each run consumes one copy of the input.
The natural interaction acts on the input in every run,
and a rejected run does not leave it in its original form.
The unamplified protocol needs on average $1/p^{\rm acc}$ runs per imported state,
and therefore a steady supply of imported states requires the natural system to return
to the same $\rho$ in every run, for example a steady or thermal state.
A state that occurs only once can still be imported,
but only with the acceptance probability of a single run,
$p^{\rm acc}$ for the unamplified protocol or $p_m$ after $m$ Grover rounds
(Sec.~\ref{sec:grover}).
This is consistent with the no-cloning theorem,
because an accepted run moves the input to $R'$ and never leaves a second copy.
For a mixed input, the imported object is the density matrix $\rho$ as a whole.

The protocol proceeds in four steps.
First, prepare
$|\Psi_0\rangle = |\psi\rangle_A \otimes |\Phi\rangle_{BB'} \otimes |\Phi\rangle_{A'R'}$,
where $|\Phi\rangle = d^{-1/2} \sum_i |i\rangle |i\rangle$
is a maximally entangled pair of the relevant dimension $d$
(the $\beta = 0$ thermofield-double state~\cite{maldacena2001eternal,wu2019variational}).
Second, scramble by the uncontrolled natural evolution $U = e^{-iHt}$ on $AB$,
whose output splits into a discarded register $C$ and a collected register $D$.
Third, on the processor, apply the decoder
(compiled into gates
by standard Hamiltonian-simulation methods~\cite{lloyd1996universal,childs2021theory})
\begin{equation}
\Ustar = e^{+iH^{*}t}
\label{eq:Ustar_def}
\end{equation}
on $A'B'$, producing a discarded register $C'$ and a collected register $D'$.
The complex conjugation in $\Ustar$ follows from the EPR transpose identity.
For the maximally entangled state $|\Phi\rangle$ defined above,
the identity reads
\begin{equation}
(M \otimes \id)| \Phi \rangle = (\id \otimes M^{\mathsf{T}}) | \Phi \rangle.
\label{eq:identity}
\end{equation}
The decoder therefore uses the complex-conjugated generator $H^*$
to reverse the dynamics in the EPR representation.
For the Dicke and transversely cavity-coupled XXZ models considered here
(Sec.~\ref{sec:benchmark_models}),
$H^{*} = H$ in the EPR/computational basis, so $\Ustar = e^{+iHt}$.
For a general complex Hamiltonian, the decoder is $e^{+iH^{*}t}$.
Fourth, project $(D,D')$ onto $|\Phi\rangle$,
which is one of the Bell outcomes of $(D,D')$ (the $\Phi$-projection).
By the EPR transpose identity, the successful $\Phi$-projection recovers
$|\psi\rangle$ in $R'$ with fidelity approaching unity
as the scrambling approaches Haar-random~\cite{hayden2007black,yoshida2017efficient}.

The unamplified protocol therefore requires a successful measurement outcome.
The successful $\Phi$-projection occurs with probability $p^{\rm acc}$,
and when it does, the state delivered in $R'$ matches
the original with the conditional fidelity $F^{\rm cond}$.
The conditional fidelity $F^{\rm cond}$ quantifies
the quality of the imported state following a successful $\Phi$-projection.
We therefore report the pair $(p^{\rm acc},F^{\rm cond})$ throughout,
namely the acceptance probability
(whose inverse $1/p^{\rm acc}$ is the mean number of repetitions needed)
and the quality of the imported state.
Proofs also use the unnormalized accepted overlap
$w_{\rm acc} := p^{\rm acc} F^{\rm cond}$.
This is a technical variable, not a performance measure (Sec.~\ref{sec:wacc}).

\begin{table*}[tbp]
\centering
\caption{
\textbf{Control, measurement, and resources in the two stages.}
Here, $A$ denotes the uncontrolled natural system and
$B$ the controllable probe
(Figs.~\ref{fig:state_import_overview} and~\ref{fig:protocol}).
The two stages are separate experimental runs and require different resources.
In Stage~1,
iTAM estimates the Hamiltonian from probe measurements
without requiring a quantum processor.
The natural system is assumed to be maximally mixed.
In Stage~2,
HPYK recovery accepts an arbitrary unknown state of $A$
and requires coherent collection of the probe and processing
on a programmable quantum processor.
The only link between the stages is the learned Hamiltonian,
so the couplings must remain stable between them.
The system can evolve freely under $H$,
but its controlled evolution is unavailable.
The decoder is therefore constructed
by estimating the Hamiltonian parameters
rather than by direct subspace tomography.}
\label{tab:access_model}
\setlength{\tabcolsep}{6pt}
\begin{tabular}{@{}>{\raggedright\arraybackslash}p{0.13\textwidth}p{0.39\textwidth}p{0.39\textwidth}@{}}
\toprule
 &
\textbf{Stage 1: Hamiltonian learning (iTAM)} &
\textbf{Stage 2: Coherent import (HPYK)} \\
\midrule
\multicolumn{3}{@{}l}{\emph{Required}} \\
\addlinespace[2pt]
Natural system $A$ &
Maximally mixed (high-temperature) state, or averaged to it over repeated runs.
No preparation of individual degrees of freedom. &
Carries the unknown input $\rho$ (pure or mixed) at the start of each run,
and, for repeated imports, returns to the same $\rho$ in every run
(e.g., a steady or thermal state).
Nothing is prepared, and nothing about $\rho$ needs to be known. \\
\addlinespace
Probe $B$ &
Prepared in an eigenstate $\ket{i}$ of a probe observable $O_B$ (with $A$ maximally mixed).
After the evolution, $O_B$ is measured.
The signals from the eigenstates are combined with weights $o_i$,
the eigenvalues of $O_B$.
The data are classical outcomes. &
Prepared as half of an EPR pair $BB'$ and fully controllable.
After the interaction, collected and transferred coherently to the processor,
and kept coherent until the $\Phi$-projection. \\
\addlinespace
Evolution &
Free evolution of $AB$ under the unknown $H$
for a range of evolution times up to $t_{\rm learning}$.
Each point may come from a fresh run. &
One free evolution of $AB$ under the same $H$ for a single time $t_{\rm scramble}$. \\
\addlinespace
Processor &
Classical computer for the fit only.
No quantum memory, mirror, or $\Phi$-projection is needed. &
Programmable mirror applying $U^{*} = e^{+iH(\hat\lambda)^{*}t}$ as a gate,
an auxiliary EPR pair $A'R'$, and a $\Phi$-projection on $(D,D')$.
Grover reflections act on these controllable registers only. \\
\addlinespace
Prior knowledge &
A known parametric family $H(\{\lambda_\mu\})$ with unknown couplings,
and the overall sign of $H$ (the $H\to-H$ ambiguity of probe-only autocorrelations). &
The couplings learned in Stage~1, and none beyond them. \\
\midrule
\multicolumn{3}{@{}l}{\emph{Not required}} \\
\addlinespace[2pt]
 &
Control over thermalization, re-thermalization at several temperatures,
and any coherence of the probe after the readout. &
Reversal of the natural evolution. \\
\midrule
\multicolumn{3}{@{}l}{\emph{Forbidden (both stages)}} \\
\addlinespace[2pt]
\multicolumn{3}{@{}p{0.92\textwidth}}{
Precise prior knowledge of the couplings, spectrum, or eigenbasis of $H$,
controlled-$e^{-iHt}$ on the natural system (Hadamard tests),
conditional (controlled) free evolution of an unknown $H$ on the mirror
(a gate that the mirror cannot compile without knowing $H$),
any gate operation on the natural system $A$, any direct measurement of $A$,
and any microscopic addressing or mid-evolution control of $A$.} \\
\bottomrule
\end{tabular}
\end{table*}

The interface can be run in two ways that differ
only in what the receiver does after the probe has been collected.
In the unamplified protocol, the $\Phi$-projection is performed once, as described above,
and a failed outcome is discarded together with the natural-system state it consumed.
In the amplified protocol, introduced by Yoshida and Kitaev~\cite{yoshida2017efficient},
the $\Phi$-projection is preceded by $m$ rounds of two reflections.
One reflection changes the phase of the preferred Bell state of the stored probe pair.
The other is constructed from the programmable mirror decoder and its inverse.
Both act only on the controllable registers,
and neither reverses the evolution of the natural quantum system.
The amplified protocol is therefore compatible with
the access model for Stage~2 in Table~\ref{tab:access_model},
provided that the collected probe remains coherent throughout the procedure.

The unamplified protocol is the case $m=0$.
We write $(p_m,F_m)$ for the acceptance probability and the conditional fidelity after $m$ rounds,
so that $(p_0,F_0) = (p^{\rm acc},F^{\rm cond})$.
For sufficiently scrambling dynamics,
the acceptance probability of the amplified protocol can approach unity
using $O(d_A)$ decoder calls~\cite{yoshida2017efficient}.
For general dynamics, however, amplification also changes the conditional fidelity.
Section~\ref{sec:theory} analyzes the two protocols in parallel,
and Sec.~\ref{sec:results} tests them on the same benchmark.
The formal definition of the accepted branch and its elementary properties
are summarized in Appendix~\ref{sec:S1}.

Implementing the protocol requires
constructing the programmable decoder $\Ustar = e^{+iH^{*}t}$
without direct access to the natural quantum system.
We achieve this using infinite-temperature autocorrelation matching (iTAM),
which determines the unknown couplings of a specified parametric Hamiltonian
from probe-only measurements (Sec.~\ref{sec:construct}).
The Hamiltonian learning and coherent import stages are performed in separate runs.
During learning, the natural quantum system is assumed to be in the maximally mixed state,
corresponding to the high-temperature regime $k_B T \gg \|H_A\|$,
where $H_A$ acts on the natural system alone.
This preparation requires no microscopic addressing.
For large systems,
a single typical pure state can reproduce the infinite-temperature trace~\cite{bartsch2009}.
The system then evolves freely under the unknown Hamiltonian $H$.
By contrast, during coherent import,
the natural quantum system hosts an unknown state $|\psi\rangle_A$.
No Hamiltonian fitting is performed during this stage.
We assume that the Hamiltonian remains unchanged between learning and import.

\subsection{Benchmark models}
\label{sec:benchmark_models}

The benchmark calculations of this paper use the following Hamiltonians
with $\hbar = 1$ and dimensionless parameters.
Spin operators are those of spin-$\tfrac{1}{2}$,
$S^{x,y,z} = \sigma^{x,y,z}/2$ and $S^\pm = S^x \pm i S^y$.
The main benchmark is the Dicke model of $N$ two-level systems
(the natural system $A$, with $d_A = 2^N$)
coupled to one bosonic mode (the probe $B$),
\begin{equation}
H_{\rm sp\text{-}ph}
= \omega_0\, a^\dagger a + \omega_z J_z + \frac{2g}{\sqrt{N}} \, J_x \, (a + a^\dagger),
\label{eq:H_spph}
\end{equation}
where $a$ is the annihilation operator of the mode,
truncated at the Fock-space dimension $n_{\rm cav} = d_B$,
$J_{x,z} = \sum_{i=1}^{N} S^{x,z}_i$ and $J_\pm = \sum_{i=1}^{N} S^\pm_i$
are the collective spin operators,
$\omega_0$ and $\omega_z$ are the mode and spin frequencies,
and $g$ is the collective coupling.
Unless stated otherwise we use $\omega_0 = \omega_z = 1$ and $g = 2$.
The coupling contains the energy-conserving terms $J_+ a + J_- a^\dagger$
and the counter-rotating terms $J_+ a^\dagger + J_- a$,
so that the excitation number $a^\dagger a + J_z$ is not conserved.

Two variants test the generality of the results.
First,
the generalized Jaynes--Cummings (JC) model is the case $N = 1$
with the counter-rotating coupling reduced to $0.4$ of the energy-conserving one,
\begin{equation}
H_{\rm JC}
= \omega_0 a^\dagger a + \omega_z S^z
+ g\,(a^\dagger S^- + a S^+)
+ 0.4\,g\,(a S^- + a^\dagger S^+),
\label{eq:H_JC}
\end{equation}
with $\omega_0 = 1$, $\omega_z = 1.2$, and $g = 2$.
Second,
the cavity-coupled XXZ chain has $N$ spins with nearest-neighbor interaction
\begin{equation}
H_{\rm sp\text{-}sp}
= J \sum_{i=1}^{N-1} \bigl( S^x_i S^x_{i+1} + S^y_i S^y_{i+1} + \Delta\,S^z_i S^z_{i+1} \bigr),
\label{eq:H_spsp}
\end{equation}
where $\Delta = 1$ is the Heisenberg chain, coupled transversely to the mode,
\begin{equation}
H_{\rm XXZ\text{-}c}
= H_{\rm sp\text{-}sp} + \omega_0 a^\dagger a
+ g\,(a + a^\dagger) \sum_{i=1}^{N} S^x_i,
\label{eq:H_XXZ_c}
\end{equation}
with $J = 1$, $\Delta = 1/2$, $\omega_0 = 1$, and $g = 2$.
The transverse coupling leaves no continuous symmetry.
The uniform chain still has two discrete symmetries acting on $A$ alone,
the spin flip $\prod_i \sigma^x_i$ and the chain reflection,
which limit the fidelity through the symmetry ceiling of Eq.~\eqref{eq:sym_ceiling}.
The Grover generality benchmark therefore uses a disordered variant,
\begin{equation}
H_{\rm XXZ\text{-}dis}
= H_{\rm sp\text{-}sp} + \sum_{i=1}^{N} h_i S^z_i + \omega_0 a^\dagger a
+ g\,(a + a^\dagger) \sum_{i=1}^{N} c_i S^x_i,
\label{eq:H_XXZ_dis}
\end{equation}
with $N = 3$, $J = 1$, $\Delta = 1/2$, $\omega_0 = 1$, $g = 2$,
$(c_1,c_2,c_3) = (1,\tfrac{1}{2},\tfrac{1}{4})$, and $(h_1,h_2,h_3) = (3,1,-2)$.
The site-dependent coupling and fields break both discrete symmetries.

In the all-spin benchmark of Appendix~\ref{sec:allspin},
the chain $H_{\rm sp\text{-}sp}$ is used without the mode,
with the first $N_A$ sites forming $A$ and the remaining sites forming $B$,
optionally with next-nearest-neighbor terms of strength $J_2$ of the same form.
Throughout all benchmark models,
all times are dimensionless (for example $t=5$ in units of $1/\omega_0$ or $1/J$)
and must be converted to physical units for a given platform
(Sec.~\ref{sec:experimental-feasibility}).

\section{Performance and Limits of Quantum State Import}
\label{sec:theory}

Section~\ref{sec:interface} reduces coherent state import to implementing $\Ustar$ on the mirror,
and it introduces two ways to run the interface,
namely the unamplified protocol ($m = 0$) and the amplified protocol ($m \ge 1$).
This section characterizes the achievable performance and fundamental limits
of both protocols when the decoder is exact, which we call the oracle decoder.
Sections~\ref{sec:merit}--\ref{sec:wacc} treat the unamplified protocol.
They give closed expressions for the conditional fidelity and the acceptance probability,
identify structural and dynamical limits on the recovery,
and bound the accepted overlap by $1/d_A$.
Sections~\ref{sec:grover} and~\ref{sec:grover_effect} treat the amplified protocol,
whose performance follows from the same reduced dynamics through a spectral filter.
Section~\ref{sec:grover_cost} compares the two protocols directly.
The accuracy requirements and construction of the learned decoder
are treated in Sec.~\ref{sec:construct}.

\subsection{Fidelity, acceptance probability, and cost}
\label{sec:merit}

The conditional fidelity $F^{\rm cond}$ measures the quality of the imported state,
whereas the acceptance probability $p^{\rm acc}$ determines the cost of obtaining it.
In the unamplified protocol, one accepted output requires on average
\begin{equation}
N_{\rm repeat} = \frac{1}{p^{\rm acc}}
\label{eq:nrepeat}
\end{equation}
runs, and each run consumes one copy of the natural quantum state and one run of the mirror.
In the amplified protocol of Sec.~\ref{sec:grover}, the pair after $m$ rounds is $(p_m,F_m)$.
The mean number of copies per accepted output is $1/p_m$,
and the mean number of mirror calls is $(2m+1)/p_m$,
because the mirror is called $2m+1$ times in each run.
The case $m=0$ reproduces Eq.~\eqref{eq:nrepeat}.
We report the pair $(p^{\rm acc},F^{\rm cond})$, or $(p_m,F_m)$,
rather than ranking protocols by their product.
Section~\ref{sec:wacc} explains why the product is useful
in proofs but unsuitable as a performance measure.

Two decoders appear below.
The oracle decoder
$\Ustar_{\rm oracle} = e^{+iH(\lambda)^{*}t}$
is built from the exact couplings and serves as the ideal reference.
By contrast,
the executable decoder
$\Ustar_{\rm learned} = e^{+iH(\hat\lambda)^{*}t}$
is built from the couplings fitted by iTAM (Sec.~\ref{sec:construct}).
Both are gates acting on the full space of the probe.

\subsection{Fidelity and acceptance probability of the unamplified protocol}
\label{sec:oracle_pair}

We now derive exact expressions for the unamplified protocol ($m=0$) with the oracle decoder.
The conditional fidelity $F^{\rm cond}_{\rm oracle}$
and the acceptance probability $p^{\rm acc}_{\rm oracle}$
can both be expressed in terms of the reduced dynamics of the natural quantum system.
The deviation of a learned decoder from these values is bounded in Sec.~\ref{sec:stability}.

The probe register $B$ is initially entangled with the reference register $B'$
in a maximally entangled state $|\Phi\rangle_{BB'}$.
The reduced density matrix of $B$ is therefore $\mathbf 1_B/d_B$.
Since the natural quantum system $A$ interacts with $B$ but not with $B'$,
the initial state of $AB$ is $|\psi\rangle\langle\psi|_A\otimes\mathbf 1_B/d_B$.
The joint system then evolves under $U_t = e^{-iHt}$ for a time $t$.

To describe the resulting state of $A$ alone,
we trace out the probe register $B$.
This defines a quantum channel acting on operators of the natural quantum system,
\begin{equation}
\begin{aligned}
\Lambda_t(X) &:= \tr_B \bigl[ e^{-iHt}\,(X\otimes\mathbf 1_B/d_B)\,e^{+iHt} \bigr], \\
 \sigma_A(t) &:= \Lambda_t \bigl( |\psi\rangle \langle\psi| \bigr).
\end{aligned}
\label{eq:sigma_def}
\end{equation}
Here $\sigma_A(t)$ is the reduced density matrix of the natural quantum system
after its interaction with the probe.
Although the probe is traced out in the definition of $\Lambda_t$,
it remains available for the $\Phi$-projection in the full recovery protocol.
The purity $\tr[\sigma_A(t)^2]$ measures
how mixed the reduced state of $A$ has become.
If the evolution does not entangle $A$ with $B$,
$\sigma_A(t)$ remains pure.
For sufficiently scrambling dynamics,
it can approach the maximally mixed state $\mathbf 1_A/d_A$.

We next relate this reduced channel to the output of the recovery protocol.
The successful $\Phi$-projection decides whether a run is accepted,
whereas the quality of an accepted run is set by the state left in the output register $R'$.
Let $\tilde\rho_{R'}$ be the unnormalized state of $R'$ conditioned on the favorable outcome.
Its trace is the acceptance probability,
$p^{\rm acc} = \tr\tilde\rho_{R'}$,
and the delivered state is $\tilde\rho_{R'}/p^{\rm acc}$ when $p^{\rm acc} > 0$.

To analyze $\tilde\rho_{R'}$,
we choose an orthonormal basis $\{|r\rangle\}_{r=0}^{d_A-1}$ of $R'$
that contains the target state $|\psi\rangle$ itself.
The diagonal element $\langle r|\tilde\rho_{R'}|r\rangle$
is then the weight of the runs that are accepted and in which $R'$ is found in $|r\rangle$.
Contracting the five-register circuit (Appendix~\ref{sec:oracle_si}) gives
\begin{equation}
\langle r| \, \tilde\rho_{R'} \, |r\rangle
= \frac{1}{d_A} \, \bigl\| \Lambda_t( |\psi\rangle \langle r| ) \bigr\|_F^{2}.
\label{eq:branch_weight}
\end{equation}
Here $\|X\|_F = \sqrt{\tr(X^\dagger X)}$ is the Frobenius norm (Appendix~\ref{sec:S_norms}),
and $|\psi\rangle\langle r|$ is the operator that maps $|r\rangle$ to $|\psi\rangle$.
Equation~\eqref{eq:branch_weight} splits the accepted output into two kinds of contributions.
The term $r = \psi$ is the weight with which the delivered register is
found in the input state itself, that is, the part that matches the target.
Since $\Lambda_t(|\psi\rangle\langle\psi|) = \sigma_A(t)$,
it equals $\tr[\sigma_A(t)^2]/d_A$.
The terms $r \neq \psi$ are the weights of outputs orthogonal to the target state.
Summing over all $r$ gives the acceptance probability.
We therefore define
\begin{equation}
\begin{aligned}
Q_t(\psi) &:= \tr \bigl[ \sigma_A(t)^{2} \bigr]
\quad \text{(aligned weight)}, \\
R_t(\psi) &:= \sum_{r=0}^{d_A-1} \bigl\| \Lambda_t(|\psi\rangle\langle r|) \bigr\|_F^{2}
\quad \text{(total weight)}.
\end{aligned}
\label{eq:QR_def}
\end{equation}
Note that $R_t(\psi)$ does not depend on the choice of orthonormal basis.

\begin{proposition}[Exact oracle quality--cost pair]
\label{prop:oracle_pair}
For the exact decoder $\Ustar_{\rm oracle} = e^{+iH(\lambda)^{*}t}$,
when all probe registers are collected and used in the $\Phi$-projection,
\begin{equation}
p^{\rm acc}_{\rm oracle}  = \frac{R_t(\psi)}{d_A}, \qquad
F^{\rm cond}_{\rm oracle} = \frac{Q_t(\psi)}{R_t(\psi)}.
\label{eq:oracle_pair}
\end{equation}
\end{proposition}

The acceptance probability is the total weight of all accepted outputs (divided by $d_A$),
and the conditional fidelity is the fraction of that weight supported on the target state.
The register-level derivation is given in Appendix~\ref{sec:oracle_si}.

The circuit analyzed here
is the unamplified decoder of Yoshida and Kitaev~\cite{yoshida2017efficient}.
In their notation, with the reference $R$ identified with $A$,
the success probability for a maximally entangled input is called $\Delta$,
and the entanglement fidelity of the output is bounded from below
by $1/(1+\delta)$ with $\delta = d_A^2\Delta-1$.
Their $\Delta$ is the input average of $p^{\rm acc}$,
which equals $\tr\omega_t^2$ (Eq.~\eqref{eq:grover_avg}),
and hence $\delta = d_A^2\tr\omega_t^2-1$.
A relation of this kind between the fidelity and the decoding probability
also appears in Ref.~\cite{li2024projective}.
Equation~\eqref{eq:oracle_pair} complements this result.
It gives the acceptance probability and the conditional fidelity exactly
for a fixed pure input in terms of the reduced channel $\Lambda_t$,
which is the form needed to discuss the limits set
by the dynamics and the stability of a learned decoder.

It is straightforward to show the bound $F^{\rm cond}_{\rm oracle} \le 1$.
With $|\psi\rangle$ in the basis,
the $r=\psi$ term of $R_t(\psi)$ is exactly $Q_t(\psi)$,
and all other terms are nonnegative, so $R_t(\psi)\ge Q_t(\psi)$.
The same decomposition gives the exact infidelity,
\begin{equation}
1 - F^{\rm cond}_{\rm oracle} = 
\frac{\sum_{r\perp\psi} \bigl\| \Lambda_t(|\psi\rangle\langle r|) \bigr\|_F^2}{R_t(\psi)},
\end{equation}
which is the share of the accepted weight carried by outputs orthogonal to the target.
Perfect conditional fidelity (for $p^{\rm acc}_{\rm oracle}>0$) therefore requires
$\Lambda_t(|\psi\rangle\langle r|) = 0$ for every $r\perp\psi$. 

The pair $(p^{\rm acc}_{\rm oracle},F^{\rm cond}_{\rm oracle})$ is determined entirely by
the joint dynamics of the natural system and the probe at the chosen time $t$.
Its two limiting cases follow immediately.
At $t = 0$, the channel is the identity, $\Lambda_0 = \mathrm{id}$,
so $Q_0 = 1$ and $R_0 = d_A$, and hence $p^{\rm acc} = 1$ and $F^{\rm cond} = 1/d_A$.
That is,
every run is accepted, but the delivered state carries no information about the input.
Under strong scrambling, the operators $\Lambda_t(|\psi\rangle\langle r|)$ with $r\perp\psi$
become small compared with $\sigma_A(t)$,
while $\sigma_A(t)$ approaches $\mathbf 1_A/d_A$.
In this regime
\begin{equation}
\begin{aligned}
R_t(\psi) &\to Q_t(\psi), \\
Q_t(\psi) &\to \frac{1}{d_A}, \\
 p^{\rm acc}_{\rm oracle} &\to \frac{1}{d_A^2}, \\
F^{\rm cond}_{\rm oracle} &\to 1.
\end{aligned}
\label{eq:oracle_scrambling_limit}
\end{equation}
Stronger scrambling thus improves the fidelity of an accepted state
while making the acceptance probability smaller.
In a finite closed system these quantities need not change monotonically in $t$.
The discrete spectrum produces quasi-periodic fluctuations,
as seen in Fig.~\ref{fig:oracle_curve} of Sec.~\ref{sec:oracle_curve_numerics}.

The decay of the off-diagonal terms
$\Lambda_t(|\psi\rangle\langle r|)$,
$r\perp\psi$, does not mean that
information about the input is lost.
Since the joint evolution $U_t$ is unitary,
the information is preserved
in the combined system of the natural quantum system and the probe.
Even when the reduced density matrix $\sigma_A(t)$ no longer
contains sufficient information to recover the input state,
that information can remain in correlations
between the natural system and the probe.
The HPYK protocol uses the programmable decoder and $\Phi$-projection
to recover the input state from these correlations.

Recovery therefore depends on the joint dynamics,
rather than on $\sigma_A(t)$ alone.
At early times, the successful $\Phi$-projection
can occur with high probability
even when the conditional fidelity is low.
For sufficiently scrambling dynamics,
the conditional fidelity can approach unity,
while the acceptance probability decreases.
The resulting trajectory of
$(p^{\rm acc}_{\rm oracle},F^{\rm cond}_{\rm oracle})$
as a function of $t$ represents a quality--cost trade-off
determined by the dynamics of the natural system.
Both quantities must therefore be considered together.
This trade-off is illustrated for the Dicke model
in Fig.~\ref{fig:tradeoff} of Sec.~\ref{sec:oracle_curve_numerics},
and further numerical analysis is given in Appendix~\ref{sec:index}.

\subsection{Structural and dynamical limits of the unamplified protocol}
\label{sec:sourcelimits}

The oracle fidelity is limited by two physically distinct mechanisms, namely
structural restrictions on information transfer and limitations of the dynamics
at the chosen evolution time.

The first effect is structural.
Some of the information may never reach the collected register,
regardless of the evolution time.
This can occur when the discarded part of the system holds information about the initial state.
Write $C$ for the discarded part and $D$
for the collected part of the natural quantum system's output.
In the benchmarks here $C = A$ and $D = B$, since the whole probe is measured.
The relevant object is the complementary channel
\begin{equation}
\begin{aligned}
\mathcal N^{c}_t(\rho_A) &= 
\tr_{D} \bigl[ U_t\,(\rho_A\otimes\mathbf 1_B/d_B)\,U_t^{\dagger} \bigr], \\
U_t &= e^{-iHt},
\end{aligned}
\label{eq:induced_channel}
\end{equation}
where $\mathbf 1_B/d_B$ is the marginal of the probe's half of the EPR pair.
Recovery is perfect when $\mathcal N^{c}_t$ is constant on the input family,
meaning that $C$ retains no information
about the input~\cite{dupuis2014decoupling,fawzirenner2015}.
When $\mathcal N^{c}_t$ remains nonconstant for all $t$,
$C$ retains information about the input at every evolution time,
and perfect recovery is impossible however long the system evolves.

One example of this structural restriction is a symmetry.
Suppose $H$ commutes with a family of projectors $\{P_s\}$ on the natural quantum system, 
$[H,P_s\otimes\mathbf 1_B] = 0$.
Then $U_t$ preserves the sector label $s$.
The oracle decoder $e^{+iH^*t}$ also preserves this label.
The resulting restriction comes from the structure of the full protocol
rather than from the natural system alone.
The registers $A'$ and $R'$ initially share an EPR pair, which correlates their sector labels.
Because the decoder preserves the sector label of $A'$ and the $\Phi$-projection acts
only on the collected registers $(D,D')$,
this correlation is maintained throughout the protocol.
After tracing out $A'$,
the state of $R'$ is therefore block diagonal in the sectors defined by $\{P_s\}$.

Importantly, the proof does not use the details of symmetry of $U_t$.
It only requires the decoder to preserve the sector label of $A'$ (Lemma~\ref{lem:sym_ceiling}).
Thus, the same bound applies to any decoder with this property,
including a learned decoder constructed from a model that respects the symmetry.
The result does not cover decoders that break the symmetry.

The proof also assumes that all probe degrees of freedom
are collected and that the $\Phi$-projection acts
only on the collected pair $(D,D') = (B,B')$.
We further require $p^{\rm acc} > 0$.
Under these conditions, 
writing
$q_s = \langle\psi|P_s|\psi\rangle$,
we obtain the ceiling
\begin{equation}
F^{\rm cond}_{\rm oracle}(\psi) \le \max_s \, q_s
\qquad
\text{for all } t.
\label{eq:sym_ceiling}
\end{equation}
This bound follows directly from the block-diagonal structure.
For $\rho = \sum_s r_s \rho_s$,
we have
\begin{equation}
\langle \psi | \rho | \psi \rangle
= \sum_s r_s \langle \psi | \rho_s | \psi \rangle
\le \sum_s r_s q_s
\le \max_s q_s.
\end{equation}
With this setting, increasing the evolution time, coupling strength,
or number of probes cannot overcome this limitation.
If the input state is encoded entirely within a single sector,
this bound no longer limits the fidelity,
although other factors may still prevent perfect recovery.

Models with collectively coupled spins give a concrete case,
because they conserve total spin and the natural quantum system then splits into spin sectors.
An input prepared entirely inside one sector has $\max_s q_s = 1$
and is not constrained by Eq.~\eqref{eq:sym_ceiling},
whereas an input carrying weight in more than one sector is capped for every $t$ and every probe.
Note that Eq.~\eqref{eq:sym_ceiling} is a bound, not an equality;
as the benchmark shows (Sec.~\ref{sec:oracle_curve_numerics}),
a symmetry-respecting natural quantum system generally remains below this bound.
The numerical analyses of input-state, time, and system-size dependence
for the Dicke model are given in Sec.~\ref{sec:results}.

The second effect comes from the dynamics of the natural quantum system.
The input may not have fully decoupled from $C$ at the chosen evolution time.
Unlike the limitation caused by symmetry,
this effect becomes smaller as the evolution proceeds.
This explains why the structured benchmark inputs
do not reach perfect fidelity at the benchmark parameters,
even though they are not subject to the symmetry bound.
The reason is that the natural quantum system has not yet fully scrambled.
These two effects are compared as functions of $t$
in Fig.~\ref{fig:oracle_curve} of Sec.~\ref{sec:oracle_curve_numerics}.

\subsection{Oracle recovery at short and long times}
\label{sec:analytic_limits}

At a generic evolution time,
$Q_t = \tr[\sigma_A(t)^2]$ has no closed form
and the eigenstates of $H$ are not available analytically.
Two limits can nevertheless be treated exactly,
namely the short-time expansion around $t=0$,
and the dephased long-time state.
The time average of the reduced-state purity is a distinct quantity,
as we clarify below.
We derive both below, and show the numerical results
in Sec.~\ref{sec:oracle_curve_numerics},
Fig.~\ref{fig:timeavg_petz}(a), and Appendix~\ref{sec:app_analytic_fig}.

For a pure state input, the purity is stationary to first order at $t = 0$.
Writing $\rho_0 = |\psi\rangle\langle\psi| \otimes \mathbf 1_B/d_B$
and $\sigma_A(t) = \tr_B[\rho(t)]$,
we find that the first Taylor coefficient of $Q_t = \tr[\sigma_A(t)^2]$
is given by $2 \tr [\rho_A \dot\sigma_A(0)]$.
For a pure state, this vanishes identically
because $\dot\sigma_A(0) = -i[\bar H_A,\rho_A]$,
with $\bar H_A := \tr_B[H]/d_B$,
and $\tr[\rho_A[\bar H_A,\rho_A]] = 0$
by the cyclic property of the trace
together with $\rho_A^2 = \rho_A$.
The second term in the Taylor expansion is
$\ddot Q(0) = 2\tr[\dot\sigma_A(0)^2] + 2\tr[\rho_A\ddot\sigma_A(0)]$.
By using the identity
$\tr[\dot\sigma_A(0)^2] = -\tr\bigl[[\bar H_A,\rho_A]^2\bigr] = 2\,\mathrm{Var}_\psi(\bar H_A)$,
we obtain
\begin{equation}
\begin{aligned}
Q_t &= 1 - c_2 \, t^2 + O(t^3), \\
c_2 &= \tr \bigl[ (\rho_A\otimes\mathbf 1_B) \, [H,[H,\rho_0]] \bigr]
- 2 \, \mathrm{Var}_\psi(\bar H_A), \\
\bar H_A &:= \frac{\tr_B[H]}{d_B}.
\end{aligned}
\label{eq:short_time_quadratic}
\end{equation}
Here, $\mathrm{Var}_\psi(O) = \langle\psi|O^2|\psi\rangle - \langle\psi|O|\psi\rangle^2$
denotes the variance of an observable $O$ in the input state $|\psi\rangle$.
The result is general for a pure initial state of $A$ and a maximally mixed initial state of $B$.
The numerical result for a Dicke model is given
in Appendix~\ref{sec:app_analytic_fig},
where the fitted value agrees with the analytic value.

The coefficient can be written directly in terms of the Hamiltonian operators.
Expand $H = \sum_{k \ge 0} A_k \otimes B_k$
in a Hermitian orthonormal basis of probe operators
(so that every $A_k$ is Hermitian) with $B_0 = \mathbf 1$,
$\tr B_k = 0$ and $\tr(B_kB_l) = d_B\delta_{kl}$ for $k \ge 1$.
With $\Pi = |\psi\rangle\langle\psi| \otimes \mathbf 1_B$, we have $\Pi^2 = \Pi$,
and hence $\tr\bigl(\Pi[H,[H,\Pi]]\bigr) = 2\tr[\Pi H(\mathbf 1-\Pi)H]$
and $\tfrac{1}{d_B}\tr[\Pi H(\mathbf 1-\Pi)H] = \sum_{k \ge 0} \mathrm{Var}_\psi(A_k)$.
Since $\bar H_A = A_0$, the correction $-2\mathrm{Var}_\psi(\bar H_A)$
of Eq.~\eqref{eq:short_time_quadratic}
removes exactly the $k=0$ term, and
\begin{equation}
c_2 = 2 \sum_{k \ge 1} \mathrm{Var}_\psi(A_k).
\label{eq:c2_closed}
\end{equation}
Thus, the short-time decoupling rate is the sum of quantum variances in the input state.
Only system operators coupled to the traceless probe operators contribute.
For the Dicke model,
$H = \omega_0 a^\dagger a + \omega_z J_z + (2g/\sqrt{N}) J_x \otimes X$
with $X = a + a^\dagger$, $\tr X = 0$, $\tr(X a^\dagger a) = 0$,
and $\tr X^2/d_B = n_{\rm cav}-1$
on the truncated Fock space, so that
\begin{equation}
c_2 = \frac{8 g^2 \, (n_{\rm cav}-1)}{N} \, \mathrm{Var}_\psi(J_x).
\label{eq:c2_dicke}
\end{equation}

At long times,
it is useful to study both the dephased state
and temporal averages of observables,
since a finite-dimensional closed system
need not approach a stationary reduced density matrix.
The function $Q(t)$ is a finite sum of terms
oscillating at the discrete Bohr frequencies of $H$,
so it keeps fluctuating at all times.
These persistent fluctuations should not be confused with a Poincar\'e recurrence,
which would require the state to return close to its initial condition,
namely, $Q$ close to $1$.
The fluctuations are caused by differences between the energy levels.
A recurrence, in contrast,
requires the relevant phases to nearly realign,
which generally takes much longer.
Because $Q(t)$ keeps fluctuating,
a useful long-time characterization
requires distinguishing the time-averaged density matrix
from the time average of $Q(t)$ itself.
The former is obtained by dephasing.
In the energy eigenbasis,
a component of the density matrix between states of different energies,
$|E\rangle\langle E'|$ with $E \ne E'$,
acquires the phase $e^{-i(E-E')t}$ under the time evolution.
This phase oscillates and averages to zero over a long time.
Therefore, as long as the spectrum is nondegenerate,
only the diagonal components $|E\rangle\langle E|$
survive the time average~\cite{dalessio2016quantum}:
\begin{equation}
\bar\rho
= \lim_{T \to \infty} \frac{1}{T} \int_0^T \rho(t) \, dt
= \sum_E P_E \rho_0 P_E,
\label{eq:dephasing_derivation}
\end{equation}
with $P_E = |E\rangle\langle E|$ the eigenprojectors of $H$.
The purity of the dephased reduced state is
\begin{equation}
\bar Q := \tr \bigl[ \bar\sigma_A^{\,2} \bigr],
\qquad
\bar\sigma_A = \tr_B \bigl[ \bar\rho \bigr].
\label{eq:diagonal_ensemble}
\end{equation}

This dephased-state purity is not generally equal to the time average of the purity.
Indeed, defining $\overline{Q(t)}$ as the infinite-time mean,
we find
\begin{equation}
\begin{aligned}
\overline{Q(t)} - \bar Q
&= \lim_{T \to \infty} \frac{1}{T} \int_0^T \! dt \; \tr
\Bigl[ \bigl( \sigma_A(t) - \bar\sigma_A \bigr)^2 \Bigr] \\
&\ge 0.
\end{aligned}
\label{eq:purity_variance}
\end{equation}
The difference is the time-averaged Hilbert--Schmidt variance
and need not vanish for finite closed systems~\cite{linden2009quantum}.
Equation~\eqref{eq:diagonal_ensemble} is computable
from the energy projectors of $H$ without time evolution.
It is a dephasing reference value,
not an exact expression for $\overline{Q(t)}$.
For example,
when $H = \omega\sigma_z \otimes \id_B$
and $\rho_A(0) = |+\rangle\langle+|$,
the reduced state remains pure,
so $\overline{Q(t)} = 1$, whereas $\bar Q = 1/2$.

Between the short- and long-time regimes, $Q_t$,
and hence $(p^{\rm acc}_{\rm oracle},F^{\rm cond}_{\rm oracle})$
by Proposition~\ref{prop:oracle_pair},
is governed by the same nonintegrable dynamics responsible for the fluctuations themselves,
and we do not have a closed form there.
Section~\ref{sec:results} verifies
the short-time expansion in Eq.~\eqref{eq:short_time_quadratic} and
the independent dephasing reference in Eq.~\eqref{eq:diagonal_ensemble}
numerically against the Dicke benchmark,
checks how both the short-time coefficient $c_2$ and the diagonal-ensemble value $\bar Q$
depend on the coupling strength,
and confirms directly that the fluctuations
never approach a return to $Q = 1$ on any time scale probed.

\subsection{The accepted overlap and its kinematic bound}
\label{sec:wacc}

The conditional fidelity is a ratio,
$F^{\rm cond} = \langle\psi|\tilde\rho_{R'}|\psi\rangle/\tr\tilde\rho_{R'}$,
and both its numerator and its denominator change when the decoder is perturbed.
For stability estimates we therefore use the unnormalized accepted overlap,
which depends linearly on the accepted output state and admits an additive perturbation bound.
It is defined by
\begin{equation}
w_{\rm acc}
:= p^{\rm acc} \, F^{\rm cond}
 = \langle \psi | \tilde\rho_{R'} | \psi \rangle,
\label{eq:wacc_def}
\end{equation}
where $\tilde\rho_{R'}$ is the unnormalized accepted-branch state
introduced in Sec.~\ref{sec:oracle_pair}.
Equation~\eqref{eq:instrument} gives its formal definition
as a completely positive, trace-non-increasing map.
We use $w_{\rm acc}$ only as an auxiliary quantity in proofs.
Operational performance is always reported as the pair $(p^{\rm acc},F^{\rm cond})$.

In all results below,
the $\Phi$-projection is applied to the two halves of the probe pair,
$B$ and $B'$, and to nothing else.
The natural quantum system $A$ and the register $A'$ on the processor are not measured.
In other words,
the entire probe is used in the measurement.
We call this the fully collected setting.

The overlap $w_{\rm acc}$ obeys a simple kinematic bound.

\begin{lemma}[Kinematic bound on the accepted overlap]
\label{lem:kinematic}
In the fully collected setting,
for any unitary $U$ on $AB$ describing the natural quantum system and the probe,
any unitary decoder $V$ on $A'B'$, and any input $|\psi\rangle_A$,
the unnormalized accepted overlap obeys
\begin{equation}
w_{\rm acc} \le \frac{1}{d_A}.
\label{eq:cap}
\end{equation}
\end{lemma}

The bound has a simple origin.
The target register $R'$ starts as half of an EPR pair and is never acted upon afterward.
Its reduced density matrix therefore remains the maximally mixed state $\mathbf 1_{R'}/d_A$
before the $\Phi$-projection,
and the overlap with any normalized state $|\psi\rangle$ is consequently $1/d_A$.
The $\Phi$-projection selects only one of the possible outcomes,
and the unnormalized overlap with $|\psi\rangle$ for this accepted outcome
cannot exceed the overlap before the measurement.
Therefore $w_{\rm acc}\le 1/d_A$.
A detailed proof is given in Appendix~\ref{sec:oracle_si}.

We note two further facts about $w_{\rm acc}$,
one for the oracle decoder and one for a learned decoder.
For the oracle,
the product of the two identities of Proposition~\ref{prop:oracle_pair} gives
\begin{equation}
w_{\rm acc}^{\rm oracle}
= \frac{Q_t(\psi)}{d_A}
= \frac{\tr [\sigma_A(t)^2]}{d_A}
\le \frac{1}{d_A}.
\label{eq:purity}
\end{equation}
For a learned decoder,
the trace-norm estimate used in the proof of Theorem~\ref{thm:main} gives
\begin{equation}
\bigl| w_{\rm acc}^{\rm learned} - w_{\rm acc}^{\rm oracle} \bigr|
\le 2 |t| \epsilon_{\rm fit}.
\label{eq:wacc_stab}
\end{equation}

The bound of Lemma~\ref{lem:kinematic} has two limitations.
First, it applies to the unnormalized accepted overlap $w_{\rm acc}$
but carries no information about the quality of the recovery.
The bound is saturated even by a protocol that transfers no information at all,
as the trivial-dynamics example below shows.
A large value of $w_{\rm acc}$ therefore does not necessarily indicate good recovery.

Second, the lemma applies only to a circuit with a single use of $U \otimes V$
followed by one $\Phi$-projection.
It does not apply to the amplified protocol of Sec.~\ref{sec:grover},
which calls the programmable mirror $2m+1$ times
and applies a Bell-basis phase operation to the stored probe pair,
without reversing the evolution of the natural quantum system.
The product $p_m F_m$ of the amplified protocol is therefore not subject to this cap
and exceeds this bound in the benchmark of
Secs.~\ref{sec:grover_numerics} and~\ref{sec:numerics_compare}.
Amplification can also change the conditional fidelity
through spectral filtering (Sec.~\ref{sec:grover_effect}).
We therefore evaluate $p$ and $F$ separately for each protocol.

We define the difference between the upper bound $1/d_A$ and the oracle accepted overlap as
\begin{equation}
\delta_{\rm acc}
:= \frac{1}{d_A} - w_{\rm acc}^{\rm oracle}
 = \frac{1 - Q_t(\psi)}{d_A}
\ge 0.
\label{eq:delta_def}
\end{equation}
Since $Q_t(\psi) = \tr[\sigma_A(t)^2]$,
this quantity is the linear entropy of $\sigma_A(t)$ divided by $d_A$.
It increases as the reduced density matrix of the natural quantum system becomes more mixed,
that is, as scrambling proceeds.
This increase reflects the progress of decoupling
and is not by itself a loss of conditional fidelity.
Combining Eq.~\eqref{eq:delta_def} with Eq.~\eqref{eq:wacc_stab} gives
\begin{equation}
w_{\rm acc}^{\rm learned}
\ge \frac{1}{d_A}
- \delta_{\rm acc}
- 2 |t| \epsilon_{\rm fit}.
\label{eq:wacc_bound}
\end{equation}
This inequality is useful for the mathematical analysis,
but it does not directly bound the conditional fidelity.
The recovery performance is instead characterized
by Eqs.~\eqref{eq:pacc_stab}, \eqref{eq:quality}, and~\eqref{eq:oracle_pair}.

We now use the two limiting cases discussed in Sec.~\ref{sec:oracle_pair}
to explain why $w_{\rm acc}$ is not a suitable measure of recovery quality.
For trivial dynamics, $U = \mathbf 1$, the acceptance probability is one,
but the conditional fidelity is only $1/d_A$.
The probe remains in its initial EPR state,
while the output register $R'$ remains maximally mixed
and carries no information about the input.
In contrast, strong scrambling gives nearly perfect conditional fidelity,
while the acceptance probability approaches $1/d_A^2$,
as shown in Eq.~\eqref{eq:oracle_scrambling_limit}~\cite{yoshida2017efficient}.
This high-fidelity recovery therefore requires $O(d_A^2)$ repetitions
on average to obtain one accepted output.

The product $w_{\rm acc} = p^{\rm acc} F^{\rm cond}$
gives $1/d_A$ for trivial dynamics and $1/d_A^2$ for ideal scrambling.
It is therefore larger for the case in which no state information is transferred.
For $d_A = 4$, the two values are $0.25$ and $0.0625$, respectively.
Maximizing $w_{\rm acc}$ would favor trivial dynamics over ideal scrambling,
even though the latter achieves much higher conditional fidelity.

This distinction is also important
when choosing an objective function for numerical optimization.
If the evolution or protocol configuration is optimized by maximizing $w_{\rm acc}$ alone,
the optimization can favor high acceptance probability without achieving high-fidelity recovery.
For this reason, we report $p^{\rm acc}$ and $F^{\rm cond}$ as separate quantities
rather than using their product to compare recovery performance.
Section~\ref{sec:results} verifies the two limiting cases numerically for the Dicke model
and examines the recovery performance between them.

\subsection{The amplified protocol and its exact description}
\label{sec:grover}

The acceptance probability $p^{\rm acc}$ is the price of the $\Phi$-projection.
In the unamplified protocol, it tends to become very small as the system size grows.
This is a heavy burden whenever many samples must be collected,
because each accepted output then requires
on average $1/p^{\rm acc}$ copies of the natural state.

\subsubsection{Grover-type amplification and the reflection circuit}

\begin{figure*}[tbp]
\centering
\includegraphics[width=0.95\textwidth]{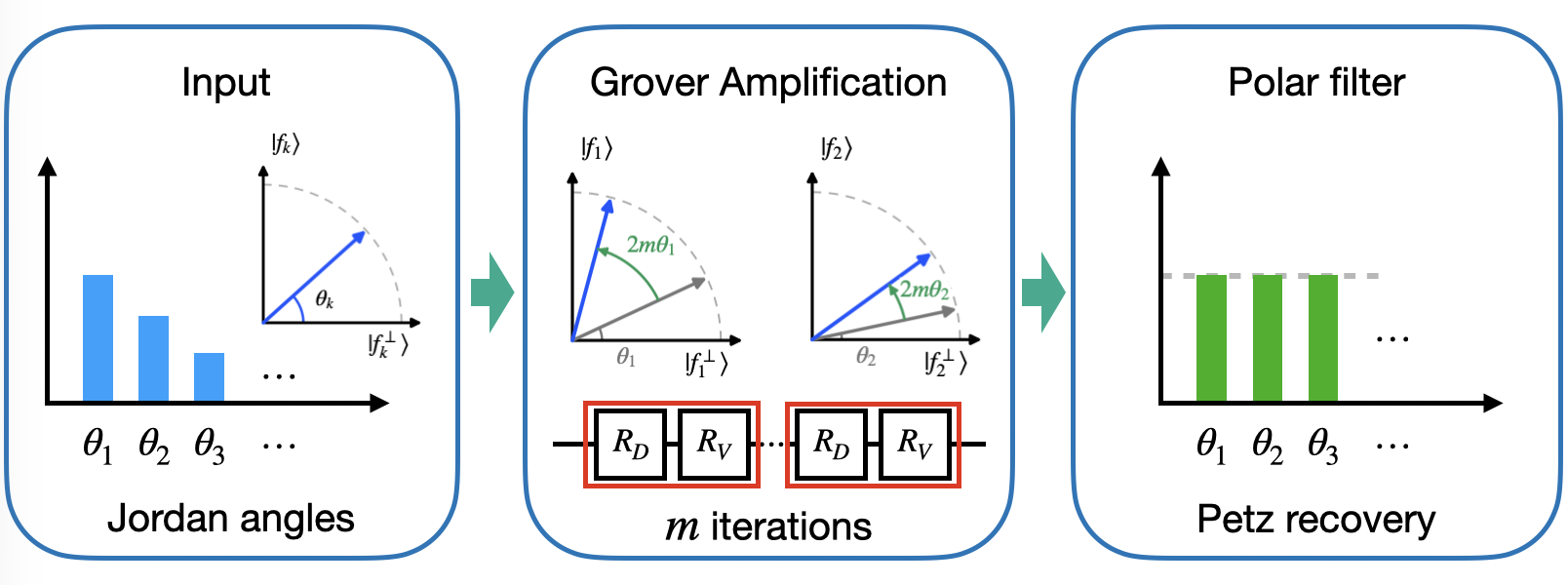}
\caption{
\textbf{Grover amplification and polar filtering in Quantum Nature Import (QNI).}
The initial HPYK decoder uses the collected probe and its mirror evolution
to recover a state after a successful $\Phi$-projection.
The input panel sketches different overlaps with the acceptance subspace
across modes labeled by Jordan angles $\theta_1, \theta_2, \theta_3, \ldots$.
For Jordan block $k$, the state lies at angle $\theta_k$ from the orthogonal
failure direction $|f_k^\perp\rangle$ toward the acceptance direction $|f_k\rangle$,
giving an initial acceptance amplitude $\sin\theta_k$.
Grover amplification repeats two reflections,
$R_D = \id-2P_D$ and $R_V = 2P_V-\id$,
where $P_D$ projects onto the acceptance subspace
and $P_V$ projects onto the decoder-defined subspace.
One Grover iteration is $\mathcal G_V = R_V R_D$ (red boxes), with $R_D$ applied first.
After $m$ iterations, the state vector in block $k$ rotates by $2m\theta_k$
(illustrated for blocks $k=1,2$ by the green arcs $2m\theta_1$ and $2m\theta_2$),
so the acceptance amplitude becomes $\sin[(2m+1)\theta_k]$.
Because the angles differ,
the same iteration count can improve some blocks
while others overshoot the acceptance direction.
An ideal polar filter instead sets the acceptance amplitude to one
in every block with a nonzero overlap (dashed line).
For the oracle mirror decoder,
its normalized output equals Petz recovery for the maximally mixed reference state,
as proved in Appendix~\ref{sec:petz}.
Polar filtering can be approximated by
quantum singular value transformation (QSVT)
using the same reflections, but requires a more involved phase sequence.
The input bars schematically indicate unequal Jordan angles.
The equal-height bars show unit acceptance amplitude
in every block with a nonzero initial acceptance amplitude.
Neither bar plot shows conditional fidelity.
Unit acceptance of the ideal polar filter does not imply unit conditional fidelity.}
\label{fig:grover_polar_overview}
\end{figure*}

Yoshida and Kitaev proposed a method to increase this probability by a Grover-type iteration
of reflections built from $U^{*}$ and $U^{\mathsf{T}}$
on the receiver's registers~\cite{yoshida2017efficient}.
The circuit used here is based on theirs, and we restate it to fix notation.
Decoders of this type were extended to general channels,
with fixed-point amplitude amplification by QSVT for nonflat spectra,
in Ref.~\cite{utsumi2026explicit}.
Figure~\ref{fig:grover_polar_overview} illustrates
how Grover amplification and polar filtering act on the same Jordan blocks.

Let $V$ denote the decoder acting on $A'B'$,
so that $V = \Ustar = e^{+iH^{*}t}$ for the oracle and
$V = e^{+iH(\hat\lambda)^{*}t}$ for the learned decoder,
and let
\begin{equation}
\begin{aligned}
\ket{\Psi_{\rm in}}
&= (U_{AB} \otimes V_{A'B'}) \, \ket{\psi}_A \ket{\Phi}_{BB'} \ket{\Phi}_{A'R'}, \\
P_D
&= \ket{\Phi} \bra{\Phi}_{BB'} \otimes \id,
\end{aligned}
\label{eq:grover_setup}
\end{equation}
be the premeasurement state and the $\Phi$-projector
on the collected pair $(D,D') = (B,B') = BB'$
(the subscript $D$ of $P_D$ refers to the pair $(D,D')$).
The receiver defines the second projector
\begin{align}
& P_V =
\nonumber \\
&( \id_{ABR'} \otimes V_{A'B'} )
\bigl( \ket{\Phi} \bra{\Phi}_{A'R'} \otimes \id_{ABB'} \bigr)
( \id_{ABR'} \otimes V_{A'B'} )^{\dagger},
\label{eq:grover_PV}
\end{align}
and iterates $\mathcal G_V = (2P_V-\id) (\id-2P_D)$.
The $\Phi$-projector on $A'R'$ does not commute with $V_{A'B'}$, since both act on $A'$.
Hence $P_V$ projects onto the states that $V^{\dagger}$ maps to $\ket{\Phi}_{A'R'}$.
Both reflections act on $B,B',A',R'$ only.
The reflection $\id-2P_D$ applies a phase flip to the Bell state of the stored probe pair.
The reflection $2P_V-\id$ requires one application each of the decoder $V$
and its inverse $V^\dagger$.
For the oracle decoder,
these are $U^*$ and $U^{\mathsf{T}}$, respectively.
No gate acts on the natural system $A$,
which is traced out at the end and never acted upon after the probe has been collected.
After $m$ iterations the receiver measures $P_D$.
In total, the mirror is called $2m+1$ times,
once to prepare $\ket{\Psi_{\rm in}}$ and twice per iteration.
As in Ref.~\cite{yoshida2017efficient},
reflecting about $P_V$ rather than about the premeasurement state
avoids any operation on the natural system,
because $\ket{\Psi_{\rm in}}$ lies in the range of $P_V$,
denoted ${\rm ran} \, P_V$,
which is the subspace onto which $P_V$ projects.

The circuit requires a probe $B$ that is held coherently,
while the mirror runs for a total time of order $(2m+1)|t|$.
This is the new experimental requirement,
and the error budget of Sec.~\ref{sec:decoder-accuracy} is evaluated against it.

\subsubsection{Acceptance map, overlap operator, and Choi spectrum}

We use the same computational basis for the registers
$A$, $A'$, and $R'$, each of dimension $d_A$,
and for $B$ and $B'$, each of dimension $d_B$.
We label basis states by $\ket{x},\ket{y}$ for the former
and $\ket{b},\ket{c}$ for the latter.
For the natural evolution $U$ acting on $AB$
and the decoder $V$ acting on $A'B'$, we define the probe blocks
\begin{equation}
U_{bc} := \bra{b}_{B} U \ket{c}_{B},
\qquad
V_{bc} := \bra{b}_{B'} V \ket{c}_{B'},
\label{eq:blocks_def}
\end{equation}
which are $d_A \times d_A$ matrices acting on $A$ and $A'$, respectively.

For any operator $X$ on a $d_A$-dimensional space,
we use the vectorization convention
\begin{equation}
\dket{X}
:= \sum_x \ket{x} \otimes X\ket{x}.
\label{eq:vectorization}
\end{equation}
The first factor labels the input basis and the second the output basis.
The order of these factors will be important
when relating the overlap operator to the Choi state.

We next introduce a linear map that describes the successful $\Phi$-projection.
After the decoder has acted, the receiver tests whether the probe pair $BB'$
is in the Bell state $\ket{\Phi}_{BB'}$.
The resulting map
$\ell_V: \mathcal H_B\otimes\mathcal H_{B'} \to \mathcal H_{A'}\otimes\mathcal H_{R'}$
is defined by
\begin{equation}
\ell_V \ket{\xi}_{BB'}
:= \bra{\Phi}_{BB'} \, V_{A'B'} \bigl( \ket{\Phi}_{A'R'} \otimes \ket{\xi}_{BB'} \bigr).
\label{eq:ellV_physical}
\end{equation}
Thus, $\ell_V\ket{\xi}$ is the unnormalized state of $A'R'$ remaining
after the decoder acts on the auxiliary EPR pair $A'R'$ and the probe state $\ket{\xi}$,
followed by a successful $\Phi$-projection on $BB'$.
Its matrix elements are
\begin{equation}
\bra{x',x} \, \ell_V \, \ket{b,c}
= \frac{\bra{x'} V_{bc} \ket{x}}{\sqrt{d_A d_B}}
= \frac{\bra{x',b} V \ket{x,c}}{\sqrt{d_A d_B}},
\label{eq:ellV_def}
\end{equation}
where $x'$ labels $A'$, $x$ labels $R'$, $b$ labels $B$, and $c$ labels $B'$.
The derivation is given at the start of Appendix~\ref{sec:grover_SI_proof}.

\begin{figure*}[tbp]
\centering
\textbf{(a)}\par\vspace{0.02in}
\includegraphics[width=0.75\textwidth]{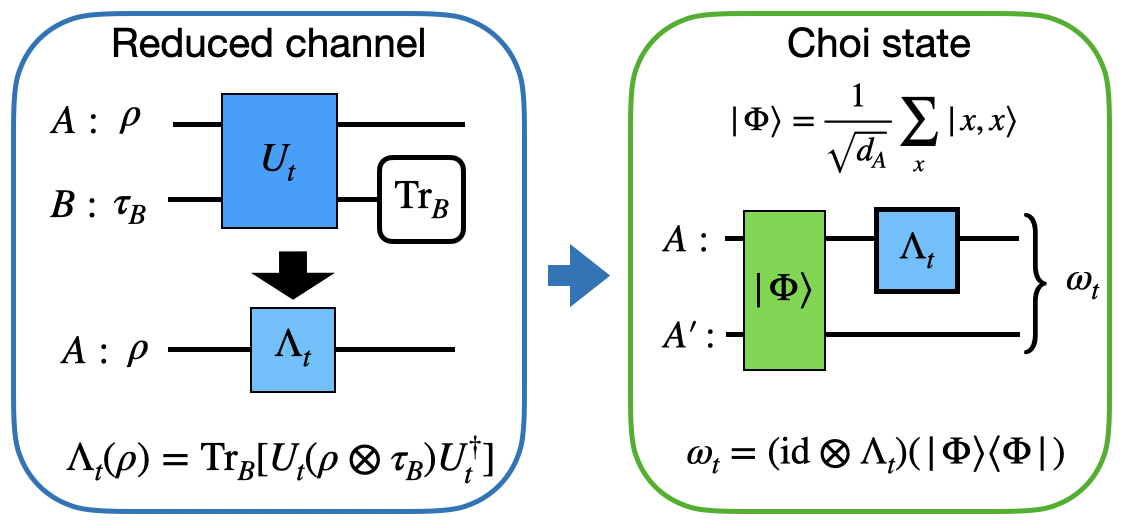}\par
\vspace{0.04in}
\textbf{(b)}\par\vspace{0.02in}
\includegraphics[width=0.81\textwidth]{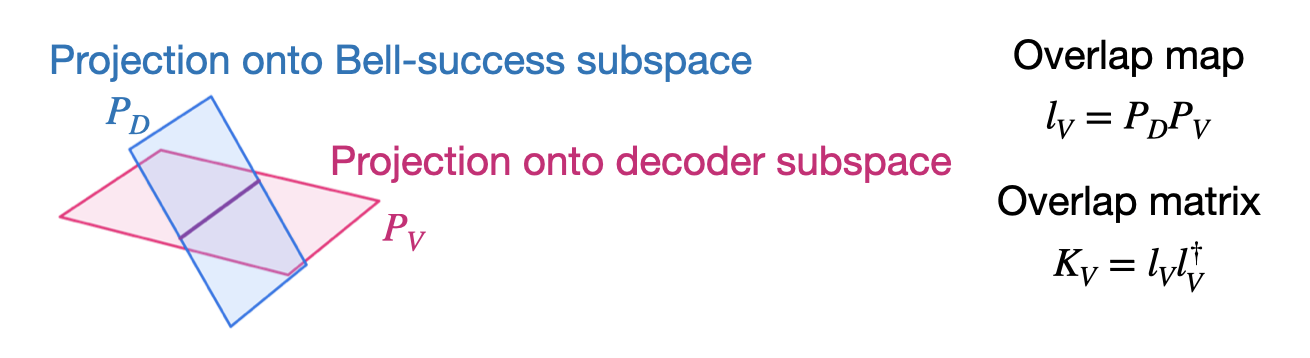}\par
\vspace{0.04in}
\textbf{(c)}\par\vspace{0.02in}
\includegraphics[width=0.89\textwidth]{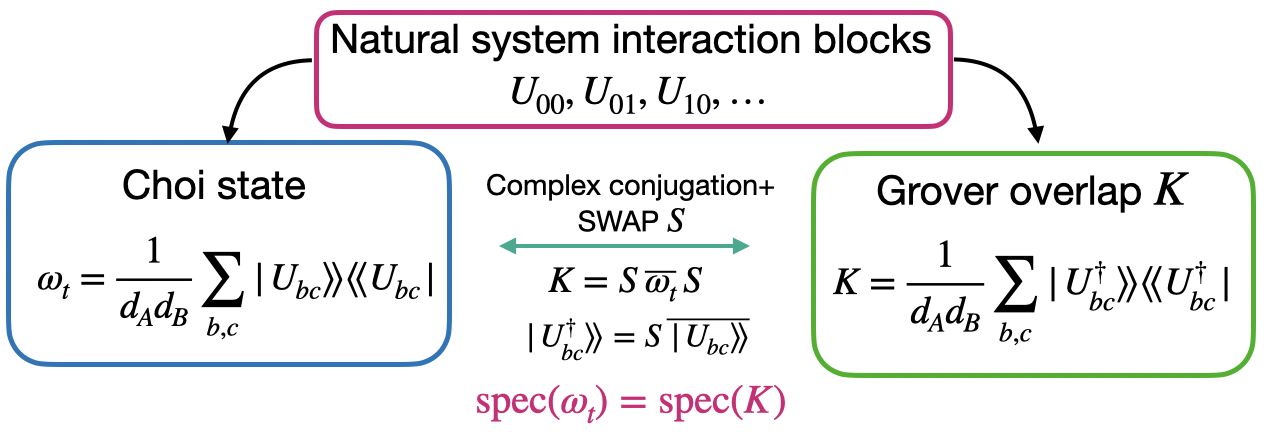}
\caption{
\textbf{Connection between the natural dynamics and Grover amplification.}
(a)~The natural system $A$ interacts with a probe $B$
through $U_t$.
Since $B$ is one half of the EPR pair $BB'$,
its initial reduced state is $\tau_B = \id_B/d_B$.
Tracing out $B$ defines the reduced channel
$\Lambda_t(\rho) = \tr_B[U_t(\rho\otimes\tau_B)U_t^\dagger]$.
The entire channel is represented by the normalized Choi state
$\omega_t = (\id\otimes\Lambda_t)(|\Phi\rangle\langle\Phi|)$,
where $|\Phi\rangle = d_A^{-1/2}\sum_x |x,x\rangle$.
(b)~Grover amplification is governed by the overlap between
the decoder-defined subspace $P_V$ and the acceptance subspace $P_D$.
Since neither projector acts on the natural system $A$,
the overlap can be evaluated on the remaining registers.
Taking matrix elements with respect to the initial EPR state of $A'R'$
and the accepted EPR state of $BB'$ gives the acceptance map
$\ell_V:\mathcal{H}_{BB'}\to\mathcal{H}_{A'R'}$
in Eq.~\eqref{eq:ellV_physical}.
Its singular values are $\sin\theta_k$,
so the eigenvalues of $K_V = \ell_V\ell_V^\dagger$
are $s_k = \sin^2\theta_k$.
(c)~For the oracle decoder $V = U_t^*$,
both $\omega_t$ and $K = K_{U_t^*}$ are constructed
from the interaction blocks
$U_{bc} = {}_B\langle b|U_t|c\rangle_B$,
where $c$ and $b$ label the initial and final probe states.
Using Eq.~\eqref{eq:vectorization},
$\omega_t = (d_A d_B)^{-1}\sum_{b,c}
\dket{U_{bc}}\dbra{U_{bc}}$
and
$K = (d_A d_B)^{-1}\sum_{b,c}
\dket{U_{bc}^\dagger}\dbra{U_{bc}^\dagger}$.
Since $\dket{U_{bc}^\dagger}
= S\,\overline{\dket{U_{bc}}}$,
where $S$ swaps the two vectorized factors,
we have $K = S\,\overline{\omega_t}\,S$.
Thus, the Choi spectrum determines the Grover rotation angles $2\theta_k$.
Unequal nonzero eigenvalues give different Grover rotation angles
and hence different amplification behavior across the corresponding blocks.}
\label{fig:choi_grover_spectrum}
\end{figure*}

The map $\ell_V$ defines a positive operator
on $\mathcal H_{A'} \otimes \mathcal H_{R'}$,
\begin{equation}
\begin{aligned}
K_V
&:= \ell_V \ell_V^{\dagger}
= \frac{1}{d_A d_B} \sum_{b,c} \dket{V_{bc}^{\mathsf{T}}} \dbra{V_{bc}^{\mathsf{T}}}, \\
\dket{V_{bc}^{\mathsf{T}}}
&= \sum_x \bigl( V_{bc} \ket{x} \bigr)_{A'} \otimes \ket{x}_{R'}.
\end{aligned}
\label{eq:KV_def}
\end{equation}
This is a $d_A^2 \times d_A^2$ matrix with $\tr K_V = 1$,
because $\sum_{b,c} \tr(V_{bc}^\dagger V_{bc}) = \tr(V^\dagger V) = d_A d_B$.
Let $K_V\ket{f_k} = s_k \ket{f_k}$,
where the eigenvectors $\ket{f_k}$ are orthonormal.
For the nonzero eigenvalues, we write
$s_k = \sin^2\theta_k$ with $\theta_k \in (0,\pi/2]$.
Equivalently, the nonzero singular values of $\ell_V$ are $\sin\theta_k$.
These angles determine the Grover rotations discussed below.
Their relation to the reduced-channel Choi state is illustrated
in Fig.~\ref{fig:choi_grover_spectrum}.

We can now express the accepted state in the eigenbasis of $K_V$.
Let $\ket{\varphi_0} := \bra{\Phi}_{BB'} \ket{\Psi_{\rm in}}$
be the unnormalized accepted state of the unamplified protocol,
a vector on $A A'R'$.
Because $\ket{\Psi_{\rm in}}$ lies in the range of $P_V$,
it has the form $V(\ket{\Phi}_{A'R'} \otimes \ket{\xi})$.
Consequently,
$\ket{\varphi_0} = (\id_A \otimes \ell_V) \ket{\xi}$
lies in $\mathcal H_A \otimes {\rm ran}\,\ell_V$,
where ${\rm ran}\,\ell_V$ is the subspace of $\mathcal H_{A'} \otimes \mathcal H_{R'}$
spanned by the vectors $\ell_V\ket{\xi}$ for all $\ket{\xi}$.
It can be expanded in the vectors $\ket{f_k}$,
\begin{equation}
\begin{aligned}
\ket{\varphi_0}
&= \sum_k \sin\theta_k \, \ket{c_k}_A \ket{f_k}_{A'R'}, \\
\ket{c_k}
&:= \frac{(\id_A \otimes \bra{f_k}) \ket{\varphi_0}}{\sin\theta_k}, \\
w_k
&:= \norm{c_k}^2.
\end{aligned}
\label{eq:ck_def}
\end{equation}
The vectors $\ket{c_k}$ are not normalized, and $w_k \ge 0$
is the weight of the input in the $k$-th block.
For the oracle decoder $V = \Ustar$, we have the explicit form
$\ket{c_k} = \sqrt{d_A} \, \sin\theta_k
\sum_a \ket{a}_A \bra{f_k} \bigl( \ket{a}_{A'} \ket{\psi}_{R'} \bigr)$,
as shown in Theorem~\ref{thm:grover_reduction}
and Appendix~\ref{sec:grover_SI_proof}.

To connect these angles to the natural dynamics,
consider the reduced channel
$\Lambda_t(\rho) = \tr_B[U(\rho\otimes\id_B/d_B) U^{\dagger}]$
of the natural system for a maximally mixed probe.
Its normalized Choi state~\cite{choi1975completely} is
$\omega_t = d_A^{-1} \sum_{x,z} \ket{x} \bra{z} \otimes \Lambda_t(\ket{x} \bra{z})$.
Theorem~\ref{thm:grover_reduction}(i) below shows that,
for the oracle decoder,
the spectrum of $K_V$ coincides with that of $\omega_t$.
Figure~\ref{fig:choi_grover_spectrum} explains this relation
by expressing both matrices in terms of the same interaction blocks of $U_t$.

\subsubsection{Jordan decomposition and spectral reduction}

The analysis of Yoshida and Kitaev~\cite{yoshida2017efficient}
applies directly to the amplified circuit,
and we summarize it in the present notation.
The state $\ket{\Psi_{\rm in}}$ lies in the range of $P_V$,
so that the pair of projectors $(P_V,P_D)$ splits the relevant part of the Hilbert space
into two-dimensional blocks~\cite{halmos1969two}.
The nonzero singular values of $P_D P_V$ are $\sin\theta_k$,
where the $\theta_k$ are the Jordan angles of the pair.
In each block the product of the two reflections
acts as a rotation by $2\theta_k$, 
exactly as in Grover's search and 
quantum amplitude amplification~\cite{grover1996fast,brassard2002amplitude}.
After $m$ iterations the unnormalized accepted state is
\begin{equation}
\begin{aligned}
\ket{\varphi_m}
&= \bra{\Phi}_{BB'} \mathcal G_V^m \ket{\Psi_{\rm in}} \\
&= \sum_k \sin \bigl[ (2m+1) \theta_k \bigr] \ket{c_k}_A \ket{f_k}_{A'R'}, \\
p_m
&= \sum_k w_k\sin^2 \bigl[ (2m+1) \theta_k \bigr], \\
w_k
&= \norm{c_k}^2,
\end{aligned}
\label{eq:grover_jordan}
\end{equation}
which is Eq.~(39) of Ref.~\cite{yoshida2017efficient} in our notation,
with their $\alpha_j = \sin^2\theta_k$.
Yoshida and Kitaev used this expression for nearly perfect scrambling,
where all angles are close to a common value.
They showed that about $(\pi/4)\sqrt{d_A d_R}$ iterations bring the output
within $O(\sqrt\delta)$ of the ideal one,
with $\delta = d_R d_C \tr\tilde\rho_{RC}^{2}-1$
for the reference $R$ and the discarded system $C$.
For the protocol shown in Fig.~\ref{fig:protocol} with $R \simeq A$,
where the entire probe is collected so that $d_C = d_A$,
this $\delta$ equals $d_A^2 \tr \omega_t^2 - 1$,
where $\omega_t$ is the Choi state defined above.

The same Jordan-block structure holds for an arbitrary decoder $V$,
including a learned one,
because the construction involves only $P_V$ and $P_D$.
For general dynamics, the spectrum need not be flat,
so the rotation angles differ between blocks.
As a result, a single Grover iteration count may amplify some blocks
while reducing the acceptance amplitudes of others.
Fixed-point amplification by QSVT can address such nonflat spectra
without relying on a common rotation angle~\cite{utsumi2026explicit,zhao2026petz}.
Here we characterize plain Grover iteration for the oracle decoder.
For a general channel, the singular values are set by the Schmidt coefficients
of the state shared by the reference and the environment~\cite{utsumi2026explicit}.
For the oracle decoder, the following theorem
identifies these values with the spectrum of the Choi state of the reduced channel
and expresses the accepted state as a function of a single operator.

\begin{theorem}[Amplified protocol as a spectral filter of the Choi state]
\label{thm:grover_reduction}
Let $V = \Ustar$ be the oracle decoder and let $m \ge 0$.
\begin{enumerate}[label=(\roman*),leftmargin=2em,itemsep=1pt]
\item
The operator $K = K_V$ is equal to $S\,\overline{\omega_t}\,S$,
where $S$ swaps the two vectorized factors,
and hence is unitarily equivalent to the complex conjugate of $\omega_t$.
Consequently, the values $\{\sin^2\theta_k\}$
form the spectrum of the Choi state of the reduced channel.

\item
The unnormalized accepted state of Eq.~\eqref{eq:grover_jordan} can be written as
\begin{equation}
\begin{aligned}
\ket{\varphi_m}
&= \sqrt{d_A} \sum_a
\ket{a}_A \otimes G_m(K) \bigl( \ket{a}_{A'} \otimes \ket{\psi}_{R'} \bigr), \\
G_m(s)
&= \sqrt{s} \sin\bigl[(2m+1)\arcsin\sqrt{s}\bigr].
\end{aligned}
\label{eq:grover_closed}
\end{equation}
In particular, $G_0(K) = K$ and $\sum_k w_k = 1$.
The latter equality shows that $\ket{\Psi_{\rm in}}$ has no dark component,
that is, no weight in Jordan blocks with $\theta_k = 0$,
which remain orthogonal to the acceptance subspace for all $m$.

\item
The conditional fidelity is $F_m = \bra{\psi} \rho_m \ket{\psi}$,
where $\rho_m \propto \tr_{AA'} \ket{\varphi_m} \bra{\varphi_m}$.
\end{enumerate}
\end{theorem}

Theorem~\ref{thm:grover_reduction} relates the Grover rotations
to the reduced dynamics of the natural system.
The matrix $K_V$ of Eq.~\eqref{eq:KV_def} measures
how much of the decoder's output can be accepted
by the $\Phi$-projection on the stored probe pair.
Its eigenvalues $\sin^2\theta_k$ fix the rotation angles of the individual blocks.
For the oracle decoder, $K_V$ is related to the Choi state $\omega_t$
by complex conjugation and a swap of the two tensor factors.
The angles are therefore determined by the natural dynamics,
while the input state determines the weights $w_k$.
For $m=0$, the theorem reproduces Proposition~\ref{prop:oracle_pair}.

The Jordan decomposition used here is the one of Ref.~\cite{yoshida2017efficient}.
The contraction of the registers,
which identifies $K$ and
shows that the natural system $A$ is not acted on by either projector,
is specific to the present setting.
The proofs are given in Appendix~\ref{sec:grover_SI_proof}.
We verify Eqs.~\eqref{eq:grover_jordan} and~\eqref{eq:grover_closed}
by comparing them with a direct simulation of the five-register circuit.
We also confirm agreement with the closed forms of
Proposition~\ref{prop:oracle_pair} at $m=0$ and with the Choi spectrum.
These comparisons agree to within $10^{-15}$ for both real and complex Hamiltonians.

Equation~\eqref{eq:grover_closed} is the central formula for the amplified protocol in this paper.
It shows that, for any number of iterations and any dynamics,
the entire protocol can be expressed as a function of a single $d_A^2\times d_A^2$ matrix $K$
acting on a maximally entangled copy of the input state.
For $m=0$, this expression reduces to $p^{\rm acc} = R_t/d_A$ and $F^{\rm cond} = Q_t/R_t$.
These results correspond to the $K^1$ term of the general expression for arbitrary $m$.

\subsubsection{Input-averaged acceptance and iteration-count convention}

Several properties follow from the spectrum of $K$.
Since $\tr K=1$, the angles obey $\sum_k\sin^2\theta_k=1$.
Moreover, because the Kraus rank of $\Lambda_t$ is at most $d_B^2$,
at most $\min(d_A^2,d_B^2)$ of them are nonzero.
Averaged over inputs
(equivalently, for $\psi$ maximally entangled with a reference, or Haar-averaged),
the weights are $\bar w_k = \sin^2\theta_k$, so that
\begin{equation}
\begin{aligned}
\bar p_m &= \sum_k \sin^2 \theta_k \, \sin^2 \bigl[ (2m+1)\theta_k \bigr], \\
\bar p_0 &= \tr\,\omega_t^{2} \ge \frac{1}{\min(d_A^2,d_B^2)},
\end{aligned}
\label{eq:grover_avg}
\end{equation}
which shows that the unamplified average acceptance probability
equals the purity of the Choi state of the reduced channel.
It equals the Yoshida--Kitaev value $1/d_A^2$ exactly
when $\omega_t = \id/d_A^2$,
that is, when the spectrum is flat and has full rank $d_A^2$.
A flat spectrum of rank $r < d_A^2$ instead gives $1/r$.

For a flat spectrum of full rank,
all Jordan angles are equal,
$\theta_k \equiv \theta = \arcsin(1/d_A)$.
Grover amplification then gives
$\bar p_m = \sin^2[(2m+1)\theta]$,
which is maximal near $m\simeq\pi d_A/4$,
the Yoshida--Kitaev iteration count.
In the numerical results of this paper,
$m^{*}$ denotes the iteration number in
$0 \le m \le \lceil\pi d_A/4\rceil + 1$
that maximizes the product $p_m F_m$.
It coincides with the count above for a flat spectrum,
and $p_{m^*} F_{m^*} \ge p_0 F_0$ holds by construction.
This is a convention for choosing a representative amplification depth
in the numerical examples and not a universally optimal choice.
For example, in the Dicke benchmark at $g = 2$
the pairs $(p,F) = (0.800,0.750)$ at $m = 1$
and $(0.583,0.875)$ at $m = 2$ favor $m = 1$
by the product and $m = 2$ by the fidelity.
If a target fidelity $F_{\rm target}$ is given, we may instead choose
$m_{\rm target} = \arg\min_{m:\,F_m \ge F_{\rm target}} (2m+1)/p_m$,
which minimizes the number of mirror calls per accepted output.

\subsection{Fidelity and acceptance probability of the amplified protocol}
\label{sec:grover_effect}

Amplification acts on two quantities,
the acceptance probability and the conditional state.
We treat them in turn, starting with the probability.

The spread of the Choi spectrum prevents the blocks
from reaching their maxima at the same iteration,
but it does not defeat amplification.
Block $k$ contributes $\sin^2\theta_k\,\sin^2[(2m+1)\theta_k]$ to $\bar p_m$
in Eq.~\eqref{eq:grover_avg},
and a block with a small angle rotates slowly.
A maximum is never smaller than a mean, so it suffices to bound the mean over $m<M$.
The exact sum $\sum_{m<M} \sin^2[(2m+1)\theta] = M/2 - \sin(4M\theta)/(4\sin 2\theta)$
shows that every block averages to $1/2$ up to a deviation of at most $1/(4M\sin2\theta_k)$.
This deviation never exceeds $1/2$,
because the mean of a squared sine is nonnegative.
Weighting the blocks by $\sin^2\theta_k$ gives, for any dynamics, the first line of
Eq.~\eqref{eq:grover_universal}, and, if no Choi eigenvalue exceeds $1/2$
(i.e., $\sin^2\theta_{\max}\le\tfrac12$), also the second line,
\begin{equation}
\begin{split}
\max_{0 \le m < M} \bar p_m
&\ge \frac{1}{2}
- \sum_k \sin^2 \theta_k \, \min\Bigl\{\frac{1}{2}, \frac{1}{4M\sin 2\theta_k} \Bigr\} \\
&\ge \frac{1}{2} - \frac{\sqrt2}{8} \, \frac{\min(d_A,d_B)}{M}.
\end{split}
\label{eq:grover_universal}
\end{equation}
The second line follows because a slow block has a small weight.
Indeed, the loss from block $k$ is at most
$\sin^2\theta_k/(4M\sin2\theta_k) = \tan\theta_k/(8M)$,
which becomes small as the angle becomes small.
When $\sin^2\theta_{\max} \le \frac{1}{2}$
we have $\tan\theta_k \le \sqrt{2} \sin\theta_k$.
The Cauchy--Schwarz inequality,
together with $\sum_k \sin^2\theta_k = 1$
and the fact that at most $\min(d_A^2,d_B^2)$ angles are nonzero,
then gives $\sum_k \sin\theta_k \le \min(d_A,d_B)$
(see Appendix~\ref{sec:grover_SI_universal} for the detailed proof).

Consequently, if no Choi eigenvalue exceeds $1/2$,
then $M = O(\min(d_A,d_B))$ iterations lift
the input-averaged acceptance probability to about one half.
The unamplified protocol needs $1/\bar p_0$ runs, which is $O(d_A^2)$ for scrambling dynamics,
so amplification reduces the number of copies of the natural state
from the order of $d_A^2$ to $O(1)$, at the price of $O(d_A)$ mirror calls.
The bound is conservative, as the numerical results of Sec.~\ref{sec:grover_numerics} show.
The second line requires that no Choi eigenvalue exceeds $1/2$.
If one does, the second line is not claimed. In that case
$\bar p_0 \ge s_{\max}^2 > \frac{1}{4}$ already without amplification,
and amplification cannot lower this value.
The bound concerns the input-averaged probability and not every fixed input.

Amplification also changes the conditional state.
Writing $s = \sin^2\theta$,
Eq.~\eqref{eq:grover_closed} gives the amplitude
$\sin\theta\,\sin[(2m+1)\theta]$ for a block,
while the unamplified protocol gives $\sin^2\theta$.
Their ratio is $\sin[(2m+1)\theta]/\sin\theta = U_{2m}(\cos\theta)$,
where $U_{2m}$ is the Chebyshev polynomial of the second kind.
Since $U_{2m}$ is even and $\cos\theta = \sqrt{1-s}$,
the ratio is a polynomial of degree $m$ in $s$, and
\begin{equation}
\ket{\varphi_m} = {\mathsf S}_m(K) \, \ket{\varphi_0}, \qquad
{\mathsf S}_m(s) = U_{2m} \bigl( \sqrt{1-s} \bigr).
\label{eq:grover_filter}
\end{equation}
Amplification therefore multiplies each eigenspace of $K$ by the factor ${\mathsf S}_m(s_k)$,
which is why we call it a spectral filter (Appendix~\ref{sec:grover_SI_filter}).
For $m = 1$, ${\mathsf S}_1(s) = 3-4s$.
Blocks with small $s$ are enhanced by almost a factor of three,
blocks with larger $s$ are suppressed,
and the block with $s = 3/4$ is removed completely
because it has been rotated past its maximum.

Amplification leaves the normalized accepted state unchanged
when the filter takes the same nonzero value on all populated eigenspaces of $K$.
This occurs, for example, when the populated spectrum is flat
and the filter is nonzero on it, or when $\ket{\varphi_0}$
is supported on a single eigenspace with a nonzero filter value.
For a nonflat spectrum, amplification may change the relative amplitudes
of the blocks and thus the conditional state and its fidelity.

The size of the change is controlled by the relative width of the populated eigenvalues,
which we measure by the input-weighted coefficient of variation
$\mathrm{CV}_w = \sqrt{\sum_k\tilde w_k(s_k-\bar s)^2}\,/\,\bar s$,
with $\tilde w_k = w_k/\sum_jw_j$ and $\bar s = \sum_k\tilde w_ks_k$
(the weights $w_k$ of the input state are those of Eq.~\eqref{eq:grover_jordan},
so $\mathrm{CV}_w$ depends on the input).
Without amplification the block amplitudes are proportional to $s_k$,
which varies by a relative amount of order $\mathrm{CV}_w$.
Treating $m$ as continuous, at the iteration $m_p$ that maximizes $p_m$,
the factor $\sin[(2m+1)\theta_k]$ lies near its maximum
and is stationary with respect to $\theta_k$.
The amplitudes are then proportional to $\sin\theta_k = \sqrt{s_k}$, whose spread is smaller.
The state deviates from its flat-spectrum form at order $\mathrm{CV}_w$,
and since the fidelity is quadratic in this deviation,
$F_{m_p}$ differs from its flat-spectrum value at order $\mathrm{CV}_w^2$.
This is a heuristic for a nearly flat populated spectrum
($\mathrm{CV}_w \ll 1$) rather than a theorem:
for a broad spectrum the modes cannot be maximized at a common $m_p$
and some are overrotated, so the estimate does not apply.
In the numerical scans of Sec.~\ref{sec:grover_numerics}, which test this behavior directly,
the iteration $m^{*}$ that maximizes $p_m F_m$ gives $F_{m^*} \ge F_0$ in every case examined.

For Haar-random $U$ the average Choi purity is exactly
$\mathbb E\,\tr\omega_t^2 = (d_A^2+d_B^2-2)/(d_A^2 d_B^2-1)$.
Here we use the unweighted coefficient of variation $\mathrm{CV}_0$
of all $d_A^2$ eigenvalues of $\omega_t$,
each with the same weight $1/d_A^2$.
It differs from the input-weighted $\mathrm{CV}_w$ defined above.
The $d_A^2$ eigenvalues have mean $1/d_A^2$,
so that $\tr \omega_t^2 = (1+\mathrm{CV}_0^2)/d_A^2$
and $\mathrm{CV}_0^2 = d_A^2 \tr \omega_t^2 - 1$ for $d_B \ge d_A$.
Its average is $(d_A^2-1)^2/(d_A^2d_B^2-1) \simeq d_A^2/d_B^2$
(Appendix~\ref{sec:grover_SI_numerics}).
The fidelity loss is thus of order $d_A^2/d_B^2$,
which reproduces the Yoshida--Kitaev condition $d_B\gg d_A$.
For the Greenberger--Horne--Zeilinger (GHZ) input and Haar-random $U$,
the weighted $\mathrm{CV}_w$ is smaller than $\mathrm{CV}_0$ but of the same order, with
$\mathrm{CV}_w \simeq 0.45$ at $d_B = 1.5d_A$
and $\simeq 0.30$ at $d_B = 3d_A$ for $N=2,\ldots,5$ (Fig.~\ref{fig:grover_N}),
whereas $\mathrm{CV}_0\simeq d_A/d_B$ is $0.67$ and $0.33$.

The filter has two informative limits.
First, taking $h \equiv 1$ in place of $\sin[(2m+1)\theta]$,
that is, equalizing all singular values,
gives the \emph{polar} output
$\ket{\varphi_{\rm pol}} = K^{-1/2} \ket{\varphi_0}$ with $p = 1$:
an ideal fixed-point amplification would deliver a deterministic import
with fidelity $F_{\rm pol}$,
where $K^{-1/2}$ is the Moore--Penrose pseudoinverse on the support of $K$.
This polar recovery produces the same output state
as applying the Petz recovery map with reference state
$\tau_A$ to the output of the forward channel
(Lemma~\ref{lem:polar_Petz} in Appendix~\ref{sec:petz}),
consistent with the polar representation of the Petz
recovery isometry~\cite{zhao2026petz}.
Quantum algorithms for implementing Petz recovery
using QSVT have been developed in
Refs.~\cite{gilyen2022petz,zhao2026petz}.
The Dicke benchmark gives $F_{\rm pol} = F_{\rm Petz}=0.874$ at $d_B = 6$.
Grover iteration therefore interpolates between the unamplified map
$\mathcal N^{\dagger}/d_A$ ($m=0$)
and the Petz map ($h \equiv 1$) in the sense of the spectral filter,
not as a monotone convergence of plain Grover iterations, whose amplitudes oscillate in $m$.
The polar limit is an ideal benchmark:
realizing $h\equiv1$ to a given precision
by QSVT costs a number of mirror calls
that grows as the smallest populated Jordan angle falls
and the target error shrinks~\cite{utsumi2026explicit,zhao2026petz}.
The finite-degree polar benchmark and its resource costs are compared
with Grover amplification in Sec.~\ref{sec:numerics_compare}.

Second, taking instead $h = \kappa\sin\theta$ rescales $\ket{\varphi_0}$
and preserves $F^{\rm cond}$ exactly,
but the rescaling cannot exceed $\kappa = 1/\sin\theta_{\max}$,
so that the acceptance probability is capped at $p_0/\sin^2\theta_{\max}$.
For the Dicke benchmark, this cap is far below the value reached
by Grover iteration (Sec.~\ref{sec:grover_numerics}),
so plain Grover amplification is the more relevant option there.

The symmetry ceiling also applies to amplification.
Both reflections commute with the symmetry operator that makes $H$ conserve total spin,
so the covariance argument behind Eq.~\eqref{eq:sym_ceiling} applies verbatim.
The ceiling $\max_s q_s$ holds for Grover amplification
and for arbitrary finite sequences of phase rotations about $P_V$ and $P_D$,
provided that the decoder preserves the symmetry
(Lemma~\ref{lem:sym_ceiling_grover} in Appendix~\ref{sec:grover_SI_sym}).
For an arbitrary spectral filter we test this numerically:
the maximization of $F$ over all spectral filters for random inputs
(Sec.~\ref{sec:grover_numerics}) gives a supremum that
approaches the ceiling from below and never crosses it.
Amplification can therefore recover the quality lost to the \emph{dynamical} limit,
a spread-out Choi spectrum, but not the quality lost to the \emph{structural} limit.

\subsection{Theoretical comparison of unamplified and amplified recovery}
\label{sec:grover_cost}

Table~\ref{tab:two_protocols} summarizes the two protocols side by side for the oracle decoder.
They use the same registers, the same natural-system evolution,
and the same final $\Phi$-projection.
They differ only in the number $m$ of reflection rounds that precede the measurement,
and every entry of the table follows from this one parameter
together with the spectrum of the Choi state of the reduced channel.

\begin{table*}[tbp]
\centering
\caption{
\textbf{Comparison of the unamplified ($m = 0$) and amplified ($m \ge 1$) protocols.}
Entries summarize the theoretical properties for the oracle decoder,
together with the worst-case deviations
$|\Delta p_m| = |p_m^{\rm learned} - p_m^{\rm oracle}|$ and
$|\Delta F_m| = |F_m^{\rm learned} - F_m^{\rm oracle}|$
for a learned decoder in the bottom row.
The quantities $w_k$, $\theta_k$, $K$, and ${\mathsf S}_m$
are defined in Secs.~\ref{sec:grover} and~\ref{sec:grover_effect},
the Hamiltonian error $\epsilon_{\rm fit}$ is defined in Sec.~\ref{sec:stability},
and $p_{\max}$ denotes the larger of the learned and oracle acceptance probabilities.
Numerical values for the Dicke benchmark are given in Sec.~\ref{sec:numerics_compare}.}
\label{tab:two_protocols}
\begin{tabular}{@{}>{\raggedright\arraybackslash}p{0.17\textwidth}>{\raggedright\arraybackslash}p{0.36\textwidth}>{\raggedright\arraybackslash}p{0.39\textwidth}@{}}
\toprule
 & Unamplified ($m = 0$) & Amplified ($m \ge 1$) \\
\midrule
Acceptance probability &
$p_0 = R_t/d_A$, of order $d_A^{-2}$
for strongly scrambling dynamics (Eq.~\eqref{eq:oracle_pair}) &
$p_m = \sum_k w_k \sin^2[(2m+1)\theta_k]$ (Eq.~\eqref{eq:grover_jordan}).
It approaches one at $m \simeq \pi d_A/4$ for a flat Choi spectrum~\cite{yoshida2017efficient},
and its input average reaches about one half within $O(\min(d_A,d_B))$ rounds
for any dynamics with $\sin^2\theta_{\max}\le\frac12$ (Eq.~\eqref{eq:grover_universal}) \\
\addlinespace
Conditional fidelity &
$F_0 = Q_t/R_t$ (Eq.~\eqref{eq:oracle_pair}) &
$F_m$, obtained from the spectral filter ${\mathsf S}_m(K)$ (Eq.~\eqref{eq:grover_filter}).
It equals $F_0$ if the filter takes the same nonzero value on all populated eigenspaces \\
\addlinespace
Copies of the natural state per accepted  output &
$1/p_0$ &
$1/p_m$ \\
\addlinespace
Mirror calls per accepted  output &
$1/p_0$ &
$(2m+1)/p_m$, about $\pi d_A/2$ at the optimum for a flat spectrum \\
\addlinespace
Additional requirement &
None beyond the access model of Table~\ref{tab:access_model} &
Coherent storage of the probe for a time of order $(2m+1)|t|$ \\
\addlinespace
Accepted overlap &
$p_0 F_0 \le 1/d_A$ (Lemma~\ref{lem:kinematic}) &
$p_m F_m$ can exceed $1/d_A$ \\
\addlinespace
Structural limit &
$F_0 \le \max_s q_s$
(Eq.~\eqref{eq:sym_ceiling}, Lemma~\ref{lem:sym_ceiling}) &
The same ceiling for a symmetry-preserving decoder
(Sec.~\ref{sec:grover_effect}, Lemma~\ref{lem:sym_ceiling_grover}) \\
\addlinespace
Dynamical limit &
Reduced fidelity due to incomplete scrambling &
Spectral filtering can reduce the fidelity loss.
Petz recovery provides a reference benchmark \\
\addlinespace
Learned decoder &
$|\Delta p_0| \le 2|t|\epsilon_{\rm fit}$
(Eq.~\eqref{eq:pacc_stab}), \newline
$|\Delta F_0| \le 2|t|\epsilon_{\rm fit}/\sqrt{p_{\max}}$
(Eq.~\eqref{eq:quality}) &
$|\Delta p_m| \le 2(2m+1)|t|\epsilon_{\rm fit}$
(Eq.~\eqref{eq:grover_stability_p}), \newline
$|\Delta F_m| \le 2(2m+1)|t|\epsilon_{\rm fit}/\sqrt{p_{\max}}$
(Eq.~\eqref{eq:grover_stability_F}) \\
\bottomrule
\end{tabular}
\end{table*}

Without amplification, an accepted output costs $1/p^{\rm acc}$ copies of the natural state
and the same number of mirror runs,
which is $O(d_A^2)$ for strongly scrambling dynamics.
With amplification, the copies fall to $1/p_{m^*} \simeq 1$
and the mirror calls to $(2m^*+1)/p_{m^*} \simeq \pi d_A/2$.
Amplification thus trades copies of the natural state,
which are consumed in every run,
for additional calls to the programmable mirror.
For a single copy,
it turns an import with acceptance probability $p^{\rm acc} \sim d_A^{-2}$
into one with acceptance probability near one.
The cost is the coherent storage of the probe for $(2m+1)|t|$
and mirror evolution forward and backward in time.
The latter is available to a programmable mirror but not to the natural system,
which is why the access model of Table~\ref{tab:access_model} is respected.

Three statements made for the unamplified protocol
therefore do not carry over to the amplified one.
First, amplification does not preserve $F^{\rm cond}$ in general (Eq.~\eqref{eq:grover_filter}).
It does so when the filter takes a common nonzero value on the populated eigenspaces,
in particular for a flat Choi spectrum.
Second, the universal upper bound of Lemma~\ref{lem:kinematic}
bounds a single use of the interface
and does not constrain the amplified circuit.
Third, the $O(4^N)$ run count for a full $N$-qubit import is a statement
about copies of the natural state in the unamplified protocol.
The amplified protocol requires $O(1)$ copies and $O(2^N)$ mirror calls
for Haar-like dynamics with $d_B \gg d_A$,
a regime that we verify numerically up to $d_A = 32$
but do not derive for specific Hamiltonians.
Two statements do carry over.
The symmetry ceiling holds for both protocols,
and the learning accuracy needed for a given error budget
is of the same order for both (Sec.~\ref{sec:stability}).
Appendix~\ref{sec:grover_SI} contains the proofs.

Section~\ref{sec:stability} establishes the accuracy required of a learned decoder,
and Sec.~\ref{sec:construct} constructs $\Ustar$ from probe data and a known model form.
This resolves the gauge obstruction and controls $\epsilon_{\rm fit}$.
Section~\ref{sec:results} then verifies numerically that
the executable decoders reproduce the oracle quality--cost pair for both protocols,
with the residual set by the dynamics of the natural quantum system
rather than by Hamiltonian learning.

\section{Accuracy and Construction of the Decoder}
\label{sec:construct}

Section~\ref{sec:theory} assumes the oracle decoder $\Ustar = e^{+iH^{*}t}$.
Here we first determine the Hamiltonian accuracy required
for an executable decoder to match the oracle,
and then show how this accuracy is achieved from restricted-access probe data.
Section~\ref{sec:stability} establishes stability bounds
that depend on the learning step only through the fitted-generator error.
Section~\ref{sec:autocorr} then introduces the infinite-temperature probe autocorrelation
and its measurement,
Sec.~\ref{sec:protocol_Aprime} formulates the iTAM reconstruction
and compares it with quantum probe tomography,
and Sec.~\ref{sec:guarantees} summarizes the resulting learning and recovery guarantees.

\subsection{Accuracy requirements for the learned decoder}
\label{sec:stability}

The stability bounds below are formulated for a closed natural system evolving unitarily
and compare the decoder constructed from fitted couplings with the oracle decoder.
They depend on the fitted-generator error
\begin{equation}
\epsilon_{\rm fit} := \bigl\| H(\hat\lambda)^{*} - H(\lambda)^{*} \bigr\|_{\rm op}.
\label{eq:eps_fit}
\end{equation}
Here $\|X\|_{\rm op} = \max_{\|v\|=1}\|Xv\|$ is the operator norm of $X$,
its largest singular value (Appendix~\ref{sec:S_norms}).

\begin{theorem}[Stability of the quality--cost pair]
\label{thm:main}
Suppose the $\Phi$-projection is performed on all probe registers,
so that no part of the scrambled probe is discarded and $(D,D') = BB'$
(Eq.~\eqref{eq:instrument}).
Then the executable decoder reproduces
both operational quantities of the oracle up to an error linear in the fitted-generator error.
We consider a pure input state $|\psi\rangle$ for simplicity;
the extension to arbitrary mixed states is given below.
Assuming that both acceptance probabilities are strictly positive
so that the conditional fidelities are well defined, we have
\begin{equation}
\bigl| p^{\rm acc}_{\rm learned} - p^{\rm acc}_{\rm oracle} \bigr|
\le 2 \, |t| \, \epsilon_{\rm fit},
\label{eq:pacc_stab}
\end{equation}
and
\begin{equation}
\begin{gathered}
\bigl| F^{\rm cond}_{\rm learned} - F^{\rm cond}_{\rm oracle} \bigr|
\le \frac{2 \, |t| \, \epsilon_{\rm fit}}{\sqrt{p_{\max}}}, \\
p_{\max}
:= \max\bigl( p^{\rm acc}_{\rm learned}, p^{\rm acc}_{\rm oracle} \bigr).
\end{gathered}
\label{eq:quality}
\end{equation}
\end{theorem}

The fidelity bound in Eq.~\eqref{eq:quality}
uses the direction of the accepted vector and is stronger than the trace-norm bound
$3|t|\epsilon_{\rm fit}/p_*$, where
$p_* = \min(p^{\rm acc}_{\rm learned}, p^{\rm acc}_{\rm oracle})$
(if either acceptance probability vanishes, the corresponding conditional fidelity is undefined
and Eq.~\eqref{eq:quality} does not apply).
Both the directional bound and the weaker trace-norm bound,
together with the mixed-state extensions below,
are proved in Appendix~\ref{sec:S4complete}.

Equation~\eqref{eq:pacc_stab} holds for any input state.
For a mixed input $\rho_A$,
let $|\psi_\rho\rangle_{AE}$ be a purification
where $E$ is an auxiliary reference system
that is not acted upon by the protocol.
The accepted branch is then represented by a state vector
$|a_i\rangle = \Pi\,\Ustar_i|\Psi\rangle$
on the protocol registers and $E$,
where $|\Psi\rangle$ is the joint state of all registers and $E$
immediately before the decoder acts,
$\Ustar_i$ is the learned or the oracle decoder,
and $\Pi = |\Phi\rangle\langle\Phi|_{BB'}\otimes\id$
is the $\Phi$-projector onto the accepted outcome.
Because the proof relies only on $\|\Pi\|_{\rm op} \le 1$ and
$\|\Ustar_1 - \Ustar_2\|_{\rm op} \le |t| \epsilon_{\rm fit}$,
independent of the Hilbert-space dimension,
Eqs.~\eqref{eq:pacc_stab} and~\eqref{eq:quality} remain valid
when $F^{\rm cond}$ is defined as the entanglement fidelity
(the overlap of the normalized conditional state on $R'E$
with $|\psi_\rho\rangle$, identifying $R'$ with $A$).
Similarly, for the Uhlmann fidelity
$F^{\rm U}( \rho_A, \hat\rho_i )
= \bigl( \tr \sqrt{\sqrt{\rho_A} \, \hat\rho_i \sqrt{\rho_A}} \bigr)^2$
of the normalized conditional state $\hat\rho_i$ on $R'$,
the same argument yields
\begin{equation}
\left| F^{\rm U}_{\rm learned} - F^{\rm U}_{\rm oracle} \right|
\le \frac{\pi |t| \epsilon_{\rm fit}}{\sqrt{p_{\max}}}.
\label{eq:uhlmann_stab}
\end{equation}

If the natural system Hamiltonian shifts
between the learning stage and the import stage by $\delta H$,
then $\epsilon_{\rm fit}$ is replaced by
\begin{equation}
\begin{split}
\epsilon_{\rm tot}
&:=  \| H(\hat\lambda)^{*} - (H+\delta H)^{*} \|_{\rm op} \\
&\le \| H(\hat\lambda)^{*} - H^{*} \|_{\rm op} + \| \delta H \|_{\rm op},
\end{split}
\label{eq:eps_tot}
\end{equation}
where the oracle is now the decoder matched to the actual generator.
Equations~\eqref{eq:pacc_stab} and~\eqref{eq:quality} still hold with this replacement.
By Eq.~\eqref{eq:quality}, the error in $F^{\rm cond}$ is at most $\delta$
whenever $\epsilon_{\rm tot} \le \delta\sqrt{p_{\max}}/(2|t|)$.
The learning error and the drift $\|\delta H\|_{\rm op}$ therefore share a single error budget.
If the generator varies during the import, $H+\delta H(s)$,
the Duhamel step is replaced by
\begin{equation}
\| U^{*}_{\rm learned} - U^{*}_{\rm actual} \|_{\rm op} \le 
\int_0^{|t|} \| H(\hat\lambda)^{*} - H_{\rm actual}(s)^{*} \|_{\rm op} \, ds
\label{eq:duhamel_replaced}
\end{equation}
in place of $|t|\,\epsilon_{\rm fit}$.

For a linear family $H(\lambda) = \sum_\mu \lambda_\mu H_\mu$,
Theorem~\ref{thm:main} specializes to the fitted-coupling form
\begin{equation}
\begin{aligned}
\bigl| p^{\rm acc}_{\rm iTAM} - p^{\rm acc}_{\rm oracle} \bigr|
&\le 2 \, |t| \, \epsilon_{\rm fit}, \\
\bigl| F^{\rm cond}_{\rm iTAM} - F^{\rm cond}_{\rm oracle} \bigr|
&\le \frac{2}{\sqrt{p_{\max}}} \, |t| \, \epsilon_{\rm fit} \\
&\le \frac{2}{\sqrt{p_{\max}}} \, |t|
\sum_\mu | \hat\lambda_\mu - \lambda_\mu | \, \|H_\mu\|_{\rm op},
\end{aligned}
\label{eq:ok_fidelity}
\end{equation}
thereby linking probe noise, parameter uncertainty, and decoder error directly
to deviations in conditional fidelity and acceptance probability,
once the couplings are estimated (Appendix~\ref{sec:Saprime})
and the model prior has fixed any probe-side gauge.
Unlike the oracle pair of Sec.~\ref{sec:oracle_pair}, this deviation is reducible.
More measurement shots reduce $\|\hat\lambda-\lambda\|$
through the identifiability Jacobian (Appendix~\ref{sec:ok_identifiability}),
while the underlying autocorrelation can be estimated
with measurement resources polynomial in $1/\varepsilon$,
using the guarantee established in the companion paper~\cite{matsuura2026opkrylov}.
This deviation is the only part of the performance the experimenter controls.

The learned decoder enters the amplified circuit $2m+1$ times.
Because $\ket{\Psi_{\rm in}}\in{\rm ran}\,P_V$ for every $V$
(Sec.~\ref{sec:grover}; see also Appendix~\ref{sec:grover_SI_proof}),
the Jordan structure remains exact for the learned decoder as well.
Only the angles and weights change,
and a dark component of weight $O(\epsilon_{\rm fit}^2)$ appears.

\begin{theorem}[Stability with $m$ amplification rounds]
\label{thm:grover_stability}
Let $\epsilon_{\rm fit} = \norm{H(\hat\lambda)^{*}-H(\lambda)^{*}}_{\rm op}$
as in Eq.~\eqref{eq:eps_fit}.
Assume that the input is pure and that both the learned and oracle circuits
have strictly positive acceptance probabilities after $m$ rounds.
Then the acceptance probability and conditional fidelity
after $m$ rounds with the learned decoder satisfy
\begin{align}
\bigl| p_m^{\rm learned} - p_m^{\rm oracle} \bigr|
&\le 2 (2m+1) \, |t| \, \epsilon_{\rm fit},
\label{eq:grover_stability_p} \\
\bigl| F_m^{\rm learned} - F_m^{\rm oracle} \bigr|
&\le \frac{2 (2m+1) \, |t| \, \epsilon_{\rm fit}}
{\sqrt{\max\bigl(p_m^{\rm learned},p_m^{\rm oracle}\bigr)}}.
\label{eq:grover_stability_F}
\end{align}
\end{theorem}

At $m = 0$, this reduces directly to Theorem~\ref{thm:main}.
The proof is a telescoping estimate over the $2m+1$ mirror calls
(Appendix~\ref{sec:grover_SI_stab}).
Its consequence for the learning requirement
is the trade-off between iteration count and acceptance probability.
Certifying $F^{\rm cond}$ to within $\delta$ requires
$\epsilon_{\rm fit} \lesssim \delta \sqrt{p_m} / [2 (2m+1) |t|]$.
In the strongly scrambling regime,
the unamplified requirement is
$\delta/(2d_A|t|)$ (since $p_0 \sim d_A^{-2}$),
whereas with $m \simeq \pi d_A/4$ and $p_m \simeq 1$
it is $\delta/(\pi d_A|t|)$;
both are of order $\delta/(d_A|t|)$.
Amplification therefore increases the acceptance probability and reduces the copy cost,
without relaxing the worst-case learning requirement.
The bound is a worst-case statement.
For the Dicke benchmark the exact first-order worst-case slope
is $16$--$30$ times smaller than $2(2m+1)|t|$
(Fig.~\ref{fig:grover_decoder}),
and the deviations for decoders constructed from perturbed Hamiltonian parameters
or from iTAM fits lie at or below the corresponding first-order estimate.

The same learned mirror decoder can also be used for polar filtering.
A quantum singular value transformation replaces the fixed Grover reflections
by a phase-controlled sequence~\cite{gilyen2022petz,zhao2026petz,utsumi2026explicit}.
These operations act on the stored probe and processor registers
without further access to the natural system.
The phase sequence requires a lower bound on the populated singular values,
but not the individual Jordan angles or the unknown input state.
We determine this bound from the model Choi spectrum in our numerical examples.
We have not assessed how Hamiltonian-learning errors affect this bound or the polynomial degree.
The stability analysis above applies to the Grover protocol
and is not extended to the polar phase sequence.

\subsection{Probe autocorrelation and its measurement}
\label{sec:autocorr}

We construct an executable decoder
using the infinite-temperature autocorrelation of a probe observable $O$,
\begin{equation}
C_O(t) = \frac{\tr [O(t) O]}{\tr [O^2]},
\qquad
O(t) = e^{+iHt} O e^{-iHt},
\label{eq:CO_main}
\end{equation}
where $O$ acts only on the probe.
Measuring $C_O(t)$ requires only probe preparation,
free evolution under the unknown Hamiltonian $H$, and probe measurements.

We first explain how this autocorrelation can be measured.
Suppose that the natural quantum system is initially maximally mixed,
or that its state is averaged over repeated runs to give the maximally mixed state.
Let $O = \mathbf 1_A \otimes O_B$,
where $O_B = \sum_j o_j P_j$ is the spectral decomposition of the probe observable.
For each eigenvector $\ket{i}$ of $O_B$ with eigenvalue $o_i$,
we prepare the state $\rho_i = \ket{i}\bra{i}_B \otimes \mathbf 1_A/d_A$,
let it evolve freely for a time $t$, and measure $O_B$.
The expectation value after the evolution is $s_O(t|\rho_i) = \tr[\rho_i\,O(t)]$,
and the autocorrelation is the combination
$C_O(t) = \sum_i o_i\,s_O(t|\rho_i) / \sum_i o_i^2$.
The observable is not evaluated at time $0$.
The initial condition is set by the state preparation,
and the expectation value is taken at time $t$.
In a sampling implementation, the eigenstate $\ket{i}$ is drawn uniformly at random,
its eigenvalue is recorded as $o_{\rm i}$,
and the outcome of the measurement after the evolution is recorded as $o_{\rm f}$.
The measurement outcomes then satisfy
\begin{equation}
\mathbb E[o_{\rm i} o_{\rm f}] = \frac{\tr[O(t)O]}{d_A d_B}, \qquad
\mathbb E[o_{\rm i}^2] = \frac{\tr[O^2]}{d_A d_B},
\end{equation}
so the autocorrelation is obtained as
\begin{equation}
C_O(t) = \frac{\mathbb E[o_{\rm i}o_{\rm f}]}{\mathbb E[o_{\rm i}^2]}.
\label{eq:CO_estimator}
\end{equation}
Preparing a single fixed probe state and measuring the same observable
does not generally give this autocorrelation.
The assumption that the natural quantum system is maximally mixed,
or averaged to this state, at $\beta = 0$ is therefore part of the protocol.
This measurement requires neither controlled-unitary operations on the natural quantum system
nor direct access to its individual degrees of freedom.
At $\beta = 0$, it also requires no control over thermalization.

We assume that the form of the Hamiltonian $H(\{\lambda_\mu\})$ is known,
while its coupling parameters $\lambda_\mu$ are unknown.
We determine these parameters by fitting the measured autocorrelations to the model.
The couplings can be recovered when they are identifiable from the probe data.
This procedure is iTAM, and it uses only restricted probe access.
It produces a fitted Hamiltonian $H(\hat\lambda)$,
which is then used to construct the executable decoder
$\Ustar_{\rm learned} = e^{+iH(\hat\lambda)^{*}t}$.
Below, we compare the experimental requirements
and theoretical guarantees of iTAM and quantum probe tomography.

The methods developed by Burgarth, Maruyama, and
Nori~\cite{burgarth2009coupling,burgarth2009indirect,burgarth2011indirect}
reconstruct the Hamiltonian from the survival amplitude
$A(t) = \langle v_0|e^{-iHt}|v_0\rangle$.
This amplitude is obtained by preparing the probe
in a superposition $|0\rangle+|1\rangle$
and performing tomography on the resulting signal.
The setting of these methods is that of excitation-conserving chains,
$[H,\Nexc] = 0$.
The iTAM method instead uses only probe autocorrelations
and does not assume this conservation law,
so it applies directly to nonconserving systems
such as the Dicke model used throughout this work.

Time-trace methods based on the eigensystem realization algorithm
also use a single probe qubit with the remaining qubits maximally mixed,
but they do not provide end-to-end guarantees on how measurement noise propagates
to the estimated parameters~\cite{zhang2014,sone2017}.

\subsection{Minimal model prior and executable reconstruction}
\label{sec:protocol_Aprime}

Probe-only measurements cannot uniquely determine an arbitrary Hamiltonian
without additional information.
Explicit examples of Hamiltonians that no probe data can distinguish
are given in Ref.~\cite{chen2025probe}.
We therefore assume that the interaction structure is known
and that only a finite number of coupling parameters remain unknown.
We write the Hamiltonian as
\begin{equation}
H = H(\lambda_1,\ldots,\lambda_p).
\end{equation}
The model specifies the operators appearing in the Hamiltonian,
the interaction graph, and the basis convention.
The remaining coupling parameters can then be determined from the probe signals,
provided that the signals contain enough information to identify them locally.

We collect the probe signals into
\begin{equation}
\mathbf C(\lambda) = \{C_{O_\alpha}(t_k;\lambda)\}_{\alpha,k}, \qquad
J_C = \frac{\partial\mathbf C}{\partial\lambda},
\label{eq:jacobian_def}
\end{equation}
where $J_C$ is the Jacobian of the measured signals with respect to the coupling parameters.
For a small change $\delta\lambda$, the corresponding change in the signals
is approximately $\delta\mathbf C \approx J_C\,\delta\lambda$.
If $J_C\,\delta\lambda = 0$ for some nonzero $\delta\lambda$,
changes in the couplings along that direction cannot be detected from the probe measurements.
A sufficient condition for local identifiability is therefore $\sigma_{\min}(J_C) > 0$.
Under this condition,
\begin{equation}
\| \hat\lambda - \lambda \| \lesssim \| J_C^{+} \| \, \| \delta\mathbf C \|
\end{equation}
(Appendix~\ref{sec:ok_identifiability}).

The factor $\|J_C^{+}\| = 1/\sigma_{\min}(J_C)$ determines
how strongly measurement noise affects the fitted parameters.
The largest uncertainty occurs along the parameter direction
to which the measured signals are least sensitive.
This relation connects probe measurement noise to uncertainty in the recovered couplings.
The parameter uncertainty then determines the error in the fitted Hamiltonian.
Finally, this Hamiltonian error enters the decoder stability bounds in Sec.~\ref{sec:stability}.

The iTAM procedure determines the unknown coupling parameters
by fitting the measured infinite-temperature ($\beta = 0$) autocorrelations.
The fitting procedure minimizes
\begin{equation}
\hat\lambda_{\rm iTAM}
= \argmin_\lambda \sum_{\alpha} \sum_{t_k \le t_{\rm learning}}
\bigl| C^{\rm meas}_{O_\alpha}(t_k) - C^{\rm model}_{O_\alpha}(t_k;\lambda) \bigr|^2,
\label{eq:aprime_fit}
\end{equation}
where $C^{\rm model}$ is the autocorrelation calculated from a candidate Hamiltonian $H(\lambda)$.
The fitted parameters are then used to construct the executable decoder
$\Ustar_{\rm iTAM} = e^{+iH(\hat\lambda_{\rm iTAM})^{*}t}$.

In some cases,
changing the sign of a coupling does not change the probe autocorrelations.
This happens when the sign change is equivalent to a transformation
that leaves the probe observables unchanged.
Such an ambiguity cannot be removed using probe-only measurements.
Decoders constructed from the different possible parameter values
give the same results for input states that are invariant under the transformation.
For other input states, the decoders can give different results.
We therefore include a sign condition in the model prior,
such as requiring the couplings to be positive.
This condition selects one of the possible parameter values.
For the Dicke model in Eq.~\eqref{eq:H_spph} used in our benchmark,
the transformations $\omega_z \to -\omega_z$ and $g \to -g$ give this type of ambiguity
(Appendix~\ref{sec:ok_gauge}).
The first corresponds to a spin rotation by $\pi$ about the $x$ axis.
The second corresponds to a parity transformation of the probe.

The iTAM method does not require additional thermalization.
It also does not require controlled operations on the natural quantum system.
The only evolution needed is the free evolution used to measure $C_O(t)$.
Thus, iTAM uses restricted probe access
and does not require an oracle for the unknown Hamiltonian.

The quantum probe tomography method was proposed by Chen, Cotler, and Huang~\cite{chen2025probe}.
It also learns an unknown local Hamiltonian from access to a single probe qubit,
but it assumes a different access model.
The system is prepared in the Gibbs state $\rho_\beta\propto e^{-\beta H}$
at known and tunable inverse temperatures,
which are small, that is, high but finite temperatures.
A single-qubit channel is applied to the probe, the system evolves for a time $t$,
and the probe is measured once.
The couplings are obtained from the Taylor coefficients of this single-time signal
around $(t,\beta) = (0,0)$
by solving a polynomial system and refining the solution with Newton steps.
This differs from iTAM, which fits the two-time autocorrelation directly.
For local Hamiltonians with a bounded-degree interaction graph that are generic
in the sense of smoothed analysis~\cite{spielman2004smoothed},
quantum probe tomography has a $\mathrm{poly}(1/\varepsilon)$ guarantee
for a fixed number of parameters.
The guarantee holds with high probability after a small random perturbation of the Hamiltonian,
and it holds up to unavoidable symmetries.

The two methods therefore rest on different assumptions and are complementary.
The iTAM method requires the natural quantum system
to be maximally mixed, or averaged to this state,
but needs no temperature control.
The quantum probe tomography method requires thermalization at known and tunable temperatures,
together with single-qubit channels and Pauli measurements on the probe.
Neither guarantee follows from the other.
The smoothed-analysis result of Ref.~\cite{chen2025probe}
cannot be applied to iTAM by setting $\beta = 0$.
At $\beta=0$, the Gibbs state itself contains no information about $H$,
whereas the time-dependent autocorrelations used by iTAM can still depend on $H$.
For iTAM, local identifiability instead requires the Jacobian $J_C$
in Eq.~\eqref{eq:jacobian_def} to have full column rank.
We discuss quantum probe tomography here for comparison and do not implement it in this work.

The full iTAM fitting procedure and its identifiability conditions
are given in Appendix~\ref{sec:Saprime}.
Additional numerical results are provided in Appendix~\ref{app:extended_results}.
Section~\ref{sec:decoder-accuracy} compares the iTAM decoder
directly with the oracle decoder using the Dicke model.

\subsection{Learning guarantees and recovery performance}
\label{sec:guarantees}

The theoretical guarantees of iTAM and quantum probe tomography
depend on different experimental and identifiability assumptions.
For iTAM, the local stability of parameter estimation is determined by $J_C^{+}$.
We do not claim a global end-to-end sample-complexity theorem for iTAM in this work.

The relation between autocorrelation measurement error $\|\delta\mathbf C\|$
and parameter error $\|\hat\lambda-\lambda\|$ holds locally
when the parameters are identifiable from the probe signals.
In particular, the Jacobian $J_C$ must have full column rank.
The resulting parameter error can then be related
to the Hamiltonian fitting error $\epsilon_{\rm fit}$.
These relations provide a local error bound under the stated assumptions.
They do not constitute a global guarantee.
Moreover, constructing an executable decoder does not by itself guarantee
that the classical parameter-fitting procedure is computationally efficient.

The quantum probe tomography method assumes controlled thermalization at known temperatures.
Under this access model, it has the smoothed-analysis guarantee established
in Ref.~\cite{chen2025probe} for the local Hamiltonian families treated there.
We include quantum probe tomography for comparison and do not test it numerically here.
We also do not claim that this guarantee applies to the Dicke model.

Both methods produce fitted coupling parameters $\hat\lambda$.
These parameters are used to construct the decoder $\Ustar = e^{+iH(\hat\lambda)^{*}t}$.
The stability bounds of Sec.~\ref{sec:stability} depend on the Hamiltonian fitting error
$\epsilon_{\rm fit} = \| H(\hat\lambda)^{*} - H(\lambda)^{*} \|_{\rm op}$.
For the executable HPYK decoder,
the effects of Hamiltonian learning enter the stability bounds only through $\epsilon_{\rm fit}$,
as defined in Eq.~\eqref{eq:eps_fit}.
Probe measurement noise affects the fitted coupling parameters
and therefore contributes to $\epsilon_{\rm fit}$.
It does not appear as a separate error term in the recovery bounds.

Once iTAM, quantum probe tomography, or another reconstruction method provides $\hat\lambda$,
Theorem~\ref{thm:main} gives the bounds on the acceptance probability and conditional fidelity
in Eqs.~\eqref{eq:pacc_stab}--\eqref{eq:quality}.
The corresponding bound on $w_{\rm acc}$ is given in Eq.~\eqref{eq:wacc_stab}.
For a Hamiltonian that depends linearly on the coupling parameters,
$H(\lambda) = \sum_\mu\lambda_\mu H_\mu$,
these results give the bound in terms of the fitted couplings in Eq.~\eqref{eq:ok_fidelity}.

Section~\ref{sec:results} compares the executable iTAM decoder
with the oracle decoder using the Dicke model.
The numerical results distinguish errors caused by Hamiltonian learning from the limits
imposed by the dynamics of the natural quantum system.

\section{Numerical Results}
\label{sec:results}

We test both protocols on the same benchmark.
The main results are summarized in Fig.~\ref{fig:tradeoff},
which places the unamplified trajectories
and the amplified points ($m=1,2$)
in the acceptance probability--conditional fidelity plane.
Section~\ref{sec:numerics-setup}
defines the Dicke model and the selected evolution time.
Sections~\ref{sec:oracle_curve_numerics} and~\ref{sec:input-dependence}
give the oracle performance of the unamplified protocol
as a function of time, coupling, and input state,
and Sec.~\ref{sec:grover_numerics}
gives the corresponding performance of the amplified protocol.
Section~\ref{sec:numerics_compare} compares the two protocols
and delineates their capabilities and limitations.
Section~\ref{sec:decoder-accuracy} replaces the oracle decoder by the decoder
learned with iTAM, for both protocols,
and Sec.~\ref{sec:other_models} extends the comparison to other Hamiltonians
and to finite measurement noise.
The case in which the probe $B$ consists of spins instead of a cavity mode
is treated in Appendix~\ref{sec:allspin}.
The exact identities of Sec.~\ref{sec:oracle_pair} are derived
for unitary dynamics of the natural quantum system,
and all numerical results refer to that setting.
Full parameter sweeps, finite-shot statistics, and results for other models,
including a cavity-coupled XXZ chain,
are provided in Appendix~\ref{sec:numdetails}.

\subsection{The Dicke-model benchmark}
\label{sec:numerics-setup}

The Dicke model is a natural choice for comparison
with earlier scrambling-based recovery proposals.
Cheng et al.~\cite{cheng2020dicke} implemented the HPYK conjugate evolution
by reversing the sign of the Dicke couplings on a second, known copy of the system.
Vikram et al.~\cite{vikram2026bidirectional}
proposed a heralded SWAP between two collective spin ensembles
that is also based on a Dicke model.
Its inverse step is realized by evolving one ensemble together with the cavity backward in time,
which is the same time-reversal principle.
In our benchmark, the couplings are treated as unknown during Hamiltonian learning and determined
from restricted-access probe measurements before compilation of the mirror gate.

The main numerical benchmark throughout this section is the Dicke model of $N$
two-level systems collectively coupled to a single bosonic cavity mode,
truncated to Fock-space dimension $n_{\rm cav}$,
with tunable coupling strength $g$
(Eq.~\eqref{eq:H_spph} of Sec.~\ref{sec:benchmark_models}).
This fixes the system and probe dimensions $d_A = 2^N$ and $d_B = n_{\rm cav}$
introduced in Sec.~\ref{sec:benchmark_models} (see also Appendix~\ref{sec:S1}).
The cavity cutoff $n_{\rm cav}$ sets the probe dimension $d_B$.
The recovery quality depends on $d_B$
through the spectrum of the Choi state of the reduced channel.
For example, at $g = 2$ and $t = 5$ the oracle fidelity falls
from $0.70$ at $n_{\rm cav} = 4$ to $0.57$ at $n_{\rm cav} = 32$,
and it does not decrease monotonically in between.
Every number below is therefore quoted together with the $n_{\rm cav}$ at which it is computed.
We use $n_{\rm cav} = 6$ and $18$ as two representative cases.
The model is a convenient benchmark because it is generic
in the sense that it has no excitation-number conservation.

\subsection{Oracle recovery in the unamplified protocol}
\label{sec:oracle_curve_numerics}

In this subsection, we evaluate the conditional fidelity and run overhead
of state import in the Dicke model when the decoder is exact.
At $g = 2$ and $t = 5$, the GHZ input can be recovered with reasonably high fidelity,
although the recovery is not perfect.
The conditional fidelity is $F^{\rm cond}_{\rm oracle} = 0.675$
for a cavity cutoff $n_{\rm cav} = 6$ and $0.596$ for $n_{\rm cav} = 18$,
which corresponds to quality deficits $\delta_{\rm cond} = 0.325$ and $0.404$
(Appendix~\ref{sec:index}).
The acceptance rate is $p^{\rm acc}_{\rm oracle} = 0.167$ at $n_{\rm cav} = 6$
and $0.155$ at $n_{\rm cav} = 18$.
This implies that about six to seven runs are needed on average to obtain one accepted output.

This limitation arises from the dynamics of the natural quantum system
rather than from the decoder.
In the noiseless fits, the learned couplings agree with the true ones to
$|\hat\lambda-\lambda| < 10^{-13}$
(Sec.~\ref{sec:decoder-accuracy}), far below every other scale in the problem,
so decoder learning makes a negligible contribution to the deficit.

We compare these results with the two limiting cases discussed in Sec.~\ref{sec:wacc}.
For $d_A=4$, trivial dynamics gives $(p^{\rm acc},F^{\rm cond}) = (1,0.25)$,
while ideal scrambling gives $(0.0625,1)$.
At the benchmark parameters ($g=2$, $t=5$, $n_{\rm cav}=6$),
the fidelity is much higher than for trivial dynamics,
but only about one in six runs is accepted.
Compared with ideal scrambling, the acceptance probability is higher,
but the fidelity remains well below one.

\begin{figure}[tbp]
\centering
\includegraphics[width=\columnwidth]{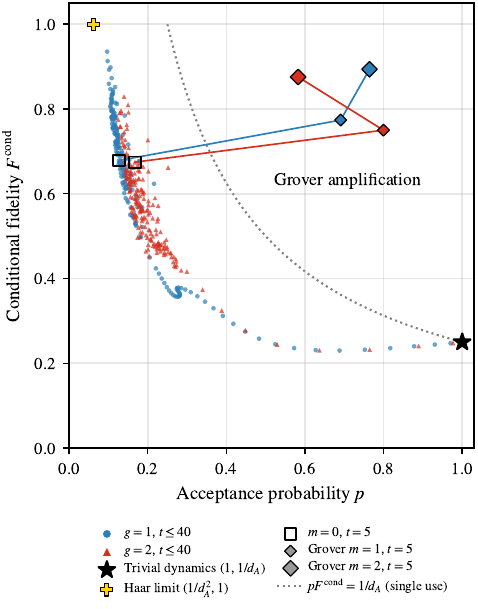}
\caption{
\textbf{Recovery fidelity and acceptance probability before and after amplification.}
Each point shows the acceptance probability $p$ and conditional fidelity $F$
for a given set of protocol parameters.
On average, $1/p$ copies of the natural state are required per accepted output.
\emph{Unamplified protocol}:
Small dots show the $m=0$ trajectories $(p^{\rm acc}(t),F^{\rm cond}(t))$
for evolution times $t \le 40$
at coupling $g = 1$ (blue circles) and $g = 2$ (red triangles),
and open squares mark the selected evolution time $t=5$,
e.g., $(0.167,0.675)$ at $g=2$.
Starting from the reference point for $U=\id$ (black star),
the acceptance probability decreases rapidly.
Both $p$ and $F$ then fluctuate within a limited range,
far from the Haar-random reference point (gold cross).
All unamplified points lie on or below
the dotted curve $p^{\rm acc} F^{\rm cond} = 1/d_A$
(universal bound for unamplified recovery, Lemma~\ref{lem:kinematic}).
\emph{Amplified protocol}:
Smaller and larger filled diamonds show $m=1,2$ Grover iterations at $t=5$
(lines connect $m=0,1,2$).
They move to much higher $p$ ($0.167 \to 0.800 \to 0.583$ at $g = 2$)
and lie above the dotted curve,
because the bound constrains a single use of the interface and not the amplified circuit.
Amplification does not preserve $F$ in general (Eq.~\eqref{eq:grover_filter}).
In this benchmark $F$ rises with $m$ ($0.675 \to 0.750 \to 0.875$ at $g = 2$),
but the figure does not show a general upper bound on the amplified fidelity.
The only ceiling proved for it is the symmetry ceiling (Lemma~\ref{lem:sym_ceiling_grover}).
Results using the exact Hamiltonian for the Dicke model
with $N=2$ two-level systems ($d_A = 2^N = 4$),
cavity cutoff $n_{\rm cav}=6$,
and a  Greenberger--Horne--Zeilinger (GHZ) input state,
from Proposition~\ref{prop:oracle_pair}.
The star and the cross are reference points, not computed data,
which depend on $d_A$ alone (Sec.~\ref{sec:wacc}).
The $m=1,2$ points are those of Sec.~\ref{sec:grover_numerics} and Fig.~\ref{fig:grover_main}.}
\label{fig:tradeoff}
\end{figure}

Figure~\ref{fig:tradeoff} shows
how the acceptance probability and conditional fidelity change with evolution time
for two coupling strengths, $g=1$ and $g=2$
(the latter is the coupling of the amplified benchmark below).
The same acceptance probability--conditional fidelity plane also contains
the amplified results of Sec.~\ref{sec:grover_numerics} at $t=5$,
which are discussed after the unamplified trajectories.
The results do not move monotonically from trivial dynamics toward ideal scrambling.
The acceptance probability decreases rapidly at short times,
after which both quantities fluctuate within a limited range.
The results do not reach the ideal scrambling limit in this finite-dimensional benchmark.
At $t=5$, increasing $g$ from $1$ to $2$ changes $(p^{\rm acc},F^{\rm cond})$
from $(0.127,0.679)$ to $(0.167,0.675)$.
Thus, the stronger coupling gives a higher acceptance probability
at an almost unchanged fidelity at this time.
Grover iteration moves both points to the upper right of the plane,
far beyond the dotted curve.
One and two iterations give $(0.691,0.774)$ and $(0.764,0.894)$ for $g=1$,
and $(0.800,0.750)$ and $(0.583,0.875)$ for $g=2$.
The curve $p^{\rm acc}F^{\rm cond} = 1/d_A$ bounds a single use of the interface
(Lemma~\ref{lem:kinematic}) and does not apply to the amplified circuit.

For $n_{\rm cav} = 6$,
the product $w_{\rm acc} = p^{\rm acc}F^{\rm cond} \simeq 0.11$
at the benchmark parameters is smaller than its trivial-dynamics value $1/d_A = 0.25$,
even though the fidelity is much higher.
Lemma~\ref{lem:kinematic} shows that $w_{\rm acc} \leq 1/d_A$ for all cases,
which explains why the points in Fig.~\ref{fig:tradeoff}
lie on or below the constant-product curve.
Because a larger value of $w_{\rm acc}$ does not necessarily mean better recovery,
we do not use this product to compare protocols (Sec.~\ref{sec:wacc} and Table~\ref{tab:limits}).
The coupling $g=2$ used for the main benchmark is well above the critical value 
$g_c = \sqrt{\omega_0\omega_z}/2 = 0.5$.
We also note that $n_{\rm cav}$ is a numerical cutoff rather than a physical limit of the cavity.
Some quantities, including $c_2\propto n_{\rm cav}-1$ (Eq.~\eqref{eq:c2_dicke}),
depend on this cutoff (Sec.~\ref{sec:discussion}).

Appendix~\ref{sec:numdetails}
checks the short- and long-time formulas of Sec.~\ref{sec:analytic_limits}
against the exact $Q(t) = \tr[\sigma_A(t)^2]$ at the operating coupling.
The short-time law $Q_t = 1 - c_2 t^2$
tracks the exact curve at short times.
The diagonal-ensemble purity $\bar Q = 0.388$
provides a dephasing reference for the fluctuations,
whereas the sampled time-window mean
$\langle Q\rangle_{[0,2\times10^4]} \simeq 0.410$
reported in Appendix~\ref{sec:numdetails} is larger,
consistent with the nonnegative infinite-time variance
in Eq.~\eqref{eq:purity_variance}.
These fluctuations persist throughout the simulated time range ($t \le 2000$)
without the state returning close to $Q = 1$.
Both $c_2$ and $\bar Q$ depend on the coupling.
The level $\bar Q$ rises monotonically with $g$,
from $0.336$ at $g = 0.5$ to $0.413$ at $g = 3$,
which is opposite to a naive expectation that stronger coupling lowers
the purity of the dephased reduced state.
This is not a statement about the actual time-averaged purity.

The Dicke-model benchmark provides a concrete example of the two limitations
discussed in Sec.~\ref{sec:sourcelimits}.
The Dicke Hamiltonian conserves total spin.
Four of the five input states studied later
in Sec.~\ref{sec:input-dependence} (Fig.~\ref{fig:multistate}),
namely $\text{GHZ} = (|\!\uparrow\rangle^{\otimes N}+|\!\downarrow\rangle^{\otimes N})/\sqrt{2}$,
$|\!\uparrow\uparrow\rangle$, $|+\rangle^{\otimes N}$,
and $\text{Cat-X} = (|+\rangle^{\otimes N}-|-\rangle^{\otimes N})/\sqrt{2}$ (with $N=2$),
lie entirely within the triplet sector.
For these states, Eq.~\eqref{eq:sym_ceiling} places no additional restriction on the fidelity.
Their fidelity remains below one at $t=5$ because of the dynamics of the natural quantum system.

The random input, however, has a singlet weight of $q=0.142$,
which gives an upper bound of $0.858$ on the fidelity.
In the numerical calculations up to $t=300$,
its maximum fidelity is $0.50$ for $d_B=6$ and $0.52$ for $d_B=18$.
The corresponding late-time averages are $0.41$ and $0.46$.
These values remain well below the upper bound of $0.858$,
and the fidelity shows little improvement at longer times.
This behavior is consistent with the presence of a structural limitation.

In contrast, the GHZ input has no restriction from symmetry,
and its fidelity improves considerably at longer evolution times.
For $d_B=18$, the conditional fidelity is $F^{\rm cond}_{\rm oracle}=0.596$ at $t=5$.
It increases to $0.89$ at $t\approx20$ and reaches its maximum $0.987$
at $t\approx190$ in the calculations extending to $t=300$
(the maximum is $0.938$ for $d_B=6$).
This improvement is obtained simply by changing the evolution time,
without changing the experimental setup.
Figure~\ref{fig:oracle_curve} compares the time dependence of the two inputs.
Figure~\ref{fig:grover_gt} in Appendix~\ref{sec:numdetails}
shows how the recovery changes with the coupling strength $g$ and the evolution time.

\begin{figure}[tbp]
\centering
\includegraphics[width=\columnwidth]{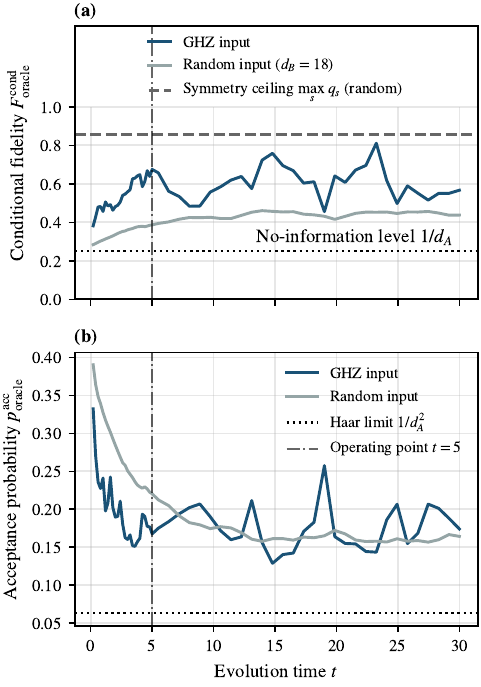}
\caption{
\textbf{Effects of symmetry and incomplete scrambling on quantum state recovery.}
Results using the exact Hamiltonian for the Dicke model with $N = 2$ two-level systems
(system dimension $d_A = 2^N = 4$) at coupling strength $g = 2$
and evolution time $t \le 30$.
Panels~(a) and~(b) show the oracle conditional fidelity $F^{\rm cond}_{\rm oracle}$
and the oracle acceptance probability $p^{\rm acc}_{\rm oracle}$, respectively.
The blue curve corresponds to a Greenberger--Horne--Zeilinger (GHZ) input
with probe dimension $d_B = 6$,
and the gray curve corresponds to a random input with $d_B = 18$.
The GHZ input lies within a single symmetry sector,
so the symmetry bound in Eq.~\eqref{eq:sym_ceiling} allows unit fidelity.
The random input carries weight in both sectors and is capped at
the symmetry ceiling $\max_s q_s \approx 0.86$ by Eq.~\eqref{eq:sym_ceiling}
(dashed gray line in panel~(a)).
The horizontal dotted lines mark the no-information fidelity $1/d_A$ in panel~(a)
and the Haar limit acceptance probability $1/d_A^2$ in panel~(b),
while the vertical dash-dotted line indicates the selected evolution time $t = 5$.
Longer-time statistics up to $t = 300$ are given in the main text.}
\label{fig:oracle_curve}
\end{figure}

\subsection{Input-state dependence of unamplified recovery}
\label{sec:input-dependence}

\begin{figure}[tbp]
\centering
\includegraphics[width=\columnwidth]{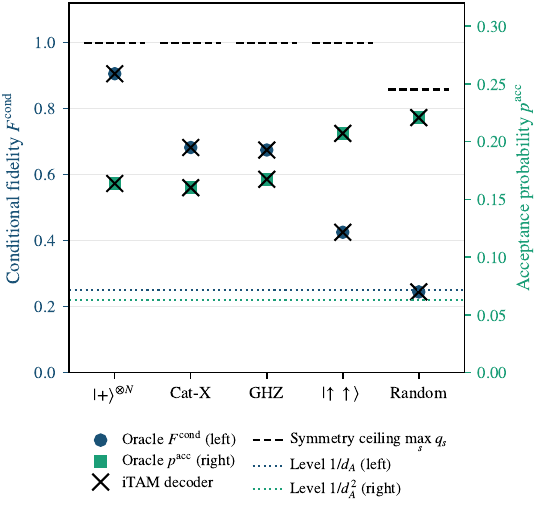}
\caption{
\textbf{Oracle and iTAM recovery for five input states.}
Dicke model with $N = 2$ two-level systems (system dimension $d_A = 2^N = 4$),
cavity Fock-space cutoff $n_{\rm cav} = 6$, coupling strength $g = 2$,
and evolution time $t = 5$.
Along the horizontal axis,
the five input states are ordered by decreasing oracle fidelity, namely
$|+\rangle^{\otimes N}$,
$\text{Cat-X} = (|+\rangle^{\otimes N} - |-\rangle^{\otimes N}) / \sqrt{2}$,
Greenberger--Horne--Zeilinger (GHZ),
$|\!\uparrow\uparrow\rangle$, and
a random state.
Filled circles show the oracle conditional fidelity $F^{\rm cond}_{\rm oracle}$ (left axis),
and filled squares show the oracle acceptance probability $p^{\rm acc}_{\rm oracle}$ (right axis).
Black crosses ($\times$) show the corresponding values obtained with the
infinite-temperature autocorrelation matching (iTAM) decoder
fitted from $\beta = 0$ probe autocorrelations alone (Appendix~\ref{sec:Saprime}).
They agree with the oracle values to within $10^{-13}$ for all five states
and coincide with the oracle markers on the scale of the plot.
The dashed step line indicates the symmetry ceiling $\max_s q_s$ of Eq.~\eqref{eq:sym_ceiling},
which equals $1$ for the four inputs in the symmetric subspace and $0.858$ for the random state.
Horizontal dotted lines mark the no-information fidelity $1/d_A$ (left axis)
and the Haar acceptance probability $1/d_A^2$ (right axis).}
\label{fig:multistate}
\end{figure}

Figure~\ref{fig:multistate} repeats the oracle calculation of the previous subsection
across five structurally different input states
(GHZ, $|\!\uparrow\uparrow\rangle$, $|+\rangle^{\otimes N}$, Cat-X, and a random state),
at the fixed parameters $g=2$, $t=5$.
We show the oracle results because iTAM reproduces them to numerical precision
for every input considered,
with $|F^{\rm cond}_{\rm oracle}-F^{\rm cond}_{\rm iTAM}| < 10^{-13}$
and $|p^{\rm acc}_{\rm oracle}-p^{\rm acc}_{\rm iTAM}| < 10^{-13}$.
The variation across inputs reflects the structural
and dynamical limitations discussed in Sec.~\ref{sec:sourcelimits}.
The four structured inputs lie within a single symmetry sector ($\max_s q_s = 1$)
and differ only in how far each has decoupled from the discarded register by $t = 5$,
a dynamical effect.
The random input straddles both sectors and is capped at $\max_s q_s = 0.858$ for every $t$,
a structural effect (numbers in Sec.~\ref{sec:oracle_curve_numerics}).
The acceptance probability $p^{\rm acc}_{\rm oracle}$ lies in the range $0.16$--$0.22$
for every state shown,
between the Haar value $1/d_A^2$ and the trivial-dynamics value $1$,
and varies roughly in the opposite direction to $F^{\rm cond}_{\rm oracle}$ across the states,
reflecting the same quality--cost trade-off seen as a function of $t$ in Fig.~\ref{fig:tradeoff},
here manifested across a discrete set of input states.

\subsection{Oracle recovery in the amplified protocol}
\label{sec:grover_numerics}

\begin{figure*}[tbp]
\centering
\includegraphics[width=\textwidth]{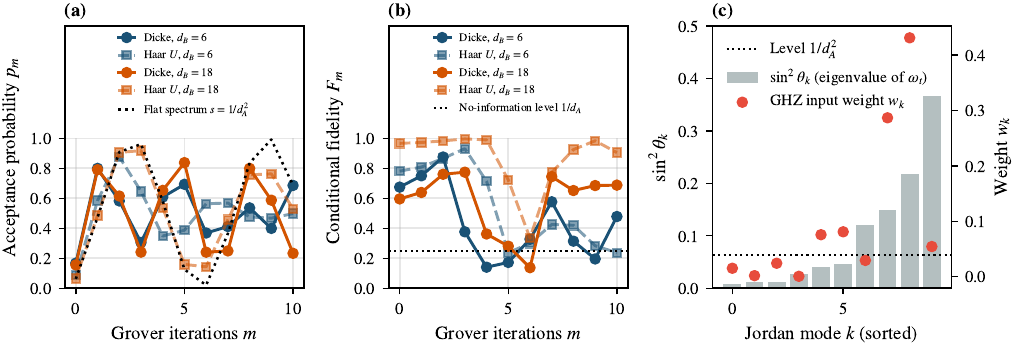}
\caption{
\textbf{Grover amplification for the Dicke model.}
Benchmark results for $N = 2$ two-level systems (system dimension $d_A = 2^N = 4$)
at coupling strength $g = 2$ with a Greenberger--Horne--Zeilinger (GHZ) input state.
After $m$ Grover iterations (Fig.~\ref{fig:grover_polar_overview})
the acceptance probability is $p_m$
and the accepted state has conditional fidelity $F_m$ ($m=0$ is the unamplified protocol).
Each mode $k$ is amplified as $\sin^2[(2m+1)\theta_k]$ with $s_k = \sin^2\theta_k$,
the eigenvalue of the normalized Choi state $\omega_t$.
Panels~(a) and~(b) show the acceptance probability $p_m$
and conditional fidelity $F_m$ at evolution time $t = 5$
versus the number of Grover iterations $m$ for the Dicke model
with probe dimensions $d_B = 6$ and $18$ (solid curves)
and for Haar-random unitaries $U$ of the same dimensions (dashed curves).
The dotted curve in panel~(a) shows the flat-spectrum law
$\sin^2[(2m+1)\arcsin(1/d_A)]$ (corresponding to $s = 1/d_A^2$),
and the horizontal dotted line in panel~(b) marks the no-information fidelity $1/d_A$.
Panel~(c) shows the Choi eigenvalues $s_k=\sin^2\theta_k$ for modes with nonzero input weight
(gray bars, left axis, where $\theta_k$ denotes the Jordan angle of sorted mode $k$)
and the input weights $w_k$ of the GHZ state (red dots, right axis)
for the Dicke model at $d_B = 6$ and $t = 5$, with the dotted line marking $1/d_A^2$.
Unequal eigenvalues $s_k$ give different Grover rotation angles,
so the acceptance probabilities of different modes
reach their maxima at different iteration numbers $m$.
This explains the irregular oscillations in panels~(a) and~(b).
The corresponding acceptance probabilities and conditional fidelities at $t=5$
are compared in Fig.~\ref{fig:tradeoff}.}
\label{fig:grover_main}
\end{figure*}

Figure~\ref{fig:grover_main} shows the amplified pair
for the benchmark of Sec.~\ref{sec:numerics-setup} ($N=2$, $g=2$, $t=5$, GHZ input).
With $d_B = 6$,
the unamplified pair is $(p^{\rm acc},F^{\rm cond})=(0.167,0.675)$,
one iteration gives $(0.800,0.750)$,
and two give $(0.583,0.875)$ (Table~\ref{tab:grover_cost}).
Both entries of the pair move in the favorable direction, which a pure rescaling could not do,
and the accepted overlap $p_mF_m$ rises from $0.113$ to $0.600$,
far above the single-use cap $1/d_A=0.25$ of Lemma~\ref{lem:kinematic},
which constrains one application of the interface and not the amplified circuit.
The reason that plain Grover iteration cannot go beyond $m \simeq 2$
is shown in Fig.~\ref{fig:grover_main}(c).
The populated Jordan spectrum has ten angles with $\sin^2\theta_k$ between $0.008$ and $0.37$
($\mathrm{CV}_w=0.50$ for the GHZ input).
Therefore, the iterations dephase after two steps and $p_m,F_m$ oscillate irregularly,
in contrast to the clean oscillation of Haar-random $U$ of the same size.
Similar results are obtained for $d_B = 18$.
The initial pair $(p_m,F_m)=(0.155,0.596)$ improves to $(0.791,0.639)$ after one iteration.
After two iterations, the acceptance probability decreases to $0.615$,
while the fidelity increases further to $0.760$.

We first examine how the amplification performs
for different coupling strengths and evolution times.
We use a $6 \times 8$ grid in $(g,t)$ for $d_B = 6$ and an $8 \times 9$ grid for $d_B = 18$
(Fig.~\ref{fig:grover_gt} of Appendix~\ref{sec:numdetails}).
The iteration number $m^*$ that maximizes $p_m F_m$
is either $1$ or $2$ at all but one of the $120$ grid points.
The amplified acceptance probability ranges
from $0.61$ to $0.89$ for $d_B = 6$ and from $0.67$ to $0.96$ for $d_B=18$.
The median increase relative to the unamplified probability $p_0$
is a factor of $4.5$ and $5$, respectively.
At every grid point, the amplified fidelity is at least as high as the unamplified fidelity.
The ideal polar filter gives even higher fidelity,
with median improvements of $0.20$ and $0.16$ over $F_0$.

We next examine how amplification performs as the system size increases
(Fig.~\ref{fig:grover_N} of Appendix~\ref{sec:numdetails}).
For Haar-random $U$ with $d_B = 3 d_A$,
the sample-averaged optimal iteration numbers are approximately
$5.8$, $12$, and $24$ for $N = 3$, $4$, and $5$, respectively,
where each average is taken over $30$ independent Haar-random unitaries.
The optimum is an integer for each sample.
It is the same in all $30$ samples for $N = 4$ and $5$,
whereas for $N = 3$ it is $5$ in $7$ samples and $6$ in $23$ samples.
These values follow the expected scaling $m^* \simeq \pi d_A/4$.
The amplified acceptance probability reaches approximately $0.93$--$0.94$,
with a fidelity of approximately $0.97$--$0.98$.
Without amplification,
the corresponding acceptance probabilities are only $0.017$, $0.004$, and $0.001$.
The Dicke model behaves differently because its permutation symmetry restricts the dynamics.
The Choi spectrum remains broad, with its
input-weighted coefficient of variation $\mathrm{CV}_w$ (Sec.~\ref{sec:grover_effect})
for the GHZ input at $d_B = 1.5 d_A$ increasing from $0.5$ at $N=2$ to $1.3$ at $N = 5$.
Amplification can raise the acceptance probability to $0.5$--$0.8$ with $m^* \le 8$.

The same exact formulas can also be used to evaluate
quantum singular-value filters~\cite{gilyen2019quantum}.
For unknown input states, we evaluate the entanglement fidelity of the import channel
(Fig.~\ref{fig:grover_filters} of Appendix~\ref{sec:numdetails}).
When the input can be any state in $\mathbb C^{d_A}$,
the unamplified Dicke channel has $F_{\rm ent} = 0.28$ at an acceptance probability of $p = 0.22$.
The ideal spectral filter reaches $F_{\rm ent} = 0.71$ at $p = 0.10$
and $F_{\rm ent} = 0.49$ at $p = 0.90$.
For inputs restricted to the symmetric (triplet) sector,
the ideal filter reaches $F_{\rm ent} = 1.0$ at $p = 0.10$ and $F_{\rm ent} = 0.76$ at $p = 0.90$,
compared with $0.43$ without amplification.
A Grover sequence with optimized phases of $m$ rounds,
requiring $2m+1$ mirror calls, approaches these ideal results.
For symmetric inputs and a requested acceptance probability $p \ge 0.1$,
the entanglement fidelity at $p = 0.1$ increases to $0.59$, $0.69$, $0.81$, and $0.86$
for $m = 1, 2, 3, 4$, respectively.
In comparison, plain Grover iteration with the same number of mirror calls
gives fidelities of $0.54$, $0.67$, and $0.16$ for $m=1,2,3$, respectively,
at acceptance probabilities that are not independently controlled.
However, finding the optimal filters requires knowledge of the spectrum of $K$.
Since this spectrum can be computed classically only for small $d_A$,
these optimal filters serve as theoretical benchmarks rather than practical protocols.

We also check the theoretical results of Sec.~\ref{sec:grover_effect} numerically.
The universal bound in Eq.~\eqref{eq:grover_universal} is not tight for the cases studied here.
The maximum input-averaged acceptance probability obtained numerically is between $0.7$ and $0.9$.
For the Dicke benchmark, the acceptance probability achievable by fidelity-preserving rescaling
is bounded by $p_0/\sin^2\theta_{\max} = 0.46$.
This is much lower than the probability achieved by Grover iteration,
making plain Grover amplification more useful for this benchmark.
Finally, we maximize the fidelity over all spectral filters for $50$ random inputs
at each of $N=2$ and $3$.
The resulting fidelities approach the symmetry bound from below but never exceed it.
The largest difference between the fidelity and the bound is $-5\times10^{-4}$.

\subsection{Numerical comparison of unamplified and amplified recovery}
\label{sec:numerics_compare}

Table~\ref{tab:grover_cost} lists, for the benchmark parameters,
the pair $(p_m,F_m)$ and the cost per accepted output of the unamplified protocol ($m=0$)
and of the amplified protocol.
Figure~\ref{fig:tradeoff} shows the same comparison
in the acceptance probability--conditional fidelity plane,
with the unamplified trajectories in $t$ and the amplified points.
In the unamplified protocol, a state of fidelity $0.675$ is delivered
after about six copies of the natural state and about six mirror runs on average.
One round of amplification lowers
the cost to about $1.25$ copies and $3.75$ mirror calls per output,
and a second round, which raises the fidelity further at a lower acceptance probability
(Sec.~\ref{sec:grover_numerics}), costs $1.72$ copies and $8.58$ calls.
The larger probe, $d_B = 18$, exhibits the same qualitative behavior.
The Haar rows show the regime in which amplification is most effective.
There the acceptance probability rises from $0.0652$ to $0.918$,
the copies fall from $15.3$ to $1.09$, and the mirror calls fall from $15.3$ to $7.63$.
The ideal polar rows show the Petz-recovery fidelity with unit acceptance.
They do not include the cost of implementing the spectral filter.

To estimate the cost of approximating the ideal polar filter via QSVT,
we also test a finite-degree polar filter by replacing
the unit acceptance amplitude on the populated singular-value interval
with a bounded odd polynomial ${\mathsf Q}_L(x)$ of degree $L$ in
$x = \sin\theta$~\cite{gilyen2019quantum,yoder2014fixed}.
The polynomial approximates one on the interval $[x_{\rm th},1]$
while satisfying $|{\mathsf Q}_L(x)| \leq 1$ on $[-1,1]$.
We expand ${\mathsf Q}_L(x)$ in odd Chebyshev polynomials of the first kind,
\begin{equation}
{\mathsf Q}_L(x) = \sum_{j=0}^{(L-1)/2} c_{2j+1} T_{2j+1}(x),
\label{eq:qsvt_poly}
\end{equation}
and determine the coefficients by linear programming
to minimize the maximum approximation error on $[x_{\rm th},1]$.
We choose the threshold $x_{\rm th} = 0.99 x_{\min}$,
where $x_{\min} = \sin\theta_{\min}$ is $0.087$ for $d_B = 6$ and $0.114$ for $d_B = 18$.
At degree $L = 41$, the acceptance probabilities are $0.989$ and $0.990$.
The corresponding fidelities are $0.875$ and $0.806$.
The results at degrees $81$ and $161$ agree with the ideal polar fidelities to three digits.

Table~\ref{tab:grover_cost} compares these results with Grover amplification.
For $d_B = 6$, two Grover iterations reach a similar fidelity
with $8.58$ mirror calls per accepted output,
compared with about $41.5$ for the degree-$41$ filter.
The polar filter reduces the mean number of natural-state copies from $1.72$ to about $1.01$.
For $d_B = 18$, the polar filter gives $F = 0.806$ with about $1.01$ copies,
while three Grover iterations give $F = 0.774$ with about $4.15$ copies.
The best choice depends on the relative cost of natural-state copies and processor operations.
In particular, the Petz fidelity is not a general upper bound on conditional fidelity.

\begin{table}[tbp]
\centering
\caption{
\textbf{Recovery performance and cost for different amplification methods.}
Dicke results are evaluated with the oracle decoder at the benchmark parameters
($N = 2$ two-level systems, $d_A = 4$, $g = 2$, $t = 5$, and a GHZ input state),
while the Haar results average over five random unitary instances with $d_A=4$ and $d_B=18$.
In the protocol column, $m = 0, 1, 2, 3$ indicates the number of Grover iterations.
For an acceptance probability $p$,
the mean number of natural-state copies per accepted output is $1/p$.
The mean number of mirror calls per accepted output is $(2m+1)/p$ for Grover amplification,
and the estimated cost of a degree-$L$ QSVT implementation of the polar filter is $L/p$.
The QSVT polar rows use $L = 41$ and threshold $x_{\rm th} = 0.99 x_{\min}$,
where $x_{\min} = \sin\theta_{\min}$ is
the smallest singular value among modes with nonzero input weight.
The ideal polar filter sets every nonzero singular
value to one and gives the Petz recovery output.
The QSVT polar filter approximates this transformation with a degree-$L$ polynomial
(Eq.~\eqref{eq:qsvt_poly}).
We evaluate the polynomial directly on the singular values of the acceptance map.
The corresponding QSVT phase sequence is not explicitly constructed.}
\label{tab:grover_cost}
\footnotesize\setlength{\tabcolsep}{2.5pt}
\begin{tabular}{llcccc}
\toprule
System & Protocol & $p_m$ & $F_m$ & Copies & Calls \\
\midrule
Dicke, $d_B=6$  & $m=0$             & 0.167 & 0.675  & 5.97 & 5.97 \\
                & $m=1$             & 0.800 & 0.750  & 1.25 & 3.75 \\
                & $m=2$             & 0.583 & 0.875  & 1.72 & 8.58 \\
                & $m=3$             & 0.305 & 0.376  & 3.28 & 22.9 \\
                & QSVT polar $L=41$ & 0.989 & 0.875  & 1.01 & 41.5 \\
                & Ideal polar       & 1     & 0.874  & 1    & ---  \\
\addlinespace[3pt]
Dicke, $d_B=18$ & $m=0$             & 0.155 & 0.596  & 6.43 & 6.43 \\
                & $m=1$             & 0.791 & 0.639  & 1.26 & 3.79 \\
                & $m=2$             & 0.615 & 0.760  & 1.63 & 8.13 \\
                & $m=3$             & 0.241 & 0.774  & 4.15 & 29.1 \\
                & QSVT polar $L=41$ & 0.990 & 0.806  & 1.01 & 41.4 \\
                & Ideal polar       & 1     & 0.805  & 1    & ---  \\
\addlinespace[3pt]
Haar $U$        & $m=0$             & 0.0652& 0.967  & 15.3 & 15.3 \\
                & $m=3$             & 0.918 & 0.996  & 1.09 & 7.63 \\
\bottomrule
\end{tabular}
\end{table}

Several fundamental properties remain unchanged.
The structural limit remains,
because the maximization of $F$ over all spectral filters for $50$ random inputs
approaches the symmetry ceiling from below and never crosses it (Sec.~\ref{sec:grover_numerics}).
The learning requirement also remains of the same order (Sec.~\ref{sec:stability}),
and Sec.~\ref{sec:decoder-accuracy}
shows that the observed deviations lie well below the bound.
The unamplified protocol therefore establishes whether coherent state import is achievable
and determines its baseline fidelity and sample cost.
The amplified protocol changes the cost in copies from $O(d_A^2)$ to $O(1)$,
at the price of $O(d_A)$ mirror calls and a coherently stored probe,
and it improves the quality only as far as the dynamical shortfall allows.

\subsection{Accuracy of iTAM for both protocols}
\label{sec:decoder-accuracy}

For noiseless Dicke-model data,
iTAM recovers the coupling $g$ to the precision of the least-squares solver,
with $|\hat g-g|<10^{-13}$ over the tested range.
Comparing iTAM with the oracle across ten coupling strengths $g \in [0.3, 5]$
($N = 2$, $n_{\rm cav} = 6$, $t = 5$, GHZ input, noiseless fit),
the differences in $p^{\rm acc}$ and $F^{\rm cond}$,
as well as the errors in every fitted parameter $\lambda_\mu$,
remain below $10^{-13}$ throughout.
Under finite measurement noise,
the coupling error grows approximately linearly with the noise level,
reaching about $4\sigma_{\rm noise}$ on average (Table~\ref{tab:aprime_noise});
finite-shot degradation is quantified in Appendix~\ref{sec:app_finite-shot}.

\begin{figure*}[tbp]
\centering
\includegraphics[width=\textwidth]{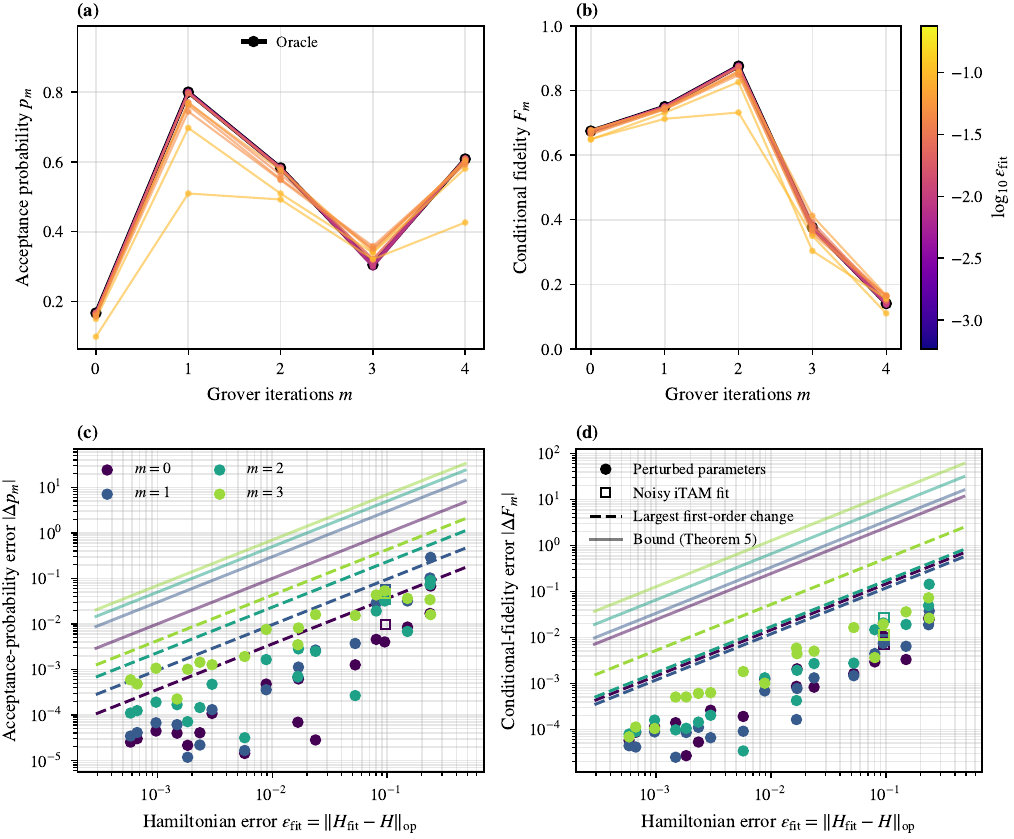}
\caption{
\textbf{Effects of decoder errors on amplification.}
Benchmark results for the Dicke model with $N = 2$ two-level systems
(system dimension $d_A = 4$), probe dimension $d_B = 6$, coupling strength $g = 2$,
and a Greenberger--Horne--Zeilinger (GHZ) input state at evolution time $t = 5$.
Panels~(a) and~(b) show the acceptance probability $p_m$ and conditional fidelity $F_m$,
respectively, versus the number of Grover iterations $m$.
Black lines represent the oracle decoder,
while colored lines represent imperfect decoders,
color-coded by the base-10 logarithm of the Hamiltonian error
$\epsilon_{\rm fit} = \|H_{\rm fit}-H\|_{\rm op}$.
Panels~(c) and~(d) display the absolute deviations
$|\Delta p_m| = |p_m-p_m^{\rm oracle}|$ and
$|\Delta F_m| = |F_m-F_m^{\rm oracle}|$ as functions of $\epsilon_{\rm fit}$
on logarithmic scales.
Colors in these lower panels distinguish the iteration number $m \in \{0,1,2,3\}$.
Circles represent decoders constructed from perturbed Hamiltonian parameters.
The parameters $(\omega_0,\omega_z,g)$ are shifted by relative amounts
$s\,\mathbf{v}$, where $\mathbf{v}$ is a random unit vector in parameter space.
The Hamiltonian error $\epsilon_{\rm fit}$ is computed from the perturbed Hamiltonian.
Squares represent decoders constructed by fitting the Hamiltonian parameters
to noisy probe autocorrelation data using iTAM.
Dashed lines show the largest first-order changes
in $p_m$ and $F_m$ per unit Hamiltonian error (Eq.~\eqref{eq:exact_slope}),
and solid lines represent the theoretical upper bounds
from Theorem~\ref{thm:grover_stability}.}
\label{fig:grover_decoder}
\end{figure*}

Because the learned decoder enters the unamplified protocol once
and the amplified protocol $2m+1$ times,
we also examine the amplified pair and its error budget.
Figure~\ref{fig:grover_decoder} compares the acceptance probability
and conditional fidelity for decoders constructed
from deliberately perturbed Hamiltonian parameters
with those for decoders constructed from iTAM fits to noisy data.
The relative perturbation size in $(\omega_0,\omega_z,g)$
ranges from $s = 10^{-4}$ to $3 \times 10^{-2}$.
For each $s$, the three parameters are shifted
along a random unit direction in the three-dimensional parameter space,
so the relative shifts differ in size and sign among the parameters.
The Hamiltonian error $\epsilon_{\rm fit}$ is computed from the resulting Hamiltonian.
Three random directions are used for each $s$.
The deviations are linear in $\epsilon_{\rm fit}$, grow roughly linearly with $2m+1$,
and lie one to two orders of magnitude below the bound of Theorem~\ref{thm:grover_stability}.
The exact first-order worst-case slopes of $p_m$ ($m=0,\dots,3$)
are $0.36, 0.96, 2.3, 4.3$ per unit
of $\epsilon_{\rm fit}$ against the bound constants $10, 30, 50, 70$.
Random coherent gate errors of operator norm $\epsilon = 0.1$ on every mirror call
leave the fidelity unchanged ($F_2 = 0.875 \to 0.875$) and lower $p_2$ from $0.583$ to $0.574$.
Errors on the stored probe act mainly on the acceptance probability,
which falls from $0.80$ to $0.56$ after one iteration for a depolarizing probability $q=0.3$
per iteration while $F_1$ moves by $0.002$ and $F_2$ moves by $0.03$
(see Fig.~\ref{fig:grover_noise} for parameter sweeps up to $\epsilon = 0.03$ and $q = 0.1$).
Such errors are largely \emph{detected}:
the $\Phi$-projection converts them into a lower acceptance probability
rather than into a lower fidelity.
The mirror gate error and the probe lifetime are the two quantities that
set the usable $m$, and both enter through the $2m+1$ mirror calls
and the storage time $(2m+1)|t|$.

\subsection{Other Hamiltonians and robustness}
\label{sec:other_models}

The comparison of the two protocols is not specific to the Dicke model.
For the generalized Jaynes--Cummings model in Eq.~\eqref{eq:H_JC} ($N = 1$, $d_B = 12$)
and the disordered cavity-XXZ chain in Eq.~\eqref{eq:H_XXZ_dis} ($N = 3$, $d_B = 24$)
of Sec.~\ref{sec:benchmark_models}, both with a random input,
$g = 2$, and $t = 5$ (Fig.~\ref{fig:grover_gen} of Appendix~\ref{sec:app_amp_figs}),
amplification raises the acceptance probability from $0.26$ to $0.98$
for the generalized Jaynes--Cummings model after one iteration,
and from $0.03$ to $0.78$ for the disordered chain after $m=4$ iterations,
compared with $0.25 \to 0.76$ for the Dicke model after one iteration.
The quality is model dependent.
For the generalized Jaynes--Cummings model it is already high and rises
($F^{\rm cond} = 0.987 \to 0.998$),
while for the disordered chain it rises from $0.66$ to $0.81$ at $m=4$ and $0.87$ at $m=5$,
so amplification raises both the acceptance probability and the fidelity.
For the uniform chain, whose two discrete symmetries leave four symmetry sectors,
the fidelity stays at about $0.14$ for every $m$,
below its symmetry ceiling of $0.38$, and amplification cannot improve it.
The spin-chain analyses of this paper use the transverse coupling,
which has no continuous symmetry.

Additional robustness and generality benchmarks are provided in the appendices:
finite-shot scaling ($10^4$ to $10^8$ shots) in Appendix~\ref{sec:app_finite-shot},
all-spin chains in Appendix~\ref{sec:allspin},
and noiseless iTAM fits across the generalized Jaynes--Cummings and cavity-XXZ models
($|\Delta F| < 10^{-13}$) together with system-size scaling
in Appendices~\ref{app:extended_results} and~\ref{sec:app_sysize}.
Across all tested regimes,
learning errors remain subdominant to the intrinsic dynamical limits.

\section{Experimental Implementation and Time Scales}
\label{sec:experimental-feasibility}

The QNI protocol may be implemented
with either an unencoded near-term quantum processor
or a fault-tolerant processor.
Because a natural quantum system cannot be error-encoded,
the system $A$ and the part of the probe $B$ that interacts with it ($U$)
remain native (unencoded) physical degrees of freedom in both architectures.
In an unencoded implementation,
all processor-side operations are likewise carried out on physical qubits
and are limited by their coherence times,
whereas a fault-tolerant implementation encodes the processor-side registers
into logical qubits so that subsequent storage, decoding, and amplification
are no longer limited by physical qubit decoherence.
Section~\ref{sec:experimental-timescales} summarizes the relevant time scales,
the experimental workflow, and the decoherence budget.
Sections~\ref{sec:experimental-stage1} and~\ref{sec:experimental-stage2}
derive the operating windows for Hamiltonian learning (Stage~1)
and coherent import (Stage~2), respectively.
Sections~\ref{sec:experimental-nisq} and~\ref{sec:experimental-ftqc}
analyze unencoded noisy intermediate-scale quantum (NISQ)
and fault-tolerant implementations,
and Sec.~\ref{sec:platform_assessment} evaluates these time scales
for three experimental platforms.

\subsection{Time scales and decoherence budget}
\label{sec:experimental-timescales}

The Hamiltonian learning stage and the coherent import stage
use separate experimental runs (Sec.~\ref{sec:interface}).
We therefore distinguish the longest evolution time $t_{\rm learning}$ used in the iTAM fit
from the natural interaction time $t_{\rm scramble}$ used for HPYK.
Table~\ref{tab:time_scales} lists all time scales of this section,
with the stage in which each appears, what determines it, and the condition it must satisfy.

\begin{table*}[tbp]
\centering
\caption{
\textbf{Time scales of the experimental implementation.}
The table lists the relevant time scales, their definitions,
and the conditions required for Hamiltonian learning and state import.
The learning and import stages use separate experimental runs.
In both stages, $A$ and $B$ evolve coherently during their interaction,
and $A$ is discarded afterward.
In Stage~2,
the collected probe and $B'$ must remain coherent until the $\Phi$-projection.
The tolerances $\delta$, $\delta_p$, and $\delta_F$ are chosen by the experimenter.
The factor $2m+1$ is the number of mirror calls in Grover amplification.
The case $m=0$ gives the unamplified protocol.}
\label{tab:time_scales}
\setlength{\tabcolsep}{6pt}
\begin{tabular}{@{}>{\raggedright\arraybackslash}p{0.14\textwidth}@{\hspace{1.2em}}>{\raggedright\arraybackslash}p{0.47\textwidth}@{\hspace{2.4em}}>{\raggedright\arraybackslash}p{0.25\textwidth}@{}}
\toprule
Time scale &
Meaning and how it is determined &
Condition \\
\midrule
\multicolumn{3}{@{}>{\raggedright\arraybackslash}p{\dimexpr0.86\textwidth+3.6em\relax}@{}}{
Stage 1: Hamiltonian learning (iTAM, Sec.~\ref{sec:experimental-stage1}).
The longest evolution time used for fitting is $t_{\rm learning}$.} \\
\addlinespace[2pt]
$t_{\rm learning}^{\rm min}$ &
Shortest evolution time needed to learn a Hamiltonian accurate enough for Stage~2.
The expected error $\hat\epsilon_{\rm fit}$ is calculated
from the measured noise $\delta C$ and the sensitivity of the signal to the couplings.
This estimate assumes that the Hamiltonian model is correct.
Before the experiment, the required time and number of shots
are estimated by simulation using nominal couplings. &
$\begin{aligned}[t]
&   \hat\epsilon_{\rm fit}(t_{\rm learning}^{\rm min}) \le \\[1pt]
&\, \dfrac{\min\{\delta_p,\,\delta_F\sqrt{p_{\max}}\}}{2(2m+1)\,|t_{\rm scramble}|}
\end{aligned}$
\par\vspace{2pt}
(Eqs.~\eqref{eq:experimental_itam_window}, \eqref{eq:experimental_learning_budget}) \\
\addlinespace[4pt]
$t_{\rm learning}^{\rm max}$ &
Longest evolution time for which the data are still useful for learning the couplings.
The signal limit $t_{\rm signal}$ is reached when the envelope of $|C_O(t)|$
falls to a few times the noise level $\delta C$.
If relaxation or loss is not included in the model,
we also use the approximate limit $\delta C\,T_x^{\min}$
to keep the resulting bias small. &
$\begin{aligned}[t]
&   t_{\rm learning} \lesssim \\
&\, \min\{t_{\rm signal},\,\delta C\,T_x^{\min}\}
\end{aligned}$
\par\vspace{2pt} (Eq.~\eqref{eq:experimental_itam_window}) \\
\addlinespace[4pt]
\midrule
\multicolumn{3}{@{}>{\raggedright\arraybackslash}p{\dimexpr0.86\textwidth+3.6em\relax}@{}}{
Stage 2: Coherent import (HPYK, Sec.~\ref{sec:experimental-stage2}).
The natural interaction between $A$ and $B$ lasts for $t_{\rm scramble}$.} \\
\addlinespace[2pt]
$t_{\rm scramble}^{\rm min}$ &
Shortest interaction time needed to reach the target
acceptance probability $p_m$ and conditional fidelity $F_m$.
Both are predicted from the learned Hamiltonian $H(\hat\lambda)$
by simulating $A$ and $B$.
Since the input state is unknown,
$F_m$ cannot be measured directly on the natural system.
For maximally mixed $A$,
the predicted $p_m$ can be checked
against the measured acceptance rate of the $\Phi$-projection.
The predicted $F_m$ can be tested on a controllable system with known inputs. &
$(p_m,F_m) \ge$ target \\
\addlinespace[4pt]
$T_x^{\min}$ &
Shortest decoherence time of the probe during its interaction with the natural system.
It is the smallest of $T_1$, $T_2$, and $1/\kappa$,
measured with the coupling to the natural system switched off.
This time is also used in Stage~1.
&
$t_{\rm scramble} \le \delta \, T_x^{\min}$
\par\vspace{2pt} (Eq.~\eqref{eq:experimental_scrambling_window}) \\
\addlinespace[4pt]
$t_{\rm mismatch} = 1/\epsilon_{\rm fit}$ &
Time over which errors in the learned Hamiltonian accumulate to order one.
This is not a decoherence time.
The error is estimated from the fit covariance
and the measured drift of $\hat\lambda$ between learning runs.
Errors from terms missing in the model must be estimated
separately by simulating plausible perturbations. &
$\begin{aligned}[t]
&   t_{\rm scramble} \le \\[1pt]
&\, \dfrac{\min\{\delta_p,\,\delta_F\sqrt{p_{\max}}\}}{2(2m+1)} \, t_{\rm mismatch}
\end{aligned}$
\par\vspace{2pt}
(Eqs.~\eqref{eq:experimental_learning_budget}, \eqref{eq:experimental_full_window}) \\
\addlinespace[4pt]
\midrule
\multicolumn{3}{@{}>{\raggedright\arraybackslash}p{\dimexpr0.86\textwidth+3.6em\relax}@{}}{
Unencoded registers (NISQ implementation, Sec.~\ref{sec:experimental-nisq}).
The physical qubits holding $B'$ and the collected probe $D$
must remain coherent until the $\Phi$-projection.
The transfer time is $t_{\rm transfer}$,
and $t_{\rm circuit}(m)$ is the gate time.
The fault-tolerant case is discussed in Sec.~\ref{sec:experimental-ftqc}.} \\
\addlinespace[2pt]
$T_x^{B'}$ &
Coherence time of the physical qubit holding $B'$.
It must remain coherent from the preparation of the pair $BB'$ until the $\Phi$-projection.
Its $T_2$ is measured using Ramsey or echo experiments,
independently of the natural interaction. &
$\begin{aligned}[t]
&  t_{\rm scramble} + t_{\rm transfer} \\
&+ t_{\rm circuit}(m) \le \delta\,T_x^{B'}
\end{aligned}$
\par\vspace{2pt} (Eq.~\eqref{eq:experimental_nisq_budget_Bp}) \\
\addlinespace[4pt]
$T_x^{D}$ &
Coherence time of the physical qubit holding the collected probe $D$.
It must remain coherent during transfer and decoding.
Its $T_2$ is measured independently of the natural interaction. &
$\begin{aligned}[t]
&  t_{\rm transfer} \\
&+ t_{\rm circuit}(m) \le \delta\,T_x^{D}
\end{aligned}$
\par\vspace{2pt} (Eq.~\eqref{eq:experimental_nisq_budget_D}) \\
\addlinespace[4pt]
\bottomrule
\end{tabular}
\end{table*}

The time scales are obtained in three different ways.
Decoherence times, the noise level $\delta C$, the time $t_{\rm signal}$,
the stability of the fit, and the transfer and gate durations of the device are measured directly.
The error $\epsilon_{\rm fit}$ of the learned Hamiltonian, in contrast,
cannot be observed on the natural system, because the true Hamiltonian is not available.
Its estimate $\hat\epsilon_{\rm fit}$,
and hence $t_{\rm learning}^{\rm min}$ and $t_{\rm mismatch}$,
is computed from the data under the assumption that the model family is correct.
The conditional fidelity $F_m$ is further out of reach.
The purpose of the protocol is to import an unknown state,
so $F_m$ cannot be measured on the natural system.
The time $t_{\rm scramble}^{\rm min}$ can therefore only be estimated
by simulating the learned model, and it serves as an empirical guide that is checked indirectly,
through $p_m$ for maximally mixed $A$ and,
where possible, on a controllable test system with known inputs.

Before the experiment, the number of shots, the run time,
and the scale of $t_{\rm learning}$ and $t_{\rm scramble}$ must be estimated
by numerical simulation of the model with nominal couplings.
In practice we proceed in four steps:
simulate the nominal model to plan the run,
learn $H(\hat\lambda)$ and monitor $\hat\epsilon_{\rm fit}$ as data are taken,
compute $t_{\rm scramble}^{\rm min}$ and $p_{\max}$ from $H(\hat\lambda)$,
and choose $t_{\rm scramble}$ and $m$
inside the window of Eq.~\eqref{eq:experimental_full_window}.

We use one rule for all decoherence processes.
If a process has a decoherence time $T_x$
(a relaxation time $T_1$, a dephasing time $T_2$, or a photon lifetime $1/\kappa$,
each measured independently of the natural interaction),
then a run of duration $t\ll T_x$ loses a fraction of about $t/T_x$ of the signal or fidelity,
since $1-e^{-t/T_x}\simeq t/T_x$.
A run of duration $t$ therefore stays within a tolerance $\delta$ when $t \le \delta\,T_x$.
The longest admissible duration is thus $\delta\,T_x$,
the time at which the decoherence effect becomes comparable with the tolerance,
with $T_x$ approximated by the measured $T_1$, $T_2$, or $1/\kappa$
(this linear approximation serves as a practical estimate, whose effect on $p_m$ and $F_m$
should be checked by noisy simulation).
When several processes act, the shortest of the measured times,
denoted $T_x^{\min} = \min\{T_1,T_2,1/\kappa\}$ of the probe
(measured with the coupling to the natural system switched off or detuned), sets the limit.
The measured values of $T_1$, $T_2$, and $\kappa$
for the platforms considered are given in Sec.~\ref{sec:platform_assessment}.

\subsection{Stage 1: Hamiltonian learning (iTAM)}
\label{sec:experimental-stage1}

The time traces must extend far enough to resolve the unknown couplings
while the measured signal is still distinguishable from noise.
The statistical uncertainty $\delta C$
of the measured autocorrelation is itself observable.
If each shot returns an outcome $\pm 1$
(e.g., the eigenvalue of a Pauli observable),
the single-shot standard deviation is at most $1$,
so that the statistical uncertainty of the average over $n_{\rm shots}$ shots is
$\delta C \le 1/\sqrt{n_{\rm shots}}$.
For bosonic cavity probes,
Stage~1 instead prepares eigenstates of the chosen probe observable,
such as Fock states for photon-number readout,
a capability demonstrated up to large photon numbers
in superconducting microwave cavities~\cite{deng2024quantum}.

The lower limit $t_{\rm learning}^{\rm min}$ is the shortest fitting time
for which the learned Hamiltonian is accurate enough for the later coherent import stage.
To determine it, we compute how the statistical uncertainty $\delta C$
of the measured autocorrelations propagates to the fitted couplings $\hat\lambda$
when only data up to a trial time $t_{\rm learning}$ are used.
For independent data points with equal uncertainty $\delta C$,
the covariance of the couplings is $(\delta C)^2\,(J_C^{\mathsf{T}}J_C)^{-1}$,
where $J_C = \partial\mathbf C / \partial\lambda$
is the sensitivity of the measured signals to the couplings,
built from the data points $t_k \le t_{\rm learning}$
and evaluated at a first estimate $\hat\lambda$ of the couplings
(obtained by fitting the data taken so far, or, when planning the experiment,
from nominal values or a numerical model of the device).
From this covariance,
we estimate the error $\hat\epsilon_{\rm fit}(t_{\rm learning})$ of the learned generator
and require it to fall below the threshold at which
the deviations of $p_m$ and $F_m$ from the exact decoder stay within their tolerances
(bounded through Eq.~\eqref{eq:experimental_learning_budget}).
Adding data points can only reduce the covariance,
so $\hat\epsilon_{\rm fit}$ decreases as $t_{\rm learning}$ increases,
and $t_{\rm learning}^{\rm min}$ is the smallest $t_{\rm learning}$
at which this threshold is met
(accounting for statistical uncertainty from the data and the learned $\hat\lambda$).

The upper limit $t_{\rm learning}^{\rm max}$ is the longest evolution time
for which the data are still useful for the fit.
It is set by two conditions.
First, the signal must remain above the noise.
Let $t_{\rm signal}$ be the time at which the envelope of the measured $|C_O(t)|$
(its root-mean-square value over a few oscillation periods)
has dropped to a few times $\delta C$. Data beyond $t_{\rm signal}$ carry no information.
Second, if relaxation and loss are not included in the fitted model,
they bias the fit by about $t_{\rm learning}/T_x^{\min}$.
Requiring this bias to stay below $\delta C$ gives $t_{\rm learning}\le\delta C\,T_x^{\min}$.
Including the measured rates in the model removes this second condition
at the cost of a smaller signal.
Hence,
the operating window of the fit is
\begin{equation}
\begin{aligned}
t_{\rm learning}^{\rm min} \lesssim t_{\rm learning}
&\lesssim t_{\rm learning}^{\rm max} \\
&= \min\{t_{\rm signal},\,\delta C\,T_x^{\min}\}.
\end{aligned}
\label{eq:experimental_itam_window}
\end{equation}

\subsection{Stage 2: Coherent import (HPYK)}
\label{sec:experimental-stage2}

For quantum state import,
$t_{\rm scramble}$ must be long enough for the natural interaction
to produce a useful acceptance probability and conditional fidelity $(p_m,F_m)$,
but short compared with the coherence time.
The lower limit $t_{\rm scramble}^{\rm min}$ is the shortest evolution time
at which the interaction between $A$ and $B$ has mixed them enough
to reach the required $(p_m,F_m)$.
In the import stage, the input state of $A$ is unknown and $F_m$ cannot be measured directly,
so $t_{\rm scramble}^{\rm min}$ is determined heuristically, either
by numerical simulation of the learned model $H(\hat\lambda)$ on a classical computer,
or in a test setup with a known input state,
such as a trapped-ion realization of the Dicke model~\cite{bullock2026quantum}.
The acceptance probability $p_m$ is the measured rate of the successful $\Phi$-projection
and can be checked against the prediction when $A$ is maximally mixed as in Stage~1,
whereas $F_m$ is bounded through Eq.~\eqref{eq:experimental_learning_budget}
in terms of the accuracy of the learned Hamiltonian.

Against decoherence, a practical upper target is
\begin{equation}
t_{\rm scramble} \le \delta\,T_x^{\min},
\label{eq:experimental_scrambling_window}
\end{equation}
where $T_x^{\min}$ is the shortest decoherence time of the probe defined above
(including spin decoherence and photonic loss)
and $\delta$ is the tolerance on the infidelity from decoherence.
A second upper limit comes from the error of the learned Hamiltonian.
The decoder replaces $e^{+iH^{*}t}$ by $e^{+iH(\hat\lambda)^{*}t}$,
and the Hamiltonian error $\epsilon_{\rm fit}$ accumulates linearly,
$\|\Ustar_{\rm learned}-\Ustar\|_{\rm op} \le |t|\,\epsilon_{\rm fit}$
(Lemma~\ref{lem:decoder_full}).
We call $t_{\rm mismatch} = 1/\epsilon_{\rm fit}$ the Hamiltonian-mismatch time,
evaluated in practice with the covariance estimate $\hat\epsilon_{\rm fit}$.
Grover amplification with $m$ rounds calls the mirror $2m+1$ times,
so the model error accumulates over $(2m+1)\,t_{\rm scramble}$
(the origin of the factor $2m+1$ in Theorem~\ref{thm:grover_stability}).
For target errors $\delta_p$ in $p_m$ and $\delta_F$ in $F_m$,
the worst-case budget is
\begin{equation}
\begin{aligned}
2(2m+1)\,|t_{\rm scramble}|\,\epsilon_{\rm fit} &\le \delta_p, \\
\frac{2(2m+1)\,|t_{\rm scramble}|\,\epsilon_{\rm fit}}{\sqrt{p_{\max}}} &\le \delta_F,
\end{aligned}
\label{eq:experimental_learning_budget}
\end{equation}
where $m=0$ is the unamplified protocol.
Together with Eq.~\eqref{eq:experimental_scrambling_window}
and the lower limit $t_{\rm scramble}^{\rm min}$,
the interaction time must lie in the window
\begin{equation}
\begin{aligned}
t_{\rm scramble}^{\rm min} \
&\lesssim \ t_{\rm scramble} \\
&\le      \ \min\left\{ \delta\,T_x^{\min},\ 
\frac{\min\{\delta_p,\,\delta_F\sqrt{p_{\max}}\}}{2(2m+1)}\,t_{\rm mismatch} \right\}.
\end{aligned}
\label{eq:experimental_full_window}
\end{equation}

\subsection{Unencoded NISQ implementation}
\label{sec:experimental-nisq}

In a fully unencoded implementation,
the probe EPR pair $BB'$ and the auxiliary EPR pair $A'R'$ are physical entangled states.
The probe half $B$ interacts with the natural system $A$ for $t_{\rm scramble}$,
while $B'$ is held coherently on the processor.
The collected probe $D=B$ is then transferred coherently to the processor
(as demonstrated, for example, with microwave photons
in superconducting circuits~\cite{kurpiers2018deterministic}),
where the learned mirror, the optional Grover amplification (Sec.~\ref{sec:grover}),
and the $\Phi$-projection on $DD'$ are applied.
No quantum error-correcting encoding is used.

The main requirement is that the physical qubits stay coherent until the $\Phi$-projection.
Let $t_{\rm transfer}$ be the time to move $D$ to the processor
and $t_{\rm circuit}(m)$ the duration of the mirror, the amplification, and the $\Phi$-projection,
which grows with $m$.
Then
\begin{align}
t_{\rm scramble} + t_{\rm transfer} + t_{\rm circuit}(m) &\le \delta\,T_x^{B'},
\label{eq:experimental_nisq_budget_Bp} \\
t_{\rm transfer} + t_{\rm circuit}(m) &\le \delta\,T_x^{D}.
\label{eq:experimental_nisq_budget_D}
\end{align}
Here $T_x^{B'}$ and $T_x^{D}$ are the shorter of the relaxation time $T_1$
and the dephasing time $T_2$ or $T_2^*$
of the qubits that hold $B'$ and $D$, measured independently of the natural interaction.
The first line is the storage of $B'$ from the creation of $BB'$ until the $\Phi$-projection,
and the second is the storage of the collected probe;
in solid-state spin registers,
memory coherence times approaching one minute have been demonstrated~\cite{bradley2019ten}.

The $A'R'$ pair may be prepared shortly before it is needed,
but must also remain coherent through its operations.
Accumulated gate, transfer, and measurement errors must also be small enough
to preserve the conditional fidelity.
The mirror's simulated evolution time $(2m+1)t_{\rm scramble}$
is not necessarily the laboratory gate duration.
It is, however, the time that multiplies $\epsilon_{\rm fit}$
in Eq.~\eqref{eq:experimental_learning_budget},
so amplification is limited by the learning accuracy.
Because $t_{\rm circuit}(m)$ generally increases with $m$,
the unamplified protocol ($m=0$) may be the more accessible first demonstration.

\subsection{Fault-tolerant implementation}
\label{sec:experimental-ftqc}

In the fault-tolerant architecture considered here,
the natural system $A$ and the interacting probe $B$ remain physical
and unencoded during the unknown evolution $U_{AB}$.
The other half of the probe EPR pair, $B'$, is encoded immediately
after $BB'$ is prepared, so that
the entanglement between physical $B$ and logical $B'$ is retained
while $B$ interacts with nature.
The auxiliary pair $A'R'$ is prepared as an encoded logical EPR pair from the outset.
Immediately after the natural interaction ends,
the collected output $D=B$ is transferred to the processor
if necessary and encoded into the chosen quantum error-correcting code.
No encoding or control of the natural system $A$ is required.

Consequently, the bare physical coherence of $A$ and $B$ is required
only for preparation and the initial natural interaction,
together with the short unprotected interface before encoding becomes effective.
If $t_{\rm transfer}$ and $t_{\rm encode}$ are the transfer
and encoding durations for the collected probe,
an additional condition is
\begin{equation}
t_{\rm transfer} + t_{\rm encode} \le \delta\,T_x^{D}.
\label{eq:experimental_ftqc_interface}
\end{equation}
The probe $B$ must also remain coherent during any waiting interval
needed to encode $B'$ before the interaction.
Importantly, encoding after the interaction does not remove
errors already acquired while $B$ was unprotected.
Preparing the physical--logical EPR pair
and encoding an unknown probe state without destroying its entanglement
are therefore important interface tasks.

Once $B$ is encoded, the learned mirror, its inverse, Grover reflections,
and the final $\Phi$-projection are performed as fault-tolerant logical operations.
Their duration is therefore not limited by
the decoherence time $T_x$ of the unencoded physical probe
and can be much longer than $t_{\rm scramble}$.
In this architecture, the time scales of the present section constrain only the physical stage,
namely the scrambling time (Eq.~\eqref{eq:experimental_scrambling_window}),
the interface time (Eq.~\eqref{eq:experimental_ftqc_interface}),
and the waiting interval for encoding $B'$.
The duration of the logical computation is set by the logical circuit depth
and the error-correction cycle time,
and the number $m$ of Grover rounds is limited by the Hamiltonian-fitting bound
in Eq.~\eqref{eq:experimental_learning_budget}.
This implementation thus separates the short physical stage of scrambling and encoding
from the longer protected computation required for HPYK amplification.

\subsection{Application to device platforms}
\label{sec:platform_assessment}

We now check, for three platforms, that each stage fits inside its own window
(Table~\ref{tab:time_scales}).
Stage~2 requires $t_{\rm scramble}^{\rm min} \le \delta\,T_x^{\min}$ with $\delta = 0.1$.
Stage~1 requires $t_{\rm learning}^{\rm min} \le t_{\rm signal}$
when relaxation and loss are included in the fit model,
and $t_{\rm learning}^{\rm min} \le \min\{t_{\rm signal},\,\delta C\,T_x^{\min}\}$ otherwise
(Eq.~\eqref{eq:experimental_itam_window}).
Learning and import are separate experiments,
so each stage need only lie within its own window.
We consider a germanium (Ge) dot chain, a silicon T center,
and a spin ensemble coupled to a resonator,
and summarize the results in Table~\ref{tab:platforms}
and Figs.~\ref{fig:sweep_ge}--\ref{fig:sweep_ensemble}.

\subsubsection{Platform Hamiltonians and model parameters}

Each platform consists of a controllable probe $B$ coupled to an uncontrolled natural system $A$,
as in the benchmarks,
and is modeled by a minimal effective Hamiltonian consistent with experiments.
The three Hamiltonians are
\begin{align}
H_{\rm Ge}
=&\, \sum_{i,j}
\bigl[ J_{\parallel,ij} (X_i X_j + Y_i Y_j) + J_{\perp,ij} Z_i Z_j \bigr]
\nonumber \\
&+ \sum_i \mu_B g_{xx} B\, X_i,
\label{eq:H_Ge} \\
H_{\rm T}
=&\, \omega_e S_z + \sum_k \omega_k I_z^{(k)}
+ \sum_k \mathbf S \cdot \mathsf A_k \cdot \mathbf I_k
\nonumber \\
&+ \sum_l \mathbf S \cdot \mathsf D_l \cdot \mathbf S'_l,
\label{eq:H_secular} \\
H_{\rm ens}
=&\, \omega_0 a^\dagger a + \omega_z \sum_j S_z^{(j)}
+ \sum_j g_j \bigl( a^\dagger S_-^{(j)} + a S_+^{(j)} \bigr)
\nonumber \\
&+ H_{\rm dd},
\label{eq:H_TC} \\
H_{\rm dd}
=&\, \sum_{i<j} J_{ij}
\bigl( 3 S_z^{(i)} S_z^{(j)} - \mathbf S^{(i)}\!\cdot\!\mathbf S^{(j)} \bigr),
\nonumber \\
J_{ij}
\propto&\, \frac{1-3\cos^2\theta_{ij}}{r_{ij}^3}.
\label{eq:H_dd}
\end{align}

Equation~\eqref{eq:H_Ge} is an XXZ chain of
Ge hole spins~\cite{john2025robust,massai2026engineering}.
Here, $X_i$, $Y_i$, and $Z_i$ are the Pauli operators of the hole spin on dot $i$;
$J_{\parallel,ij}$ and $J_{\perp,ij}$ are
the anisotropic exchange couplings~\cite{hetenyi2020exchange,geyer2024anisotropic}
with $J_\parallel = 2 J_\perp$,
and the last term is the Zeeman energy of an in-plane magnetic field $B$ along $x$,
with the Bohr magneton $\mu_B$ and the in-plane $g$-factor $g_{xx}$.

Equation~\eqref{eq:H_secular} is the electron--nuclear Hamiltonian of the silicon
T center~\cite{bergeron_characterization_2020,bergeron2020silicon,song_entanglement_2026}.
Here, $\mathbf S$ is the spin-$1/2$ operator of the electron (the probe $B$),
$\mathbf I_k$ that of the $k$th nuclear spin, $\mathbf S'_l$
that of the $l$th further electron spin;
$\omega_e$ and $\omega_k$ are the Zeeman splittings of the electron and of the $k$th nucleus,
$\mathsf A_k$ is the hyperfine tensor, and $\mathsf D_l$ is the electron--electron dipolar
(or exchange) tensor.
For the silicon T center the nuclei are the hydrogen nucleus and nearby $^{29}$Si nuclei.

Equation~\eqref{eq:H_TC} is the Tavis--Cummings model of $N$ defect spins (the system $A$)
and one resonator mode (the probe $B$) with the dipolar interaction of
Eq.~\eqref{eq:H_dd}~\cite{tavis_exact_1968,schuster_high_2010,kubo_strong_2010,zollitsch_high_2015}.
Here $a$ is the annihilation operator of the mode with frequency $\omega_0$,
$S_z^{(j)}$ and $S_\pm^{(j)}$ are the operators of the $j$th spin,
normalized so that $\omega_z = \gamma_e B_0$
is the Zeeman splitting in the static field $B_0$,
and $g_j$ is the coupling of spin $j$ to the mode.
The collective coupling is $g_{\rm ens}=(\sum_jg_j^2)^{1/2}$.
The counter-rotating terms have been dropped in the rotating-wave approximation,
so that Eq.~\eqref{eq:H_TC} is the spin--photon model of Eq.~\eqref{eq:H_spph}
in the rotating-wave limit.

The first two are spin--spin models of the type of Eq.~\eqref{eq:H_spsp},
with a spin probe $B$ and a spin system $A$.
The simulations use the following restrictions of Eqs.~\eqref{eq:H_Ge}--\eqref{eq:H_dd}.
For the Ge dot chain, the sum runs over neighboring dots only,
with uniform $J_\parallel = J$, $J_\perp = \Delta J$, $\Delta = 1/2$,
and $h = \mu_B g_{xx} B$ taken as a free parameter.
For the T center, only the hydrogen nucleus ($k=1$) is kept, with the electron as the probe,
and the electron--electron term and the $^{29}$Si nuclei are not included.
The hyperfine tensor has the principal values $(4.04,-4.50,-2.93)$~MHz
of Ref.~\cite{brunelle2026hyperfine}.
The coordinate axes are chosen so that $z$ points along the field,
with longitudinal hyperfine component $A_\parallel = A_{zz}$.
At the field $0.26$~T of Ref.~\cite{song_entanglement_2026},
we use $\omega_e/2\pi=7.3$~GHz and $\omega_n/2\pi=11.07$~MHz.
The field direction is varied so that $|A_\parallel|/2\pi$ covers $1$--$3$~MHz.

For the ensemble, we work in the frame rotating at $\omega_0=\omega_z$,
in which the first two terms of $H_{\rm ens}$ vanish.
The ensemble consists of $N=2$ spins.
We normalize the couplings $g_j$ so that the collective coupling
$g_{\rm ens} = (\sum_j g_j^2)^{1/2}$ is $1$,
and we set all spin--spin couplings to $J_{ij} = 10^{-3}g_{\rm ens}$.
These values are chosen to match typical experiments,
where $J_{ij}/2\pi\sim1$~kHz and $g_{\rm ens}/2\pi\sim1$--$50$~MHz.

\subsubsection{Simulation protocol and time-scale criteria}

For the Ge dot chain simulation, the system sizes of $A$ and $B$ are chosen
to be $N_A = 2$ and $N_B = 3$, namely $d_A = 4$ and $d_B = 8$.
For the T center, $A$ is the hydrogen nuclear spin ($d_A = 2$)
and $B$ is the electron ($d_B = 2$).
For the ensemble, $A$ consists of $N = 2$ spins ($d_A = 4$) and $B$
is the resonator mode truncated at $d_B = 6$ photon levels.
For each case, we compute the acceptance probability $p_m$
and the conditional fidelity $F_m$ of the amplified protocol
with the oracle decoder $V = U^*$.
Both are evaluated exactly, without shot noise.
At each time, we average over pure input states of $A$
drawn from the Haar measure (4 to 24 states depending on the panel).

In the parameter scans, $p_1$ and $F_1$ are further averaged over time.
Because the systems are small, $p_1(t)$ and $F_1(t)$ keep fluctuating,
so we average them over the second half of the simulated window for the dots and the ensemble,
and over $t>3~\mu$s for the T center.

The scrambling time is defined in two ways.
The first crossing is the earliest sampled time at which $F_1$ reaches
or exceeds $90\%$ of its late-time mean.
The sustained crossing is the earliest sampled time from which $F_1$
remains at or above this threshold for the rest of the simulation window.
The learning time of Stage~1 is estimated separately and includes shot noise.
From the Fisher information of the autocorrelations of the probe observables,
with $10^4$ shots per time point,
we obtain the statistical error of the generator,
$\hat\epsilon_{\rm fit} = \sum_\mu \sigma_\mu \|\partial H/\partial\lambda_\mu\|_{\rm op}$,
where $\sigma_\mu$ is the standard deviation of the parameter $\lambda_\mu$.
The learning time is the shortest time window of the data for which
$\hat\epsilon_{\rm fit}\,t_{\rm scramble} \le 0.1$,
where $t_{\rm scramble}$ is the time of the first crossing.
This criterion omits the factor $2(2m+1)/\sqrt{p_{\max}}$
of Eq.~\eqref{eq:experimental_learning_budget},
which is about $6.7$ for $m=1$ and $p_{\max} \simeq 0.8$.
We refer to this approximation as the simplified learning criterion.

All times are in units of $1/\Omega$, with $\Omega/2\pi$ the quoted coupling scale.
The dot chain is simulated with the Pauli matrices $X,Y,Z$ as in Eq.~\eqref{eq:H_Ge},
and $S = \sigma/2$ is used where spin operators appear
in Eqs.~\eqref{eq:H_secular}--\eqref{eq:H_dd}.

\begin{table*}[tbp]
\centering
\caption{
\textbf{Time scales for quantum state import on three experimental platforms.}
Here, $\Omega/2\pi$ denotes the characteristic coupling scale of each platform
($J/2\pi$ for the Ge dot chain, $A_X/2\pi$ for the silicon T center,
and $g_{\rm ens}/2\pi$ for the spin ensemble plus resonator).
The available coherence window $\delta T_x^{\min}$ is $10\%$ ($\delta = 0.1$)
of the shortest probe coherence time
($T_2^*$ for the Ge dots, electron $T_2$ for the T center, and inverse linewidth $1/\gamma$,
corresponding to $1/\kappa$ in Table~\ref{tab:time_scales}, for the ensemble).
The column $t_{\rm learning}^{\min}$ gives the shortest Stage~1 learning window
under the simplified learning criterion.
The column $t_{\rm scramble}^{\min}$ gives the Stage~2 scrambling times
for the first and sustained crossings, in that order
(Sec.~\ref{sec:platform_assessment}).
The first crossing is the first sampled time at which $F_1$ reaches
or exceeds $90\%$ of its late-time mean.
For the sustained crossing, $F_1$ must remain at or above this threshold
at all subsequent sampled times within the simulation window.
The term ``Not reached'' means that the sustained crossing criterion is not met
within that window.
The last column summarizes the time-scale requirements
for each platform and the main experimental limitations.
For Stage~2, the first crossing time is compared with the available
coherence window $\delta T_x^{\min}$.
The column $F_1$ reports the late-time mean of the conditional fidelity after one Grover round,
averaged over input states as described in Sec.~\ref{sec:platform_assessment}
(for the T center, at $0.26$~T and $0.08$~mT, respectively).}
\label{tab:platforms}
\setlength{\tabcolsep}{3pt}
\begin{tabular}{@{}
  >{\raggedright\arraybackslash}p{0.135\textwidth}
  >{\centering\arraybackslash}p{0.155\textwidth}
  >{\centering\arraybackslash}p{0.065\textwidth}
  >{\centering\arraybackslash}p{0.100\textwidth}
  >{\centering\arraybackslash}p{0.180\textwidth}
  >{\centering\arraybackslash}p{0.090\textwidth}
  >{\raggedright\arraybackslash}p{\dimexpr0.275\textwidth-12\tabcolsep\relax}
@{}}
\toprule
Platform & 
$\Omega/2\pi$ & 
$\delta T_x^{\min}$ & 
$t_{\rm learning}^{\min}$ & 
$t_{\rm scramble}^{\min}$ \par (first / sustained) & 
$F_1$ & 
Experimental requirements \\
\midrule
Ge dot chain & 
10~MHz--20~GHz & 
2~$\mu$s & 
$\le 50$~ns & 
$\le 24$~ns / $\le 24$~ns & 
0.8 & 
Both stages fit within the available time windows.
Gate errors limit $m$. \\
\addlinespace[2pt]
T center & 
4~MHz & 
100~$\mu$s & 
0.10~$\mu$s & 
0.05~$\mu$s / \mbox{Not reached} & 
0.5 / 0.8 & 
Both stages fit within the estimated time windows.
High fidelity requires a low field ($\omega_e \sim A$). \\
\addlinespace[2pt]
Ensemble + resonator & 
1--50~MHz & 
16~ns & 
6--320~ns & 
4--190~ns / \mbox{Not reached} & 
0.6 & 
Stage~2 requires $g_{\rm ens}/\gamma \gtrsim 12$.
Stage~1 requires modeling the linewidth $\gamma$. \\
\bottomrule
\end{tabular}
\end{table*}

Both times are inversely proportional to the coupling,
so the time-scale conditions become lower bounds on the coupling.
Panels~(a) and~(b) of Figs.~\ref{fig:sweep_ge}--\ref{fig:sweep_ensemble}
show $F_1$ and $p_1$ against the parameter that matters most for each platform,
panels~(c) and~(d) show a second parameter and a robustness parameter,
panel~(e) shows the time trace against the decoherence window,
and panel~(f) shows the smallest coupling for which $t_{\rm scramble}^{\rm min}$
and $t_{\rm learning}^{\rm min}$ fit within the Stage~2 window $\delta\,T_x^{\min}$,
used for both times as a common reference
(the separate Stage~1 window of Eq.~\eqref{eq:experimental_itam_window}
is investigated where relevant below).
We evaluate each platform in turn.

\subsubsection{Germanium hole-spin dot chain}

\begin{figure*}[tbp]
\centering
\includegraphics[width=\textwidth]{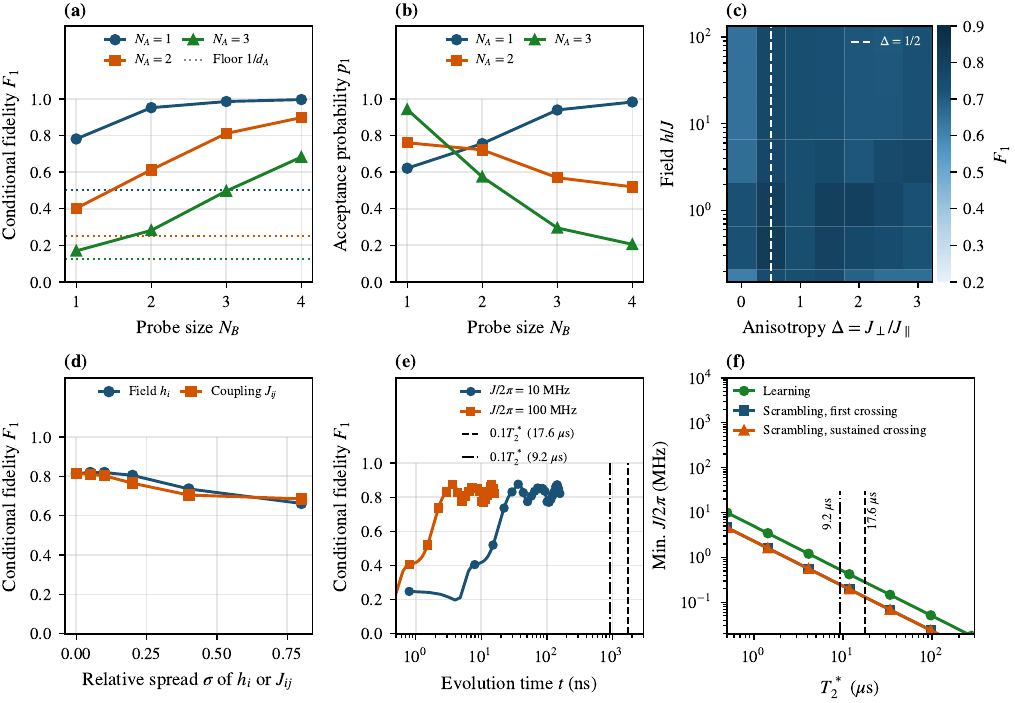}
\caption{
\textbf{Recovery performance and time scales for the Ge hole-spin dot chain.}
Simulations use the anisotropic XXZ Hamiltonian in Eq.~\eqref{eq:H_Ge}
with $J_{\parallel} = J = 1$ (unless stated)
and oracle $m=1$ Grover recovery averaged over Haar-random pure inputs of $A$;
here $F_1$ and $p_1$ denote the time- and input-averaged conditional fidelity
and acceptance probability after one Grover round (Sec.~\ref{sec:platform_assessment}).
Panels~(a) and~(b) show $F_1$ and $p_1$ versus the probe size $N_B$
for $N_A = 1,2,3$ at anisotropy $\Delta = J_\perp/J_\parallel = 1/2$ and field $h = J$;
horizontal dotted lines in panel~(a) mark the no-information fidelity levels $1/d_A$
in matching colors.
Panel~(c) maps $F_1$ for $N_A = 2$, $N_B = 3$ across $\Delta$ and $h/J$,
with the vertical dashed line marking $\Delta = 1/2$.
Panel~(d) shows $F_1$ as a function of the relative standard deviation $\sigma$
of Gaussian disorder in the local fields $h_i$ or exchange couplings $J_{ij}$,
averaged over four disorder realizations.
Panel~(e) plots the single-run fidelity $F_1(t)$ in physical time (nanoseconds)
for $J/2\pi = 10$ and $100$~MHz, where vertical dashed and dash-dotted lines mark
the available coherence windows $0.1 T_2^*$ for $T_2^* = 17.6$ and $9.2~\mu$s~\cite{hendrickx2024sweet}.
Panel~(f) shows the minimum coupling $J/2\pi$ required for the iTAM learning time
and both scrambling times (first and sustained crossings) to fit within $0.1 T_2^*$,
with vertical lines marking the same two $T_2^*$ values.
The learning time is evaluated
under the simplified learning criterion of Sec.~\ref{sec:platform_assessment}
and compared with the same Stage~2 window $0.1 T_2^*$ as a common reference.}
\label{fig:sweep_ge}
\end{figure*}

For the Ge dot chain, $T_2^* \simeq 17.6~\mu$s~\cite{hendrickx2024sweet}
gives a window of $2~\mu$s.
At the coupling $J/2\pi = 10$~MHz,
learning and the interaction each take only tens of nanoseconds, far inside this window.
The requirement is met down to $J/2\pi \simeq 0.3$~MHz (Fig.~\ref{fig:sweep_ge}(f)),
about a thirtieth of the smallest coupling quoted for these devices.
The conditional fidelity is $F_1 \simeq 0.8$ against the no-information floor $0.25$,
and it stays between $0.6$ and $0.8$ over the whole range of the anisotropy $\Delta$
and the field $h$ (Fig.~\ref{fig:sweep_ge}(a),(c)).
On this platform, the primary limitation is instead the gate count.
A two-qubit fidelity of $99.3\%$~\cite{wang2024operating}
allows only about $14$ gates for an error of $10\%$,
so the unamplified protocol ($m=0$) is the realistic first target
(while single-qubit geometric gates in Ge quantum dots
have already surpassed $99.9\%$ fidelity~\cite{zhou2025high}).

\subsubsection{Silicon T center}

\begin{figure*}[tbp]
\centering
\includegraphics[width=\textwidth]{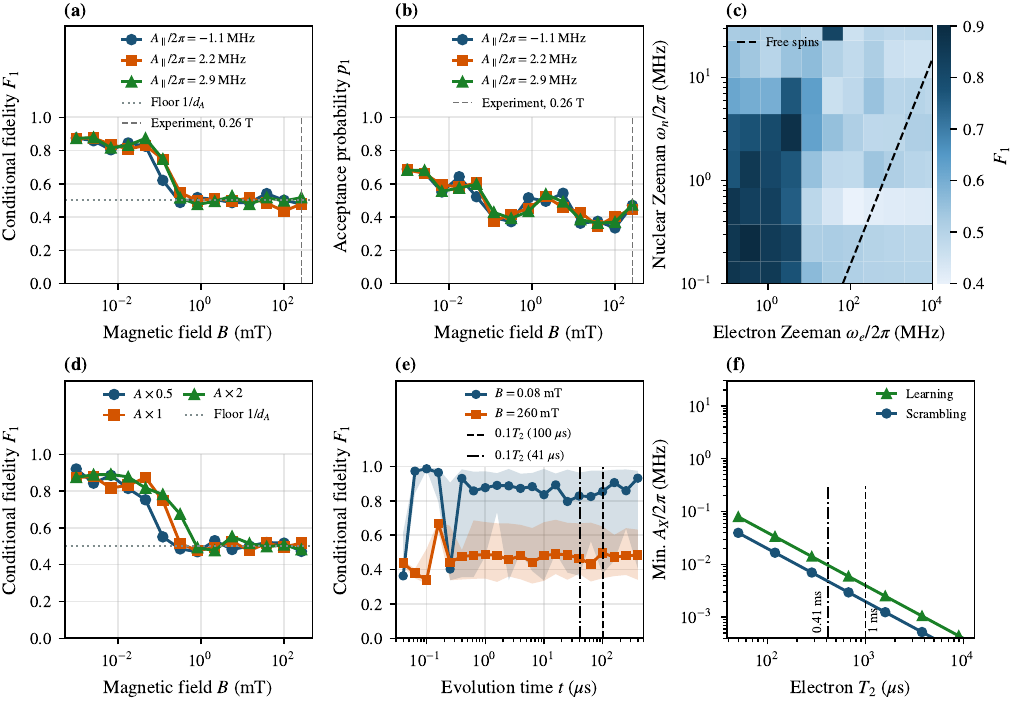}
\caption{
\textbf{Recovery performance and time scales for the silicon T center.}
Simulations use the electron--hydrogen Hamiltonian in Eq.~\eqref{eq:H_secular}
($d_A = d_B = 2$), where $F_1$ and $p_1$ denote the input- and time-averaged
conditional fidelity and acceptance probability for $m=1$ Grover recovery
(Sec.~\ref{sec:platform_assessment}).
Panels~(a) and~(b) show $F_1$ and $p_1$ versus the static magnetic field $B$
for three field orientations giving longitudinal hyperfine couplings
$A_\parallel/2\pi = -1.1$, $2.2$, and $2.9$~MHz;
in panel~(a), the horizontal dotted line marks the no-information fidelity $1/d_A = 0.5$
and the vertical gray dashed line marks the experimental
field $0.26$~T~\cite{song_entanglement_2026}.
Panel~(c) maps $F_1$ across the electron and nuclear Zeeman frequencies
$\omega_e/2\pi$ and $\omega_n/2\pi$ at $A_\parallel/2\pi = 2.9$~MHz,
with the black dashed line indicating
the electron-to-proton Zeeman frequency ratio $\omega_e/\omega_n = 658$
swept by varying $B$.
Panel~(d) shows $F_1$ versus $B$ when the hyperfine tensor ${\mathsf A}_1$
(labeled $A$ in the legend) is scaled by $0.5$, $1$, and $2$.
Panel~(e) shows the time trace $F_1(t)$ in microseconds
at $B = 0.08$~mT and $B = 260$~mT ($0.26$~T).
The data are grouped into logarithmic time intervals of width $0.2$ in $\log_{10}(t)$.
Markers show the median and shaded bands show the 10th to 90th percentiles.
Vertical dashed and dash-dotted lines mark $0.1 T_2$
for electron coherence times $T_2 = 1$~ms
and $0.41$~ms~\cite{bergeron2020silicon,song_entanglement_2026}.
Panel~(f) plots the minimum hyperfine scale $A_X/2\pi$
(where $A_X$ is the largest positive principal value of ${\mathsf A}_1$, $4.04$~MHz
at unit scale~\cite{brunelle2026hyperfine})
for which the learning time and the time of the first crossing
at low field fit within $0.1 T_2$.
The learning time is evaluated
under the simplified learning criterion of Sec.~\ref{sec:platform_assessment}
and compared with the same Stage~2 window $0.1 T_2$ as a common reference.}
\label{fig:sweep_tcenter}
\end{figure*}

For the T center,
at the experimental field of $0.26$~T,
the electron Zeeman splitting is far larger than the hyperfine couplings,
so the electron spin along the field is conserved and $F_1$ stays near the floor $0.5$
(Fig.~\ref{fig:sweep_tcenter}(a)).
Because this conserved quantity acts on the probe $B$ rather than on $A$,
it differs from the sector ceiling of Eq.~\eqref{eq:sym_ceiling},
and restricting the input state of $A$ to a single sector does not lift this limitation.
Lowering the field to $0.08$~mT,
where the electron Zeeman splitting is comparable to the hyperfine couplings,
raises $F_1$ to about $0.8$ (Fig.~\ref{fig:sweep_tcenter}(a)--(e)).
We use a representative millisecond-scale electron coherence time
$T_2 = 1$~ms~\cite{bergeron_characterization_2020,bergeron2020silicon}
(with $T_2 = 0.41$~ms measured at $0.26$~T in silicon photonic waveguides~\cite{song_entanglement_2026}),
assuming that the high-field $T_2$ is preserved at $0.08$~mT.
The window is then $100~\mu$s ($41~\mu$s for $T_2 = 0.41$~ms),
hundreds to a thousand times longer than the learning and interaction times
at the hyperfine coupling $A_X/2\pi = 4$~MHz (Fig.~\ref{fig:sweep_tcenter}(e),(f)).
In this case, the time scale is not a limiting factor.

\subsubsection{Spin ensemble coupled to a resonator}

\begin{figure*}[tbp]
\centering
\includegraphics[width=\textwidth]{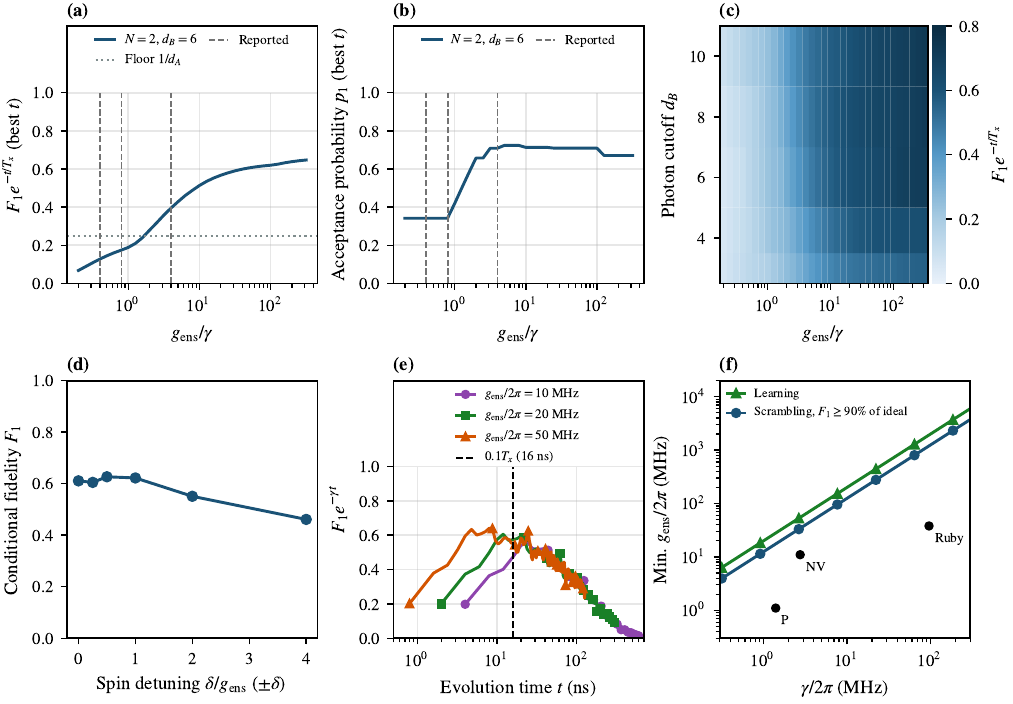}
\caption{
\textbf{Recovery performance and time scales for a spin ensemble coupled to a resonator.}
Simulations use the dipolar Tavis--Cummings Hamiltonian in Eqs.~\eqref{eq:H_TC}
and~\eqref{eq:H_dd} with $N = 2$ spins ($d_A = 4$) and collective coupling $g_{\rm ens} = 1$
(unless stated) for $m=1$ Grover recovery (Sec.~\ref{sec:platform_assessment}).
Panels~(a) and~(b) show the fidelity $F_1 e^{-t/T_x}$
estimated with a phenomenological dephasing factor $e^{-t/T_x}$
(with $T_x = 1/\gamma$ set by the ensemble linewidth $\gamma$)
evaluated at its optimal evolution time $t$,
and the corresponding acceptance probability $p_1$,
versus $g_{\rm ens}/\gamma$ at photon cutoff $d_B = 6$;
the horizontal dotted line in panel~(a) marks the no-information fidelity $1/d_A = 0.25$,
and vertical gray dashed lines mark reported ratios
$g_{\rm ens}/\gamma = 0.4$, $0.8$, and $4$ for ruby, phosphorus (P) donors,
and NV centers~\cite{schuster_high_2010,zollitsch_high_2015,kubo_strong_2010}.
Panel~(c) maps the optimal $F_1 e^{-t/T_x}$ across $g_{\rm ens}/\gamma$
and the photon cutoff $d_B$.
Panel~(d) shows the lossless fidelity $F_1$ versus symmetric spin frequency detunings
$\pm\delta/g_{\rm ens}$ relative to the resonator
(distinct from the decoherence tolerance $\delta = 0.1$).
Panel~(e) plots the fidelity $F_1(t) e^{-\gamma t} = F_1(t) e^{-t/T_x}$
including the same phenomenological dephasing factor
in nanoseconds for $\gamma/2\pi = 1$~MHz and $g_{\rm ens}/2\pi = 10$, $20$, and $50$~MHz,
with the vertical dashed line marking the window $0.1T_x = 16$~ns.
Panel~(f) shows the minimum collective coupling $g_{\rm ens}/2\pi$ versus $\gamma/2\pi$
for which the learning time and the scrambling time at the first crossing fit within $0.1 T_x$
and compares these requirements with the reported devices (black circles).
The first crossing is defined using $90\%$ of the late-time lossless fidelity.
Separately, the window $0.1T_x$ limits the reduction
from the phenomenological dephasing factor to about $10\%$.
The learning time is evaluated
under the simplified learning criterion of Sec.~\ref{sec:platform_assessment}
and compared with the same Stage~2 window $0.1 T_x$ as a common reference.
When the loss rate is included in the fit model,
the Stage~1 window is $t_{\rm signal}$ instead.}
\label{fig:sweep_ensemble}
\end{figure*}

For the ensemble and resonator,
a linewidth $\gamma/2\pi \simeq 1$~MHz gives a Stage~2 window of only $16$~ns.
The requirement is met for $g_{\rm ens}/2\pi \gtrsim 12$~MHz for the interaction,
that is, for a collective coupling more than ten times the linewidth
(Fig.~\ref{fig:sweep_ensemble}(f)).
Imposing the same Stage~2 window on the learning time requires $g_{\rm ens}/2\pi \gtrsim 20$~MHz,
which is more restrictive than the Stage~1 limit $t_{\rm signal}$
applicable when the loss rate is included in the fit model.
Without it, the bias condition $t_{\rm learning}\lesssim\delta C/\gamma$
gives only $1.6$~ns for $10^4$ shots per time point.
With $\gamma$ fitted as one more parameter,
the learning window is limited by $t_{\rm signal}\simeq\ln(1/\delta C)/\gamma\approx0.7~\mu$s,
and the learning times of Table~\ref{tab:platforms} ($6$--$320$~ns) fit inside it.
The simulation itself is lossless;
we incorporate dissipation phenomenologically
following the decay model above, multiplying
the lossless $F_1(t)$ by $e^{-\gamma t}$, where $\gamma = 1/T_x$ is the linewidth.
This product first rises and then falls with the run time $t$,
because a longer interaction enhances scrambling while incurring greater loss.
For $g_{\rm ens}/\gamma \gtrsim 10$,
its maximum keeps at least $80\%$ of the lossless $F_1$
(Fig.~\ref{fig:sweep_ensemble}(a),(e)).
The reported experiments have $g_{\rm ens}/\gamma \approx 0.4$--$4$
(ruby, phosphorus (P) donors, and
NV centers~\cite{schuster_high_2010,zollitsch_high_2015,kubo_strong_2010}),
so a ratio of $10$ represents a target for future experiments.
It requires a narrower ensemble linewidth
(the inhomogeneous width is not the intrinsic $T_2$~\cite{ryan2010,tyryshkin_electron_2012})
or a larger $g_{\rm ens}$.

\subsubsection{Cross-platform summary}

In summary, the time scales do not rule out iTAM and HPYK on any of the three platforms.
The Ge dot chain meets the requirement with present devices.
The T center needs a low magnetic field,
and the ensemble needs a narrower linewidth or a stronger coupling.
These conclusions rest on small models
and on the assumed normalization of the couplings.
The gate count, the $\Phi$-projection fidelity,
and the transfer of the probe are device issues
that are not addressed here.
Recent advances in hole-spin readout
and error mitigation~\cite{kelly2026identification},
gate-dispersive charge detection
in germanium quantum dots~\cite{tanvir2026gate},
and multiqubit donor processors
in silicon~\cite{edlbauer202511qubit}
provide promising building blocks
toward the required processor control.

\section{Discussion}
\label{sec:discussion}

We have developed Quantum Nature Import (QNI),
a restricted-access protocol for coherently importing quantum states
from natural systems into programmable processors.
As one concrete realization of QNI,
the protocol combines Hayden--Preskill--Yoshida--Kitaev recovery
with infinite-temperature autocorrelation matching (iTAM).
Its implementation uses a decoder compiled from a single-temperature Hamiltonian learning stage,
and the learned decoder is benchmarked against the oracle in Sec.~\ref{sec:results}
and across additional models and noise regimes in Appendix~\ref{sec:numdetails}.
Section~\ref{sec:disc_scaling} summarizes the resource scaling
and physical limitations of the protocol,
Sec.~\ref{sec:disc_comparison} compares QNI with related learning and sensing frameworks,
and Sec.~\ref{sec:disc_outlook} outlines open theoretical and experimental questions.

\subsection{Scaling, resource requirements, and physical limitations}
\label{sec:disc_scaling}

In the strongly scrambling limit,
the unamplified protocol requires $O(d_A^2)$ runs on average for one accepted output,
where $d_A$ is the dimension of the imported register.
Thus, importing an entire $N$-qubit natural system requires $O(4^N)$ copies.
For Haar-like dynamics with $d_B \gtrsim 3 d_A$,
Grover amplification reduces the number of copies to $O(1)$
at the cost of $O(d_A) = O(2^N)$ coherent mirror calls (Sec.~\ref{sec:grover});
our numerical benchmarks test this up to $d_A = 32$.
Amplification acts as a spectral filter and does not generally preserve $F^{\rm cond}$,
nor can it overcome recovery ceilings imposed by symmetries of the natural quantum system
(Sec.~\ref{sec:sourcelimits}).
Importing a fixed-size $k$-qubit subsystem could instead cost $O(4^k)$
if an appropriate partial-collection protocol achieves the strongly scrambling recovery regime.
Our analysis, however, assumes closed-system dynamics
and complete collection of the probe degrees of freedom.
Extending the framework to partial collection, locally coupled probes,
and environmental leakage requires determining whether discarded degrees of freedom
retain information about the input,
as characterized by Eq.~\eqref{eq:induced_channel}.

The required Hamiltonian learning accuracy
also depends on the acceptance probability.
According to Theorem~\ref{thm:main},
an error of at most $\delta$ in $F^{\rm cond}$
requires $\epsilon_{\rm fit} \le \delta\sqrt{p_{\max}}/(2|t|)$,
which becomes $\delta/(2d_A|t|)$ in the strongly scrambling regime.
Amplification does not relax this worst-case requirement:
after $m$ rounds, the stability bound is $2(2m+1)|t|\epsilon_{\rm fit}/\sqrt{p_{\max}}$
(Theorem~\ref{thm:grover_stability}, Eq.~\eqref{eq:grover_stability_F}),
while $p_{\max}$ grows at most as $(2m+1)^2p$,
so the precision requirement remains of order $\delta/(d_A|t|)$.

At the hardware level, the QNI realization analyzed here
assumes two EPR pairs of dimensions $d_B$ and $d_A$,
a programmable mirror implementing $e^{+iH(\hat\lambda)^*t}$,
a joint $\Phi$-projection on collected registers, complete probe collection,
and a Hamiltonian that remains stable between learning and import.
A further physical limitation concerns bosonic probes.
Our numerical benchmarks truncate the cavity at $n_{\rm cav}$ Fock states,
treating $d_B = n_{\rm cav}$ as a finite parameter
(for which the quoted results at $n_{\rm cav} = 6$ and $18$ hold).
Because a physical bosonic mode is infinite dimensional
and the short-time rate $c_2\propto n_{\rm cav}-1$
(Eq.~\eqref{eq:c2_dicke}) diverges with the cutoff,
an experimental implementation with bosonic modes must replace
the maximally entangled probe pair with a finite-energy entangled resource.

\subsection{Comparison with related learning and sensing frameworks}
\label{sec:disc_comparison}

Both iTAM and quantum probe tomography~\cite{chen2025probe}
learn Hamiltonians from probe access, but under complementary assumptions.
The iTAM method uses
an infinite-temperature probe autocorrelation and a known parametric Hamiltonian family,
whereas quantum probe tomography uses Gibbs states at known and tunable inverse temperatures
and establishes a $\mathrm{poly}(1/\varepsilon)$ guarantee for local Hamiltonian families
via smoothed analysis.
The local identifiability condition $\sigma_{\min}(J_C)>0$ and fitting bounds used for iTAM
are parametric and do not establish an analogous global sample-complexity guarantee
or efficient reconstruction of an arbitrary unknown Hamiltonian.
Similarly, the model-independent operator-Krylov spectral-learning
result of Ref.~\cite{matsuura2026opkrylov}
reconstructs a spectral measure rather than compiling the parametric decoder required here.
Time-trace identification based on the eigensystem realization
algorithm~\cite{zhang2014,sone2017}
relies on a numerically fragile transfer-function step
(see also Ref.~\cite{difranco2009hamiltonian} for access-limited tomography
without state initialization).
For parameter estimation from local measurements,
robustness to out-of-model interactions
is analyzed separately in Ref.~\cite{ghosh2025local}.

Gauge freedom in the probe commutant cannot be resolved from probe-only measurements,
so both iTAM and quantum probe tomography rely on prior physical assumptions to select a gauge.
Because a probe-side gauge transformation can alter the recovery performance of a decoder
built from an inequivalent representative (Appendix~\ref{sec:ok_gauge}),
fixing the gauge is a genuine physical requirement rather than a mere convention.
Finally, processing sensor signals with a programmable quantum processor is also central to
quantum computational sensing~\cite{allen2025qces,khan2025qspqnn,khan2025qcsa,kannan2026aqs};
QNI goes a step further by using the processor to coherently reconstruct
the microscopic quantum state of the natural system itself.

\subsection{Open questions and outlook}
\label{sec:disc_outlook}

Several theoretical and experimental directions remain open.
On the theoretical side, we have modeled the probe--system interaction using unitary dynamics
and accounted for decoherence through time-scale comparisons;
a fuller treatment should incorporate environmental dissipation directly,
for example by extending the stability bounds of Sec.~\ref{sec:stability} to Lindbladian dynamics.
Other open problems include relaxing prior assumptions
on the Hilbert-space dimension and interaction form,
detecting model mismatch from restricted-access measurements,
monitoring-assisted recovery using environmental jump records as syndromes,
and task-oriented extraction of partial state information for specific downstream observables.

On the experimental side, a central challenge is balancing scrambling against decoherence:
the natural interaction must last long enough for scrambling,
yet remain short enough to limit loss.
In a fault-tolerant implementation,
quantum error correction can protect the stored probe
after collection and throughout the decoding circuit,
but it cannot correct errors incurred during the unprotected interaction with the natural system,
which must therefore be controlled by choosing an appropriate interaction window.
Measuring the coupling strengths, coherence times, transfer durations,
and gate and readout fidelities against the error budgets established here
will help identify optimal device platforms for realizing QNI.

\begin{acknowledgments}
We thank Polina Feldmann for useful discussions.
This work was supported by JSPS KAKENHI Grant Number JP24K00634.
This work was also supported by
the NEDO Challenge, Quantum Computing ``Solve Social Issues!''
by NEDO (New Energy and Industrial Technology Development Organization)
under Japan's Ministry of Economy, Trade and Industry.
\end{acknowledgments}

\section*{Author Contributions}

S.M., Y.K., and S.I. developed the theoretical framework, performed numerical calculations, and drafted the manuscript.
J.S. and E.B. contributed to the HPYK framework and the analysis of numerical models suitable for experimental realization.
F.N. contributed to scientific discussions, literature review, and manuscript revision.

AI tools (Claude Opus 5.5, Sonnet 5.5 by Anthropic and ChatGPT GPT-6.2 by OpenAI)
were used to improve the English writing, assist with code generation,
cross-check the proofs of the theorems, and conduct literature searches.

\appendix

\numberwithin{equation}{section}
\renewcommand{\theequation}{\thesection\arabic{equation}}
\renewcommand{\thefigure}{A\arabic{figure}}
\renewcommand{\thetable}{A\arabic{table}}
\setcounter{equation}{0}
\setcounter{figure}{0}
\setcounter{table}{0}

\section{Notation and Mathematical Prerequisites}
\label{sec:S1}

This appendix summarizes the notation and mathematical definitions
used in the main text and throughout Appendices~\ref{sec:oracle_si}--\ref{sec:numdetails}.
Appendix~\ref{sec:S_spaces} introduces the Hilbert- and Liouville-space conventions,
Appendix~\ref{sec:S_norms} defines the operator norms used in the proofs,
Appendix~\ref{sec:S_channels} recalls quantum channels and transfer fidelity,
and Appendix~\ref{sec:S_instrument} formulates the accepted branch of the HPYK circuit
as a completely positive, trace-non-increasing map.
While the circuit contractions and stability proofs are carried out directly on Hilbert space,
the operator-space inner product and commutator generator underlie
the operator-Schmidt decomposition in Appendix~\ref{sec:petz}
and the short-time autocorrelation moments in Appendix~\ref{sec:Saprime};
the executable iTAM construction itself fits the time traces directly
to a parametric Hamiltonian model.

\subsection{Hilbert and Liouville spaces}
\label{sec:S_spaces}

Let $\Hcal_{AB} = \Hcal_A \otimes \Hcal_B$ be the joint system--probe Hilbert space
of dimension $\dAB = d_A d_B$
(with $d_A = 2^N$ and $d_B = n_{\rm cav}$ in the spin--cavity benchmarks).
The \emph{Liouville space} (operator space) is $\Bcal(\Hcal_{AB})$
equipped with the Hilbert--Schmidt inner product
\begin{equation}
\ip{A}{B} := \frac{1}{\dAB} \tr(A^\dagger B),
\label{eq:HS_inner}
\end{equation}
so that $\|A\|_{\rm HS}^2 = \ip{A}{A}$.
The \emph{Liouvillian superoperator} acts as
$\Liou[X] = \mathrm{ad}_H X = [H, X] = HX - XH$,
which is self-adjoint on $\Bcal(\Hcal_{AB})$ with respect to Eq.~\eqref{eq:HS_inner}.

\subsection{Operator norms}
\label{sec:S_norms}

We use three norms:
\begin{itemize}[leftmargin=*,label=\textbullet]\raggedright
\item Operator (spectral) norm: $\|A\|_{\rm op} = \sup_{\|v\|=1} \|Av\|$.
\item Frobenius (Hilbert--Schmidt) norm: $\|A\|_F = \sqrt{\tr(A^\dagger A)}$.
\item Trace norm: $\|A\|_1 = \tr\sqrt{A^\dagger A}$.
\end{itemize}
These satisfy $\norm{A}_{\rm op} \leq \norm{A}_F \leq \sqrt{r}\norm{A}_{\rm op}$
for rank-$r$ matrices $A$.

\subsection{Quantum channels and fidelity}
\label{sec:S_channels}

A quantum channel $\Phi:\Bcal(\Hcal)\to\Bcal(\Hcal')$
is a completely positive, trace-preserving (CPTP) map.
The transfer fidelity between input state $\rho_{\rm in}$ and
recovered state $\rho_{R'} = \Phi(\rho_{\rm in})$ is
$F = \tr(\rho_{\rm in}\,\rho_{R'})$
(for pure $\rho_{\rm in}$ this equals $\langle\psi|\rho_{R'}|\psi\rangle$).

\subsection{The Hayden--Preskill recovery channel and the accepted instrument}
\label{sec:S_instrument}

A successful $\Phi$-projection defines a completely positive, trace-non-increasing map.
Its trace gives the acceptance probability.
Specifically, the accepted branch of the protocol's $\Phi$-projection (Sec.~\ref{sec:interface})
is the completely positive, trace-non-increasing map
\begin{equation}
\begin{split}
\mathcal M^{\Ustar}_{\rm acc}(\rho_\psi)
={}& \tr_{AA'} \Bigl[
\bigl( \langle \Phi |_{BB'} \otimes \id \bigr)
\bigl( U_{AB} \otimes \Ustar_{A'B'} \bigr) \\
&\quad \times \bigl( \rho_\psi \otimes |\Phi\rangle\langle\Phi|_{BB'}
\otimes |\Phi\rangle\langle\Phi|_{A'R'} \bigr) \\
&\quad \times \bigl( U_{AB} \otimes \Ustar_{A'B'} \bigr)^{\dagger}
\bigl( | \Phi \rangle_{BB'} \otimes \id \bigr) \Bigr],
\end{split}
\label{eq:instrument}
\end{equation}
mapping input states on $A$ to (unnormalized) output states on $R'$, with
$p^{\rm acc} = \tr\,\mathcal M^{\Ustar}_{\rm acc}(\rho_\psi)$,
$w_{\rm acc} = \langle\psi|\mathcal M^{\Ustar}_{\rm acc}(\rho_\psi)|\psi\rangle$, and
$F^{\rm cond} = w_{\rm acc}/p^{\rm acc}$.
The single-outcome $\Phi$-projection is completely positive but not trace preserving.
All contraction arguments in these appendices
use only trace-non-increase of this instrument branch, on Hermitian inputs.

In the benchmark circuit, the probe register $B$ is fully collected.
For partial access, we split the scrambled registers into collected $(D,D')$
and discarded $(C,C')$ parts and project only $(D,D')$.

In the proofs below,
we also write $\mathcal{R}[\Ustar]\equiv\mathcal M^{\Ustar}_{\rm acc}$
for the same map in an equivalent explicit form.
The two expressions act on identical registers
with the same fully collected $\Phi$-projector,
since tracing $ABB'A'$ against $|\Phi\rangle\langle\Phi|_{BB'}$
is equivalent to applying $\langle\Phi|\cdots|\Phi\rangle$ followed by $\tr_{AA'}$.
Explicitly, for pure input $|\psi\rangle_A$,
\begin{equation}
\begin{split}
\mathcal{R}[\Ustar](\rho_{\rm in})
={}& \tr_{ABB'A'} \Bigl[
\bigl( \id_A \otimes | \Phi \rangle \langle \Phi |_{BB'} \otimes \id_{A'R'} \bigr) \\
&\quad \times \bigl( \id_{AB} \otimes \Ustar_{A'B'} \otimes \id_{R'} \bigr) \\
&\quad \times | \Psi_1 \rangle \langle \Psi_1 |
\bigl( \id_{AB} \otimes \Ustar_{A'B'}{}^\dagger \otimes \id_{R'} \bigr) \Bigr],
\end{split}
\label{eq:HP_channel}
\end{equation}
where $|\Psi_1\rangle = (e^{-iHt} \otimes \id_{A'B'R'}) |\Psi_0\rangle$ is the scrambled state.

\section{Exact Oracle Identities and the Kinematic Bound}
\label{sec:oracle_si}

This appendix supplements Secs.~\ref{sec:oracle_pair}, \ref{sec:sourcelimits},
and~\ref{sec:wacc} through direct contractions of the five-register circuit
in Fig.~\ref{fig:protocol}, independent of the stability theorems.
Appendix~\ref{sec:kinematic-proof} proves Lemma~\ref{lem:kinematic},
Proposition~\ref{prop:oracle_pair}, and the purity identity in Eq.~\eqref{eq:purity}
(derived as Eq.~\eqref{eq:oracle_purity_proof}),
and Appendix~\ref{sec:sym-proof} proves the symmetry ceiling in Eq.~\eqref{eq:sym_ceiling}
(restated as Lemma~\ref{lem:sym_ceiling}, Eq.~\eqref{eq:sym_ceiling_si}).

\subsection{Contraction of the five-register circuit}
\label{sec:kinematic-proof}

Let $U$ be the natural evolution and $V$ the decoder.
The state before the $\Phi$-projection is
\begin{equation}
| X \rangle
= ( U_{AB} \otimes V_{A'B'} )
| \psi \rangle_A
| \Phi \rangle_{BB'}
| \Phi \rangle_{A'R'}.
\end{equation}
After projecting $BB'$ onto $|\Phi\rangle$,
the unnormalized accepted state is
\begin{equation}
| \chi \rangle
= ( \langle \Phi |_{BB'} \otimes \mathbf 1) | X \rangle.
\end{equation}
We define
\begin{equation}
| v \rangle
= ( \mathbf 1_{AA'} \otimes \langle\psi|_{R'} ) | \chi \rangle,
\qquad
w_{\rm acc}
= \norm{ |v\rangle }^2.
\end{equation}
Thus, $w_{\rm acc}$ is the probability of acceptance multiplied by the conditional fidelity.

Using the normalized EPR states
\begin{equation}
| \Phi \rangle_{BB'}
= \frac{1}{\sqrt{d_B}}
\sum_n |n\rangle_B |n\rangle_{B'}
\end{equation}
and
\begin{equation}
\langle \psi |_{R'} | \Phi \rangle_{A'R'}
= \frac{1}{\sqrt{d_A}} | \bar\psi \rangle_{A'},
\end{equation}
we obtain
\begin{equation}
\begin{aligned}
| v \rangle
&= \frac{1}{d_B \sqrt{d_A}} \sum_{n,m}
\bigl( \langle m |_BU | \psi \rangle_A | n \rangle_B \bigr) \\
&\quad \otimes
\bigl( \langle m |_{B'} V | \bar\psi \rangle_{A'} | n \rangle_{B'} \bigr).
\end{aligned}
\label{eq:v_formula}
\end{equation}
The same indices $n$ and $m$ appear on both probe registers
because of the EPR preparation and $\Phi$-projection.

To simplify this expression, define
\begin{equation}
t_U
= U( |\psi\rangle_A \otimes \mathbf 1_B ),
\qquad
t_V
= V( |\bar\psi\rangle_{A'} \otimes \mathbf 1_{B'} ).
\end{equation}
These are isometries from the probe Hilbert space
to the corresponding joint system and probe spaces.
Their columns are orthonormal because $U$ and $V$ are unitary.

Next, we define
\begin{equation}
\Xi = t_U t_V^{\mathsf{T}},
\qquad
M = \tr_B \, \Xi,
\end{equation}
where the transpose is taken in the fixed computational basis. 
(We denote this auxiliary matrix by $\Xi$,
to avoid confusion with the $d_A^2\times d_A^2$ operator $K_V$ of Sec.~\ref{sec:grover}.)
In components,
\begin{equation}
M_{aj} = \sum_m \, \Xi_{(am),(jm)}.
\end{equation}
Equation~\eqref{eq:v_formula} then gives
\begin{equation}
v_{aj} = \frac{M_{aj}}{d_B\sqrt{d_A}}.
\label{eq:M_formula}
\end{equation}

\begin{proof}[Proof of Lemma~\ref{lem:kinematic}]
By the Cauchy--Schwarz inequality,
\begin{equation}
|M_{aj}|^2 \le d_B \sum_m \left| \Xi_{(am),(jm)} \right|^2.
\end{equation}
Summing over $a$ and $j$ gives
\begin{equation}
\norm{M}_F^2 \le d_B \norm{\Xi}_F^2.
\end{equation}
Since $t_U$ and $t_V$ are isometries,
\begin{equation}
\begin{split}
\norm{\Xi}_F^2
&= \norm{t_U t_V^{\mathsf{T}}}_F^2 \\
&\le \norm{t_U}_{\rm op}^2 \norm{t_V}_F^2 \\
&= d_B.
\end{split}
\end{equation}
Therefore,
\begin{equation}
w_{\rm acc}
= \frac{\norm{M}_F^2}{d_B^2 d_A}
\le \frac{1}{d_A}.
\end{equation}
This bound holds for any decoder $V$.
\end{proof}

\begin{proof}[Proof of Proposition~\ref{prop:oracle_pair} and Eq.~\eqref{eq:purity}]
For the oracle decoder $V = U^*$,
\begin{equation}
t_V
= U^*(|\bar\psi\rangle \otimes \mathbf 1_B)
= t_U^*.
\end{equation}
It follows that
\begin{equation}
\Xi
= t_U t_V^{\mathsf{T}}
= t_U t_U^\dagger
= \Pi,
\end{equation}
where
\begin{equation}
\Pi
= U\bigl( |\psi\rangle\langle\psi|_A \otimes \mathbf 1_B \bigr) U^\dagger
\end{equation}
is the orthogonal projector onto $U(|\psi\rangle_A\otimes\mathcal H_B)$.

Taking the partial trace over $B$ gives
\begin{equation}
M
= \tr_B \Pi
= d_B \sigma_A(t),
\end{equation}
where
\begin{equation}
\sigma_A(t)
= \tr_B \left[
U\left( |\psi\rangle\langle\psi|_A \otimes \frac{\mathbf 1_B}{d_B} \right)
U^\dagger \right].
\end{equation}
Since $\sigma_A(t)$ is a density operator,
Eq.~\eqref{eq:M_formula} gives
\begin{equation}
w_{\rm acc}^{\rm oracle}
= \frac{\norm{M}_F^2}{d_B^2 d_A}
= \frac{\tr [\sigma_A(t)^2]}{d_A}.
\label{eq:oracle_purity_proof}
\end{equation}

To obtain the acceptance probability,
we leave the index $r$ of $R'$ uncontracted.
Define
\begin{equation}
t_U^{(r)}
= U(|r\rangle_A \otimes \mathbf 1_B).
\end{equation}
The corresponding accepted amplitude is
\begin{equation}
\chi^{(r)}
= \frac{1}{d_B\sqrt{d_A}}
\tr_B \left[ t_U \left(t_U^{(r)}\right)^\dagger \right].
\end{equation}
Using the reduced channel
\begin{equation}
\Lambda_t(X)
= \tr_B \left[
U\left( X \otimes \frac{\mathbf 1_B}{d_B} \right)
U^\dagger \right],
\end{equation}
we find
\begin{equation}
\chi^{(r)}
= \frac{1}{\sqrt{d_A}}
\Lambda_t(|\psi\rangle\langle r|).
\end{equation}
Summing the squared norms over $r$ gives
\begin{equation}
p^{\rm acc}
= \sum_r \norm{\chi^{(r)}}_F^2
= \frac{1}{d_A} \sum_r
\norm{\Lambda_t(|\psi\rangle\langle r|)}_F^2.
\label{eq:oracle_pacc_proof}
\end{equation}
Together with the purity identity,
this proves the exact oracle formulas.
\end{proof}

The purity identity has three useful consequences.

First, the kinematic bound is saturated
whenever $\sigma_A(t)$ remains pure.
In that case,
$\tr[\sigma_A(t)^2] = 1$ and
$w_{\rm acc}^{\rm oracle} = 1/d_A$.
Trivial dynamics provides one example (Table~\ref{tab:limits}).

Second, in the strongly scrambling limit,
$\sigma_A(t) \to \mathbf 1_A/d_A$.
Therefore,
\begin{equation}
w_{\rm acc}^{\rm oracle}
\longrightarrow
\frac{1}{d_A^2}.
\end{equation}
When $F^{\rm cond}\to1$,
this reproduces the Yoshida--Kitaev acceptance probability
$1/d_A^2$~\cite{yoshida2017efficient}.

Third, the difference between the kinematic bound
and the oracle accepted overlap (Eq.~\eqref{eq:delta_def}) is
\begin{equation}
\delta_{\rm acc}
= \frac{1 - \tr[\sigma_A(t)^2]}{d_A}.
\end{equation}
It is determined by the linear entropy of
the evolved reduced state $\sigma_A(t)$.
This relates the loss in accepted overlap
to the mixing of the natural system
under the probe-averaged dynamics.
Related purity-based measures of decoding
have been studied for random and dual-unitary circuits~\cite{rampp2023hayden}.

Finally, the exact oracle identities are verified numerically
to within $2 \times 10^{-15}$ at both benchmark points
in Appendix~\ref{sec:numdetails}.

\subsection{Symmetry ceiling for the full circuit}
\label{sec:sym-proof}

Symmetries can limit the fidelity of quantum state recovery.
General bounds on recovery under symmetry
were derived by Tajima and Saito~\cite{tajima2021universal}.
Nakata, Wakakuwa, and Koashi studied the Hayden--Preskill protocol
with conserved quantities~\cite{nakata2023black}.
Here we derive a fidelity bound for the complete HPYK circuit,
including the decoder and $\Phi$-projection.

\begin{lemma}[Symmetry ceiling]
\label{lem:sym_ceiling}
Let $\{P_s\}$ be mutually orthogonal projectors
on the natural-system register $A$ satisfying
$\sum_s P_s = \id_A$.
Assume that the projectors are real symmetric
in the computational basis used for the EPR pairs
and that the following conditions hold.

\begin{enumerate}[label=(\alph*),leftmargin=2.1em,itemsep=1pt,topsep=2pt]
\item The Hamiltonian preserves each sector,
\begin{equation}
[H,P_s\otimes\id_B] = 0.
\end{equation}

\item The decoder also preserves each sector,
\begin{equation}
[V,P_s\otimes\id_{B'}] = 0.
\end{equation}
The oracle decoder $V=e^{+iH^*t}$ satisfies
this condition because the projectors are real.

\item The $\Phi$-projection acts only on $BB'$ and
therefore commutes with all operators on $AA'R'$.

\item The acceptance probability is nonzero,
$p^{\rm acc} > 0$.
\end{enumerate}

Then the normalized accepted state on $R'$ is
block diagonal with respect to $\{P_s\}$.
For an input state $|\psi\rangle$,
its conditional fidelity satisfies
\begin{equation}
F^{\rm cond}(\psi)
\le \max_s q_s,
\qquad
q_s
= \langle \psi | P_s | \psi \rangle.
\label{eq:sym_ceiling_si}
\end{equation}
\end{lemma}

\begin{proof}[Proof of Lemma~\ref{lem:sym_ceiling}]
Choose distinct real numbers $\lambda_s$ and define
\begin{equation}
Z = \sum_s \lambda_s P_s.
\end{equation}
Since the projectors are real symmetric,
$Z^{\mathsf{T}} = Z$.
For the maximally entangled state on $A'R'$,
the transpose identity in Eq.~\eqref{eq:identity} gives
\begin{equation}
(Z_{A'} - Z_{R'}) | \Phi \rangle_{A'R'} = 0.
\end{equation}
Thus, $Z_{A'}-Z_{R'}$ annihilates the initial five-register state.

By assumption (b),
$Z_{A'}$ commutes with the decoder $V$.
It also commutes with the natural evolution $U_{AB}$
because they act on different registers.
The operator $Z_{R'}$ commutes with both unitaries,
and assumption (c) ensures that
the $\Phi$-projection preserves these commutation relations.
Therefore, $Z_{A'}-Z_{R'}$ also annihilates
the unnormalized accepted state $|\chi\rangle$.
Since the eigenvalues $\lambda_s$ are distinct,
the sector labels of $A'$ and $R'$ must agree.
Hence
\begin{equation}
|\chi\rangle
= \sum_s
\left( \id_A \otimes P_s^{A'} \otimes P_s^{R'} \right)
|\chi\rangle.
\end{equation}

When $A$ and $A'$ are traced out,
terms involving different sectors vanish
because $P_sP_{s'} = 0$ for $s \ne s'$.
The reduced accepted state on $R'$ is therefore block diagonal,
\begin{equation}
\tilde\rho_{R'}
= \sum_s P_s \tilde\rho_{R'} P_s.
\end{equation}
Since $p^{\rm acc} > 0$,
we can write the normalized state as
\begin{equation}
\hat\rho_{R'} = \sum_s r_s \hat\rho_s,
\qquad
r_s \ge 0,
\qquad
\sum_s r_s = 1,
\end{equation}
where each density operator $\hat\rho_s$ is supported in sector $s$.
Because $\hat\rho_s \le \id$, we have
\begin{equation}
\begin{split}
\langle\psi|\hat\rho_s|\psi\rangle
&= \langle\psi|P_s\hat\rho_sP_s|\psi\rangle \\
&\le \langle\psi|P_s|\psi\rangle \\
&= q_s.
\end{split}
\end{equation}
It follows that
\begin{equation}
\begin{split}
F^{\rm cond}(\psi)
&= \langle\psi|\hat\rho_{R'}|\psi\rangle \\
&\le \sum_s r_s q_s \\
&\le \max_s q_s.
\end{split}
\end{equation}
This proves the lemma.
\end{proof}

The condition on the decoder is essential.
Replacing the oracle decoder with a Haar-random unitary on $A'B'$
generally destroys the block structure.
In the Dicke benchmark,
the trace norm of the off-block part increases
from approximately $10^{-16}$ to $10^{-1}$.
By contrast, for the oracle decoder,
the block structure is preserved.
We verify this numerically
for the Dicke model with $N=2$, $g=2$,
and $n_{\rm cav} = 6,18$.
For all tested times $t = 1,5,20,73$ and three random input states,
the off-block trace norm is below $10^{-14}$.
The fidelity bound in Eq.~\eqref{eq:sym_ceiling_si}
is also satisfied in every case
(Secs.~\ref{sec:oracle_curve_numerics} and~\ref{sec:grover_numerics},
and Appendix~\ref{sec:app_amp_figs}).

\section{The Hayden--Preskill Channel as a Degenerate Petz Recovery Map}
\label{sec:petz}

In support of the theoretical framework
in Secs.~\ref{sec:interface} and~\ref{sec:grover_effect},
this appendix relates the HPYK circuit to Petz recovery.
Appendix~\ref{sec:petz-intuition} reviews the Petz recovery map
and its flat-spectrum (Petz-lite) reduction,
and Appendix~\ref{sec:petz-circuit} relates the unamplified HPYK circuit
to the adjoint channel established in
Refs.~\cite{nakayama2023petzlite,li2024projective,yoshida2017efficient}.
Appendix~\ref{sec:petz-polar} then proves that the ideal polar spectral filter
gives the exact Petz output for the maximally mixed reference state
(Lemma~\ref{lem:polar_Petz}),
following the approach of Refs.~\cite{gilyen2022petz,zhao2026petz},
and Appendix~\ref{sec:petz-general} summarizes the limits of the unamplified circuit
for general spectra and reference states.

\subsection{The Petz map and its degenerate form}
\label{sec:petz-intuition}

For a quantum channel $\mathcal N$ and a reference state $\sigma$,
the Petz recovery map~\cite{petz1986sufficient} acting on an output operator $Y$ is
\begin{equation}
\mathcal P_{\mathcal N,\sigma}(Y)
=
\sigma^{1/2}
\mathcal N^\dagger
\left(
\mathcal N(\sigma)^{-1/2}
Y
\mathcal N(\sigma)^{-1/2}
\right)
\sigma^{1/2},
\label{eq:petz_def}
\end{equation}
where $\mathcal N^\dagger$ is the Hilbert--Schmidt adjoint of $\mathcal N$.
The inverses are taken on the support of $\mathcal N(\sigma)$.

The reference state $\sigma$ plays the role of a prior
in a quantum analog of Bayes' rule.
The inverse square roots correct for the output state $\mathcal N(\sigma)$,
while the outer factors account for the reference state.
The adjoint channel alone does not include these corrections.

We take the maximally mixed reference state $\tau_A = \id_A/d_A$,
so the outer factors reduce to $1/\sqrt{d_A}$.
Let $\Pi$ project onto the support of $\mathcal N(\tau_A)$
and let $r = \operatorname{rank} \mathcal N(\tau_A)$.
If $\mathcal N(\tau_A) = \Pi/r$,
its inverse square root is $\sqrt{r}\,\Pi$ on this support.
For any $Y$ supported there,
the Petz map becomes
\begin{equation}
\mathcal P_{\mathcal N,\tau_A}(Y)
=
\frac{r}{d_A}
\mathcal N^\dagger(Y).
\label{eq:petz_lite}
\end{equation}
This equality is exact under the stated flat-spectrum and support conditions.
For a nearly flat spectrum,
replacing the inverse square root by a scalar is an approximation.
This simplified recovery map is known as Petz-lite.
Nakayama, Miyata, and Ugajin studied it
for Haar-random Hayden--Preskill dynamics
and the Sachdev--Ye--Kitaev model~\cite{nakayama2023petzlite}.

For the Hayden--Preskill channel $\mathcal N: A \to DD'$,
the rank of $\mathcal N(\tau_A)$ is at most $d_A^2$.
Indeed, the joint state before discarding the output of $A$ has rank $d_A$,
and tracing out a $d_A$-dimensional system increases rank
by at most a factor of $d_A$.
When $d_B > d_A$,
the output space $DD'$ has dimension $d_B^2 > d_A^2$.
Thus the output cannot be maximally mixed on the entire space.
Equation~\eqref{eq:petz_lite} requires flatness only on the support.

\subsection{The HPYK circuit and the adjoint channel}
\label{sec:petz-circuit}

Nakayama et al.~\cite{nakayama2023petzlite}
showed that the Yoshida--Kitaev recovery circuit
implements the adjoint of the Hayden--Preskill channel,
up to a constant factor and an isomorphism of the output register.
This relation follows from the transpose identity in Eq.~\eqref{eq:identity}
for maximally entangled states and does not require scrambling.
Li and Wang obtained the same identification in Ref.~\cite{li2024projective}.

To define the channel $\mathcal N$,
we first introduce the isometry
$W: \mathcal H_A \to \mathcal H_A \otimes \mathcal H_B \otimes \mathcal H_{B'}$
given by
\begin{equation}
\begin{aligned}
W\ket{\psi}
&= \frac{1}{\sqrt{d_B}} \sum_{b,c}
\bigl( U_{bc} \ket{\psi} \bigr)_A \otimes \ket{b}_B \ket{c}_{B'}, \\
U_{bc}
&= \bra{b}_B U \ket{c}_B,
\end{aligned}
\label{eq:W_def}
\end{equation}
which describes the natural evolution $U$ acting on $A$
and on the probe half $B$ of the EPR pair $BB'$
($c$ is the initial and $b$ the final probe index).
It is an isometry because $\sum_{b,c} U_{bc}^\dagger U_{bc} = d_B\,\id_A$.
The channel $\mathcal N$ maps the natural-system input to the collected registers $(D,D')=(B,B')$
(written $DD'=BB'$ below, with $D = B$ and $D'=B'$).
It is obtained by tracing out the output of $A$,
\begin{equation}
\mathcal N(\rho) := \tr_A \bigl[ W \rho W^\dagger \bigr],
\label{eq:N_def}
\end{equation}
and $\mathcal N^\dagger$ is its Hilbert--Schmidt adjoint.
Here $\tau_A = \id_A/d_A$ is the maximally mixed reference state.

The unnormalized state delivered in $R'$ by the unamplified HPYK circuit is exactly
\begin{equation}
\tilde\rho_{R'}
= \frac{1}{d_A} \mathcal N^\dagger \mathcal N(\rho).
\label{eq:petz_adjoint_exact}
\end{equation}
For a pure input
$\rho = |\psi\rangle\langle\psi|$,
the acceptance probability and conditional fidelity are
\begin{equation}
p^{\rm acc}
= \tr [ \mathcal N(\rho) \mathcal N(\tau_A) ]
\end{equation}
and
\begin{equation}
F^{\rm cond}
= \frac{\tr[\mathcal N(\rho)^2]}{d_A p^{\rm acc}}.
\end{equation}
These expressions agree with Eq.~\eqref{eq:oracle_pair}.
We also verify Eq.~\eqref{eq:petz_adjoint_exact}
numerically against the five-register circuit to within $10^{-14}$.

Equation~\eqref{eq:petz_adjoint_exact} holds for any unitary evolution $U$.
No scrambling assumption is needed for this identity.
However, approximating the Petz map by the adjoint channel
requires the additional flat-spectrum condition described above.

For the Dicke benchmark with $d_B = 6$,
the Petz recovery fidelity is $F_{\rm Petz} = 0.874$.
The HPYK and Petz fidelities can be compared through the algebraic identity
\begin{equation}
\begin{split}
1 - F_{\rm HPYK}
&= (1 - F_{\rm Petz}) + (F_{\rm Petz} - F_{\rm HPYK}) \\
&= 0.126 + 0.200.
\end{split}
\end{equation}
The first term is the infidelity of Petz recovery
and the second is the fidelity difference between the two decoders.
This is an algebraic decomposition,
not a separation into independent physical errors.

Note that the Petz map is not generally
the optimal recovery map~\cite{barnum2002reversing,gilyen2022petz}.
Meanwhile,
a numerical comparison of the HPYK and Petz fidelities over time for the Dicke benchmark
is provided in Appendix~\ref{sec:numdetails} (see Fig.~\ref{fig:timeavg_petz}).

\subsection{The polar filter and the Petz map}
\label{sec:petz-polar}

The polar spectral filter introduced in Sec.~\ref{sec:grover_effect}
gives exactly the Petz recovery output for the maximally mixed reference state.
Related connections were studied
in Refs.~\cite{utsumi2026explicit,zhao2026petz,lloyd2020quantum}.
Importantly, this result holds even when the Choi spectrum is not flat.

We use the oracle decoder $V = \Ustar$ and the positive operator $K = K_V$
defined in Eq.~\eqref{eq:KV_def}.
In the basis of $A'R'$,
its explicit form is
\begin{equation}
\begin{aligned}
K
&= \frac{1}{d_A d_B} \sum_{b,c}
\dket{U_{bc}^{\dagger}} \dbra{U_{bc}^{\dagger}}, \\
\dket{U_{bc}^{\dagger}}
&= \sum_x
\ket{x}_{A'} \otimes U_{bc}^\dagger \ket{x}_{R'}.
\end{aligned}
\label{eq:petz_K_explicit}
\end{equation}
The vectors $\dket{U_{bc}^{\dagger}}$ are vectorized probe blocks and need not be orthogonal.
The double ket follows Eq.~\eqref{eq:vectorization}.
If $S$ swaps the two $d_A$-dimensional factors, then
$\dket{U_{bc}^{\dagger}} = S\,\overline{\dket{U_{bc}}}$.
Thus $K = S\,\overline{\omega_t}\,S$
(proved in Appendix~\ref{sec:grover_SI_proof}),
where $\omega_t$ is the normalized Choi state of the reduced channel $\Lambda_t$.
Hence the eigenvalues of $K$ are the Choi eigenvalues $s_k = \sin^2\theta_k$.
The unamplified accepted vector is $\ket{\varphi_0}$ of Eq.~\eqref{eq:grover_closed}.
The polar filter acts on $A'R'$ as $K^{-1/2}$
and changes the spectral weight from $s_k$ to $\sqrt{s_k}$.
The channel $\mathcal N$ is defined in Eq.~\eqref{eq:N_def}.

\begin{lemma}[Polar output as the Petz map]
\label{lem:polar_Petz}
For any unitary $U$ and any input state $\rho$ on $A$,
consider the polar-filtered vector
\begin{equation}
| \varphi_{\rm pol} \rangle
= (\id_A \otimes K^{-1/2}) |\varphi_0\rangle.
\label{eq:petz_polar_vector}
\end{equation}
The inverse square root is the pseudoinverse on the support of $K$.
The resulting state delivered in $R'$ is
\begin{equation}
\begin{split}
\tilde\rho_{\rm pol}(\rho)
&=
\frac{1}{d_A}
\mathcal N^\dagger
\left(
\mathcal N(\tau_A)^{-1/2}
\mathcal N(\rho)
\mathcal N(\tau_A)^{-1/2}
\right) \\
&=
\mathcal P_{\mathcal N,\tau_A}
\bigl( \mathcal N(\rho) \bigr).
\end{split}
\label{eq:polar_petz_identity}
\end{equation}
The inverse of $\mathcal N(\tau_A)$ is taken on its support.
For the outputs $\mathcal N(\rho)$ considered here,
the recovered state has unit trace.
\end{lemma}

\begin{proof}[Proof of Lemma~\ref{lem:polar_Petz}]
We use an operator-Schmidt decomposition of the isometry $W$ in Eq.~\eqref{eq:W_def}.
First write
\begin{equation}
W = \frac{1}{\sqrt{d_B}} \sum_e U_e \otimes \ket{e},
\end{equation}
where $e = (b,c)$ labels the basis $\ket{b}_B\ket{c}_{B'}$ of $BB'=DD'$
and $U_e := U_{bc} = \bra{b}_B U \ket{c}_B$ acts on the system register $A$.
The $U_e$ are generally not unitary.
We use $c$ for the probe-input index to distinguish it from the discarded register $C$.
Treating the operator space on $A$ as a Hilbert space with Hilbert--Schmidt inner product,
we obtain the operator-Schmidt decomposition
\begin{equation}
W = \sqrt{d_A} \sum_k \sqrt{s_k} \, u_k \otimes |e_k\rangle,
\end{equation}
where
\begin{equation}
\tr( u_k^\dagger u_l ) = \delta_{kl},
\qquad
\langle e_k | e_l \rangle = \delta_{kl},
\qquad
\sum_k s_k = 1.
\end{equation}

Orthogonality of the Schmidt operators gives
\begin{equation}
\mathcal N(\tau_A)
= \sum_k s_k | e_k \rangle \langle e_k |
\end{equation}
and
\begin{equation}
\mathcal N(\rho)
= d_A \sum_{k,l} \sqrt{s_k s_l} \,
\tr( u_k \rho u_l^\dagger )
| e_k \rangle \langle e_l |.
\end{equation}
The adjoint channel acts as
\begin{equation}
\mathcal N^\dagger(Y)
= d_A \sum_{k,l} \sqrt{s_ks_l} \,
\langle e_k | Y | e_l \rangle u_k^\dagger u_l.
\end{equation}
The support of $\mathcal N(\rho)$ is contained in
the support of $\mathcal N(\tau_A)$.
The inverse square roots in Eq.~\eqref{eq:petz_def} cancel
the factors $\sqrt{s_ks_l}$ in $\mathcal N(\rho)$.
Applying the adjoint channel then gives
\begin{equation}
\mathcal P_{\mathcal N,\tau_A}\bigl( \mathcal N(\rho) \bigr)
= d_A \sum_{k,l} \sqrt{s_k s_l} \,
\tr( u_k \rho u_l^\dagger) u_k^\dagger u_l.
\label{eq:petz_spectral_output}
\end{equation}

We now evaluate the polar filter using the spectral decomposition
of the same operator $K$ defined in Eq.~\eqref{eq:petz_K_explicit}:
\begin{equation}
K = \sum_k s_k |f_k\rangle \langle f_k|,
\end{equation}
where
\begin{equation}
|f_k\rangle
= \sum_{p,X} \overline{(u_k)_{pX}} \,
|p\rangle_{A'} |X\rangle_{R'}.
\end{equation}
The vectors $|f_k\rangle$ are orthonormal.
Indeed, the Schmidt decomposition gives
$U_e = \sqrt{d_A d_B} \sum_k \sqrt{s_k} \langle e|e_k\rangle u_k$.
Substitution into Eq.~\eqref{eq:petz_K_explicit}
and orthogonality of the environment vectors
yield the displayed spectral decomposition of $K$.
This is the same $K_V$ used in Sec.~\ref{sec:grover}.

The unamplified accepted vector is
\begin{equation}
|\varphi_0\rangle
= \sqrt{d_A} \sum_a
|a\rangle \otimes K |a,\psi\rangle.
\end{equation}
Applying $\id_A\otimes K^{-1/2}$ on the support
of $K$ replaces $K$ by $K^{1/2}$ and gives
\begin{equation}
|\varphi_{\rm pol}\rangle
= \sqrt{d_A} \sum_a
|a\rangle \otimes K^{1/2} |a,\psi\rangle.
\end{equation}
Tracing out the first register and $A'$ gives
\begin{equation}
\begin{split}
\tilde\rho_{\rm pol}(\rho)
&= d_A \tr_{A'} \left[
K^{1/2} (\id_{A'}\otimes\rho) K^{1/2} \right] \\
&= d_A \sum_{k,l} \sqrt{s_ks_l} \,
\langle f_k| \id_{A'} \otimes \rho |f_l\rangle
\tr_{A'}(|f_k\rangle\langle f_l|).
\end{split}
\label{eq:polar_spectral_output}
\end{equation}
Using
\begin{equation}
\langle f_k| \id_{A'} \otimes \rho |f_l\rangle
= \tr (u_k \rho u_l^\dagger)
\end{equation}
and
\begin{equation}
\tr_{A'}(|f_k\rangle \langle f_l|)
= u_k^\dagger u_l,
\end{equation}
we obtain
\begin{equation}
\tilde\rho_{\rm pol}(\rho)
= d_A \sum_{k,l} \sqrt{s_ks_l} \,
\tr (u_k \rho u_l^\dagger) u_k^\dagger u_l.
\end{equation}
This is identical to Eq.~\eqref{eq:petz_spectral_output}.

Finally,
the equality extends to mixed inputs by linearity.
To see trace preservation,
let $\Pi$ project onto the support of $\mathcal N(\tau_A)$.
Then
$\Pi\mathcal N(\rho)\Pi = \mathcal N(\rho)$,
and the Petz output has trace
$\tr[\Pi\mathcal N(\rho)] = 1$.
\end{proof}

The identity holds for any unitary $U$.
It does not require strong scrambling,
a flat Choi spectrum, or nondegenerate eigenvalues.

However,
the ideal polar filter is not obtained simply by repeating Grover iterations.
In each Jordan block,
Grover changes the acceptance amplitude to $\sin[(2m+1)\theta_k]$,
which generally oscillates with $m$.
The polar filter instead makes the acceptance amplitude unity for each nonzero block
and requires an appropriate singular-value transformation.

Finally,
we verify the identity numerically for random complex input states
and Haar-random unitaries with
\begin{equation}
(d_A,d_B)
=
(4,12),\ (4,6),\ (4,3),\ (4,2),\ (8,24).
\end{equation}
The outputs agree to machine precision,
including cases where $K$ is rank deficient.
For $d_A = 4$, its ranks are
$9$ and $4$ at $d_B=3$ and $d_B=2$,
respectively.

\subsection{Limits of the degenerate case}
\label{sec:petz-general}

The unamplified HPYK circuit implements the adjoint channel up to a scalar factor,
not the general Petz map.
For the maximally mixed reference state,
its normalized accepted output equals the Petz output
when $\mathcal N(\tau_A)$ is flat on its support.
By contrast,
for a general reference state $\sigma$,
the outer factors $\sigma^{1/2}$ are not scalar
and are absent from the HPYK circuit.
Even for $\sigma = \tau_A$,
a nonflat $\mathcal N(\tau_A)$ requires
the inner weights $\mathcal N(\tau_A)^{-1/2}$.
The adjoint channel does not apply these weights,
whereas the ideal polar filter does.

The nonflat spectrum reflects the specific dynamics
and can help explain differences between HPYK and Petz
fidelities in the Dicke benchmark.
It should not be confused with structural information loss,
which no recovery operation can undo.
The dynamical limitations are discussed in Sec.~\ref{sec:sourcelimits},
with an example in Fig.~\ref{fig:oracle_curve}.

Consequently,
the full Petz map generally requires additional operator-dependent transformations.
The unamplified HPYK circuit avoids this cost
but need not achieve the same conditional fidelity.

\section{Proofs for the Amplified Protocol}
\label{sec:grover_SI}

This appendix provides the detailed proofs
supporting the amplified protocol investigated
in Secs.~\ref{sec:grover} and~\ref{sec:grover_effect}.
Appendix~\ref{sec:grover_SI_proof} proves the spectral reduction
of the amplified circuit (Theorem~\ref{thm:grover_reduction}),
Appendix~\ref{sec:grover_SI_filter} derives its input-averaged acceptance
and spectral-filter properties,
Appendix~\ref{sec:grover_SI_universal} establishes the universal lower bound
on the input-averaged acceptance probability in Eq.~\eqref{eq:grover_universal},
and Appendix~\ref{sec:grover_SI_sym} extends the symmetry ceiling
to the amplified circuit (Lemma~\ref{lem:sym_ceiling_grover}).

\subsection{Proof of Theorem~\ref{thm:grover_reduction} (spectral reduction)}
\label{sec:grover_SI_proof}

With the system and probe dimensions $d_A$ and $d_B$,
we write $U = e^{-iHt}$ and use the probe blocks $U_{bc} = \langle b|_B U |c\rangle_B$
and $V_{bc} = \langle b|_{B'}V|c\rangle_{B'}$ of Eq.~\eqref{eq:blocks_def},
where $c$ is the input probe index and $b$ is the output probe index.
Both $U_{bc}$ and $V_{bc}$ are $d_A \times d_A$ matrices.

\begin{proof}[Proof of Theorem~\ref{thm:grover_reduction}]
We first consider an arbitrary decoder $V$.
The amplification circuit uses the two projectors
\begin{equation}
P_V = V \Pi V^\dagger,
\qquad
P_D = \ket{\Phi} \bra{\Phi}_{BB'} \otimes \id,
\end{equation}
where
\begin{equation}
\Pi = |\Phi\rangle \langle\Phi|_{A'R'} \otimes \id_{ABB'}.
\end{equation}
The Jordan decomposition of these projectors gives
two-dimensional blocks with angles $\theta_k$~\cite{halmos1969two}.
Each Grover round produces a rotation by $2\theta_k$,
as derived by Yoshida and Kitaev~\cite{yoshida2017efficient}.

The initial state satisfies
\begin{equation}
P_V |\Psi_{\rm in}\rangle
= |\Psi_{\rm in}\rangle.
\end{equation}
This follows because the initial EPR pair belongs to the range of $\Pi$,
and $U_{AB}$ commutes with $\Pi$.
The initial circuit includes the corresponding application of $V$.
Consequently, the Jordan decomposition applies for any decoder $V$,
including a learned decoder.

We next determine the Jordan angles.
Every vector in the range of $P_V$ can be written as
\begin{equation}
V\bigl(\ket{\Phi}_{A'R'} \otimes \ket{\xi}_{ABB'}\bigr),
\end{equation}
with $\ket{\xi}\in\mathcal H_{ABB'}$ arbitrary,
and its norm is $\norm{\ket{\xi}}$.
Applying the projector $P_D$ and keeping only the amplitude of $\ket{\Phi}_{BB'}$
gives the acceptance map
\begin{equation}
T\ket{\xi}
= \bra{\Phi}_{BB'} \, V\bigl( \ket{\Phi}_{A'R'} \otimes \ket{\xi} \bigr),
\end{equation}
so that $\norm{P_DV(\ket{\Phi}\otimes\ket{\xi})} = \norm{T\ket{\xi}}$.
The singular values of $P_D$ restricted to ${\rm ran}\,P_V$,
that is, of $P_DP_V$, are therefore those of $T$.
Neither $V$ nor the $\Phi$-projection acts on $A$,
so $T = \id_A \otimes \ell_V$ with $\ell_V$ the map of Eq.~\eqref{eq:ellV_physical},
acting on $BB'$ alone.

Its matrix elements follow by direct contraction.
Take $\ket{\xi}=\ket{b}_B\ket{c}_{B'}$ and expand
$\ket{\Phi}_{A'R'} = d_A^{-1/2} \sum_y \ket{y}_{A'} \ket{y}_{R'}$.
Then
\begin{equation}
V\bigl( \ket{y}_{A'} \ket{c}_{B'} \bigr)
= \sum_{x',b'} \bra{x',b'} V \ket{y,c} \, \ket{x'}_{A'} \ket{b'}_{B'},
\end{equation}
and the bra $\bra{\Phi}_{BB'} = d_B^{-1/2} \sum_{b'} \bra{b'}_B \bra{b'}_{B'}$
keeps only $b' = b$.
This gives
\begin{equation}
\begin{aligned}
\ell_V\ket{b,c}
&= \frac{1}{\sqrt{d_Ad_B}} \sum_{x',y}
\bra{x',b} V \ket{y,c} \, \ket{x'}_{A'} \ket{y}_{R'} \\
&= \frac{\dket{V_{bc}^{\mathsf{T}}}}{\sqrt{d_A d_B}},
\end{aligned}
\end{equation}
which is Eq.~\eqref{eq:ellV_def},
with $V_{bc} = \bra{b}_{B'} V \ket{c}_{B'}$ the probe block of Eq.~\eqref{eq:blocks_def}.
Consequently $\ell_V\ell_V^\dagger = K_V$ of Eq.~\eqref{eq:KV_def},
whose eigenvalues are $s_k = \sin^2\theta_k$,
and the nonzero singular values of $P_D P_V$ are $\sin\theta_k$,
each with an additional $d_A$-fold degeneracy coming from the natural-system register $A$.
Thus the Jordan angles are determined by the $d_A^2 \times d_A^2$ matrix $K_V$.

We now specialize to the oracle decoder $V = U^*$ and derive the closed form.
The decoder blocks satisfy $V_{bc} = \overline{U_{bc}}$.
Using the Bell overlap and the transpose identity,
we obtain
\begin{equation}
\begin{split}
\ket{\varphi_0}
&= \frac{1}{d_B} \sum_{b,c}
U_{bc}\ket{\psi}_A \otimes (\id\otimes U_{bc}^\dagger)
\ket{\Phi}_{A'R'} \\
&= \frac{1}{d_B\sqrt{d_A}} \sum_{b,c}
U_{bc}\ket{\psi}_A \otimes \dket{U_{bc}^{\dagger}},
\end{split}
\label{eq:SI_phi0}
\end{equation}
where
\begin{equation}
\dket{U_{bc}^{\dagger}}
= \sum_x \ket{x}_{A'} \otimes U_{bc}^\dagger \ket{x}_{R'}.
\end{equation}
Next, define
\begin{equation}
K = \frac{1}{d_A d_B} \sum_{b,c}
\dket{U_{bc}^{\dagger}} \dbra{U_{bc}^{\dagger}}.
\end{equation}
Since
\begin{equation}
\dbra{U_{bc}^{\dagger}}
\bigl( \ket{a}_{A'} \ket{\psi}_{R'} \bigr)
= \bra{a}U_{bc}\ket{\psi},
\end{equation}
Eq.~\eqref{eq:SI_phi0} becomes
\begin{equation}
\ket{\varphi_0}
= \sqrt{d_A} \sum_a
\ket{a}_A \otimes K\bigl( \ket{a}_{A'} \ket{\psi}_{R'} \bigr).
\end{equation}
This is the $m=0$ case of Eq.~\eqref{eq:grover_closed}.
This $K$ coincides with the operator $K_V = \ell_V\ell_V^\dagger$
of Eq.~\eqref{eq:KV_def} for $V = \Ustar$:
the decoder blocks are $V_{bc} = \overline{U_{bc}}$,
and the EPR transpose identity in Eq.~\eqref{eq:identity},
$(\overline{M}\otimes\id)\sum_y\ket{y}\ket{y} = \sum_y\ket{y}\otimes M^\dagger\ket{y}$,
gives $\dket{V_{bc}^{\mathsf{T}}} = \dket{U_{bc}^{\dagger}}$.

We next relate $K$ to the Choi state of the reduced channel
\begin{equation}
\Lambda_t(\rho)
= \frac{1}{d_B} \sum_{b,c} U_{bc} \rho U_{bc}^\dagger.
\end{equation}
Its normalized Choi state is
\begin{equation}
\omega_t
= \frac{1}{d_A d_B} \sum_{b,c}
\dket{U_{bc}} \dbra{U_{bc}},
\end{equation}
where the double kets follow Eq.~\eqref{eq:vectorization}.
The vectorization identity gives
\begin{equation}
\dket{U_{bc}^{\dagger}}
= S \, \overline{\dket{U_{bc}}}.
\end{equation}
Therefore,
\begin{equation}
K = S \, \overline{\omega_t} \, S.
\label{eq:SI_Komega}
\end{equation}
Complex conjugation and the swap preserve the eigenvalues of a Hermitian matrix.
Consequently,
\begin{equation}
\operatorname{spec} K = \operatorname{spec} \omega_t,
\qquad
\tr K = 1,
\end{equation}
and
\begin{equation}
\operatorname{rank} K
\le \min(d_A^2,d_B^2).
\end{equation}

We now show that the oracle initial state has no dark component.
Let $|f_k\rangle$ be an eigenvector of $K$ with eigenvalue $s_k > 0$.
The weights of the populated Jordan blocks are
\begin{equation}
w_k = d_A s_k \sum_a |\langle f_k|a,\psi\rangle|^2.
\end{equation}
Because $\Lambda_t$ is trace preserving,
the appropriate input marginal of its Choi state is maximally mixed.
Equation~\eqref{eq:SI_Komega} therefore gives
\begin{equation}
\tr_{A'} K = \frac{\id_{R'}}{d_A}.
\end{equation}
It follows that
\begin{equation}
\begin{split}
\sum_k w_k
&= d_A \sum_a \langle a,\psi|K|a,\psi\rangle \\
&= d_A \langle\psi| \tr_{A'} K |\psi\rangle \\
&= 1.
\end{split}
\end{equation}
Thus, the initial state has no weight in Jordan blocks with $s_k = 0$.

In a populated Jordan block,
the accepted amplitude changes from $\sin\theta_k$ to $\sin[(2m+1)\theta_k]$
after $m$ rounds.
The corresponding factor is
\begin{equation}
\frac{\sin[(2m+1)\theta_k]}{\sin\theta_k}
= \frac{G_m(s_k)}{s_k},
\end{equation}
where
\begin{equation}
G_m(s)
= \sqrt{s} \, \sin\left[ (2m+1)\arcsin\sqrt{s} \right].
\end{equation}
This proves the closed form in Eq.~\eqref{eq:grover_closed}.
\end{proof}

\subsection{Input averaging and spectral-filter properties}
\label{sec:grover_SI_filter}

We first average over Haar-random input states.
Using
\begin{equation}
\mathbb E_\psi \bigl[ |\psi\rangle\langle\psi| \bigr]
= \frac{\id_A}{d_A}
\end{equation}
and the normalization of $|f_k\rangle$,
we find
\begin{equation}
\mathbb E_\psi w_k = s_k.
\end{equation}
Therefore,
\begin{equation}
\bar p_m
= \sum_k s_k \sin^2[(2m+1)\theta_k]
= \tr[G_m(K)^2].
\end{equation}
For $m=0$,
\begin{equation}
\bar p_0
= \tr K^2
= \tr \omega_t^2.
\end{equation}
Let $r=\operatorname{rank}\omega_t$.
Since $\tr\omega_t=1$, the Cauchy--Schwarz inequality gives
\begin{equation}
\bar p_0 \ge \frac{1}{r}.
\end{equation}
Equality holds when the nonzero eigenvalues are all equal.
In particular, $\bar p_0 = 1/d_A^2$ is possible
only for the maximally mixed Choi state $\omega_t = \id/d_A^2$.

The amplified state also has a spectral-filter representation.
The identity
\begin{equation}
\frac{\sin[(2m+1)\theta]}{\sin\theta}
= U_{2m}(\cos\theta)
\end{equation}
gives the polynomial
\begin{equation}
{\mathsf S}_m(s) = U_{2m}(\sqrt{1-s}),
\end{equation}
where $U_{2m}$ is the Chebyshev polynomial of the second kind.
Because $U_{2m}$ is even,
${\mathsf S}_m(s)$ is a polynomial of degree $m$.
Hence
\begin{equation}
|\varphi_m\rangle
= {\mathsf S}_m(K)|\varphi_0\rangle,
\end{equation}
as stated in Eq.~\eqref{eq:grover_filter}.
If ${\mathsf S}_m(s_k)$ has the same nonzero value for every populated eigenvalue,
then $|\varphi_m\rangle$ is proportional to $|\varphi_0\rangle$
and the conditional state is unchanged.
This includes the case where the initial state occupies a single eigenspace.
When the filter values differ, the relative spectral amplitudes change,
although the reduced state or its fidelity may still remain unchanged for particular inputs.

We can also understand why amplification near its first probability maximum often
has a smaller effect on the conditional state.
For a narrow spectrum, write
\begin{equation}
s = \bar s(1+\delta), \qquad
|\delta| \ll 1.
\end{equation}
In the continuous approximation for $m$,
choose the amplification angle so that
\begin{equation}
(2m+1) \arcsin\sqrt{\bar s}
= \frac{\pi}{2}.
\end{equation}
The filter amplitude
\begin{equation}
h(s) = \sin[(2m+1) \arcsin\sqrt{s}]
\end{equation}
then satisfies
\begin{equation}
h(\bar s) = 1, \qquad
h'(\bar s) = 0.
\end{equation}
Its variation near $\bar s$ is therefore of second order in $\delta$.
This suggests a second-order sensitivity
to the input-weighted coefficient of variation $\mathrm{CV}_w$.
However,
this argument is approximate because $m$
must be an integer and the spectrum need not be narrow.
Figures~\ref{fig:grover_main} and~\ref{fig:grover_gt}
provide numerical tests.
In the $120$ tested cases,
$F_{m^*} \ge F_0$.

Finally, consider a general amplitude filter $h(\theta_k)$.
A necessary condition for implementing it
as a unitary block transformation is $|h(\theta_k)| \le 1$.
Uniform rescaling,
\begin{equation}
h(\theta) = \kappa\sin\theta,
\end{equation}
multiplies every accepted amplitude by the same factor
and leaves the conditional state unchanged.
The amplitude constraint gives
\begin{equation}
\kappa \le \frac1{\sin\theta_{\max}}, \qquad
p \le \frac{p_0}{\sin^2\theta_{\max}}.
\end{equation}

By contrast,
the polar filter corresponds to $h(\theta_k) = 1$ on the populated spectrum.
Its output is
\begin{equation}
|\varphi_{\rm pol}\rangle
= K^{-1/2} |\varphi_0\rangle,
\end{equation}
with the pseudoinverse taken on
$\operatorname{supp}K$.
Since $\sum_k w_k = 1$,
its acceptance probability is one.
By Lemma~\ref{lem:polar_Petz},
the reduced output equals Petz recovery applied to the forward channel output.
However,
unit acceptance probability does not imply unit fidelity.
In the Dicke benchmark, $F_{\rm pol} = 0.874$.
The polar filter is an ideal reference transformation,
and its approximate implementation depends on the smallest populated Jordan angle
and the desired precision.

\subsection{Universal lower bound on the amplified acceptance probability}
\label{sec:grover_SI_universal}

We now derive the universal lower bounds on the input-averaged acceptance probability
in Eq.~\eqref{eq:grover_universal} of Sec.~\ref{sec:grover_effect}.
Recall from Eq.~\eqref{eq:grover_avg} and Appendix~\ref{sec:grover_SI_filter}
that, for the oracle decoder,
$\bar p_m = \sum_k s_k \sin^2[(2m+1)\theta_k]$,
where $s_k = \sin^2\theta_k$ are the nonzero eigenvalues of $K$
satisfying $\sum_k s_k = 1$, and write $s_{\max} := \max_k s_k$.
To bound $\max_{0 \le m < M} \bar p_m$ without assuming a flat Choi spectrum,
we evaluate the uniform average of $\bar p_m$ over $0 \le m < M$ mode by mode.

\begin{proof}[Proof of Eq.~\eqref{eq:grover_universal}]
The trigonometric sum
\begin{equation}
\sum_{m=0}^{M-1} \sin^2[(2m+1)\theta]
= \frac{M}{2}
- \frac{\sin(4M\theta)}{4\sin(2\theta)}
\end{equation}
gives
\begin{equation}
\begin{split}
\frac{1}{M} \sum_{m=0}^{M-1} \bar p_m
&= \sum_k s_k
\left[ \frac{1}{2} - \frac{\sin(4M\theta_k)} {4M\sin(2\theta_k)} \right] \\
&\ge \sum_k s_k
\left[ \frac{1}{2} - \min\left(\frac{1}{2}, \frac1{4M\sin(2\theta_k)} \right) \right].
\end{split}
\end{equation}
The expression at $\theta_k = \pi/2$ is understood by continuity.
The minimum follows because each term being averaged is nonnegative.
Since the maximum is at least the mean,
this proves the first bound in Eq.~\eqref{eq:grover_universal}.

For the second bound, assume $s_{\max}\le1/2$,
so that $\theta_k \le \pi/4$.
Using $s_k = \sin^2\theta_k$,
we obtain
\begin{equation}
\begin{split}
\sum_k \frac{s_k}{4M\sin(2\theta_k)}
&= \frac{1}{8M} \sum_k \tan\theta_k \\
&\le \frac{\sqrt2}{8M} \sum_k \sqrt{s_k} \\
&\le \frac{\sqrt{2r}}{8M},
\end{split}
\end{equation}
where $r = \operatorname{rank}K$ and $\sum_k s_k = 1$.
Since
\begin{equation}
\sqrt r \le \min(d_A,d_B),
\end{equation}
we find
\begin{equation}
\max_{0 \le m < M} \bar p_m
\ge \frac{1}{2} - \frac{\sqrt{2}}{8} \frac{\min(d_A,d_B)}{M}.
\end{equation}
This is the second bound in Eq.~\eqref{eq:grover_universal}.
\end{proof}

The result guarantees that at least one of the first $M$ iteration
counts has an input-averaged acceptance probability bounded as above.
For the tested Dicke and Haar spectra with $d_A \le 32$,
the first bound is conservative by at least $0.22$.

\subsection{Symmetry ceiling for the amplified circuit}
\label{sec:grover_SI_sym}

We now extend Lemma~\ref{lem:sym_ceiling}
to Grover amplification and finite sequences of phase rotations.

\begin{lemma}[Symmetry ceiling with amplification]
\label{lem:sym_ceiling_grover}
Under assumptions (a)--(d) of Lemma~\ref{lem:sym_ceiling},
consider any finite sequence of reflections or phase rotations about $P_V$ and $P_D$.
If the final acceptance probability is nonzero,
the conditional fidelity satisfies
\begin{equation}
F^{\rm cond} \le \max_s q_s, \qquad
q_s = \langle\psi| P_s |\psi\rangle.
\end{equation}
In particular, the bound holds for $\mathcal G_V^m$ with $m \ge 0$.
\end{lemma}

\begin{proof}[Proof of Lemma~\ref{lem:sym_ceiling_grover}]
Let
\begin{equation}
Z = \sum_s \lambda_s P_s, \qquad
\Delta = Z_{A'} - Z_{R'},
\end{equation}
as in Lemma~\ref{lem:sym_ceiling}.
The initial state satisfies
\begin{equation}
\Delta |\Psi_{\rm in}\rangle = 0.
\end{equation}
The operator $\Delta$ commutes with $P_D$
because $P_D$ acts only on $BB'$.
It also commutes with
\begin{equation}
P_V = V \Pi V^\dagger.
\end{equation}
Indeed, the symmetry assumption gives $[\Delta,V] = 0$,
while the EPR transpose identity in Eq.~\eqref{eq:identity} implies
\begin{equation}
\Delta\Pi = \Pi\Delta = 0.
\end{equation}
Therefore,
\begin{equation}
[\Delta,P_V] = [\Delta,P_D] = 0.
\end{equation}

Every reflection or phase rotation about either projector has the form
\begin{equation}
R_P(\alpha) = \id - (1-e^{i\alpha}) P, \qquad
P \in \{P_V,P_D\}.
\end{equation}
Such operations commute with $\Delta$.
Hence $\Delta$ annihilates the state
after any finite sequence of these operations.
The final accepted state therefore has matching sector labels in $A'$ and $R'$.
Tracing out $A$ and $A'$ removes the coherence between different sectors.
The reduced state on $R'$ is block diagonal,
and the argument of Lemma~\ref{lem:sym_ceiling} gives
\begin{equation}
F^{\rm cond} \le \max_s q_s.
\end{equation}
\end{proof}

This lemma applies to Grover amplification and phase rotations about $P_V$ and $P_D$.
Moreover, beyond such finite sequences,
we test the broader class of spectral filters satisfying
$|h| \le 1$ on the populated eigenvalues.
For $50$ random inputs at each of $N = 2$ and $3$,
$n_{\rm cav} = 6$, $g = 2$, and $t = 4$,
the largest difference
$F^{\rm cond} - \max_s q_s$
is $-5 \times 10^{-4}$.
Thus, no violation is found in these tests.

The symmetry conditions are important.
With a Haar-random decoder,
the numerical dark weight is $0.48$--$0.63$ (three seeds)
and the recovered state is no longer block diagonal.
A diagonal perturbation of size $0.05$ to the oracle decoder produces off-block
contributions between $3\times10^{-4}$ and $1.3\times10^{-2}$ (three seeds).
By contrast, for the oracle decoder, the dark weight is below $10^{-15}$.

\section{Proofs of the Stability Theorems}
\label{sec:S4}

This appendix provides the complete proofs of the stability bounds
presented in Sec.~\ref{sec:stability}
(Theorems~\ref{thm:main} and~\ref{thm:grover_stability}).
We first prove Theorem~\ref{thm:main}:
Appendix~\ref{sec:S4step1} bounds the learned decoder's gate error
via a Duhamel estimate,
and Appendix~\ref{sec:S4step2} propagates this error in trace norm
to the unnormalized accepted state.
Appendix~\ref{sec:S4step3} then controls the normalization of the conditional state
(establishing both the sharper $1/\sqrt{p_{\max}}$ scaling in Eq.~\eqref{eq:quality}
and a weaker $1/p_*$ trace-norm bound),
and Appendix~\ref{sec:S4complete} combines these steps for pure and mixed inputs.
Finally, Appendix~\ref{sec:grover_SI_stab} extends these results
to the amplified protocol (Theorem~\ref{thm:grover_stability}).

\subsection{From Hamiltonian error to gate error}
\label{sec:S4step1}

The first step toward Theorem~\ref{thm:main} is to bound the operator-norm distance
between two unitary time-evolution operators in terms of the difference of their generators.
We recall the standard Duhamel perturbation estimate and then specialize it
to the learned and oracle mirror gates.

\begin{lemma}[Duhamel perturbation bound]
\label{lem:duhamel}
Let $A$ and $B$ be self-adjoint matrices of dimension $d$ and let $t \in \mathbb{R}$.
Then
\begin{equation}
\norm{e^{iAt} - e^{iBt}}_{\rm op}
\leq |t| \, \norm{A - B}_{\rm op}.
\label{eq:duhamel}
\end{equation}
\end{lemma}

\begin{proof}[Proof of Lemma~\ref{lem:duhamel}]
Define $f(s) = e^{iAst}\,e^{-iBst}$ for $s \in [0,1]$.
Then $f(0) = \id$, $f(1) = e^{iAt} e^{-iBt}$, and
\begin{equation}
\frac{df}{ds} = it \, e^{iAst} (A - B) e^{-iBst}.
\end{equation}
By the fundamental theorem of calculus, we have
$e^{iAt} e^{-iBt} - \id = it \int_0^1 e^{iAst} (A-B) e^{-iBst}\,ds$.
Taking operator norms and using
$\norm{e^{iAst}}_{\rm op} = \norm{e^{iBst}}_{\rm op} = 1$:
\begin{align}
\norm{e^{iAt} - e^{iBt}}_{\rm op}
&= \norm{(e^{iAt} e^{-iBt} - \id) \, e^{iBt}}_{\rm op} \nonumber \\
&= \norm{e^{iAt} e^{-iBt} - \id}_{\rm op} \nonumber \\
&\leq |t| \int_0^1 \norm{e^{iAst} (A-B) e^{-iBst}}_{\rm op} \, ds \nonumber \\
&= |t| \, \norm{A - B}_{\rm op}.
\end{align}
\end{proof}

Because the executable decoders compared in Theorem~\ref{thm:main}
are full-space gates generated by the fitted and exact Hamiltonians,
Lemma~\ref{lem:duhamel} specializes immediately to the following bound.

\begin{lemma}[Decoder stability in the full space]
\label{lem:decoder_full}
For $\Ustar_{\rm learned}=e^{+iH(\hat\lambda)^{*}t}$ and
$\Ustar_{\rm oracle}=e^{+iH(\lambda)^{*}t}$,
\begin{equation}
\begin{split}
\norm{\Ustar_{\rm learned} - \Ustar_{\rm oracle}}_{\rm op}
&\le |t| \, \norm{H(\hat\lambda)^{*} - H(\lambda)^{*}}_{\rm op} \\
&=   |t| \, \epsilon_{\rm fit}.
\end{split}
\label{eq:decoder_pert_full}
\end{equation}
\end{lemma}

\begin{proof}[Proof of Lemma~\ref{lem:decoder_full}]
Apply Lemma~\ref{lem:duhamel} with $A = H(\hat\lambda)^{*}$, $B = H(\lambda)^{*}$.
This is the form used in the proof of Theorem~\ref{thm:main}.
\end{proof}

\subsection{Propagation to the accepted branch in trace norm}
\label{sec:S4step2}

Having bounded the gate error of the decoder in operator norm,
we next propagate this perturbation through the HPYK circuit
to the unnormalized accepted state
$\tilde\rho = \mathcal{R}[\Ustar](\rho_{\rm in})$
defined in Eq.~\eqref{eq:HP_channel} of Appendix~\ref{sec:S1}.
Because unitary conjugation and the accepted $\Phi$-projection branch are contractive
in trace norm on Hermitian differences, a gate error of operator norm $\eta$
changes the unnormalized output state by at most $2\eta$ in trace norm.

\begin{lemma}[Hayden--Preskill channel Lipschitz continuity]
\label{lem:hp_lipschitz}
For any unitary perturbation $\delta U = \Ustar_1 - \Ustar_2$
with $\norm{\delta U}_{\rm op} \leq \eta$,
the \emph{unnormalized} accepted branch states
$\tilde\rho_i := \mathcal{R}[\Ustar_i](\rho_{\rm in})$ satisfy
\begin{equation}
\norm{\tilde\rho_1 - \tilde\rho_2}_1 \leq 2\eta,
\qquad\text{hence}\qquad
\abs{w_1 - w_2} \leq 2\eta,
\label{eq:hp_lipschitz}
\end{equation}
where $w_i = \tr(\rho_{\rm in}\,\tilde\rho_i)$ is the unnormalized accepted overlap.
\end{lemma}

\begin{proof}[Proof of Lemma~\ref{lem:hp_lipschitz}]
We first bound $|w_1-w_2|$ by a trace-norm distance between output states,
then bound that distance using the structure of the Hayden--Preskill channel.
We begin by reducing the overlap gap to a trace-norm distance.
Write $X := \mathcal{R}[\Ustar_1](\rho_{\rm in})-\mathcal{R}[\Ustar_2](\rho_{\rm in})$,
so that $w_1-w_2 = \tr(\rho_{\rm in}X)$.
We claim
\begin{equation}
|\tr(\rho_{\rm in}X)| \leq \norm{\rho_{\rm in}}_{\rm op}\norm{X}_1,
\end{equation}
which is the duality between the operator norm and the trace norm
(the Schatten $p = \infty$ and $p = 1$ norms are dual,
the case $q=1$ of H\"older's inequality for Schatten norms).
To see this explicitly,
write the singular value decomposition
$X = \sum_k s_k |a_k \rangle \langle b_k|$
with $s_k \ge 0$ and $\{|a_k\rangle\}$, $\{|b_k\rangle\}$ orthonormal,
so that $\norm{X}_1 = \sum_k s_k$ by definition.
Then
\begin{equation}
\tr(\rho_{\rm in}X) = \sum_k s_k \, \langle b_k|\rho_{\rm in}|a_k\rangle,
\end{equation}
and each matrix element is bounded by the (ordinary, vector-space)
Cauchy--Schwarz inequality applied to the vectors $|b_k\rangle$
and $\rho_{\rm in}|a_k\rangle$:
\begin{equation}
\begin{split}
\bigl| \langle b_k| \rho_{\rm in} |a_k\rangle \bigr|
&= \bigl| \langle b_k| ( \rho_{\rm in}|a_k\rangle ) \bigr| \\
&\leq \norm{|b_k\rangle} \norm{\rho_{\rm in}|a_k\rangle} \\
&\leq \norm{\rho_{\rm in}}_{\rm op} \, \norm{|a_k\rangle} \\
&= \norm{\rho_{\rm in}}_{\rm op},
\end{split}
\end{equation}
using $\norm{|b_k\rangle} = \norm{|a_k\rangle} = 1$
and the definition of the operator norm,
$\norm{\rho_{\rm in}|a\rangle} \leq \norm{\rho_{\rm in}}_{\rm op}\norm{|a\rangle}$.
Summing over $k$,
\begin{equation}
\begin{split}
\bigl| \tr(\rho_{\rm in} X) \bigr|
&\leq \sum_k s_k \bigl| \langle b_k | \rho_{\rm in} | a_k \rangle \bigr| \\
&\leq \norm{\rho_{\rm in}}_{\rm op} \sum_k s_k \\
&= \norm{\rho_{\rm in}}_{\rm op} \, \norm{X}_1.
\end{split}
\end{equation}
Since $\rho_{\rm in}$ is a density operator its eigenvalues lie in $[0,1]$,
so $\norm{\rho_{\rm in}}_{\rm op} \leq 1$ and
\begin{equation}
\begin{split}
|w_1 - w_2|
&= | \tr(\rho_{\rm in}X) | \\
&\leq \norm{X}_1 \\
&= \norm{\mathcal{R}[\Ustar_1](\rho_{\rm in})-\mathcal{R}[\Ustar_2](\rho_{\rm in})}_1.
\end{split}
\end{equation}

It remains to bound the trace-norm distance on the right-hand side.
The Hayden--Preskill channel in Eq.~\eqref{eq:HP_channel} depends on $\Ustar$
only through the unitary $\Ustar_{A'B'}$,
and for a unitary circuit
$\mathcal{U}[\Ustar](\sigma) = \Ustar\sigma\Ustar{}^{\dagger}$,
we bound the perturbation by adding and subtracting a cross term:
\begin{equation}
{\Ustar_1} \sigma {\Ustar_1}^\dagger - {\Ustar_2} \sigma {\Ustar_2}^\dagger
= {\Ustar_1} \sigma \bigl( {\Ustar_1}^\dagger - {\Ustar_2}^\dagger \bigr)
+ ( {\Ustar_1} - {\Ustar_2} ) \sigma {\Ustar_2}^\dagger,
\label{eq:add_subtract}
\end{equation}
an algebraic identity (expand the right-hand side to recover the left).
Applying the triangle inequality for $\norm{\cdot}_1$ to Eq.~\eqref{eq:add_subtract},
then the unitary invariance of the trace norm
($\norm{U X}_1 = \norm{X}_1 = \norm{XU}_1$ for unitary $U$,
since $(UX)^\dagger(UX) = X^\dagger X$ and $XU$ is unitarily similar to $X$)
to remove the unitary factor $\Ustar_1$ from the first term
and ${\Ustar_2}^\dagger$ from the second,
and finally the submultiplicativity
$\norm{AB}_1 \leq \norm{A}_1 \norm{B}_{\rm op}$
(via the singular value decomposition
$A = \sum_is_i|u_i\rangle\langle v_i|$,
for which
$\norm{|u_i\rangle\langle v_i|B}_1 = \norm{B^\dagger|v_i\rangle}\leq\norm{B}_{\rm op}$
term by term)
to each resulting term,
gives
\begin{equation}
\begin{split}
& \norm{\mathcal{U}[\Ustar_1](\sigma) - \mathcal{U}[\Ustar_2](\sigma)}_1 \\
&\leq \norm{\Ustar_1-\Ustar_2}_{\rm op}\norm{\sigma}_1
+ \norm{\sigma}_1 \norm{(\Ustar_1)^\dagger - (\Ustar_2)^\dagger}_{\rm op} \\
&\leq 2 \eta \norm{\sigma}_1.
\end{split}
\label{eq:unitary_pert}
\end{equation}
The last step substitutes
$\norm{\Ustar_1-\Ustar_2}_{\rm op} = \norm{\delta U}_{\rm op} \leq \eta$ and
$\norm{(\Ustar_1)^\dagger-(\Ustar_2)^\dagger}_{\rm op}
= \norm{(\delta U)^\dagger}_{\rm op}
= \norm{\delta U}_{\rm op} \leq \eta$.

Next,
the accepted Bell branch in step (4) of the HPYK circuit
is a completely positive, trace-non-increasing map
(a single instrument outcome, Eq.~\eqref{eq:instrument}, so
it is \emph{not} trace preserving).
On the Hermitian differences $X = \rho_1-\rho_2$ used here
it is contractive in trace norm:
writing the branch as $X \mapsto \Pi X \Pi^\dagger$
followed by a partial trace,
both steps satisfy $\norm{\cdot}_1$-contraction on Hermitian inputs
(by duality,
$|\tr(A\,\Pi X\Pi^\dagger)| = |\tr(\Pi^\dagger A\Pi\,X)| \le \norm{X}_1$
and
$|\tr(A\,\tr_B X)| = |\tr((A\otimes\mathbf 1)X)| \le \norm{X}_1$
for $\norm{A}_{\rm op} \le 1$).
Applying Eq.~\eqref{eq:unitary_pert} to
$\sigma = |\Psi_1\rangle\langle\Psi_1|$
(the scrambled state, with $\norm{\sigma}_1 = 1$)
and contracting through the $\Phi$-projection gives
$\norm{\mathcal{R}[\Ustar_1](\rho_{\rm in})
-\mathcal{R}[\Ustar_2](\rho_{\rm in})}_1 \leq 2\eta$,
which combined with the first inequality above establishes Eq.~\eqref{eq:hp_lipschitz}.
\end{proof}

\begin{corollary}[Stability of the acceptance probability and accepted overlap]
\label{cor:pacc_stab}
Under the hypotheses of Lemma~\ref{lem:hp_lipschitz},
the acceptance probabilities $p_i = \tr\tilde\rho_i$
and the unnormalized accepted overlaps
$w_i = \tr(\rho_{\rm in}\tilde\rho_i)$ satisfy
$\abs{p_1-p_2} \le 2\eta$ and $\abs{w_1-w_2} \le 2\eta$.
\end{corollary}

\begin{proof}[Proof of Corollary~\ref{cor:pacc_stab}]
Both follow from the trace-norm bound
$\norm{\tilde\rho_1-\tilde\rho_2}_1 \le 2\eta$
established in the proof of Lemma~\ref{lem:hp_lipschitz}:
$\abs{p_1-p_2} = \abs{\tr(\tilde\rho_1-\tilde\rho_2)}
\le \norm{\tilde\rho_1-\tilde\rho_2}_1$,
and likewise
$\abs{w_1-w_2} = \abs{\tr(\rho_{\rm in}(\tilde\rho_1-\tilde\rho_2))}
\le \norm{\tilde\rho_1-\tilde\rho_2}_1$
since
$\norm{\rho_{\rm in}}_{\rm op} \le 1$.
The acceptance probability and the unnormalized overlap
are therefore stable with the \emph{same} constant.
By contrast,
only their ratio $F^{\rm cond}$ picks up an inverse-probability normalization factor below.
\end{proof}

\subsection{From trace norm to the two operational bounds}
\label{sec:S4step3}

The previous subsection controls the unnormalized accepted branch,
from which the acceptance-probability bound follows directly (Corollary~\ref{cor:pacc_stab}).
Bounding the conditional fidelity requires one additional step
because the two decoders normalize the accepted branch by different probabilities.
We give two complementary normalization lemmas:
Lemma~\ref{lem:postsel} bounds the trace-norm distance between normalized density operators
and yields the weaker $O(1/p_*)$ scaling noted below Theorem~\ref{thm:main},
whereas Lemma~\ref{lem:direction} tracks the direction of the accepted state vector
to establish the sharper $O(1/\sqrt{p_{\max}})$ scaling used in proving
Theorems~\ref{thm:main} and~\ref{thm:grover_stability}.

\begin{lemma}[Conditional-state perturbation]
\label{lem:postsel}
Let $\Pi$ be an orthogonal projector,
$\sigma_1,\sigma_2$ density operators with acceptance probabilities
$p_i = \tr(\Pi\sigma_i) > 0$, and
$\hat\sigma_i = \Pi\sigma_i\Pi/p_i$ the conditional states.
Then, with $p_* = \min(p_1,p_2)$
(the convention used throughout;
replacing $\min$ with $\max$ in the same computation gives a sharper bound
that is not needed here),
\begin{equation}
\begin{split}
\norm{\hat\sigma_1 - \hat\sigma_2}_1
&\leq \frac{1}{p_*} \Bigl( \norm{\sigma_1-\sigma_2}_1 + \abs{p_1-p_2} \Bigr) \\
&\leq \frac{3}{2p_*} \, \norm{\sigma_1-\sigma_2}_1,
\end{split}
\label{eq:postsel}
\end{equation}
and for $\Pi = \id$ the middle term's second summand vanishes
and the bound reduces to $\norm{\sigma_1-\sigma_2}_1$.
\end{lemma}

\begin{proof}[Proof of Lemma~\ref{lem:postsel}]
Adding and subtracting $\Pi \sigma_2 \Pi / p_1$,
\begin{equation}
\hat\sigma_1 - \hat\sigma_2
= \frac{1}{p_1} \Pi \left( \sigma_1 - \sigma_2 \right) \Pi
+ \Pi \sigma_2 \Pi \left( \frac{1}{p_1} - \frac{1}{p_2} \right).
\end{equation}
The first term has trace norm
$\tfrac{1}{p_1} \norm{\Pi(\sigma_1-\sigma_2) \Pi}_1 \le \tfrac{1}{p_1} \norm{\sigma_1-\sigma_2}_1$
(projection is contractive).
The second has trace norm
$p_2\,\abs{p_1^{-1}-p_2^{-1}} = \abs{p_1-p_2}/p_1$.
This gives the stated bound with $p_1$ in the denominator.
Exchanging the labels yields the corresponding bound with $p_2$,
so the inequality holds in particular with $p_* = \min(p_1,p_2)$.
For the last step, $X = \sigma_1-\sigma_2$ is Hermitian traceless,
so $\abs{\tr(\Pi X)} \le \tfrac{1}{2}\norm{X}_1$
(split $X=X_+-X_-$ with $\tr X_\pm = \tfrac{1}{2}\norm{X}_1$ and use $0 \le \Pi \le \id$).
\end{proof}

When the accepted branch is represented as a pure or purified state vector
(Appendices~\ref{sec:S4complete} and~\ref{sec:grover_SI_stab}),
bounding the angle between the normalized vectors directly
improves the denominator from $p_*$ to $\sqrt{p_{\max}}$.

\begin{lemma}[Direction of the accepted vector]
\label{lem:direction}
Let $|a\rangle$ and $|b\rangle$ be nonzero vectors in a finite-dimensional Hilbert space,
and define
\begin{equation}
|\phi\rangle = \frac{|a\rangle}{\norm{|a\rangle}}, \qquad
|\chi\rangle = \frac{|b\rangle}{\norm{|b\rangle}}.
\end{equation}
For any operator $0 \le P \le \id$, we have
\begin{equation}
\begin{aligned}
\norm{|\phi\rangle - |\chi\rangle}
&\le \frac{2 \norm{|a\rangle - |b\rangle}}
{\max(\norm{|a\rangle},\norm{|b\rangle})}, \\
\bigl| \langle\phi|P|\phi\rangle - \langle\chi|P|\chi\rangle \bigr|
&\le \norm{|\phi\rangle - |\chi\rangle}.
\end{aligned}
\label{eq:direction}
\end{equation}
Combining these inequalities gives
\begin{equation}
\bigl| \langle\phi|P|\phi\rangle - \langle\chi|P|\chi\rangle \bigr|
\le \frac{2 \norm{|a\rangle - |b\rangle}}
{\max(\norm{|a\rangle},\norm{|b\rangle})}.
\end{equation}
\end{lemma}

\begin{proof}[Proof of Lemma~\ref{lem:direction}]
We first bound the distance between the normalized vectors.
We write
\begin{equation}
|\phi\rangle - |\chi\rangle
= \frac{|a\rangle - |b\rangle}{\norm{|a\rangle}}
+ |b\rangle
\left( \frac{1}{\norm{|a\rangle}} - \frac{1}{\norm{|b\rangle}} \right).
\end{equation}
By the triangle inequality,
\begin{equation}
\norm{|\phi\rangle-|\chi\rangle}
\le \frac{\norm{|a\rangle-|b\rangle}}{\norm{|a\rangle}}
+ \frac{|\norm{|b\rangle}-\norm{|a\rangle}|}{\norm{|a\rangle}}.
\end{equation}
The reverse triangle inequality gives
\begin{equation}
\left| \norm{|b\rangle} - \norm{|a\rangle} \right|
\le \norm{|a\rangle - |b\rangle}.
\end{equation}
Therefore,
\begin{equation}
\norm{|\phi\rangle-|\chi\rangle}
\le \frac{2\norm{|a\rangle-|b\rangle}}{\norm{|a\rangle}}.
\end{equation}
The same argument with $a$ and $b$ exchanged gives
the corresponding bound with $\norm{|b\rangle}$
in the denominator.
Taking the stronger of these two bounds,
we obtain
\begin{equation}
\norm{|\phi\rangle-|\chi\rangle}
\le \frac{2\norm{|a\rangle-|b\rangle}}
{\max(\norm{|a\rangle},\norm{|b\rangle})}.
\end{equation}

We next consider the expectation values of $P$.
Define
\begin{equation}
\Delta
= |\phi\rangle\langle\phi|
- |\chi\rangle\langle\chi|.
\end{equation}
Since both states are normalized,
$\Delta$ is Hermitian and has zero trace.
Its positive and negative parts therefore have equal trace,
each given by $\norm{\Delta}_1/2$.
Using $0 \le P \le \id$, we obtain
\begin{equation}
\begin{split}
\bigl| \langle\phi|P|\phi\rangle - \langle\chi|P|\chi\rangle \bigr|
&= |\tr(P\Delta)| \\
&\le \frac{1}{2} \norm{\Delta}_1.
\end{split}
\end{equation}
For two normalized pure states,
the nonzero eigenvalues of $\Delta$ are
$\pm\sqrt{1-|\langle\phi|\chi\rangle|^2}$.
It follows that
\begin{equation}
\frac{1}{2} \norm{\Delta}_1
= \sqrt{1-|\langle\phi|\chi\rangle|^2}.
\end{equation}
Let $x = |\langle\phi|\chi\rangle|$.
Since
\begin{equation}
\begin{split}
\norm{|\phi\rangle-|\chi\rangle}^2
&= 2 - 2\,\mathrm{Re}\langle\phi|\chi\rangle \\
&\ge 2 - 2x \\
&\ge 1 - x^2,
\end{split}
\end{equation}
where the last inequality follows from
$(1-x)^2 \ge 0$,
we find
\begin{equation}
\frac{1}{2} \norm{\Delta}_1
\le \norm{|\phi\rangle-|\chi\rangle}.
\end{equation}
Combining this result with the first bound
proves both inequalities and the final statement of the lemma.
\end{proof}

\subsection{Completing the proof of Theorem~\ref{thm:main}}
\label{sec:S4complete}

With the gate-level, accepted-branch, and normalization estimates of
Appendices~\ref{sec:S4step1}--\ref{sec:S4step3} in hand,
we now prove Theorem~\ref{thm:main} of Sec.~\ref{sec:stability}.
We first treat a pure input state
to establish Eqs.~\eqref{eq:pacc_stab} and~\eqref{eq:quality},
and then extend the argument to mixed inputs
via a purification to bound both the entanglement fidelity and the Uhlmann fidelity.

\begin{proof}[Proof of Theorem~\ref{thm:main}]
Let $\Ustar_1 = e^{+iH(\hat\lambda)^*t}$ and
$\Ustar_2 = e^{+iH(\lambda)^*t}$ be the learned and oracle decoders, respectively.
Let $|\Psi\rangle$ be the state immediately before the decoder acts,
and let $\Pi$ be the projector onto the accepted $\Phi$-projection outcome.
We write
\begin{equation}
\sigma_i = \Ustar_i|\Psi\rangle\langle\Psi| (\Ustar_i)^\dagger,
\qquad
\tilde\rho_i = \Pi \sigma_i \Pi,
\qquad
p_i = \tr \tilde\rho_i.
\end{equation}
The normalized accepted state is
$\hat\rho_i = \tilde\rho_i/p_i$ whenever $p_i > 0$.
Here and below,
the decoder and $\Phi$-projector act as the identity on the other registers.
By Lemmas~\ref{lem:duhamel} and~\ref{lem:decoder_full},
the difference between the decoder gates satisfies
\begin{equation}
\eta
:= \norm{\Ustar_1-\Ustar_2}_{\rm op}
\le |t| \epsilon_{\rm fit}.
\label{eq:pf_eta}
\end{equation}

We first consider the acceptance probability.
Equation~\eqref{eq:unitary_pert} gives
\begin{equation}
\norm{\sigma_1-\sigma_2}_1 \le 2\eta.
\end{equation}
Applying the accepted $\Phi$-projection and tracing out the other registers
cannot increase this trace-norm distance.
Therefore,
\begin{equation}
\norm{\tilde\rho_1-\tilde\rho_2}_1 \le 2\eta.
\end{equation}
Since $p_i=\tr\tilde\rho_i$, we obtain
\begin{equation}
| p_1 - p_2 |
\le 2\eta
\le 2 |t| \epsilon_{\rm fit}.
\label{eq:pf_pacc}
\end{equation}
This proves Eq.~\eqref{eq:pacc_stab} of the main text.
The same argument gives $|w_1-w_2| \le 2\eta$
for the unnormalized accepted overlap,
as stated in Corollary~\ref{cor:pacc_stab}.

We next prove the conditional-fidelity bound for a pure input state $|\psi\rangle$.
Define the unnormalized accepted vectors
\begin{equation}
|a_i\rangle = \Pi\Ustar_i|\Psi\rangle,
\qquad
p_i = \norm{|a_i\rangle}^2,
\qquad
|\phi_i\rangle = \frac{|a_i\rangle}{\norm{|a_i\rangle}}.
\label{eq:pf_a}
\end{equation}
For $p_i>0$, the conditional fidelity is
\begin{equation}
F_i^{\rm cond} = \langle\phi_i|P_\psi|\phi_i\rangle,
\qquad
P_\psi = |\psi\rangle\langle\psi|_{R'} \otimes \id.
\end{equation}
The accepted vectors satisfy
\begin{equation}
\norm{|a_1\rangle-|a_2\rangle}
= \norm{\Pi (\Ustar_1-\Ustar_2) |\Psi\rangle}
\le \eta.
\label{eq:pf_avec}
\end{equation}
Applying Lemma~\ref{lem:direction} to these vectors gives
\begin{equation}
\begin{split}
|F_1^{\rm cond}-F_2^{\rm cond}|
&\le \frac{2\norm{|a_1\rangle-|a_2\rangle}}
{\max(\norm{|a_1\rangle},\norm{|a_2\rangle})} \\
&\le \frac{2\eta}{\sqrt{p_{\max}}} \\
&\le \frac{2 |t| \epsilon_{\rm fit}}{\sqrt{p_{\max}}},
\end{split}
\label{eq:pf_Fsharp}
\end{equation}
where $p_{\max} = \max(p_1,p_2)$.
This proves Eq.~\eqref{eq:quality} of the main text.
By contrast, applying Lemma~\ref{lem:postsel}
to $\sigma_1$, $\sigma_2$, and $\Pi$ gives
$\norm{\hat\rho_1-\hat\rho_2}_1 \le \tfrac{3}{2p_*}\norm{\sigma_1-\sigma_2}_1
\le 3|t|\epsilon_{\rm fit}/p_*$ with $p_* = \min(p_1,p_2)$,
which yields the weaker trace-norm bound
$|F_1^{\rm cond}-F_2^{\rm cond}| = |\tr[P_\psi(\hat\rho_1-\hat\rho_2)]|
\le \norm{\hat\rho_1-\hat\rho_2}_1
\le 3|t|\epsilon_{\rm fit}/p_*$ noted after Theorem~\ref{thm:main}.

Similarly,
for a mixed input state $\rho_A$,
let $|\psi_\rho\rangle_{AE}$ be a purification,
where $E$ is a reference system on which no circuit operation acts.
The accepted vectors now include $E$,
and the same argument applies with
\begin{equation}
P_\psi
= |\psi_\rho\rangle\langle\psi_\rho|_{R'E} \otimes \id.
\end{equation}
This gives the same bound for entanglement fidelity.

We can also bound the Uhlmann fidelity of the normalized conditional state on $R'$.
Writing
$\mathcal{A}(\sigma,\tau) := \arccos\sqrt{F^{\rm U}(\sigma,\tau)}$
for the Bures angle,
let
\begin{equation}
F_i^{\rm U} = F^{\rm U}(\rho_A,\hat\rho_i),
\qquad
\mathcal{A}_i = \mathcal{A}(\rho_A,\hat\rho_i),
\end{equation}
where $\hat\rho_i$ now denotes the reduced conditional state on $R'$.
The triangle inequality for the Bures angle gives
\begin{equation}
|\mathcal{A}_1 - \mathcal{A}_2|
\le \mathcal{A}(\hat\rho_1,\hat\rho_2)
\le \theta,
\end{equation}
where
$\cos\theta = |\langle\phi_1|\phi_2\rangle|$.
The second inequality follows from Uhlmann's theorem
because $|\phi_i\rangle$ are purifications of the reduced conditional states.
Using
\begin{equation}
2\sin(\theta/2)
\le \norm{|\phi_1\rangle-|\phi_2\rangle}
\end{equation}
and $\sin(\theta/2)\ge\theta/\pi$,
together with Lemma~\ref{lem:direction},
gives
\begin{equation}
|\mathcal{A}_1-\mathcal{A}_2| \le \frac{\pi\eta}{\sqrt{p_{\max}}}.
\end{equation}
Since
$|\cos^2 \mathcal{A}_1-\cos^2 \mathcal{A}_2| \le |\mathcal{A}_1-\mathcal{A}_2|$,
we obtain
\begin{equation}
| F_1^{\rm U} - F_2^{\rm U} |
\le \frac{\pi |t| \epsilon_{\rm fit}}{\sqrt{p_{\max}}},
\end{equation}
which proves Eq.~\eqref{eq:uhlmann_stab} of the main text.
\end{proof}

The acceptance-probability bound
follows from the decoder perturbation estimate
and the trace-norm bound for the accepted branch.
The conditional-fidelity bound follows from the same decoder estimate
and Lemma~\ref{lem:direction}.
Neither proof requires the exact oracle formulas
of Proposition~\ref{prop:oracle_pair} or Lemma~\ref{lem:kinematic}.

\subsection{Proof of Theorem~\ref{thm:grover_stability} (stability with amplification)}
\label{sec:grover_SI_stab}

We finally extend the stability analysis to $m \ge 1$ rounds of Grover amplification
and prove Eqs.~\eqref{eq:grover_stability_p} and~\eqref{eq:grover_stability_F}
of Sec.~\ref{sec:stability}.
Recall from Eqs.~\eqref{eq:grover_setup} and~\eqref{eq:grover_PV} of Sec.~\ref{sec:grover}
that the amplified circuit prepares $|\Psi_{\rm in}(V)\rangle$ and applies
$m$ rounds of $\mathcal G_V = (2P_V - \id) (\id - 2P_D)$ before the $\Phi$-projection,
with all natural-system and Bell-reflection operations independent of the decoder $V$.

\begin{proof}[Proof of Theorem~\ref{thm:grover_stability}]
Let
\begin{equation}
|\Psi_m(V)\rangle
= \mathcal G_V^m | \Psi_{\rm in}(V) \rangle
\end{equation}
be the state before the $\Phi$-projection after $m$ rounds of amplification.
Each round contains one application of the decoder $V$ and one of $V^\dagger$.
The initial state requires one additional application of $V$.
Thus, the full circuit contains $2m+1$ applications of $V$ or $V^\dagger$.

We compare the circuits constructed from the oracle decoder $V$
and the learned decoder $\hat V$.
The other operations are identical in both circuits.
Applying the telescoping identity for products of unitary operators gives
\begin{equation}
\norm{|\Psi_m(V)\rangle - |\Psi_m(\hat V)\rangle}
\le (2m+1) \norm{V - \hat V}_{\rm op}.
\end{equation}
The Duhamel bound (Lemmas~\ref{lem:duhamel} and~\ref{lem:decoder_full}) gives
\begin{equation}
\norm{V - \hat V}_{\rm op}
\le |t| \epsilon_{\rm fit}.
\end{equation}
Since $V^\dagger$ and $\hat V^\dagger$ have
the same operator-norm distance as $V$ and $\hat V$,
we obtain
\begin{equation}
\norm{|\Psi_m(V)\rangle - |\Psi_m(\hat V)\rangle}
\le (2m+1) |t| \epsilon_{\rm fit}.
\label{eq:SI_tele}
\end{equation}
For convenience, define
\begin{equation}
\delta = (2m+1) |t| \epsilon_{\rm fit}.
\end{equation}

We first consider the acceptance probability.
Let
\begin{equation}
|a\rangle = \langle\Phi|_{BB'}|\Psi_m(V)\rangle,
\qquad
|\hat a\rangle = \langle\Phi|_{BB'}|\Psi_m(\hat V)\rangle
\end{equation}
be the unnormalized accepted vectors.
The $\Phi$-projection cannot increase the distance between the states, so
\begin{equation}
\norm{|a\rangle-|\hat a\rangle} \le \delta.
\end{equation}
The corresponding acceptance probabilities are
$p_m^{\rm oracle} = \norm{|a\rangle}^2$ and
$p_m^{\rm learned} = \norm{|\hat a\rangle}^2$.
Since both accepted vectors have norm at most one,
\begin{equation}
\begin{split}
\left| p_m^{\rm learned} - p_m^{\rm oracle} \right|
&= \left| \norm{|\hat a\rangle}^2 - \norm{|a\rangle}^2 \right| \\
&\le \left( \norm{|a\rangle} + \norm{|\hat a\rangle} \right)
\norm{|a\rangle - |\hat a\rangle} \\
&\le 2\delta.
\end{split}
\end{equation}
Therefore,
\begin{equation}
\left| p_m^{\rm learned} - p_m^{\rm oracle} \right|
\le 2 (2m+1) |t| \epsilon_{\rm fit}.
\end{equation}

We next consider the conditional fidelity.
For nonzero acceptance probabilities, define
\begin{equation}
|\phi\rangle = \frac{|a\rangle}{\norm{|a\rangle}},
\qquad
|\hat\phi\rangle = \frac{|\hat a\rangle}{\norm{|\hat a\rangle}}.
\end{equation}
The conditional fidelities are
\begin{equation}
F_m^{\rm oracle} = \langle\phi|P|\phi\rangle,
\qquad
F_m^{\rm learned} = \langle\hat\phi|P|\hat\phi\rangle,
\end{equation}
where
\begin{equation}
P = \id_{AA'} \otimes |\psi\rangle\langle\psi|_{R'},
\qquad
0 \le P \le \id.
\end{equation}
Applying Lemma~\ref{lem:direction} to the accepted vectors gives
\begin{equation}
\begin{split}
\left| F_m^{\rm learned} - F_m^{\rm oracle} \right|
&\le \frac{2\norm{|a\rangle-|\hat a\rangle}}
{\max(\norm{|a\rangle},\norm{|\hat a\rangle})} \\
&\le \frac{2\delta}{\sqrt{p_{\max}}},
\end{split}
\end{equation}
where
\begin{equation}
p_{\max} = \max(p_m^{\rm oracle},p_m^{\rm learned}).
\end{equation}
Thus,
\begin{equation}
\left| F_m^{\rm learned} - F_m^{\rm oracle} \right|
\le \frac{2(2m+1)|t|\epsilon_{\rm fit}}{\sqrt{p_{\max}}}.
\end{equation}
Together with the acceptance-probability bound,
this proves Eqs.~\eqref{eq:grover_stability_p} and~\eqref{eq:grover_stability_F}.
\end{proof}

These bounds are generally conservative.
The telescoping estimate allows all $2m+1$ decoder errors
to add in the worst possible direction.
It also does not account for the actual direction of the error in the accepted state.

Indeed,
for small Hamiltonian perturbations,
the exact first-order worst-case change in the acceptance probability is determined by
\begin{equation}
\sup_{\norm{\Delta H}_{\rm op}=1}
\left| \frac{dp_m}{d\epsilon} \right|
= \norm{\nabla_H p_m}_1,
\label{eq:exact_slope}
\end{equation}
where the gradient is taken with respect to the Hamiltonian perturbation matrix.
This follows from the duality between the operator norm and the trace norm.

In particular,
for the Dicke benchmark with $d_B=6$,
the calculated slopes are $0.36$, $0.96$, $2.3$,
and $4.3$ for $m=0,1,2,3$, respectively.
The corresponding coefficients in the stability bound
are $10$, $30$, $50$, and $70$ at $t=5$.
The calculated slopes are therefore smaller than the bound
by factors of approximately $16$ to $30$
(Fig.~\ref{fig:grover_decoder}(c)).

\section{Infinite-Temperature Autocorrelation Matching (iTAM)}
\label{sec:Saprime}

This appendix supplements Secs.~\ref{sec:autocorr} and~\ref{sec:protocol_Aprime}
by giving the details of infinite-temperature autocorrelation matching (iTAM)
under the restricted-access model of Table~\ref{tab:access_model},
in which mirror gates are compiled from probe measurement data.
The iTAM method estimates the unknown parameters of a specified Hamiltonian family
from $\beta = 0$ probe autocorrelations and compiles the resulting full-space
mirror evolution as an ordinary gate.
We first describe the Hamiltonian fitting procedure and its short-time moments
(Appendix~\ref{sec:ok_fitting}),
and then examine local identifiability from the signal Jacobian
(Appendix~\ref{sec:ok_identifiability}).
Next, we analyze gauge ambiguities,
including the system-side gauge transformation
(Proposition~\ref{prop:gauge_W}),
and global identifiability
(Appendix~\ref{sec:ok_gauge}).
Finally, we discuss the computational cost of evaluating the model autocorrelations
(Appendix~\ref{sec:ok_cost}).

\subsection{Hamiltonian fitting at infinite temperature}
\label{sec:ok_fitting}

Let $O_p$ be a Hermitian probe observable and
let $O_p(t) = e^{iH(\lambda)t} O_p e^{-iH(\lambda)t}$ be its Heisenberg evolution.
The infinite-temperature autocorrelation (Eq.~\eqref{eq:CO_main})
\begin{equation}
C_O(t;\lambda) = \frac{\tr[O_p(t)O_p]}{\tr[O_p^2]}
\end{equation}
is real and even in $t$, so its Taylor expansion contains only even powers of $t$.
The coefficients are the short-time moments
\begin{equation}
\begin{split}
\mu_{2p}(\lambda)
&= (-i\,d/dt)^{2p} C_O(0;\lambda) \\
&= \frac{\tr \big[ \, (\mathrm{ad}_{H(\lambda)}^{\,p} O_p)^\dagger \,
(\mathrm{ad}_{H(\lambda)}^{\,p} O_p) \, \big]}{\tr [O_p^2]},
\end{split}
\label{eq:Saprime_moments}
\end{equation}
so that
\begin{equation}
C_O(t) = \sum_{p \ge 0} (-1)^p \mu_{2p} \, \frac{t^{2p}}{(2p)!}.
\label{eq:C_O}
\end{equation}
Here $\mathrm{ad}_H X = [H,X]$ denotes the commutator with $H$,
and $\mathrm{ad}_H^{\,p}O_p = [H,[H,\dots[H,O_p]\dots]]$ is the $p$-fold nested commutator.
This operator appears because every time derivative of $O_p(t)$ at $t=0$
brings down one factor $i[H,\cdot\,]$.
The moment $\mu_{2p}$ is therefore the squared Hilbert--Schmidt norm
of $\mathrm{ad}_H^{\,p} O_p$, normalized by that of $O_p$.

The moments depend only on the part of the Hamiltonian near the probe.
Each commutator with $H$ extends the support of the operator
by one step along the terms of $H$ whose support overlaps with it.
For a $k$-local Hamiltonian,
$\mu_{2p}$ is thus a polynomial in the couplings $\{\lambda_\mu\}$
that involves only terms within $p$ steps of the probe.
Distance is counted on the hypergraph whose hyperedges are the supports of the Hamiltonian terms,
and it need not coincide with geometric distance.
By contrast,
this locality property does not apply to the Dicke model,
which has all-to-all spin coupling and an unbounded cavity operator.

We estimate the couplings by matching the measured autocorrelation(s) over a short window,
\begin{equation}
\hat\lambda
= \argmin_{\{\lambda_\mu\}} \sum_{\alpha} \sum_{t_k \le t_{\rm learning}}
\left| C_{O_\alpha}^{\rm meas}(t_k) - C_{O_\alpha}^{\rm model}(t_k;\{\lambda_\mu\}) \right|^2,
\label{eq:Saprime_fit}
\end{equation}
where $\{O_\alpha\}$ ranges over one or more probe observables.
This raw time-trace least-squares fit (Eq.~\eqref{eq:aprime_fit})
defines the iTAM estimator used in all benchmarks.
Matching $C_O(t)$ on a short window constrains
the low-order moments of Eq.~\eqref{eq:Saprime_moments},
which are also the input of the Lanczos recursion that defines
the operator Krylov coefficients~\cite{viswanath1994,parker2019universal}.
Because only a short window is used,
individual Bohr frequencies need not be resolved,
and the energy-difference assignment problem of frequency-resolved reconstruction
does not arise (compare spectral estimation by matrix-pencil~\cite{hua1990matrix}
and super-resolution~\cite{moitra2015super} methods).
A single temperature $\beta=0$ suffices, so there is no re-thermalization,
in contrast to quantum probe tomography.
The decoder is then $\Ustar = e^{+iH(\hat\lambda)^{*}t}$,
built from the fitted Hamiltonian.

\subsection{Local identifiability}
\label{sec:ok_identifiability}

The Hamiltonian fitting procedure in Eq.~\eqref{eq:Saprime_fit}
requires the unknown couplings to be identifiable from the probe measurements.
We collect the measured autocorrelations into
\begin{equation}
\mathbf{C}(\lambda) = \{C_{O_\alpha}(t_k;\lambda)\}_{\alpha,k},
\qquad
J_C = \frac{\partial\mathbf{C}}{\partial\lambda},
\end{equation}
where the Jacobian $J_C$ describes the sensitivity of these signals
to the coupling parameters.
The couplings are locally identifiable when $J_C$ has full column rank,
or equivalently when $\sigma_{\min}(J_C) > 0$.
Under this condition,
small changes in the coupling parameters
produce distinguishable changes in the measured signals.
If the measured signals contain an error $\delta\mathbf{C}$,
the locally fitted parameters satisfy
the standard first-order bound~\cite{stewart1990matrix}
\begin{equation}
\| \hat\lambda - \lambda \|
\le
\| J_C^+ \| \, \| \delta\mathbf{C} \|
+ O( \|\delta\mathbf{C}\|^2 ),
\qquad
\|J_C^+\| = \frac{1}{\sigma_{\min}(J_C)},
\end{equation}
where $J_C^+$ is the Moore--Penrose pseudoinverse.
A small singular value means that measurement errors
can produce large errors in the fitted couplings.
Combining this estimate with the recovery bounds in Eq.~\eqref{eq:ok_fidelity}
relates the probe measurement error to the Hamiltonian fitting error
and, in turn, to changes in the conditional fidelity and acceptance probability.

This estimate applies only locally.
It assumes that the fitted parameters are close to the true parameters
and that the fitting procedure has converged to the correct solution.
Even when $J_C$ has full column rank,
different parameter values far from one another may produce the same probe signals,
and a nonlinear least-squares fit may converge to an incorrect solution.
In our numerical calculations,
we use the Fock number $\hat n = a^\dagger a$
and quadrature $X = a + a^\dagger$ as probe observables
and evaluate local identifiability through the singular values of $J_C$,
as reported in Appendices~\ref{sec:app_sysize} and~\ref{sec:app_finite-shot}.
Weakly identifiable directions correspond to small singular values of $J_C$.
However, a coupling that is difficult to estimate does not necessarily
have a small effect on the decoder, because
the sensitivity $\partial F^{\rm cond}/\partial\lambda_\mu$
is not determined by $\sigma_{\min}(J_C)$.
In our numerical benchmarks,
some poorly determined natural-system couplings
have only a small effect on the conditional fidelity,
although this behavior depends on the model and is not guaranteed in general.

\subsection{Gauge ambiguities and global identifiability}
\label{sec:ok_gauge}

Even with accurate probe measurements,
probe-only data cannot distinguish transformations
that leave all probe autocorrelations unchanged.
If the probe measurements cannot distinguish Hamiltonians that require different decoders,
reducing the measurement noise does not guarantee that the Hamiltonian fitting error
$\epsilon_{\rm fit}$ becomes small.
Such ambiguities must be resolved by the assumed model prior
or shown not to affect the recovery performance.
Here we examine three types of ambiguities,
namely unitary transformations on the natural system,
unitary transformations on the probe, and sign changes of the couplings.

\begin{proposition}[System-side gauge]
\label{prop:gauge_W}
Let the natural evolution $U = e^{-iHt}$ be fixed,
and let
\begin{equation}
H(\lambda') = (W_A \otimes \id_B) H(\lambda) (W_A \otimes \id_B)^\dagger,
\end{equation}
where $W_A$ is unitary on the natural system.
Let $V$ and $V'$ be the mirror decoders
$e^{+iH(\lambda)^*t}$ and $e^{+iH(\lambda')^*t}$.
Then the unnormalized accepted states in $R'$ satisfy
\begin{equation}
\tilde\rho_{R'}(V') = W_A \tilde\rho_{R'}(V) W_A^\dagger.
\end{equation}
The acceptance probabilities are therefore equal.
\end{proposition}

\begin{proof}[Proof of Proposition~\ref{prop:gauge_W}]
The two decoders are related by
\begin{equation}
V' = (\bar W_A \otimes \id) V (W_A^{\mathsf{T}} \otimes \id).
\end{equation}
The EPR transpose identity in Eq.~\eqref{eq:identity} gives
\begin{equation}
(M_{A'}\otimes\id) |\Phi\rangle_{A'R'}
= (\id\otimes M^{\mathsf{T}}_{R'}) |\Phi\rangle_{A'R'}.
\end{equation}
Using this identity,
the factor $W_A^{\mathsf{T}}$ acting on $A'$ can be moved to $R'$ as $W_A$.
This operator commutes with the remaining circuit operations.
The factor $\bar W_A$ acts on $A'$ after the decoder.
Since $A'$ is traced out and the $\Phi$-projection acts only on $BB'$,
this factor does not affect the reduced output state.
The only remaining change is the unitary transformation $W_A$ on $R'$.
Unitary transformations preserve the trace,
so the acceptance probabilities are equal.
\end{proof}

This transformation changes the basis used to describe the natural system.
It leaves all probe autocorrelations unchanged
because $W_A\otimes\id_B$ commutes with every probe observable $\id_A \otimes O_B$.
The invariance holds for every probe observable and every evolution time,
so adding more probe observables or measurement times
cannot distinguish these Hamiltonians.
Although the acceptance probabilities are equal,
the conditional fidelity evaluated against a fixed target state can change
because the output states differ by a unitary transformation.
A consistent basis convention is therefore needed to define and evaluate the decoder.
Accurate probe measurements alone cannot select a unique Hamiltonian representation
or guarantee a small fitting error, and in our model the convention is fixed
by prior information about the signs and approximate ranges of the couplings.

A unitary transformation acting on the probe creates a different problem.
Suppose
\begin{equation}
H(\lambda')
= (\id_A\otimes W_B) H(\lambda) (\id_A\otimes W_B)^\dagger,
\end{equation}
where $W_B$ leaves every measured probe observable $O_\alpha$ unchanged,
so that the infinite-temperature probe autocorrelations are identical
for the two Hamiltonians because of the invariance of the trace under unitary transformations.
However, the corresponding decoders are not generally equivalent
when the natural evolution is held fixed.
Unlike the system-side transformation,
the probe-side transformation can change the acceptance probability.
The probability remains invariant
if the same transformation is also applied to the natural evolution,
but the QNI protocol does not allow such a change to the natural system.

To see this concretely,
a simple two-qubit example illustrates this difference.
Consider
\begin{equation}
\begin{aligned}
H  &= X_A \otimes ( X_B + 0.7 Z_B), \qquad W_B = Z_B, \qquad O_B = Z_B, \\
H' &= X_A \otimes (-X_B + 0.7 Z_B),
\end{aligned}
\end{equation}
where $H'$ is the transformed Hamiltonian.
The two Hamiltonians give identical autocorrelations of $O_B$.
When we keep the natural evolution fixed at $U = e^{-0.6iH}$
and use the input state $|0\rangle_A$ with the usual EPR-pair resources,
direct evaluation of the full recovery circuit gives
$p^{\rm acc} = 0.5056$ for the correct decoder $U^*$,
but only $p^{\rm acc} = 0.3291$ for the decoder $(U')^*$.
If the transformation is applied to both the natural evolution and the decoder,
the probability returns to $0.5056$.

Sign changes of the couplings can also leave the probe autocorrelations unchanged.
In the Dicke model, this occurs even when the measured probe observables
have a trivial commutant.
For the truncated cavity,
the commutant of $\{\hat n,a+a^\dagger\}$ has dimension one,
as verified numerically.
Nevertheless, the probe parity transformation
\begin{equation}
W_B = e^{i\pi\hat n}
\end{equation}
leaves $\hat n$ unchanged and sends $X = a + a^\dagger$ to $-X$.
Since the autocorrelation $C_X$ contains $X$ twice,
it is unchanged by this sign transformation.
For the Dicke Hamiltonian,
the same transformation sends $g$ to $-g$,
as verified numerically to $10^{-15}$.
This is equivalent to rotating the spins by $\pi$ about the $z$ axis
and is therefore also related to the system-side transformation described above,
so the sign of $g$ cannot be determined from these probe autocorrelations
and is fixed by assuming positive coupling.

Finally,
changing $H$ to $-H$ is another possible ambiguity.
For a general Hamiltonian,
this is not a unitary conjugation and therefore
does not represent a gauge transformation of the type discussed above,
so using the opposite sign generally gives an incorrect decoder.
Because two Hamiltonians producing the same probe data
can lead to different recovery performance,
probe-side ambiguities and the signs of the couplings must be fixed
by the assumed model prior (Table~\ref{tab:access_model}),
unless the recovery performance can be shown to be invariant
under the transformation for the model being studied.

These examples also show why local identifiability does not guarantee
a unique solution over the full parameter range.
For example, the signal $C(\lambda) = \lambda^2$
has a nonzero derivative when $\lambda \ne 0$,
but it cannot distinguish $\lambda$ from $-\lambda$,
and such a discrete ambiguity need not reduce the rank of $J_C$.
By contrast, a continuous gauge transformation
can produce a direction along which the signals do not change
and can therefore make $J_C$ rank deficient,
whereas a loss of rank at a special parameter value
does not necessarily imply the existence of a gauge.

The end-to-end recovery guarantee therefore requires several assumptions.
The true Hamiltonian must belong to the chosen model family,
and the allowed parameter domain must exclude other parameter values
that produce the same probe data but lead to inequivalent decoders.
The Jacobian $J_C$ must have full column rank near the true parameters,
and the fitting procedure must converge to the correct local solution.
Under these conditions, the decoder can be constructed from probe-only data
and its error can be related to the recovery performance.
This does not establish the recovery of an arbitrary unknown Hamiltonian,
nor does $\sigma_{\min}(J_C) > 0$ exclude distant parameter values
that produce identical data.
A general proof of global identifiability for iTAM,
possibly using smoothed-analysis methods similar to those of Ref.~\cite{chen2025probe},
remains an open problem.
The smoothed-analysis guarantee of Ref.~\cite{chen2025probe}
applies to the measurement model and estimator of quantum probe tomography
and cannot be applied directly to iTAM.

\subsection{Computational cost}
\label{sec:ok_cost}

We finally consider the computational cost of Hamiltonian learning.
The fitting procedure in Eq.~\eqref{eq:Saprime_fit}
requires evaluating $C_{O_\alpha}^{\rm model}(t_k;\lambda)$
for different candidate parameters.
For a general many-body Hamiltonian,
this can be as difficult as simulating the full quantum dynamics,
so a direct classical calculation may require computational resources
that grow exponentially with the system size.

There are three possible approaches to reducing this cost.
The first approach is to fit only low-order autocorrelation moments
in Eq.~\eqref{eq:Saprime_moments}.
For a $k$-local Hamiltonian on a bounded-degree interaction graph,
these moments are local polynomials in the couplings within a bounded distance of the probe
by the nested-commutator structure of the time evolution.
At fixed moment order, locality, local dimension, and interaction degree,
they can therefore be evaluated classically at a cost independent of the total system size.
The second approach is to calculate the model autocorrelations
on the programmable quantum processor.
Because the processor is assumed to implement $e^{\pm iH(\lambda)t}$
for a specified candidate Hamiltonian,
it can also be used to evaluate the corresponding probe signals.
The third approach is to restrict the model to a family
that can be simulated efficiently on a classical computer,
as in our numerical benchmarks using exact diagonalization of small systems,
which can be extended to larger models by Krylov-subspace propagation
of $e^{-iHt}$~\cite{hochbruck1997krylov}.

The appropriate method depends on the Hamiltonian
and the available computational resources.
Among these approaches,
low-order moment fitting provides a possible scalable method for local Hamiltonians,
although its fixed-cost property applies only under the locality assumptions stated above.
It does not apply directly to the Dicke model,
whose collective interactions do not have bounded-degree locality,
or to the exact diagonalization used in our benchmarks.
We therefore do not claim that the full fitting procedure is computationally efficient
for arbitrary many-body Hamiltonians.

\section{Numerical Details}
\label{sec:numdetails}

This appendix provides the numerical methods and results supporting Sec.~\ref{sec:results}.
We first describe the numerical methods and their validation
(Appendix~\ref{sec:grover_SI_numerics}),
and then compare conditional fidelity, acceptance probability,
and accepted overlap for the oracle decoder (Appendix~\ref{sec:index}).
Next, we examine the short-time law and long-time dephasing
of the reduced dynamics (Appendix~\ref{sec:app_analytic_fig}),
the scaling and generality of the amplified protocol
(Appendix~\ref{sec:app_amp_figs}),
an all-spin probe benchmark (Appendix~\ref{sec:allspin}),
and the gate and storage noise models for the error budget
(Appendix~\ref{sec:grover_SI_noise}).
Finally, we test iTAM across Hamiltonians and system sizes
(Appendices~\ref{app:extended_results} and~\ref{sec:app_sysize}),
under finite-shot and Gaussian measurement noise
(Appendices~\ref{sec:app_finite-shot} and~\ref{sec:itam_numerics}),
and under model mismatch (Appendix~\ref{sec:app_mismatch}).

\subsection{Numerical methods and validation}
\label{sec:grover_SI_numerics}

We use several independent numerical methods to check the amplified protocol.
The first method directly simulates the five-register circuit by tensor contractions,
the second uses the Jordan decomposition and diagonalizes the matrix
$K_V = \ell_V \ell_V^\dagger$ (Eq.~\eqref{eq:KV_def}),
and the third evaluates the closed expressions in terms of the Choi spectrum.
These methods allow independent comparisons of the acceptance probability
and conditional fidelity,
and the direct circuit simulation, Jordan reduction, and Choi spectral formulas
agree to within $10^{-16}$--$3 \times 10^{-15}$,
including tests with complex Hamiltonians.
We also calculate ensemble entanglement fidelity and average state fidelity.
For an input space of dimension $d_S$,
which can be the full Hilbert space or the symmetric subspace,
the latter is obtained from
\begin{equation}
\bar F = \frac{d_S F_{\rm ent} + 1}{d_S + 1}.
\end{equation}
For amplification with optimized phases,
we optimize sequences of rotations about $P_V$ and $P_D$,
where each Jordan block is represented by an SU(2) rotation,
and we also optimize the ensemble fidelity over bounded spectral amplitude functions
at fixed acceptance probability.

For Haar-random dynamics, the mean Choi purity is
\begin{equation}
\mathbb E_U \tr\omega_t^2
= \frac{d_A^2 + d_B^2 - 2}{d_A^2 d_B^2 - 1},
\label{eq:haar_choi_purity}
\end{equation}
which follows from the second moment of Haar-random unitaries.
For $d_B\ge d_A$, the Choi state has full rank $d_A^2$ with probability one,
and the mean squared unweighted coefficient of variation
$\mathrm{CV}_0^2 = d_A^2 \tr \omega_t^2 - 1$
of all $d_A^2$ eigenvalues (Sec.~\ref{sec:grover_effect})
is therefore
\begin{equation}
\mathbb E[\mathrm{CV}_0^2]
= \frac{(d_A^2 - 1)^2}{d_A^2 d_B^2 - 1}
\approx \frac{d_A^2}{d_B^2}
\end{equation}
for large dimensions.
Table~\ref{tab:haar_validation} compares these predictions with direct Haar sampling,
and the numerical averages agree with the analytical predictions at the reported precision.

\begin{table*}[tbp]
\centering
\caption{
\textbf{Numerical verification of Choi purity and spectral spread for Haar-random dynamics.}
The numerical columns report sample averages over the indicated numbers
of independent Haar-random unitaries on $\mathcal{H}_A \otimes \mathcal{H}_B$,
whereas the exact columns evaluate the mean Choi purity $\mathbb{E}_U \tr\omega_t^2$
from Eq.~\eqref{eq:haar_choi_purity} and the mean squared unweighted
coefficient of variation $\mathbb{E}[\mathrm{CV}_0^2]$ (Sec.~\ref{sec:grover_effect}).}
\label{tab:haar_validation}
\setlength{\tabcolsep}{6pt}
\begin{tabular}{@{}cccccc@{}}
\toprule
$(d_A,d_B)$
& Samples
& Purity, numerical
& Purity, exact
& $\mathrm{CV}_0^2$, numerical
& $\mathrm{CV}_0^2$, exact \\
\midrule
$(4,6)$
& $200$ & $0.0869$ & $0.0870$ & $0.391$  & $0.391$  \\
$(4,12)$
& $200$ & $0.0686$ & $0.0686$ & $0.0971$ & $0.0977$ \\
$(8,24)$
&  $60$ & $0.0173$ & $0.0173$ & $0.107$  & $0.108$  \\
\bottomrule
\end{tabular}
\end{table*}

\subsection{Numerical results for fidelity, cost, and accepted overlap}
\label{sec:index}

We compare the acceptance probability, conditional fidelity, and accepted overlap.
For the oracle decoder, using the universal upper bound $1/d_A$ (Lemma~\ref{lem:kinematic}),
we recall the accepted-overlap deficit $\delta_{\rm acc}$ (Eq.~\eqref{eq:delta_def})
and define the conditional fidelity deficit $\delta_{\rm cond}$ alongside
the accepted-overlap identity (Eq.~\eqref{eq:purity}),
\begin{equation}
\begin{aligned}
w_{\rm acc}^{\rm oracle}
&= p^{\rm acc}F^{\rm cond}
= \frac{\tr[\sigma_A(t)^2]}{d_A}, \\
\delta_{\rm acc}
&= \frac1{d_A} - w_{\rm acc}^{\rm oracle}, \qquad
\delta_{\rm cond}
= 1 - F_{\rm oracle}^{\rm cond}.
\end{aligned}
\end{equation}
Table~\ref{tab:numerical_anatomy} compares two cavity dimensions
for the Dicke benchmark with $N=2$, $g=2$, $t=5$, and GHZ input.
Both the accepted overlap and the conditional fidelity decrease
when $n_{\rm cav}$ increases from $6$ to $18$ at these parameters,
a behavior that depends on the dynamics at the chosen time.
The accepted-overlap deficit follows directly from the purity identity,
and the values $0.137$ and $0.157$ are both below the Haar reference $0.1875$.

\begin{table}[tbp]
\centering
\caption{
\textbf{Oracle recovery for two cavity dimensions.}
Results are shown for cavity dimensions $n_{\rm cav} = 6$ and $18$
in the Dicke benchmark ($N=2$ two-level systems, $g=2$, $t=5$, and a GHZ input state).
Here, $d_A=4$, so the universal upper bound on the unamplified accepted overlap is $1/d_A=0.25$.
For the ideal strongly scrambling reference,
the difference between this bound and the accepted overlap
is $\delta_{\rm acc} = (d_A-1)/d_A^2 = 0.1875$.}
\label{tab:numerical_anatomy}
\setlength{\tabcolsep}{6pt}
\begin{tabular}{@{}lcc@{}}
\toprule
Quantity
& $n_{\rm cav}= 6$
& $n_{\rm cav}=18$ \\
\midrule
$F^{\rm cond}_{\rm oracle}$
& $0.675$ & $0.596$ \\
$p^{\rm acc}_{\rm oracle}$
& $0.167$ & $0.155$ \\
$w_{\rm acc}^{\rm oracle}$
& $0.113$ & $0.0927$\\
$\tr[\sigma_A(t)^2]$
& $0.452$ & $0.371$ \\
$\delta_{\rm cond}$
& $0.325$ & $0.404$ \\
$\delta_{\rm acc}$
& $0.137$ & $0.157$ \\
\midrule
Universal upper bound $1/d_A$
& $0.25$  & $0.25$  \\
Haar reference $\delta_{\rm acc}$
& $0.1875$& $0.1875$\\
\bottomrule
\end{tabular}
\end{table}

To compare recovery quality and cost more broadly,
Table~\ref{tab:limits} shows trivial dynamics,
the Dicke benchmark, and a Haar-random scrambler.
Trivial dynamics has acceptance probability one
but conditional fidelity only $1/d_A$,
because the accepted state is maximally mixed
and does not recover the input information.
In contrast, the Haar-random circuit
approaches unit conditional fidelity
but has acceptance probability close to $1/d_A^2$,
while the Dicke benchmark lies between these two limits.
For comparison, the Haar simulation at $d_B=16$ gives
\begin{equation}
\begin{gathered}
F^{\rm cond} = 0.958,  \qquad p^{\rm acc}     = 0.0659, \\
w_{\rm acc}  = 0.0632, \qquad \tr[\sigma_A^2] = 0.253,
\end{gathered}
\end{equation}
showing that as the probe dimension increases,
these values approach the expected strong-scrambling limits.
These results show why acceptance probability
and conditional fidelity must be reported separately,
since a large accepted overlap does not by itself imply accurate state recovery.

\begin{table*}[tbp]
\centering
\caption{
\textbf{Recovery fidelity and cost for different types of dynamics.}
Oracle results are shown for three dynamical regimes with $d_A = 4$ and a GHZ input state.
The Dicke benchmark uses $N = 2$ two-level systems, $g = 2$, $t = 5$, and $d_B = 6$.
The Haar row averages over $400$ random unitary instances with $d_B = 32$.
In the Haar row,
the accepted overlap $w_{\rm acc}$ is averaged separately over realizations
and is not calculated as the product of the two reported means.}
\label{tab:limits}
\setlength{\tabcolsep}{6pt}
\begin{tabular}{@{}lccccc@{}}
\toprule
Dynamics
& $F^{\rm cond}$
& $p^{\rm acc}$
& $1/p^{\rm acc}$
& $\tr[\sigma_A^2]$
& $w_{\rm acc}$ \\
\midrule
Trivial, $U = \id$
& $0.25$ & $1$ & $1$ & $1$ & $0.25$ \\
Dicke benchmark
& $0.675$ & $0.167$ & $5.97$ & $0.452$ & $0.113$ \\
Haar, $d_B = 32$
& $0.989$ & $0.0634$ & $15.8$ & $0.251$ & $0.0627$ \\
\bottomrule
\end{tabular}
\end{table*}

We also test the stability bounds of Theorem~\ref{thm:main}
(Eqs.~\eqref{eq:pacc_stab} and~\eqref{eq:quality}) under coupling perturbations
$\delta g \in [10^{-3},3\times10^{-2}]$.
The observed acceptance-probability and fidelity changes remain below their respective bounds,
which exceed the observed errors by approximately
$1.6$--$3.0$ and $2.1$--$2.5$ orders of magnitude, respectively.
For $\delta g\gtrsim 10^{-2}$,
the fidelity bound can exceed one and becomes uninformative as an absolute error estimate,
whereas the observed fidelity change remains below $0.03$ over the tested range.

\begin{figure*}[tbp]
\centering
\includegraphics[width=\textwidth]{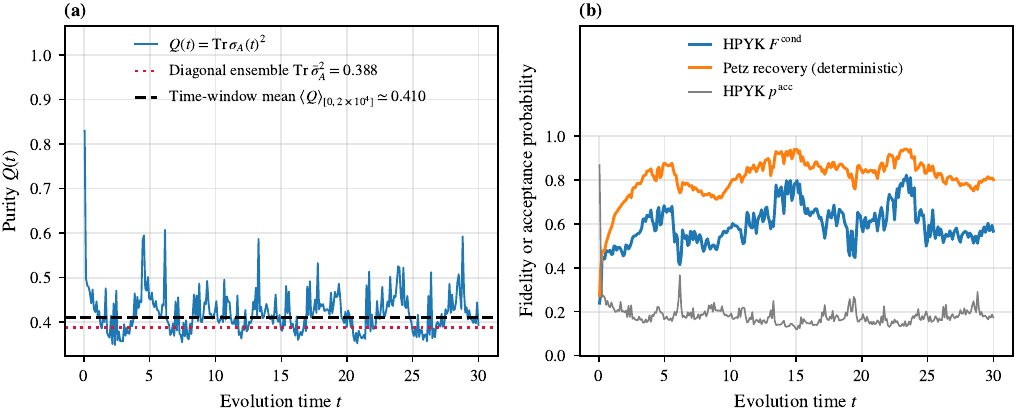}
\caption{
\textbf{Time-averaged purity and comparison with Petz recovery.}
Results are shown for the Dicke benchmark with $N = 2$ two-level systems
(system dimension $d_A = 2^N = 4$), cavity Fock-space cutoff $n_{\rm cav} = 6$,
coupling strength $g = 2$, and a Greenberger--Horne--Zeilinger (GHZ) input state
over evolution time $0 \le t \le 30$.
(a)~Purity $Q(t) = \tr[\sigma_A(t)^2]$ of the reduced natural-system state $\sigma_A(t)$
(blue solid curve).
The red dotted line shows the purity of the infinite-time averaged state,
$\bar Q = \tr[\bar\sigma_A^2] = 0.388$.
The black dashed line shows the average of the purity
over $0 \leq t \leq 2 \times 10^4$ (sampled),
$\langle Q\rangle_{[0, 2 \times 10^4]} \simeq 0.410$.
The two values use different averaging operations,
so their difference is not an evaluation of the variance in Eq.~\eqref{eq:purity_variance}.
(b)~Conditional fidelity $F^{\rm cond}$ of the HPYK circuit (blue solid curve),
recovery fidelity of the deterministic Petz map with maximally mixed reference state
$\tau_A = \mathbf{1}_A/d_A$ (orange solid curve),
and acceptance probability $p^{\rm acc}$ of the HPYK circuit (thin gray curve)
as functions of evolution time $t$.
The Petz fidelity exceeds the HPYK conditional fidelity by at least $0.027$
throughout $0 \le t \le 30$.}
\label{fig:timeavg_petz}
\end{figure*}

To further illustrate the long-time dynamics,
Fig.~\ref{fig:timeavg_petz} shows the behavior of both the reduced-state purity
and the recovery fidelities.
As shown in Fig.~\ref{fig:timeavg_petz}(a),
the mean of the instantaneous purity over $0 \le t \le 2 \times 10^4$,
$\langle Q\rangle_{[0,2\times10^4]} \simeq 0.410$ (sampled average),
differs from the purity of the infinite-time dephased state, $\bar Q = 0.388$.
The identity in Eq.~\eqref{eq:purity_variance}
accounts for the corresponding difference of infinite-time averages.
The two numerical values shown here use different averaging intervals,
so their difference is not itself the exact infinite-time variance.
Correspondingly, Fig.~\ref{fig:timeavg_petz}(b)
compares the conditional fidelity of the HPYK circuit with the Petz recovery fidelity,
demonstrating that the Petz fidelity consistently provides an upper reference over time.

\subsection{Short-time law, long-time dephasing, and coupling dependence}
\label{sec:app_analytic_fig}

We first examine the purity $Q(t) = \tr[\sigma_A(t)^2]$
of the reduced natural-system state,
whose exact trace is plotted in Fig.~\ref{fig:timeavg_petz}(a),
and compare it numerically with the short-time expansion
and the diagonal-ensemble reference.
At $g=2$, the short-time behavior is well described by
\begin{equation}
Q(t) = 1-c_2 t^2 + O(t^3),
\end{equation}
where the fitted value $c_2 = 79.99$ agrees with the direct evaluation
of Eqs.~\eqref{eq:short_time_quadratic} and~\eqref{eq:c2_dicke}, which is $80.00$.
The quadratic approximation is accurate only at short times,
as the comparison over $0 \le t \le 0.15$ shows.
At longer times, the purity continues to fluctuate around the dephased-state value $\bar Q$,
and these fluctuations persist in simulations up to $t = 2000$
without a return close to the initial purity $Q(0) = 1$.

The coupling strength affects both the oscillation time scale
and the dephased-state purity $\bar Q$.
As $g$ increases, the spectral width $\Delta_H$ grows
and the characteristic time scale $2\pi/\Delta_H$ decreases.
Over the tested range, the diagonal-ensemble purity instead increases
from $0.336$ at $g = 0.5$ to $0.413$ at $g = 3$.
Thus, stronger coupling need not lower the dephased-state purity in this model,
although this comparison does not determine the corresponding dependence
of $\overline{Q(t)}$ on $g$.

\subsection{Scaling, parameter dependence, and generality of the amplified protocol}
\label{sec:app_amp_figs}

\begin{figure*}[tbp]
\centering
\includegraphics[width=\textwidth]{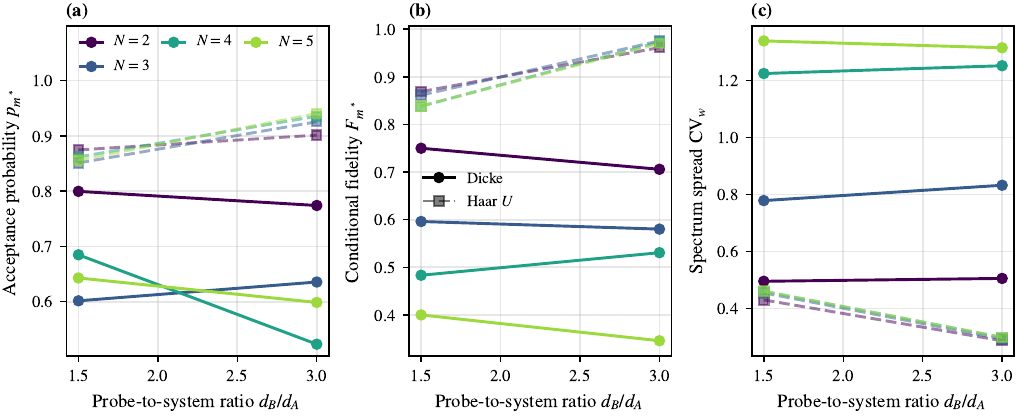}
\caption{
\textbf{Dependence of Grover amplification on system size.}
Results are shown for $N=2,\ldots,5$ two-level systems
(system dimension $d_A = 2^N$) and probe dimensions $d_B = 1.5 d_A$ and $3 d_A$.
Solid lines with circles represent the Dicke model (at $g = 2$ and $t = 5$),
and dashed lines with squares represent Haar-random unitaries of the same dimensions,
with colors indicating the system size $N$.
Each Haar-random point is the average over $30$ independent samples,
and each Dicke point is calculated for a fixed Hamiltonian without random sampling.
The iteration count $m^*$ is chosen separately for each sample,
so its sample average can be noninteger.
Panels~(a), (b), and~(c) show
the amplified acceptance probability $p_{m^*}$,
the amplified conditional fidelity $F_{m^*}$,
and the relative spread $\mathrm{CV}_w$ of the Choi eigenvalues,
measured by their input-weighted coefficient of variation, respectively,
for a Greenberger--Horne--Zeilinger (GHZ) input state.
The iteration count $m^*$ maximizes the product $p_m F_m$.}
\label{fig:grover_N}
\end{figure*}

\begin{figure*}[tbp]
\centering
\includegraphics[width=\textwidth]{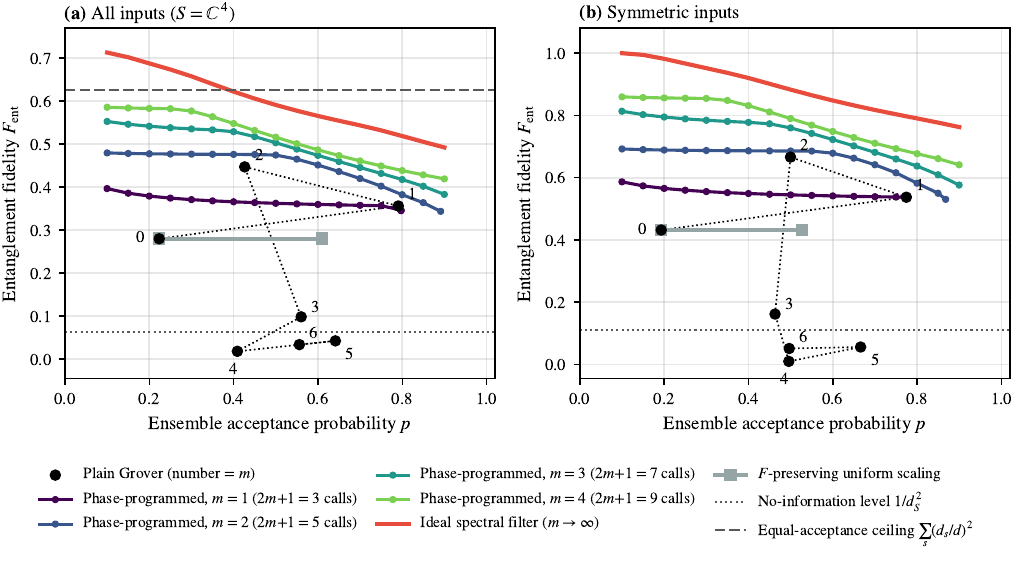}
\caption{
\textbf{Recovery fidelity versus acceptance probability for different spectral filters.}
Results are for the Dicke model with $N=2$ two-level systems
($d_A=4$), $d_B=6$, $g=2$, and $t=5$, using the oracle decoder.
Panel~(a) allows any input in $S = \mathbb C^4$,
while panel~(b) restricts the input to the three-dimensional triplet subspace.
The horizontal axis gives the input-averaged acceptance probability $p$,
and the vertical axis gives the entanglement fidelity $F_{\rm ent}$
of the accepted output with respect to a maximally entangled input
between $S$ and an external reference.
Black dots show ordinary Grover amplification for $m=0,\ldots,6$,
with dotted lines indicating the order of the iterations.
The gray line with squares shows uniform rescaling of the acceptance
amplitudes, which increases $p$ up to $p_0/\sin^2\theta_{\max}$
without changing the unamplified fidelity.
Here, $p_0$ is the unamplified acceptance probability and
$\theta_{\max}$ is the largest Jordan angle among modes with nonzero input weight.
Colored curves show Grover amplification with numerically optimized phases
with $m=1,\ldots,4$ rounds ($2m+1$ mirror calls).
The red curve is an ideal benchmark obtained by optimizing over real
spectral amplitudes in $[-1,1]$ that are equal for degenerate Jordan angles,
without imposing a circuit-depth limit.
The filters are optimized to maximize $F_{\rm ent}$ with a requested
minimum acceptance probability between $0.1$ and $0.9$.
The horizontal coordinates show the actual acceptance probabilities.
Horizontal dotted lines mark the no-information level $1/d_S^2$,
where $d_S=\dim S$.
In panel~(a), the horizontal dashed line marks the symmetry ceiling
$\sum_s (d_s/d_A)^2 = (3/4)^2 + (1/4)^2 = 0.625$ for input-independent acceptance probability, where $d_s$ is the dimension of total-spin sector $s$.
The ideal filter exceeds this ceiling at small $p$ by preferentially
accepting triplet inputs.
At the requested minimum $p=0.1$, the sector-averaged acceptance
probabilities are $0.126$ for triplet inputs and $0.021$ for the singlet.
The higher fidelity thus results from preferential acceptance of triplet inputs,
rather than recovery of coherence between the singlet and triplet sectors.}
\label{fig:grover_filters}
\end{figure*}

\begin{figure*}[tbp]
\centering
\includegraphics[width=\textwidth]{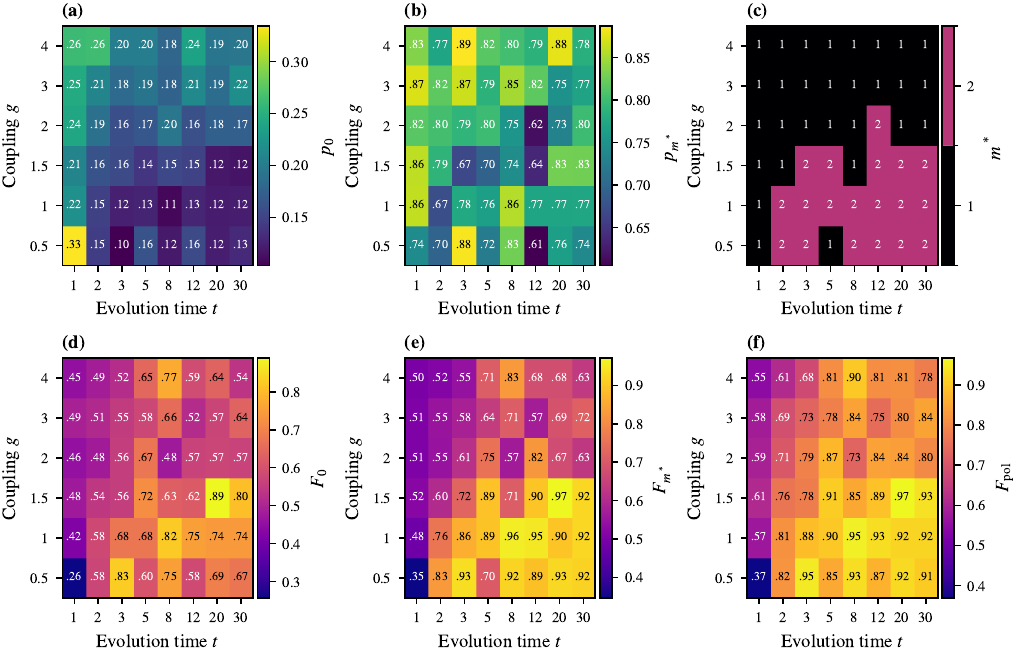}
\caption{
\textbf{Dependence of recovery on coupling strength and evolution time.}
Results are shown for the Dicke model with $N = 2$ two-level systems
(system dimension $d_A = 2^N = 4$),
probe dimension $d_B = 6$, and a Greenberger--Horne--Zeilinger (GHZ) input state
across a $6 \times 8$ grid ($g \in \{0.5, 1, 1.5, 2, 3, 4\}$ and
$t \in \{1, 2, 3, 5, 8, 12, 20, 30\}$, with numerical values printed in each cell).
(a)~unamplified acceptance probability $p_0$,
(b)~amplified acceptance probability $p_{m^*}$, and
(c)~Grover iteration count $m^*$ maximizing $p_m F_m$.
(d)~unamplified conditional fidelity $F_0$,
(e)~amplified conditional fidelity $F_{m^*}$, and
(f)~ideal polar fidelity $F_{\rm pol}$.
The iteration count $m^*$ maximizes the product $p_m F_m$
over $0 \le m \le \lceil\pi d_A/4\rceil+1$.
Results for the larger probe dimension $d_B = 18$ are summarized in the text.}
\label{fig:grover_gt}
\end{figure*}

\begin{figure*}[tbp]
\centering
\includegraphics[width=\textwidth]{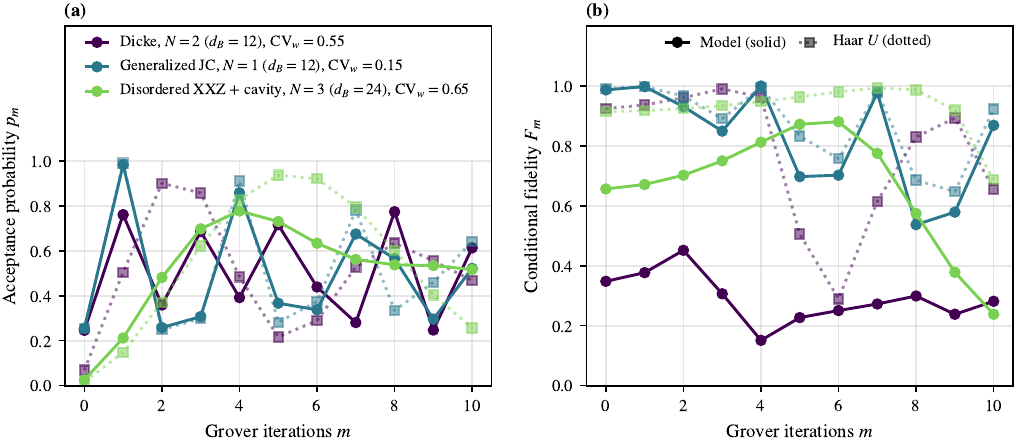}
\caption{
\textbf{Grover amplification for different Hamiltonian models.}
Solid curves with circles show results for three Hamiltonian models:
the Dicke model with $N = 2$ spins (system dimension $d_A = 2^N = 4$)
and probe dimension $d_B = 12$,
the generalized Jaynes--Cummings (generalized JC) model with $N = 1$ ($d_A = 2$) and $d_B = 12$,
and the disordered cavity-coupled XXZ spin chain with $N = 3$ ($d_A = 8$) and $d_B = 24$.
Dotted curves with squares show reference results for Haar-random unitaries $U$
of the matching dimensions $(d_A, d_B)$ in matching colors.
All models use coupling strength $g = 2$ and evolution time $t = 5$.
In the disordered XXZ chain, the cavity couples transversely through
$g \sum_i c_i S^x_i(a + a^\dagger)$ with site-dependent fields $h_i S^z_i$
(Sec.~\ref{sec:benchmark_models}).
For each model, a single random input state is used and held fixed
across all Grover iteration rounds $m = 0,\ldots,10$.
Panels~(a) and~(b) compare the acceptance probability $p_m$
and conditional fidelity $F_m$, respectively, as functions of $m$.
The legend in panel~(a) reports the relative spread of the Choi eigenvalues,
measured by the input-weighted coefficient of variation $\mathrm{CV}_w$
for each model's random input.}
\label{fig:grover_gen}
\end{figure*}

This subsection provides extended numerical results for the amplified protocol.
Figure~\ref{fig:grover_N} examines whether amplification remains effective
as the system size grows,
and Fig.~\ref{fig:grover_filters} evaluates how far receiver-side spectral filters
can go beyond plain Grover iteration.
Figure~\ref{fig:grover_gt} tests whether the gain persists across coupling strengths
and evolution times rather than requiring a fine-tuned choice of parameters,
and Fig.~\ref{fig:grover_gen} checks whether the behavior extends
to Hamiltonians beyond the Dicke model.
Results for $N=3$ and for $d_B=18$, which repeat these figures for other parameters,
are given in the text.

Figure~\ref{fig:grover_N} shows how the amplified protocol scales with the number of spins
for $N=2,\ldots,5$.
For Haar-random unitaries with $d_B = 3d_A$,
the selected iteration number follows approximately
\begin{equation}
m^* \simeq \frac{\pi d_A}{4},
\end{equation}
with sample-averaged values of approximately
$2.1$, $5.8$, $12$, and $24$ for
$N=2$, $3$, $4$, and $5$.
Each Haar-random point is an average over $30$ independent samples,
and the optimum is an integer for each sample.
It is the same in all samples for $N = 4$ and $5$,
and it takes the values $5$ and $6$ for $N = 3$
and $2$ and $3$ for $N = 2$.
The input-weighted coefficient of variation $\mathrm{CV}_w$ of the populated Choi spectrum
is about $0.45$ at $d_B = 1.5d_A$ and $0.30$ at $d_B = 3d_A$ for every $N$,
and amplification brings the acceptance probability to between $0.85$ and $0.94$
with a conditional fidelity of $0.84$ to $0.87$ at $d_B = 1.5d_A$ and $0.96$ to $0.98$
at $d_B = 3 d_A$ (compared with unamplified acceptance probabilities of
$0.07$, $0.017$, $0.004$, and $0.001$ at $d_B = 3d_A$).
The Dicke model, whose permutation symmetry restricts the dynamics, has a larger $\mathrm{CV}_w$,
which grows from about $0.5$ at $N=2$ to $1.3$ at $N=5$,
so that the spectrum is far from flat.
At $d_B = 1.5d_A$ the amplified acceptance probability stays between $0.5$ and $0.8$
(with $m^* \le 8$), while the conditional fidelity at the selected iteration falls
from $0.75$ at $N=2$ to $0.40$ at $N=5$.
Amplification therefore keeps compensating for the loss of acceptance probability
as the system grows,
but it does not remove the restrictions imposed by the natural-system dynamics
or compensate for the loss of fidelity.

Figure~\ref{fig:grover_filters} compares receiver-side spectral filters for $N=2$
on the full input space (panel~(a)) and on the symmetric subspace (panel~(b)).
Uniform rescaling of the amplitudes raises the acceptance probability
but leaves the entanglement fidelity at its unamplified value.
Ordinary Grover amplification changes both quantities along the numbered trajectory.
On the full input space it takes
$(p,F_{\rm ent}) = (0.22,0.28)$ at $m = 0$ to $(0.79,0.36)$ at $m = 1$.
Amplification with optimized phases instead optimizes the fidelity
at a requested acceptance probability.
At $p=0.1$ the entanglement fidelity increases monotonically
with the number of rounds $m=1,\ldots,4$,
from $0.40$ to $0.59$ on the full input space and from $0.59$ to $0.86$ on the symmetric subspace,
and approaches the values of the ideal filter, which are $0.71$ and $1.00$, respectively.
The ideal filter exceeds the equal-acceptance ceiling $0.625$ at small $p$
because it accepts the triplet inputs with a higher probability than the singlet input,
as stated in the caption.

For $N=3$ ($d_B=12$, $g=2$, $t=5$), repeating the filter comparison gives the following.
At $p=0.1$ and $m=1,2,3$ the entanglement fidelity is $0.14$, $0.22$, and $0.25$
on the full input space and $0.40$, $0.61$, and $0.68$ on the symmetric subspace.
The ideal filter gives $0.45$ on the full input space and reaches $1.00$
on the symmetric subspace at $p=0.143$.
For the same $m$, the gap to the ideal filter is therefore larger than for $N=2$,
which means that more rounds are required as the input space grows.

Turning to the coupling-time scans
(Fig.~\ref{fig:grover_gt} for $d_B = 6$ on a $6 \times 8$ grid of $48$ points,
and an unplotted $8 \times 9$ grid of $72$ points for $d_B = 18$),
amplification is not confined to a fine-tuned choice of $(g,t)$.
The summary over all $120$ grid points, namely $F_{m^*} \ge F_0$ and the median gains,
is given in Sec.~\ref{sec:grover_numerics}.

Specifically, for $d_B = 6$,
the unamplified acceptance probability $p_0$ lies between $0.10$ and $0.33$,
and amplification raises it to between $0.61$ and $0.89$,
using one iteration at $29$ of the $48$ points and two iterations at the remaining $19$.
The unamplified fidelity $F_0$ never exceeds $0.89$,
whereas the amplified fidelity $F_{m^*}$ exceeds $0.9$ at $9$ points
and reaches $0.97$ at $(g,t) = (1.5, 20)$.
For $d_B = 18$,
$p_0$ lies between $0.09$ and $0.24$ and $p_{m^*}$ between $0.67$ and $0.96$,
with $m^* = 1$, $2$, and $4$ at $43$, $28$, and $1$ of the $72$ points, respectively;
$F_{m^*}$ exceeds $0.9$ at $25$ points (compared with $6$ points for $F_0$)
and reaches $0.99$ at $(g,t) = (1, 20)$.

Figure~\ref{fig:grover_gen} shows that
the amplification of the acceptance probability is not specific to the Dicke model.
One iteration raises it from $0.26$ to $0.98$ for the generalized Jaynes--Cummings model
and from $0.25$ to $0.76$ for the Dicke model.
For the disordered cavity-XXZ chain, whose unamplified acceptance is $0.03$,
it reaches $0.78$ at $m=4$.
The fidelity depends on the model.
It is already high for the generalized Jaynes--Cummings model and rises from $0.987$ to $0.998$,
while it rises from $0.66$ to $0.81$ at $m=4$ and $0.87$ at $m=5$ for the disordered chain.
The uniform XXZ chain with the same coupling stays at about $0.14$ for every $m$,
because its spin-flip and reflection symmetries split $A$ into four sectors
and limit the fidelity to $\max_s q_s\approx 0.38$ for this input.

\subsection{All-spin benchmark with a spin-\texorpdfstring{$\tfrac{1}{2}$}{1/2} probe}
\label{sec:allspin}

The probe $B$ and its EPR partner $B'$ need not be bosonic modes.
In the Dicke, generalized Jaynes--Cummings, and cavity-XXZ benchmarks above,
$B$ is the truncated cavity mode.
Since a projection onto a single Bell state is difficult for photonic modes,
we also consider the case in which \emph{every} subsystem is a spin-$\tfrac{1}{2}$.
The system $A$ consists of $N_A=2$ qubits ($d_A=4$),
the probe $B$ of $N_B$ qubits ($d_B=2^{N_B}$),
and $B'$ is a second register of $N_B$ qubits.
The $\Phi$-projection is then the product of $N_B$ two-qubit Bell-state projections on $BB'$,
that is, a transversal Bell-state projection of $N_B$ EPR pairs
(one controlled-NOT and one Hadamard per pair, followed by $Z$ measurements).
The natural dynamics is the open XXZ chain
\begin{equation}
H = \sum_{i=1}^{N_A+N_B-1} J
\left( S^x_i S^x_{i+1} + S^y_i S^y_{i+1} + \Delta S^z_i S^z_{i+1} \right),
\end{equation}
optionally with the next-nearest-neighbor term
$J_2 \sum_{i} \left( S^x_i S^x_{i+2} + S^y_i S^y_{i+2} + \Delta S^z_i S^z_{i+2} \right)$
added to $H$, with $J=1$,
in which the first $N_A$ sites form $A$ and the remaining sites form $B$.
The case $\Delta=1$ is the isotropic Heisenberg chain.
The nearest-neighbor chains are integrable.
The optional next-nearest-neighbor term $J_2$ breaks integrability.
All other ingredients (GHZ input, oracle decoder $V=U^*$, $t=5$ unless stated otherwise)
are those of Sec.~\ref{sec:grover_numerics}.
Only the Hamiltonian is changed, so the formulas for $(p_m,F_m)$ apply without modification.

The couplings of this model can also be determined by iTAM.
For $N_A = 2$ and $N_B = 3,4$ with $J = 1$ and $\Delta = 0.5$,
the two singular values of the Jacobian of the probe-only autocorrelations
with respect to $(J,\Delta)$ at $t\in[0.5,5]$ are $1.14$ and $0.61$ for $N_B=3$
and $1.27$ and $0.64$ for $N_B=4$.
Both are positive, so $J$ and $\Delta$ are locally identifiable from the probe alone.

Table~\ref{tab:spinB} shows that the all-spin probe behaves like the Dicke probe.
For the Heisenberg chain with $N_B=4$ ($d_B=16$) at $t=5$,
the unamplified pair is $(p_0,F_0)=(0.112,0.572)$,
and one and two Grover iterations give $(0.643,0.638)$ and $(0.745,0.791)$.
The XXZ chain with $\Delta=0.5$ gives $(0.126,0.554)$, $(0.663,0.625)$, and $(0.650,0.801)$.
In all twelve cases of Table~\ref{tab:spinB} the amplified acceptance probability exceeds $0.5$
after one iteration,
the fidelity increases from $m=0$ to $m=2$,
and $m=2$ maximizes the accepted overlap $p_mF_m$ among $m\le4$.
For the Heisenberg chain with $N_B=4$ at $t=20$, $F_2=0.975$ at $p_2=0.758$.

The fidelity is not limited by a symmetry ceiling
because the exchange terms transfer $S^z$ between $A$ and $B$,
so that $S^z_A$ is not conserved even though $S^z_{\rm tot}$ is.
The GHZ input has weight $1/2$ in each of the two sectors $S^z_A=\pm1$,
and fidelities above $1/2$ show that the coherence between these sectors is recovered.
The spectrum is again broad, with $\mathrm{CV}_w=0.45$--$0.73$ at $d_B=8$ and $16$,
so the plain Grover iteration stops improving after $m\simeq2$ as for the Dicke probe.
Because $A$ is located at the end of an open chain,
only the nearest probe spins are reached within the time window.
At $t=5$ and $\Delta=1$ the pair for $N_B=5$ ($d_B=32$)
differs from that for $N_B=4$ by at most $0.004$ through $m=2$,
which is why the all-spin results do not approach the Haar limit with growing $d_B$ at fixed $t$.
The numbers for the random input state, for $t=5$ and $t=20$, are similar.
The acceptance probability after one iteration lies between $0.53$ and $0.70$
for all twelve random-input cases computed.

\begin{table*}[tbp]
\centering
\caption{
\textbf{Grover amplification in spin chains.}
The table reports $(p_m,F_m)$ for $m=0,1,2$
and the input-weighted coefficient of variation $\mathrm{CV}_w$
for a GHZ input ($N_A=2$) in open chains with $J=1$.
Here, NNN denotes the additional next-nearest-neighbor coupling $J_2$.}
\label{tab:spinB}
\setlength{\tabcolsep}{6pt}
\begin{tabular}{@{}lrrccccccc@{}}
\toprule
Model & $d_B$ & $t$ & $p_0$ & $F_0$ & $p_1$ & $F_1$ & $p_2$ & $F_2$ & $\mathrm{CV}_w$ \\
\midrule
Heisenberg ($\Delta=1$) &  8 &  5 & 0.119 & 0.544 & 0.657 & 0.612 & 0.715 & 0.778 & 0.64 \\
                        &  8 & 20 & 0.091 & 0.708 & 0.581 & 0.763 & 0.813 & 0.878 & 0.56 \\
                        & 16 &  5 & 0.112 & 0.572 & 0.643 & 0.638 & 0.745 & 0.791 & 0.62 \\
                        & 16 & 20 & 0.088 & 0.769 & 0.540 & 0.848 & 0.758 & 0.975 & 0.73 \\
XXZ ($\Delta=0.5$)      &  8 &  5 & 0.130 & 0.533 & 0.674 & 0.604 & 0.631 & 0.786 & 0.65 \\
                        &  8 & 20 & 0.088 & 0.723 & 0.585 & 0.757 & 0.857 & 0.838 & 0.46 \\
                        & 16 &  5 & 0.126 & 0.554 & 0.663 & 0.625 & 0.650 & 0.801 & 0.66 \\
                        & 16 & 20 & 0.087 & 0.736 & 0.580 & 0.767 & 0.863 & 0.843 & 0.45 \\
XXZ$+$NNN 
($\Delta=0.5$, $J_2=0.5$) &  8 &  5 & 0.081 & 0.806 & 0.543 & 0.848 & 0.843 & 0.929 & 0.52 \\
                          &  8 & 20 & 0.140 & 0.510 & 0.708 & 0.572 & 0.628 & 0.709 & 0.61 \\
                          & 16 &  5 & 0.083 & 0.787 & 0.553 & 0.829 & 0.844 & 0.913 & 0.51 \\
                          & 16 & 20 & 0.087 & 0.749 & 0.568 & 0.797 & 0.821 & 0.896 & 0.55 \\
\bottomrule
\end{tabular}
\end{table*}

\subsection{Noise model for the error budget}
\label{sec:grover_SI_noise}

We simulate the full five-register circuit
for random realizations of gate and storage errors
and report the ensemble-averaged acceptance probability and conditional fidelity,
\begin{equation}
p_m = \mathbb E[p], \qquad
F_m = \frac{\mathbb E[q]}{\mathbb E[p]},
\end{equation}
where $q$ is the unnormalized accepted overlap with the target state,
so that the fidelity is calculated from the accepted ensemble rather than
by averaging the conditional fidelity of each trajectory.
We consider two error models.
First, each of the $2m+1$ decoder calls is followed by a small random unitary error,
\begin{equation}
W_j \longmapsto W_j e^{-i\epsilon X_j},
\end{equation}
where $W_j$ is either $V$ or $V^\dagger$, and
the matrices $X_j$ are independent random Hermitian matrices
drawn from a Gaussian unitary ensemble and normalized to $\norm{X_j}_{\rm op} = 1$.
Although the telescoping bound gives a worst-case state error of at most $(2m+1)\epsilon$,
the numerical errors can be smaller because the perturbations are independent.
Second, we model errors in the probe stored between amplification rounds.
After each round, a random Weyl operator $X^a Z^b$ with $0 \le a,b < d_B$
acts on $B$ with probability $q$,
where $X\ket{j} = \ket{j+1 \bmod d_B}$ and $Z\ket{j} = e^{2\pi i j/d_B}\ket{j}$
are the shift and clock operators on the $d_B$-dimensional probe
(the generalized Pauli operators).
Because the Weyl operators are sampled uniformly, including the identity,
the probability of applying a nonidentity Weyl operator is $q(1 - d_B^{-2})$,
which is the effective error probability for this stochastic model.
We do not apply a global depolarizing channel to all registers, and instead
the storage-error model acts directly on the probe register
that must remain coherent throughout amplification.

\begin{figure*}[tbp]
\centering
\includegraphics[width=\textwidth]{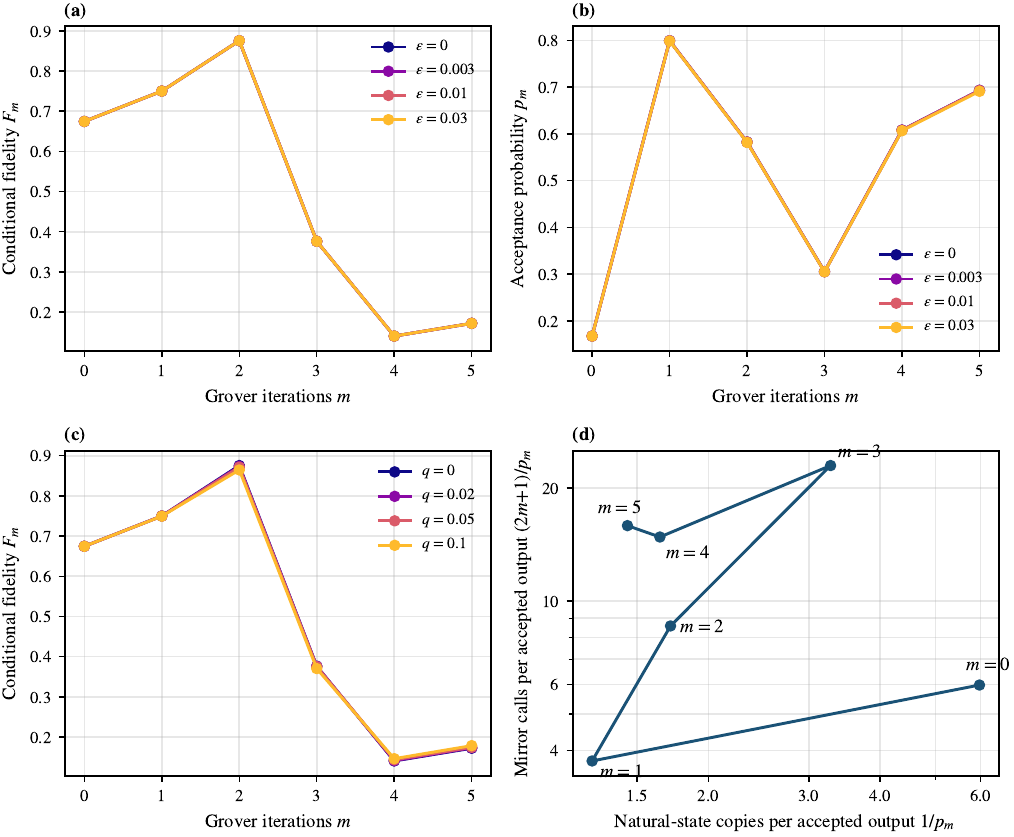}
\caption{
\textbf{Effects of noise and resource costs of Grover amplification.}
Results are shown for the Dicke model with $N = 2$ two-level systems
(system dimension $d_A = 2^N = 4$),
probe dimension $d_B = 6$, coupling strength $g = 2$,
and a Greenberger--Horne--Zeilinger (GHZ) input state at evolution time $t = 5$.
Each noisy data point is averaged over $300$ independent noise realizations.
Panel~(a) shows the conditional fidelity $F_m$ and
panel~(b) shows the acceptance probability $p_m$
versus the Grover iteration count $m$ ($m=0,\ldots,5$)
in the presence of random coherent unitary errors of strength
$\epsilon \in \{0, 0.003, 0.01, 0.03\}$ applied at every mirror decoder call.
Panel~(c) shows $F_m$ versus $m$ when random Weyl probe-storage errors
(generalized Pauli operators $X^a Z^b$ on the probe) occur
with probability $q \in \{0, 0.02, 0.05, 0.1\}$ per iteration round
(the corresponding reduction in $p_m$ under storage noise
is quantified in Sec.~\ref{sec:decoder-accuracy}).
Across both error models, $F_m$ remains nearly unchanged over the tested noise range,
because the $\Phi$-projection converts
these errors primarily into a lower acceptance probability.
Panel~(d) compares the resource requirements in the absence of noise on logarithmic scales,
plotting the mean mirror calls per accepted output $(2m+1)/p_m$
against the mean natural-state copies per accepted output $1/p_m$ for $m=0,\ldots,5$.}
\label{fig:grover_noise}
\end{figure*}

The $\Phi$-projection onto $|\Phi\rangle_{BB'}$ determines
which trajectories are accepted, and
Fig.~\ref{fig:grover_noise} shows the simulation results for these two error models
as a function of the error strength and the number of amplification rounds.
In these numerical results,
both error models primarily reduce the acceptance probability,
while the conditional fidelity changes less,
although this behavior depends on the noise model and is not assumed to hold for general errors.
In Fig.~\ref{fig:grover_noise}(a)--(c),
the curves for different noise strengths nearly coincide,
demonstrating the robustness of the amplified protocol over the tested error range,
whereas Fig.~\ref{fig:grover_noise}(d) summarizes the corresponding resource trade-off.

Finally,
for the Dicke benchmark at $N = 2$, $g = 2$, and $t = 5$ (GHZ input)
with the larger probe dimension $d_B = 18$,
extending the decoder-error check of Fig.~\ref{fig:grover_decoder} gives
an oracle acceptance probability that peaks at $m = 1$ with $p_1 = 0.79$
and an oracle fidelity that peaks at $m = 3$ with $F_3 = 0.77$.
All $18$ controlled coupling perturbations and all $3$ decoders
from noisy iTAM fits lie below the bounds of Theorem~\ref{thm:grover_stability},
and for $m \le 3$ the largest ratio between the observed deviation
and the bound is $0.041$ for $p_m$ and $0.0038$ for $F_m$.

\subsection{Generality of iTAM across Hamiltonians}
\label{app:extended_results}

We test the executable iTAM decoder for three different Hamiltonians,
namely the Dicke model,
a generalized Jaynes--Cummings model with counter-rotating terms,
and an XXZ spin chain coupled transversely to a cavity.
With $S^\alpha = \sigma^\alpha/2$ and $S^\pm = S^x \pm i S^y$
(so that $S^+ = \ket{\uparrow}\bra{\downarrow}$
and $S^- = \ket{\downarrow}\bra{\uparrow}$),
the generalized Jaynes--Cummings model with a single spin is
\begin{align}
H_{\rm JC}
= \omega_0 a^\dagger a
+ \omega_z S^z
&+ g \left( a^\dagger S^- + a S^+ \right) \nonumber \\
&+ 0.4 \,g \left( a S^- + a^\dagger S^+ \right),
\end{align}
where the first coupling term is the rotating-wave term and
the second is the counter-rotating term with the fixed relative strength $0.4$.
The Dicke Hamiltonian is given
in Eq.~\eqref{eq:H_spph} of Sec.~\ref{sec:benchmark_models},
and the XXZ chain coupled to a cavity is
\begin{align}
H_{\rm XXZ}^{(c)}
=&\, J\sum_i\left( S^x_i S^x_{i+1} + S^y_i S^y_{i+1} + \Delta S^z_i S^z_{i+1} \right) \nonumber \\
 &+  \omega_0 a^\dagger a + g\,(a + a^\dagger) \sum_i S^c_i,
\end{align}
with $c = x$, the transverse coupling (Eq.~\eqref{eq:H_XXZ_c}).
The transverse chain has no continuous symmetry and is the case used
for the iTAM tests of this subsection (Table~\ref{tab:generality},
and the noise study of Appendix~\ref{sec:itam_numerics}),
while Fig.~\ref{fig:grover_gen} uses its disordered variant
$H_{\rm XXZ\text{-}dis}$ of Sec.~\ref{sec:benchmark_models}.
All three models violate excitation-number conservation,
and we compare the decoder obtained from fitted couplings with the oracle decoder
constructed from the exact Hamiltonian.

The fits use two probe autocorrelation channels at infinite temperature
with time spacing $\Delta t = 0.05$,
using a fitting window of $t_{\rm learning} = 2.5$
for the Dicke and generalized JC models and $t_{\rm learning} = 5$ for the XXZ model.
We constrain the couplings to be positive
and use several initial guesses within $\pm30\%$ of the reference values.
For the Dicke and generalized JC models we fit $(\omega_0,\omega_z,g)$,
where the generalized JC model uses $\omega_z = 1.2$ and input $|\uparrow\rangle$,
while for the XXZ model we fit $(J,\Delta,g,\omega_0)$ with reference values
$J = 1$, $\Delta = 0.5$, and $\omega_0 = 1$
under the transverse variant $c = x$,
so that the cavity couples through $g \sum_i S_i^x (a + a^\dagger)$.
Table~\ref{tab:generality} shows the results at $g = 2$ and $t = 5$.
For every model, the learned decoder reproduces the oracle fidelity to numerical precision,
whereas the oracle fidelities differ substantially between models
because their natural dynamics are different.

\begin{table*}[tbp]
\centering
\caption{
\textbf{Comparison of oracle and learned decoders across Hamiltonian models.}
Conditional fidelity $F^{\rm cond}$ is reported for three Hamiltonian models at $g=2$ and $t=5$
(with GHZ input for the Dicke and transversely coupled XXZ models,
and $|\!\uparrow\rangle$ input for the generalized Jaynes--Cummings model).
The iTAM decoder uses Hamiltonian parameters fitted
from noiseless $\beta = 0$ probe autocorrelations,
while the oracle uses the exact Hamiltonian.
All three models violate excitation-number conservation ($\norm{[H,\Nexc]}_F > 0$).
The last column gives the absolute fidelity difference
$|\Delta F| = |F_{\rm iTAM} - F_{\rm oracle}|$.}
\label{tab:generality}
\setlength{\tabcolsep}{6pt}
\begin{tabular}{@{}lcccc@{}}
\toprule
Model
& $(N,n_{\rm cav})$
& $F_{\rm oracle}$
& $F_{\rm iTAM}$
& $|\Delta F|$ \\
\midrule
Dicke
& $(2,8)$
& $0.5982$
& $0.5982$
& $4.4 \times 10^{-16}$ \\
Generalized JC
& $(1,10)$
& $0.9811$
& $0.9811$
& $2.2 \times 10^{-16}$ \\
XXZ + cavity
& $(3,6)$
& $0.2400$
& $0.2400$
& $8.3 \times 10^{-17}$ \\
\bottomrule
\end{tabular}
\end{table*}

Over the coupling ranges $g \in [0.5,3]$ (Dicke and generalized Jaynes--Cummings)
and $[0.5,2.5]$ (XXZ),
the maximum fidelity differences over the tested ranges are
$2.4 \times 10^{-15}$, $6.2 \times 10^{-15}$, and $4.7 \times 10^{-16}$
for the three models, respectively,
and the fitted coupling errors remain below $1.2 \times 10^{-13}$.
The XXZ model has a relatively low oracle fidelity,
typically between $0.20$ and $0.25$ in the tested range,
which reflects the dynamics of that model
rather than an error in the learned decoder.
The oracle and iTAM fidelities agree to numerical precision across these ranges,
and the norm $\|[H,N_{\rm exc}]\|_F$ is large and nonzero,
confirming that the models do not conserve excitation number
(the curves are not plotted separately,
and Table~\ref{tab:generality} gives the values at $g = 2$).

\subsection{System-size dependence of iTAM identifiability}
\label{sec:app_sysize}

We repeat the iTAM fit for $N=2,\ldots,5$
with $n_{\rm cav}=6$, $g=2$, and GHZ input,
and Table~\ref{tab:system-size} reports
the resulting oracle recovery quantities and fitting accuracy.
The local identifiability becomes weaker as $N$ increases,
with the smallest singular value of $J_C$ decreasing from $0.293$ to $0.0825$
and its condition number increasing from $15$ to $46$.
Nevertheless, the learned decoder continues to
reproduce the oracle fidelity to numerical precision.
Although the oracle fidelity also decreases over this size range,
this behavior is a property of the recovery dynamics at fixed probe size
and does not follow from the fitting error.
For $N = 3$, we also test a larger probe with $n_{\rm cav} = 12$,
which gives
\begin{equation}
\begin{gathered}
F_{\rm oracle}^{\rm cond} = 0.380, \qquad p^{\rm acc} = 0.101, \\
w_{\rm acc} = 0.0384, \qquad 1/d_A = 0.125.
\end{gathered}
\end{equation}
The reduced-state purity is $0.307$,
giving
$\delta_{\rm acc} = \frac{1-0.307}{8} \approx 0.0866$ (Eq.~\eqref{eq:delta_def}),
while the fit gives $\sigma_{\min}(J_C) = 0.089$ and
$|\Delta F| = 3.1 \times 10^{-15}$.

\begin{table*}[tbp]
\centering
\caption{
\textbf{Effects of system size on recovery and Hamiltonian learning.}
Oracle recovery and local identifiability are evaluated in the Dicke model
as the number of spins $N$ increases ($g=2$, $t=5$, GHZ input, noiseless iTAM fit).
The cavity dimension is fixed at $n_{\rm cav} = 6$ ($d_B = 6$),
so the system and total dimensions are $d_A = 2^N$ and $d_{AB} = d_A d_B$.
Here, $\sigma_{\min}(J_C)$ denotes the smallest singular value of the autocorrelation Jacobian
and $|\Delta F| = |F^{\rm cond}_{\rm iTAM} - F^{\rm cond}_{\rm oracle}|$.
The accepted overlap satisfies the universal upper bound for unamplified recovery
$w_{\rm acc} \le 1/d_A$ in every case.}
\label{tab:system-size}
\setlength{\tabcolsep}{6pt}
\begin{tabular}{@{}cccccccc@{}}
\toprule
$N$
& $d_{AB}$
& $F^{\rm cond}_{\rm oracle}$
& $p^{\rm acc}$
& $w_{\rm acc}$
& $1/d_A$
& $\sigma_{\min}(J_C)$
& $|\Delta F|$ \\
\midrule
$2$ &  $24$ & $0.675$  & $0.167$  & $0.113$   & $0.25$    & $0.293$  & $5.9 \times 10^{-15}$ \\
$3$ &  $48$ & $0.296$  & $0.148$  & $0.0439$  & $0.125$   & $0.230$  & $8.3 \times 10^{-16}$ \\
$4$ &  $96$ & $0.246$  & $0.0646$ & $0.0159$  & $0.0625$  & $0.184$  & $2.8 \times 10^{-16}$ \\
$5$ & $192$ & $0.0760$ & $0.0975$ & $0.00741$ & $0.03125$ & $0.0825$ & $2.8 \times 10^{-17}$ \\
\bottomrule
\end{tabular}
\end{table*}

\subsection{Finite-shot errors and local identifiability}
\label{sec:app_finite-shot}

We next examine how measurement noise affects the fitted Hamiltonian
and the resulting decoder in the benchmark with
$N=2$, $n_{\rm cav}=6$, $g=2$, $t=5$, and GHZ input.
The two probe observables are $\{\hat n, X\}$ with $X = a+a^\dagger$,
and we use $51$ time samples with $\Delta t = 0.05$ and $t_{\rm learning} = 2.5$.
Both the autocorrelation measurements and the recovery circuit
use the same truncated cavity Hilbert space,
and the natural system is maximally mixed during the autocorrelation measurements.
For each time sample $t_k$ and observable $O_\alpha \in \{\hat n, X\}$,
we add independent zero-mean Gaussian noise with variance
$\sigma_{O_\alpha}^2(t_k) / n_{\rm shots}$,
where $\sigma_{O_\alpha}^2(t_k)$
is the single-shot variance of the two-time autocorrelation estimator
$o_{\rm i}o_{\rm f}/\mathbb{E}[o_{\rm i}^2]$
defined in Eq.~\eqref{eq:CO_estimator} of Sec.~\ref{sec:autocorr},
and we then refit $(\omega_0,\omega_z,g)$ and construct the learned decoder.
Table~\ref{tab:shot_count} reports means
over $100$ independent noise realizations at each shot count.
The signal, coupling, and Hamiltonian errors
decrease approximately as $n_{\rm shots}^{-1/2}$,
while the accepted-overlap errors remain much smaller than the stability bounds.
Across all $300$ realizations,
the largest ratio of the observed overlap error to its bound is $7.0\times10^{-3}$.

\begin{table*}[tbp]
\centering
\caption{
\textbf{Effects of a finite number of measurements on Hamiltonian learning and recovery.}
Results are shown for the Dicke benchmark
($N=2$, $n_{\rm cav}=6$, $g=2$, $t=5$, GHZ input, with $51$ time samples
up to $t_{\rm learning}=2.5$ for $\{\hat n, X\}$),
where $n_{\rm shots}$ denotes the number of shots per time sample.
Columns~2--6 report means over $100$ independent noise realizations at each shot count.
The final two columns compare the accepted-overlap error
$|\delta w_{\rm acc}| = |w_{\rm acc}^{\rm iTAM} - w_{\rm acc}^{\rm oracle}|$
with the stability bound $2|t|\epsilon_{\rm fit}$ of Eq.~\eqref{eq:wacc_stab}.}
\label{tab:shot_count}
\setlength{\tabcolsep}{6pt}
\begin{tabular}{@{}cccccc@{}}
\toprule
$n_{\rm shots}$
& $\norm{\delta\mathbf C}$
& $\norm{\hat\lambda-\lambda}$
& $\epsilon_{\rm fit}$
& $|\delta w_{\rm acc}|$
& Bound \\
\midrule
$10^4$
& $2.6 \times 10^{-2}$
& $9.6 \times 10^{-3}$
& $2.6 \times 10^{-2}$
& $8.7 \times 10^{-4}$
& $2.6 \times 10^{-1}$ \\
$10^6$
& $2.6 \times 10^{-3}$
& $9.3 \times 10^{-4}$
& $2.5 \times 10^{-3}$
& $1.7 \times 10^{-5}$
& $2.5 \times 10^{-2}$ \\
$10^8$
& $2.6 \times 10^{-4}$
& $1.0 \times 10^{-4}$
& $2.6 \times 10^{-4}$
& $1.7 \times 10^{-6}$
& $2.6 \times 10^{-3}$ \\
\bottomrule
\end{tabular}
\end{table*}

The local sensitivity of the fit is determined by the signal Jacobian
$J_C = \partial\mathbf C/\partial\lambda$,
whose smallest singular values and condition numbers
are shown in Table~\ref{tab:jacobian_condition}.
The smallest singular value is lowest at weak coupling.
At the benchmark coupling $g = 2$,
the singular values are approximately $4.53$, $0.74$, and $0.29$.
For isotropic signal noise,
these values give an expected coupling-error-to-signal-error ratio of approximately $0.36$,
which agrees closely with the observed ratio of approximately $0.37$.

\begin{table}[tbp]
\centering
\caption{
\textbf{Local identifiability of Hamiltonian parameters from probe autocorrelations.}
Results are shown for the Dicke model at infinite temperature ($\beta=0$)
with $N=2$ and $n_{\rm cav}=6$.
Columns report the smallest singular value $\sigma_{\min}(J_C)$ and condition number
$\operatorname{cond}(J_C) = \sigma_{\max}(J_C)/\sigma_{\min}(J_C)$ of the signal Jacobian
$J_C = \partial\mathbf{C}/\partial\lambda$ with respect to $\lambda = (\omega_0, \omega_z, g)$
across coupling strengths $g$, evaluated using $\{\hat n, X\}$ over $51$ time samples
($\Delta t = 0.05$, $t_{\rm learning} = 2.5$).}
\label{tab:jacobian_condition}
\setlength{\tabcolsep}{6pt}
\begin{tabular}{@{}ccc@{}}
\toprule
$g$ & $\sigma_{\min}(J_C)$ & $\operatorname{cond}(J_C)$ \\
\midrule
$0.5$ & $0.041$ & $194$ \\
$1$   & $0.092$ &  $67$ \\
$2$   & $0.293$ &  $15$ \\
$4$   & $0.237$ &  $18$ \\
\bottomrule
\end{tabular}
\end{table}

We can also combine local identifiability with the stability theorem.
Let $\gamma = \sigma_{\min}(J_C) > 0$
and suppose that the fitted parameters remain in a neighborhood
where the local inverse of the signal map is valid,
so that for signal error $\varepsilon_C$ we have
$\norm{\hat\lambda-\lambda}_2 \le \varepsilon_C/\gamma + O(\varepsilon_C^2)$.
For a linear Hamiltonian model $H(\lambda) = \sum_\mu \lambda_\mu H_\mu$,
we define $L_H = \bigl( \sum_\mu \norm{H_\mu}_{\rm op}^2 \bigr)^{1/2}$,
which gives $\epsilon_{\rm fit} \le L_H \norm{\hat\lambda-\lambda}_2$.
Theorem~\ref{thm:main} then gives
\begin{equation}
|\Delta F^{\rm cond}|
\le \frac{2 |t| L_H \varepsilon_C}{\gamma \sqrt{p_{\max}}}
+ O(\varepsilon_C^2).
\label{eq:finite_shot_fidelity_bound}
\end{equation}
For $M$ measurement points with $n$ shots per point,
the signal error scales as $\varepsilon_C = O(\sqrt{M/n})$
when the relevant variance bounds are fixed,
so reaching fidelity error at most $\delta$ requires
\begin{equation}
n = O\left( \frac{M|t|^2L_H^2}{\gamma^2p_{\max}\delta^2} \right)
\end{equation}
shots per point, with total shot count $Mn$.
This result gives polynomial scaling with the target precision $\delta^{-1}$,
although it does not establish efficiency in the system size,
since $\gamma$, $L_H$, $p_{\max}$, and the measurement variance
may depend strongly on that size.
Moreover, the bound assumes a correct Hamiltonian model,
a fixed gauge, convergence to the correct local fit,
positive acceptance probabilities, and the pure-input fidelity
considered in Theorem~\ref{thm:main},
while the Gaussian noise model approximates finite-shot fluctuations
and does not represent the exact distribution of the individual probe measurements.

\subsection{Noise robustness of iTAM}
\label{sec:itam_numerics}

We also examine how errors in the autocorrelation data affect
the fitted Hamiltonian and conditional fidelity.
For the Dicke model,
we use $N = 2$, $n_{\rm cav} = 6$ with $g \in [0.3,5]$,
and $n_{\rm cav} = 8$ with $g \in [0.5,3]$,
where the measured observables are $\{\hat n, X\}$
with $\Delta t = 0.05$ and $t_{\rm learning} = 2.5$.
Without measurement noise,
all fitted couplings agree with the true values to within $10^{-13}$,
and the resulting fidelity differences remain below $10^{-13}$.
We then add Gaussian noise of standard deviation $\sigma_{\rm noise}$
to the autocorrelation data.
Table~\ref{tab:aprime_noise} reports the results
for $n_{\rm cav} = 8$, $g = 2$, and $t=5$
using $200$ independent realizations at each nonzero noise level,
where we separate the coupling errors from the fidelity errors
to make the statistics easier to compare.
The mean coupling error grows approximately linearly with $\sigma_{\rm noise}$,
and at $\sigma_{\rm noise} = 10^{-3}$
the largest fidelity error is $2.6 \times 10^{-3}$.
At higher noise levels,
the fidelity errors develop a broader distribution.
For $\sigma_{\rm noise} = 10^{-2}$,
$3.0\%$ of the realizations have $|\Delta F| > 0.1$,
and at $3 \times 10^{-2}$ the fraction increases to $46\%$,
so the maximum errors become much larger than the median errors.

\begin{table*}[tbp]
\centering
\caption{
\textbf{Effects of autocorrelation noise on Hamiltonian learning and recovery.}
Results are shown for the Dicke model
with $N=2$, $n_{\rm cav}=8$, $g=2$, $t=5$, and a GHZ input state.
The oracle conditional fidelity is $F^{\rm cond}_{\rm oracle} = 0.5982$.
The upper subtable reports the maximum absolute error
among the fitted parameters $\lambda = (\omega_0, \omega_z, g)$ in each realization.
The lower subtable reports the absolute conditional-fidelity error
$|\Delta F| = |F^{\rm cond}_{\rm iTAM} - F^{\rm cond}_{\rm oracle}|$
together with the conditional fidelity $\langle F_{\rm iTAM}\rangle$
averaged over noise realizations.
Statistics are taken over $200$ independent noise realizations per nonzero noise level.}
\label{tab:aprime_noise}
\setlength{\tabcolsep}{6pt}
\begin{tabular}{@{}ccccc@{}}
\toprule
 & \multicolumn{4}{c}{$\max_\mu |\hat\lambda_\mu-\lambda_\mu|$} \\
\cmidrule(lr){2-5}
$\sigma_{\rm noise}$ & Mean & Median & 90th percentile & Maximum \\
\midrule
$0$
& $< 10^{-13}$
& $< 10^{-13}$
& $< 10^{-13}$
& $< 10^{-13}$ \\
$10^{-3}$
& $3.9 \times 10^{-3}$
& $3.5 \times 10^{-3}$
& $7.5 \times 10^{-3}$
& $1.1 \times 10^{-2}$ \\
$10^{-2}$
& $3.8 \times 10^{-2}$
& $3.2 \times 10^{-2}$
& $7.3 \times 10^{-2}$
& $1.5 \times 10^{-1}$ \\
$3 \times 10^{-2}$
& $1.3 \times 10^{-1}$
& $1.1 \times 10^{-1}$
& $2.3 \times 10^{-1}$
& $4.3 \times 10^{-1}$ \\
\bottomrule
\end{tabular}

\vspace{1em}

\begin{tabular}{@{}cccccc@{}}
\toprule
 & \multicolumn{4}{c}{$|\Delta F|$} & $\langle F_{\rm iTAM}\rangle$ \\
\cmidrule(lr){2-5}
$\sigma_{\rm noise}$ & Mean & Median & 90th percentile & Maximum & \\
\midrule
$0$
& $4.4 \times 10^{-16}$
& $4.4 \times 10^{-16}$
& $4.4 \times 10^{-16}$
& $4.4 \times 10^{-16}$
& $0.5982$ \\
$10^{-3}$
& $7.5 \times 10^{-4}$
& $6.5 \times 10^{-4}$
& $1.5 \times 10^{-3}$
& $2.6 \times 10^{-3}$
& $0.5982$ \\
$10^{-2}$
& $1.5 \times 10^{-2}$
& $6.0 \times 10^{-3}$
& $1.7 \times 10^{-2}$
& $3.6 \times 10^{-1}$
& $0.5904$ \\
$3 \times 10^{-2}$
& $1.3 \times 10^{-1}$
& $5.7 \times 10^{-2}$
& $3.1 \times 10^{-1}$
& $3.9 \times 10^{-1}$
& $0.4758$ \\
\bottomrule
\end{tabular}
\end{table*}

In addition,
we test a transversely coupled XXZ chain with parameters
$(J, \Delta, g, \omega_0)$.
The noiseless fit determines all four parameters
to within $1.8 \times 10^{-13}$
and reproduces the oracle fidelity to numerical precision.
We repeat the fit for $100$ noise realizations at each level,
with $g=2$, $t=5$, and $t_{\rm learning}=5$.
With $\sigma_{\rm noise} = 10^{-3}$,
the mean relative errors in the cavity-facing couplings $g$ and $\omega_0$
are $3.2 \times 10^{-4}$ and $3.2 \times 10^{-4}$,
whereas the corresponding errors in the natural-system couplings $J$ and $\Delta$ are
$34\%$ and $29\%$, with medians $11\%$ and $9\%$.
At $\sigma_{\rm noise} = 10^{-2}$,
the mean relative errors in $J$ and $\Delta$ increase to $110\%$ and $56\%$.
Nevertheless, the mean fidelity errors at the two noise levels are only
$4.4 \times 10^{-4}$ and $1.5 \times 10^{-3}$, respectively,
and the largest observed fidelity error is $1.4 \times 10^{-2}$.
In this benchmark,
the poorly determined natural-system parameters
therefore have relatively little effect on the recovered fidelity.

\subsection{Effects of model mismatch}
\label{sec:app_mismatch}

Finally,
we test perturbations outside the fitted Hamiltonian family.
Let
\begin{equation}
H_{\rm true} = H(\lambda) + \kappa V,
\end{equation}
where $V$ cannot be represented by changing the fitted parameters.
Each perturbation is normalized to unit operator norm, $\norm{V}_{\rm op} = 1$,
so that $\kappa$ is the Hamiltonian error it introduces.
The odd perturbation is
$V = J_z(a+a^\dagger)/\norm{J_z(a+a^\dagger)}_{\rm op}$,
and the two even ones are
$V = J_x^2/\norm{J_x^2}_{\rm op}$ and
$V = J_z a^\dagger a/\norm{J_z a^\dagger a}_{\rm op}$,
all for $N=2$ and $n_{\rm cav}=6$ at $g=2$ and $t=5$.
The coupling $\hat\lambda = (\hat\omega_0,\hat\omega_z,\hat g)$
is fitted to the autocorrelations of $H_{\rm true}$
with the procedure of Appendix~\ref{sec:Saprime}.
The accepted-overlap error is
$\delta w_{\rm acc} = |w_{\rm acc}^{\rm fit}-w_{\rm acc}^{\rm oracle}|$,
where both overlaps are evaluated with the dynamics of $H_{\rm true}$
and the decoder is built from $H(\hat\lambda)$
for the first and from $H_{\rm true}$ for the second.
Analogous to Eq.~\eqref{eq:eps_tot},
the total Hamiltonian error must then include the unmodeled perturbation,
\begin{equation}
\begin{split}
\epsilon_{\rm total}
&= \norm{H_{\rm true}^{*} - H(\hat\lambda)^{*}}_{\rm op} \\
&\le |\kappa| \norm{V}_{\rm op}
+ \sum_\mu |\hat\lambda_\mu-\lambda_\mu| \norm{H_\mu}_{\rm op}.
\end{split}
\end{equation}
Thus, a small fitting error does not necessarily imply a small Hamiltonian error.

Parity symmetry can suppress the leading response to some perturbations.
For the Dicke model, define
\begin{equation}
\Gamma = \exp\left[ i\pi\left(a^\dagger a+J_z+\frac N2\right) \right],
\end{equation}
so that the unperturbed Hamiltonian satisfies $\Gamma H \Gamma^\dagger = H$.
If $V$ is parity odd, $\Gamma V \Gamma^\dagger = -V$,
then $\Gamma H_{\rm true}(\kappa) \Gamma^\dagger = H_{\rm true}(-\kappa)$.
For probe observables that transform as $\Gamma O \Gamma^\dagger = \pm O$,
the two signs cancel in the autocorrelation function,
giving $C_O(t;\kappa) = C_O(t;-\kappa)$,
so the signal has no linear response to $\kappa$ at the origin.
If the local least-squares solution is unique and varies smoothly with $\kappa$,
its fitted parameters satisfy $\hat\lambda(\kappa) = \hat\lambda(-\kappa)$,
and under these assumptions the parameter shift is $O(\kappa^2)$.
The same symmetry applies to the recovery quantities when the input has definite parity,
$\Gamma_A\ket{\psi} = \pm\ket{\psi}$,
for which the acceptance probability and conditional fidelity
are even functions of $\kappa$.

In the GHZ benchmark, we find
\begin{equation}
\norm{\hat\lambda-\lambda}
\approx
1.3 \times 10^{-2} \kappa^2,
\qquad
|\delta w_{\rm acc}|
\approx
4.4 \times 10^{-3} \kappa^2
\end{equation}
over $\kappa\in[10^{-3},10^{-1}]$.
However,
for a random two-spin input without definite parity,
the recovery probability need not be even.
At $\kappa = 0.1$,
the simulation gives
$p^{\rm acc}(\kappa) - p^{\rm acc}(-\kappa) \approx -6.3 \times 10^{-4}$
with the decoder fixed at $H(\lambda)$,
and its magnitude stays below $9 \times 10^{-4}$ for eight random inputs.
By contrast, for parity-even perturbations,
a linear response is allowed,
and Table~\ref{tab:model_mismatch} shows
the observed accepted-overlap errors for two such perturbations.
These errors increase with the perturbation strength,
but not with a common power law over the tested range,
and they remain substantially below the worst-case stability estimate,
which scales linearly with the Hamiltonian error.

\begin{table}[tbp]
\centering
\caption{
\textbf{Recovery errors caused by Hamiltonian model mismatch.}
The table reports the accepted-overlap errors
$\delta w_{\rm acc} = |w_{\rm acc}^{\rm fit} - w_{\rm acc}^{\rm oracle}|$
when the true Hamiltonian contains an additional parity-preserving interaction,
$H_{\rm true} = H(\lambda) + \kappa V$, with $V$
of unit operator norm ($\norm{V}_{\rm op} = 1$) in the Dicke benchmark
($N=2$, $n_{\rm cav}=6$, $g=2$, $t=5$, GHZ input, noiseless iTAM fit).
The column headings specify the operators $V$ before normalization to unit operator norm,
and both overlaps are evaluated under the true dynamics $H_{\rm true}$.}
\label{tab:model_mismatch}
\setlength{\tabcolsep}{6pt}
\begin{tabular}{@{}ccc@{}}
\toprule
$\kappa$ & $V = J_x^2$ & $V = J_z a^\dagger a$ \\
\midrule
$10^{-3}$ & $4.3 \times 10^{-6}$ & $8.8 \times 10^{-6}$ \\
$10^{-2}$ & $6.3 \times 10^{-5}$ & $9.1 \times 10^{-5}$ \\
$10^{-1}$ & $2.7 \times 10^{-3}$ & $1.2 \times 10^{-3}$ \\
\bottomrule
\end{tabular}
\end{table}

\clearpage
\bibliography{refs_hp}

\end{document}